\documentclass[amsmath,onecolumn,a4paper, floatfix,nofootinbib, prx, aps, usenames, dvipsnames,11pt,unpublished]{quantumarticle}
\pdfoutput=1

\usepackage[utf8]{inputenc}
\usepackage[english]{babel}
\usepackage[T1]{fontenc}
\usepackage{natbib}
\usepackage{bbold}

\usepackage[nottoc]{tocbibind} %Add bibliography in the table of contents, unnumbered

\usepackage[]{fancyhdr} % Headers and footers

\usepackage[page]{totalcount}

\usepackage{qcircuit} % QCircuit

\usepackage[usenames,dvipsnames, table]{xcolor}
\usepackage{graphicx}
\usepackage{float}
\usepackage{afterpage} % \afterpage{...}: used for a figure whose caption has a footnote
\usepackage[ colorlinks = true, 
             linkcolor = MidnightBlue,
             urlcolor  = MidnightBlue,
             citecolor = orange,
             anchorcolor = ForestGreen,
]{hyperref} 
\usepackage{bookmark} % builds the PDF bookmarks

\usepackage[sans]{dsfont} % contains font for identity character
\usepackage{bbm}
\usepackage[mathscr]{euscript}
\usepackage{cancel} %to strike out things

\usepackage{chngcntr}

\usepackage{tcolorbox} %boxes 
\usepackage{framed}
\usepackage{mdframed}
\usepackage{makecell}
\usepackage{amsmath, amssymb, amsfonts, amsthm}
\usepackage{units}
\usepackage{mathtools}
\usepackage{thmtools, thm-restate} %pretty  and restatable theorems

\usepackage{ucs}
\usepackage{subcaption}
\usepackage{adjustbox}
\usepackage{csquotes}
\usepackage{epigraph}

\usepackage{cleveref}

\usepackage{enumerate}
\usepackage{booktabs}
\usepackage{relsize}
\tcbuselibrary{theorems}

\usepackage{tikz}
\usetikzlibrary{positioning}
\usetikzlibrary {arrows.meta}

\usepackage{caption}

\usepackage{longtable}
\usepackage{booktabs}
\usepackage{array}

\tcbset{colback=orange!5,colframe=orange!75!yellow, 
fonttitle= \bfseries, float=htb}

\definecolor{lightorange}{RGB}{253,245,230}

\newcommand{\footnoterecall}[1]{\hyperref[#1]{\footnotemark[\value{#1}]}}

\declaretheoremstyle[
    spaceabove=6pt, 
    spacebelow=6pt, 
    headfont=\normalfont\bfseries,
    notefont=\mdseries\bfseries, 
    notebraces={(}{)}, 
    bodyfont=\normalfont\itshape,
    postheadspace=1em,
    headpunct={:}]{thmstyle}

\makeatletter
\ifdefined\newcounteralias
  \let\preamble@newcounteralias\newcounteralias
  \renewcommand*{\newcounteralias}[2]{%
    \expandafter\ifx\csname c@#1\expandafter\endcsname\csname c@#2\endcsname
    \else
      \preamble@newcounteralias{#1}{#2}%
    \fi}
\fi
\makeatother

\newtheorem{theorem}{Theorem}[section]
\newtheorem{corollary}[theorem]{Corollary}

\newtheorem{lemma}[theorem]{Lemma}

\newtheorem{definition}[theorem]{Definition}

\AddToHook{cmd/theorem/before}{\crefalias{section}{theorem}}
\AddToHook{cmd/corollary/before}{\crefalias{theorem}{corollary}}
\AddToHook{cmd/principle/before}{\crefalias{theorem}{principle}}
\AddToHook{cmd/lemma/before}{\crefalias{theorem}{lemma}}
\AddToHook{cmd/observation/before}{\crefalias{theorem}{observation}}
\AddToHook{cmd/proposition/before}{\crefalias{theorem}{proposition}}
\AddToHook{cmd/definition/before}{\crefalias{theorem}{definition}}
\AddToHook{cmd/claim/before}{\crefalias{theorem}{claim}}
\AddToHook{cmd/axiom/before}{\crefalias{theorem}{axiom}}
\AddToHook{cmd/assumption/before}{\crefalias{theorem}{assumption}}
\AddToHook{cmd/conjecture/before}{\crefalias{theorem}{conjecture}}
\AddToHook{cmd/example/before}{\crefalias{theorem}{example}}

\numberwithin{equation}{section} % section-relative equation numbering
\counterwithin{figure}{section}
\counterwithin{table}{section}
\makeatletter

\@for\@tempa:=corollary,principle,lemma,observation,proposition,definition,claim,axiom,assumption,conjecture,example\do{%
  \expandafter\edef\csname theH\@tempa\endcsname{\noexpand\theHsection.\noexpand\arabic{theorem}}}
\makeatother

\allowdisplaybreaks

	\newcommand{\blue}[1]{\textcolor{Blue}{#1}}
	\newcommand{\green}[1]{\textcolor{OliveGreen}{#1}}

	\newcommand{\orange}[1]{\textcolor{Orange}{#1}}

\makeatletter
\renewcommand{\sectionmark}[1]{\markboth{\protect\hyperlink{\@currentHref}{\thesection\hskip 1em\relax #1}}{}}
\makeatother

\fancypagestyle{footloose}{%
    \fancyhf{}%
    \fancyfoot[C]{\thepage}
}

\crefname{figure}{Figure}{Figures}
\Crefname{figure}{Figure}{Figures}
\crefname{table}{Table}{Tables}
\Crefname{table}{Table}{Tables}
\crefname{definition}{Definition}{Definitions}
\Crefname{definition}{Definition}{Definitions}
\crefname{theorem}{Theorem}{Theorems}
\Crefname{theorem}{Theorem}{Theorems}
\crefname{lemma}{Lemma}{Lemmas}
\Crefname{lemma}{Lemma}{Lemmas}
\crefname{corollary}{Corollary}{Corollaries}
\Crefname{corollary}{Corollary}{Corollaries}
\crefname{section}{Section}{Sections}
\Crefname{section}{Section}{Sections}
\crefname{appendix}{Appendix}{Appendices}
\Crefname{appendix}{Appendix}{Appendices}
\crefname{equation}{Eq.}{Eqs.}
\Crefname{equation}{Eq.}{Eqs.}
	
    \newcommand{\ket}[1]{\vert  #1 \rangle}

	\renewcommand{\vec}[1]{\mathbf{#1}}

\newcommand{\sink}[1]{{\sigma^{#1}_{\mathrm{sink}}}}
\newcommand{\source}[1]{{\sigma^{#1}_{\mathrm{source}}}}
\newcommand{\pto}[1]{\ \xrightarrow {\ #1\ } \ }
\newcommand{\pfrom}[1]{\ \xleftarrow {\ #1\ } \ }
\newcommand{\refs}{{\mathrm{ref}}}

\newcommand{\initial}[2]{ \lfloor #1  \rfloor^i_{#2}}
\newcommand{\final}[2]{ \lceil #1  \rceil^f_{#2}}

\newcommand{\QuantSystemArg}[4]{\QuantSystem{{#1}}{#2}{#3}\, (#4)}
\newcommand{\TwoPointFunction}[6]{\QuantSystemArg {#6} {#1}{#2|#3}{#4 \to #5}}
\newcommand{\A}[4]{\TwoPointFunction {}{#1}{#2}{#3}{#4}{A}}

\newcommand{\EntR}[3]{\QuantSystemArg S {}{#1|#2}{#3}}
\newcommand{\Ent}[2]{\QuantSystemArg S {}{#1}{#2}}
\newcommand{\T}[2]{T^{#1}(#2)}
\newcommand{\W}[3]{\QuantSystemArg W {#1}{#2}{#3}}
\newcommand{\U}[3]{\QuantSystemArg U {#1}{#2}{#3}}
\newcommand{\Q}[3]{\QuantSystemArg Q {#1}{#2}{#3}}
\newcommand{\QuantSystem}[3]{{#1}^{\, #2}_{#3}}

\newcommand{\DEntR}[2]{\Delta S_{#1|#2}}

\newcommand{\landauer}{{p_\ell}}
\newcommand{\circth}{{\ \circ_{\mathrm{th}}\ }} 

\newcommand{\circpar}{{\ \tilde \circ_{\mathrm{th}}\ }}

\usepackage{tikz}
\usetikzlibrary{arrows}
\usetikzlibrary{arrows.meta, positioning, fit, decorations.pathreplacing, calc}
\usetikzlibrary{decorations.pathmorphing}
\tikzset{wavy/.style={decorate, decoration=snake}}
\usepackage{rotating}
\usetikzlibrary{shapes}
\usetikzlibrary{hobby}
\usetikzlibrary{decorations.markings}

\usepackage{multirow}
\usepackage{collcell}
\usepackage{multicol} %break into cloumns

\usetikzlibrary{tikzmark}

\newcommand{\ApplyGradient}[1]{%
        \pgfmathsetmacro{\PercentColor}{100}
        \hspace{-0.33em}\colorbox{cyan!\PercentColor!white}{}
}

\newcommand{\colorcell}[1]{%
        \hspace{0em}\colorbox{#1}{}
}

\newcolumntype{X}{>{\collectcell\colorcell}c<{\endcollectcell}}

\newcolumntype{R}{>{\collectcell\ApplyGradient}c<{\endcollectcell}}

\newcommand{\SetNumber}[1]{%
        \hspace{0.50em}#1\hspace{0.50em}
}

\newcolumntype{C}{>{\collectcell\SetNumber}c<{\endcollectcell}}
\newcolumntype{M}{>{\collectcell\SetNumber}c<{\endcollectcell}}
\renewcommand{\arraystretch}{0}
\newif\ifcolour
\colourtrue %colour mode
\ifcolour % colour
  \graphicspath{{pics-new/colour/}}
\else % grayscale
  \selectcolormodel{gray}
  \graphicspath{{pics-new/grayscale/}}
\fi

\makeatletter\clubpenalty=10000 \@clubpenalty=\clubpenalty \widowpenalty=10000 \makeatother
\begin{document}

\title{Thermodynamics, from magnets to black holes}

\author{Ladina Hausmann}
\affiliation{Institute for Theoretical Physics, ETH Zurich, 8093 Z\"{u}rich, Switzerland}
\email{hladina@phys.ethz.ch}

\author{Nuriya Nurgalieva}
\affiliation{Foundational Questions Institute}
\affiliation{Institute of Physics, University of Zurich, 8057 Z\"{u}rich, Switzerland}
\affiliation{Institute for Theoretical Physics, ETH Zurich, 8093 Z\"{u}rich, Switzerland}

\author{Renato Renner}
\affiliation{Institute for Theoretical Physics, ETH Zurich, 8093 Z\"{u}rich, Switzerland}
%\email{renner@ethz.ch}

\author{Lídia del Rio}
\affiliation{Institute of Physics, University of Zurich, 8057 Z\"{u}rich, Switzerland}
\affiliation{Institute for Theoretical Physics, ETH Zurich, 8093 Z\"{u}rich, Switzerland}
%\email{I receive too much spam from papers, ask my coworkers.}

\date{}

\begin{abstract}
  We generalise an operational derivation of thermodynamics~\cite{Kammerlander_2020, thermo_thesis} to settings with multiple conserved charges.  We find the generalised second law of thermodynamics, demonstrating that \emph{information} can be used as a universal resource to trade between different  conserved charges, like angular momentum and energy, through Landauer erasure protocols. We define a \emph{Landauer potential}, which generalises the concept of free energy, and show how to derive the entropy from it. Our phenomenological approach complements microscopic approaches to quantum thermodynamics~\cite{Brandao_2013,Guryanova_2016,Hinds_Mingo_2018,Yunger_Halpern_2016, Sparaciari_2020}, and can also be applied to macroscopic settings for which we do not necessarily have a microscopic model --- such as black holes, magnetocalorics and generalised process theories. We derive explicit conditions under which textbook thermodynamics (from Carnot engines to Maxwell relations and heat capacities) can be recovered from an operational starting point.  Among other examples, we apply our approach to derive black hole entropy from a minimal set of assumptions, and compare it to other derivations in the literature. 
\end{abstract}

\maketitle

\setlength{\epigraphwidth}{4in}
\epigraph{Nothing is lost... Everything is transformed.}{Michael Ende, \emph{The Neverending Story}}

\thispagestyle{footloose} % No headers on first page

\newpage 

\thispagestyle{footloose} % No headers

\setcounter{tocdepth}{5}
\tableofcontents

%\listoffigures

%\listoftables

\newpage
\phantomsection
\addcontentsline{toc}{section}{Acknowledgements}
\section*{Acknowledgements}
\markboth{Acknowledgements}{}
Let us place the acknowledgements up front, because in 2026, when a 174-page paper pops up on the arXiv, one wonders if humans wrote it. We did! 

\paragraph{Discussions.} 
We are thankful to Rob Spekkens and Philipp Kammerlander for inspiring discussions. In particular, we have learned that in parallel to this project, Philipp Kammerlander started developing an alternative approach to what we call Landauer processes and boxes back in the early 2020s; we direct the interested reader to the author.  We thank Mark Fisher for patient explanations of how thermodynamic concepts are used in practice by condensed-matter physicists.

\paragraph{Funding and institutional support.} We acknowledge support from the Swiss National Science Foundation through SNSF projects No.\ $200021\_188541$ and No.\ $200021\mathrm{E}\_232425$, and through the National Centres of Competence in Research \emph{Quantum Science and Technology} (QSIT) and \emph{SwissMAP}. NN acknowledges support from the Foundational Questions Institute (FQxI). LdR further acknowledges support from  the FQxI grant \emph{Consciousness in the Physical World} and the continued support  of the Essentia Foundation, who fund her position at UZH. Part of the research towards this manuscript took place at the Perimeter Institute for Theoretical Physics, whose hospitality LdR cherishes. 

\paragraph{Author contributions.} RR proposed the idea for this project and supervised initial steps. LdR and NN supervised the project, which started as a master's thesis by LH in 2021. Most proofs by LH, some by LdR. Definitions by LH, NN and LdR. LdR and LH wrote the manuscript. All authors reviewed the manuscript. All figures by NN. Most analogies by LdR. LdR has been living under a rock for the past few years; if you have recent work that should be cited here, please contact LH. No cockroaches were harmed. 

\paragraph{AI use statement.} AI was not used for writing, mathematical derivations, or figures. This manuscript has been written over the course of at least five years, and the only use of AI was in December 2026, to run consistency checks through Claude Fable 5.2, after the whole manuscript was written. We have ignored all ``writing advice'' from the darn thing, and acted only on flagged typos, inconsistencies, and suggestions for making assumptions more explicit. We also ignored suggestions to make things more formal where it would make the manuscript unreadable. The full list of AI suggestions, as well as the prompt used, can be shared.

\paragraph{Navigation.} Pressing the blue arrow in the top right corner of each page brings you back to the table of contents. Clicking on the section name on the top left brings you to the beginning of the section. At the start of \crefrange{sec:systems}{sec:continuous}, a clickable diagram summarises the workflow of each section. There is another diagram reproduced at the end of the introduction and at the start of the conclusions, summarising most of the manuscript.

\newpage
\section{Introduction}
\label{sec:introduction}
\paragraph{Motivation.} Thermodynamics, the cockroach of physics, has been through a lot these last two centuries. It endured revolutions in the concepts of heat, work and entropy, transcended domains of application, from quantum nanoengines to atmospheres, and survived aggravating attempts to undermine it, reminding demons and black holes not even they can escape it. No matter how we try to axiomatise thermodynamics, or whether we try to ignore it altogether when modelling a new physical setting, it always seems to emerge, its laws encroaching on all areas of physics. Despite this ubiquity, or  perhaps because of it, thermodynamics remains one of the most poorly taught disciplines in undergraduate physics degrees. This is of course a subjective claim, and one that can cause strong gut reactions among experts. Before you look away, please indulge us for a minute and try to remember your first lectures in thermodynamics. Compared to how you learned electromagnetism, quantum mechanics or calculus, where did the notions seem clearest and best motivated?  If, like us, you have had to teach thermodynamics, we are willing to bet that it was not your favourite assignment. Some of us have worked on quantum thermodynamics for a decade, and even so we are not happy with the way we connected thermodynamic and statistical entropy in classes: yes, we can derive it rigorously in models like quantum thermodynamics~\cite{Brandao_2013, Weilenmann_2016}, but is there a more general connection that is independent of the substrate? Definitions like quasi-static processes feel at the same time overly formal and hand-wavy. Maxwell relations show up as convenient mathematical properties for continuous state spaces and clever choices of coordinates, but what are the operational principles that would allow us to find them in new physical models? We have learned that information and subjectivity of observers play an important role in thermodynamics, but how central are they, beyond explicit examples of classical and quantum memories? We know that thermodynamics is about more than energy, but are other conserved charges on the same footing? We have been mulling over such questions for years, and this manuscript is our attempt to gain a deeper understanding of thermodynamics. We set out to investigate which aspects of the theory apply at all scales, and which reflect an agent's level of control and description of physical systems.  

\paragraph{Types of approaches to thermodynamics.} Before describing our approach and results, let us frame it in the panorama of thermodynamics research. Acknowledging that there is no taxonomy without bias or exception, we can classify contemporary approaches to thermodynamics into roughly four camps (\cref{tab:taxonomy_thermodynamics}).
\begin{table}[t]
    \centering
{ 
\renewcommand{\arraystretch}{1.4}
\setlength{\tabcolsep}{6pt}
\rowcolors{1}{white}{lightorange}
\small
\begin{tabular} {
    l
    >{\raggedright\arraybackslash}m{0.34\textwidth}
    >{\raggedright\arraybackslash}m{0.40\textwidth}
    } 
  & \textbf{Microscopic} & \textbf{Phenomenological}\\
  \bottomrule
  \textbf{Top-down} & Resource theories of quantum thermodynamics~\mbox{\cite{Brandao_2013,Goold_2016,Vinjanampathy_2016,Ng_2018, Lostaglio_2019}}. & Axiomatic derivations~\mbox{\cite{Caratheodory_1909,Giles_1964,Lieb_1998,Lieb_1999,Lieb_2002,Lieb_2013,Lieb_2014,Thess_2011,Marletto_2016,Hulse_2018,Kammerlander_2020,thermo_thesis}}, abstract resource theories~\mbox{\cite{Coecke2016Resources, Kraemer2021, Gonda2023}}. \\
 \textbf{Bottom-up} & Quantum heat engines~\mbox{\cite{Vaccaro_2011,Brunner_2012,Skrzypczyk_2014,Park2015,Clivaz_2019,Alhambra_2019}}.
 & Carnot's engines~\mbox{\cite{Carnot_1824, Feynman_1963}}, magnetocalorics~\mbox{\cite{Kitanovski_2015}}. \\
 \bottomrule
  
\end{tabular}
\renewcommand{\arraystretch}{1}}
    \caption[Approaches to thermodynamics]{\textbf{Types of approaches to thermodynamics.} Examples sorted by whether they start from a microscopic model of the physics or take a phenomenological approach, and whether they impose conservation laws from the top down or start by looking for explicit useful protocols (bottom-up).}
\label{tab:taxonomy_thermodynamics}
\end{table}
\begin{itemize}
    \item \textbf{Top-down microscopic approaches} include a microscopic model of states and systems, and of the restrictions on allowed operations, defining  a resource theory with an emergent thermodynamic behaviour. For instance, in resource theories of quantum thermodynamics~\cite{Brandao_2013}, states are represented by density operators, thermal states for example have canonical form, and constraints like energy preservation are enforced by forcing quantum transformations to commute with a global Hamiltonian. These approaches succeed at deriving
    thermodynamic laws in general settings that satisfy the microscopic model (like non-relativistic quantum systems~\cite{Goold_2016,Vinjanampathy_2016,Ng_2018}). For an excellent review of these approaches, see~\cite{Lostaglio_2019}.
    
    \item \textbf{Bottom-up microscopic approaches} also start from a microscopic model, but rather than looking for universal restrictions, they search for explicit thermodynamic protocols: this is the case of recent proposals for quantum work extraction or nano quantum heat engines~\cite{Vaccaro_2011,Brunner_2012,Skrzypczyk_2014,Park2015,Clivaz_2019,Alhambra_2019}.  Eventually, the discoveries of these approaches are either incorporated in a top-down theory, or lead to a change in the current theories. One example is how the thorough study of Maxwell's demon's protocol forced us to start modelling agents and their memories more explicitly in thermodynamics~\cite{Bennett1982}. 

    \item \textbf{Top-down phenomenological approaches} derive thermodynamic laws from first principles, like a set of axioms, independently of a microscopic model. The challenge then is to find appropriate implementations to apply the results of these approaches to a wide variety of explicit systems. The first derivations of thermodynamics were naturally phenomenological~\cite{Joule_1854,Clausius_1854,Clausius_1865}; they were later put on an axiomatic basis~\cite{Caratheodory_1909,Giles_1964,Lieb_1998,Lieb_1999,Lieb_2002,Thess_2011,Lieb_2013,Lieb_2014}, and some modern information-inspired derivations follow the same phenomenological and axiomatic approach~\cite{Marletto_2016,Hulse_2018}. Works on general properties of abstract resource theories under minimal composability assumptions~\cite{Coecke2016Resources,Kraemer2021,Gonda2023} also fit in this \emph{category}. 
    
    \item \textbf{Bottom-up phenomenological approaches} try to design explicit thermodynamic protocols independently of the microscopic model, based only on operational properties of the systems at hand. Here we could fit Carnot's original engines~\cite{Carnot_1824, Feynman_1963}, as well as recent attempts to model the thermodynamics of materials such as magnetocalorics, without relying on explicit microscopic models~\cite{Kitanovski_2015}, for example.
\end{itemize} 

\paragraph{Approach of this manuscript.} Here we generalise top-down phenomenological approaches such as Kammerlander and RR's~\cite{Kammerlander_2020, thermo_thesis} to settings with  multiple conserved charges. We do this by explicitly centring the agent who applies the theory. First the agent must list the physical processes that they can implement, like turning knobs, pushing pistons, raising a magnetic field or applying a laser. The agent also tells us how much  it costs them to implement each of these processes: for example, how much a process depletes their batteries, the potential energy gained in some gas expansion, or how much spin they need to invest. These operational costs will define \emph{work}, and tell us which physical properties should be considered conserved charges in the theory (like energy, angular momentum, particle number). We find that even the notion of conserved charge is subjective: for example, in quantum thermodynamics' resource theory of thermal operations, coherence emerges as a conserved resource; however, for an agent with free access to sources of coherence like ideal quantum reference frames, some of these constraints are lifted, and they recover only the constraints and monotones of semi-classical treatments of thermodynamics (see~\cite{Lostaglio_2019} for a review). We also allow agents to determine the level of detail and parametrisation of their descriptions of physical systems, and indeed how they arrange a system into subsystems. Equipped with this operational description of states and processes, the agent may then check if it satisfies basic conditions necessary to apply our framework and recover the traditional thermodynamic results. At every step, we offer alternatives that the agent may follow if they find that their model does not fit an assumption of the framework. We see this manuscript as a road map to discover, for any new physical setting, which aspects of thermodynamics apply. Thermodynamics emerges in a similar way to game theory --- a meta-theory that can be very useful to explain the behaviour of  physical systems in a multitude of applications and settings, if a number of basic assumptions are satisfied by the setting.  We believe that most of the assumptions are  minimal and intuitive; a few are still compromises, and may be generalised in future work. Crucially, most assumptions can be tweaked, and it should be straightforward to adapt our derivations and see how much can be recovered. 

\paragraph{Contributions.} 
Our generalisation makes us reconsider the second law of thermodynamics, adapting it to cover exchanges of different conserved charges, for example, energy, electrical charge and angular momentum or spin. One guiding principle is to use \textit{information} as a universal token of exchange to convert between different charges, via Landauer's principle~\cite{Landauer_1961}. Note that multiple conserved charges have been studied in top-down~\cite{Jaynes_1957_1,Jaynes_1957_2,Guryanova_2016,Lostaglio_2017,Hinds_Mingo_2018,Yunger_Halpern_2016,Yunger_Halpern_2016_2,Yunger_Halpern_2018,Ito_2018,Bera_2019,Sparaciari_2020,Majidy_2023} and bottom-up~\cite{Vaccaro_2011,Barnett_2013,Wright_2018,Croucher_2021} microscopic approaches to quantum thermodynamics. This manuscript is inspired by these efforts, and we argue that our framework is more general, in that it can be applied to systems for which we do not have an explicit microscopic model; in particular we apply the results of this framework to black hole thermodynamics (\cref{sec:blackhole}). Moreover, having a phenomenological axiomatic approach to thermodynamics allows us to identify which thermodynamic laws and properties are specific to a microscopic model like quantum physics, and which hold in any physical theory. Our results can be applied to study the thermodynamics of generalised process theories, and other generalisations and foils of quantum mechanics~\cite{Foils2016,Hanggi_2013,Chiribella_2015,Chiribella_2017,Krumm_2017,Selby_2021,Gonda2023}, although we leave explicit examples as future work. We also derive conditions for when we can extrapolate from tested operations to a continuous model, so that the usual textbook thermodynamics concepts apply: $S$-$T$ diagrams, Maxwell relations and heat capacities. 

\begin{figure}[t]
    \centering
    \begin{center}
    \makebox[\textwidth][c]{\includegraphics[width=1.1\textwidth]{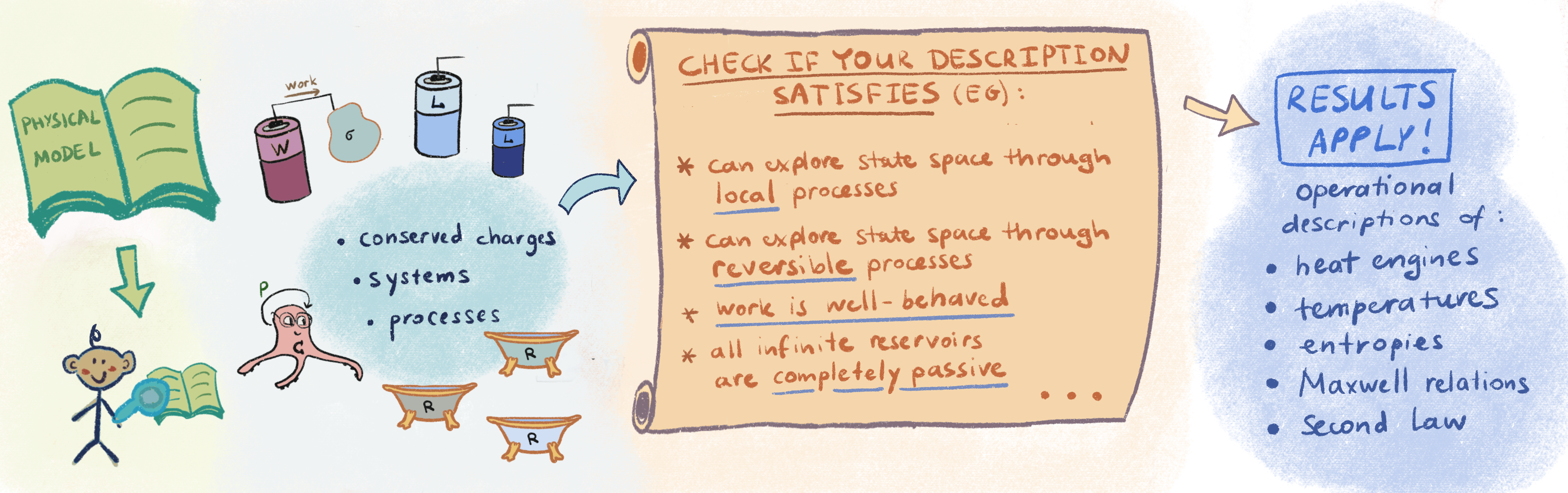}}
    \end{center}
    
    \caption[How to apply this manuscript]{\textbf{How to apply this manuscript.}  Starting from your physical model (a process theory, a description of physical systems, a game), try to identify the key ingredients of a thermodynamic setting: conserved charges, subsystems and processes available to the user. Then check if those satisfy a few basic principles. If so, you can now derive the second law of thermodynamics in your setting, notions of entropy and temperature, Maxwell relations and constructions for heat engines. A more fine-grained version of this diagram can be found at the end of the introduction. 
    }
    \label{fig:recipe}
\end{figure}

\paragraph{How to apply this manuscript.} This manuscript allows you to find thermodynamic descriptions of a large range of physical setups. That is, starting from an operational description of how the reader observes and interacts with a given physical model, resource theory, or new physical phenomenon, we give a recipe to find meaningful entropy measures, temperatures, Carnot engines, the second law, Maxwell relations, heat capacities, and so on. \Cref{fig:recipe} illustrates how to do so: first you identify the accessible systems, processes and conserved charges you wish to analyse; then check which of the properties laid out in this manuscript they satisfy; this tells you which thermodynamic behaviours we can recover in your setting. 
 
\paragraph{Structure of this manuscript.}  In \cref{sec:systems}, we introduce the infrastructure of our approach: an operational notion of processes, systems, work, heat and conserved charges. In \cref{sec:resources}, we consider the building blocks of typical thermodynamic theories, like heat reservoirs, heat engines, batteries and catalysts. In \cref{sec:results}, we derive universal results for theories with one or more conserved charges: generalising the free energy through a Landauer potential, converting between different types of work, entropy, the Clausius theorem and Carnot efficiency. In \cref{sec:continuous}, we look at conditions for recovering textbook thermodynamics: we start by considering processes in $S$-$T$ diagrams, expand our models to a continuous state space, and end up with Maxwell relations. 

Applications: In \cref{sec:rotating-gas}, we go through a first pedagogical example, an application to an ideal rotating gas, followed by a second application, to magnetocaloric energy conversion, in \cref{sec:magnetocaloric}. Finally, in \cref{sec:blackhole} we discuss our main application: black hole thermodynamics. In particular, \cref{sec:discussion_literature_holes} contains a somewhat thorough  comparison to other approaches (by Bekenstein, Hawking, Curiel, Wallace and Belgiorno), which we hope is helpful for both experts and newcomers. 

In \cref{sec:conclusion}, we discuss conclusions, open questions and outlook, which concludes the manuscript, just above the 100-page mark. That is, unless the reader would like to learn more about black holes (\cref{appendix:black-hole}) or to go through the proofs (\cref{appendix:proofs}). But then we're hardly to blame. 

The following diagram represents a coarse-grained workflow of our thermodynamic framework, and is reproduced at the start of the conclusions, when (if we did our job right) the reader will have more context to understand it. The rough idea is that we start adding ingredients going from the left to the right, reaching progressively stronger results. For example, the first two steps read as ``from the definitions of connectivity and work we prove the first law; adding complete passivity of unbounded resources we get to the second law''. More fine-grained workflows can be found at the start of the individual sections. 

\vspace{2cm}

\begin{adjustbox}{center}
\begin{tikzpicture}[x=0.0095cm,y=-0.0095cm,
  font=\footnotesize,
  t/.style={anchor=west,inner sep=1pt,align=left},
  hdr/.style={anchor=west,Magenta,inner sep=1pt},
  note/.style={anchor=west,Magenta,inner sep=1pt,font=\scriptsize},
  ar/.style={-{Stealth[length=5pt]}}]

    \node[hdr] at (60,45)   {\underline{Ingredients}};
    \node[hdr] at (280,45)  {\hyperref[sec:systems]{Section~\ref*{sec:systems}}};
    \node[hdr] at (505,45)  {\hyperref[sec:resources]{Section~\ref*{sec:resources}}};
    \node[hdr] at (790,45) {\hyperref[sec:results]{Section~\ref*{sec:results}}};
    \node[hdr] at (1100,45) {\hyperref[sec:results]{Section~\ref*{sec:results}}};
    \node[hdr] at (1400,45) {\hyperref[sec:continuous]{Section~\ref*{sec:continuous}}};
    \node[hdr] at (1670,45) {\hyperref[sec:continuous]{Section~\ref*{sec:continuous}}};
    
    \node[t] at (50,125)  {\hyperref[pos:processes:connectivity]{Connectivity}};
    \node[t] at (50,195)  {\hyperref[pos:work]{Work}};
    \node[t] at (50,315) {\hyperref[lemma:meaningless]{Complete passivity}\\\hyperref[lemma:meaningless]{(of unbounded resources)}};
    \node[t] at (380,430) {\hyperref[def:motile_theory]{Thermal reversibility}};
    \node[t] at (515,525) {\hyperref[def:scalable_theories]{Scalable \& continuous theories}};
    \node[t] at (980,625) {\hyperref[def:quasi-static]{Quasi-static processes}};
    \node[t] at (1150,715) {\hyperref[def:extension_charges]{Continuous theoretical model}};
    \node[t] at (1520,805) {Well-behaved regimes};
    
    \node[t] at (320,145) {\hyperref[def:heat]{1st law}};
    
    \node[t] at (500,145) {\hyperref[lemma:meaningless]{2nd law}};
    \node[t] at (500,210) {\hyperref[def:engines]{Heat engines}};
    \node[t] at (500,295) {\hyperref[def:landauer_box]{Landauer}\\ \hyperref[def:landauer_box]{boxes}};
    
    \node[t] at (780,175) {\hyperref[def:temperature_reservoirs]{Temperature}\\ \hyperref[def:temperature_reservoirs]{(reservoirs)}};
    \node[t] at (780,245) {\hyperref[cor:carnot_efficiency]{Carnot eff.}};
    \node[t] at (780,305) {\hyperref[def:landauer_free_potential]{Potentials}};
    
    \node[t] at (1060,160) {\hyperref[def:state_entropy]{State entropy}};
    \node[t] at (1060,225) {\hyperref[def:entropy_processes]{Process entropy}};
    \node[t] at (1060,285) {\hyperref[thm:entropy_traditional]{Trad.\ 2nd law}};
    \node[t] at (1060,345) {\hyperref[thm:Clausius]{Clausius th.}};
    \node[t] at (1060,405) {\hyperref[theorem:zeroth_law]{0th law}};
    
    \node[t] at (1390,342) {\hyperref[def:operational_temperature]{Temperature}\\ \hyperref[def:operational_temperature]{(systems)}};
    \node[t] at (1395,435) {\hyperref[def:S-T_diagram]{$S$-$\vec{T}$ diagram}};
    
    \node[t] at (1680,325) {\hyperref[def:differential_heat_work]{$\delta Q$}};
    \node[t] at (1680,385) {\hyperref[def:differential_heat_work]{$\delta W$}};
    \node[t] at (1680,443) {\hyperref[thm:TdS]{$\delta Q = T\,\mathrm{d}S$}};
    \node[t] at (1680,525) {\hyperref[thm:xdY]{Coordinate}\\ \hyperref[thm:xdY]{changes}};
    \node[t] at (1675,620) {\hyperref[thm:maxwell_relations]{Maxwell rel.}};
    
    \draw (235,88)--(265,88)--(265,222)--(145,222);
    \draw[ar] (265,148)--(305,148);
    
    \draw (413,88)--(443,88)--(443,365)--(160,365);
    \draw[ar] (443,213)--(485,213);
    
    \draw (690,88)--(720,88)--(720,455)--(375,455);
    \draw[ar] (720,245)--(765,245);
    
    \draw (970,88)--(1000,88)--(1000,553)--(520,553);
    \draw[ar] (1000,285)--(1050,285);
    
    \draw (1305,88)--(1335,88)--(1335,650)--(960,650);
    \draw[ar] (1335,390)--(1375,390);
    
    \draw (1580,88)--(1610,88)--(1610,745)--(1130,745);
    \draw[ar] (1610,443)--(1660,443);
    
    \draw (1200,835)--(1890,835)--(1890,88)--(1850,88);
    \draw[ar] (1685,835)--(1685,880);
    
    \node[t,align=center] at (1450,930) {\hyperref[par:heat_capacities]{(Meaningful) heat capacities}\\ \hyperref[par:heat_capacities]{and phase transitions}};
    \end{tikzpicture}
\end{adjustbox}

\newpage 
\section{Basic definitions: systems, processes, work and heat}
\label{sec:systems}  
\begin{center}
\begin{tikzpicture}[
  >=Latex,
  every node/.style={font=\small},
  arr/.style={->, thick},
  box/.style={draw, rounded corners=2pt, inner sep=4pt, anchor=center, align=center},
  bracket/.style={decorate, decoration={brace, amplitude=6pt, mirror}, thick},
  note/.style={font=\scriptsize\itshape},
]

\node[box,Blue] (sys)   at (-1.6,0)              {Systems\\(Def.~\ref{pos:thermo:systems})};
\node[box,Blue] (ss)    at (1.27,0)   {State space\\(Def.~\ref{def:thermodynamic_states})};
\node[box,Blue] (proc)  at (4.8,0)    {Physical processes\\(Def.~\ref{pos:processes})};
\node[box,BrickRed]  (lc)    at (8.8,0)  {Local connectivity\\(Def.~\ref{pos:processes}, cond.~\ref{pos:processes:connectivity})};

\draw[arr] (sys)  -- (ss);
\draw[arr] (ss)   -- (proc);
\draw[arr] (proc) -- (lc);

\node[box,Blue]  (wc)    at (0,-1.95)   {Conserved charges \\ and work (Def.~\ref{pos:work})};

\node[box,Blue] (eq)  at (0,-3.9)    {Thermodynamically \\ equivalent processes (Def.~\ref{def:thermal_equivalence})};

\node[box,Blue] (tp)  at (4.8,-3.9)   {Thermodynamic \\ processes (Def.~\ref{def:thermodynamic_processes})};

\node[box,BrickRed]  (pi)   at (4.8,-1.95) {Path independence of work \\ (Def.~\ref{pos:work}, cond.~\ref{pos:work:path})};

\node[box,Blue] (ic)    at (8.8,-1.95)    {Internal charge\\(Def.~\ref{thermo:def:internal_Quantity})};
\node[box,Blue] (heat1) at (8.8,-3.9)    {Heat {$\bigl[$1\textsuperscript{st} law$\bigr]$}\\(Def.~\ref{def:heat})};

\draw[arr] (wc) -- (pi);
\draw[arr,BrickRed] (pi) -- (ic);
\draw[arr] (ic) -- (heat1);

\draw[arr] (wc) -- (eq);
\draw[arr] (eq) -- (tp);

\draw[arr,rounded corners=6pt] (proc.south)  -- ++(0,-0.38) -| (wc.north);
\draw[arr,BrickRed] (lc.south)  -- (ic.north);

\end{tikzpicture}
\end{center}

\begin{figure}[t]
    \centering
    \includegraphics[width=\textwidth]{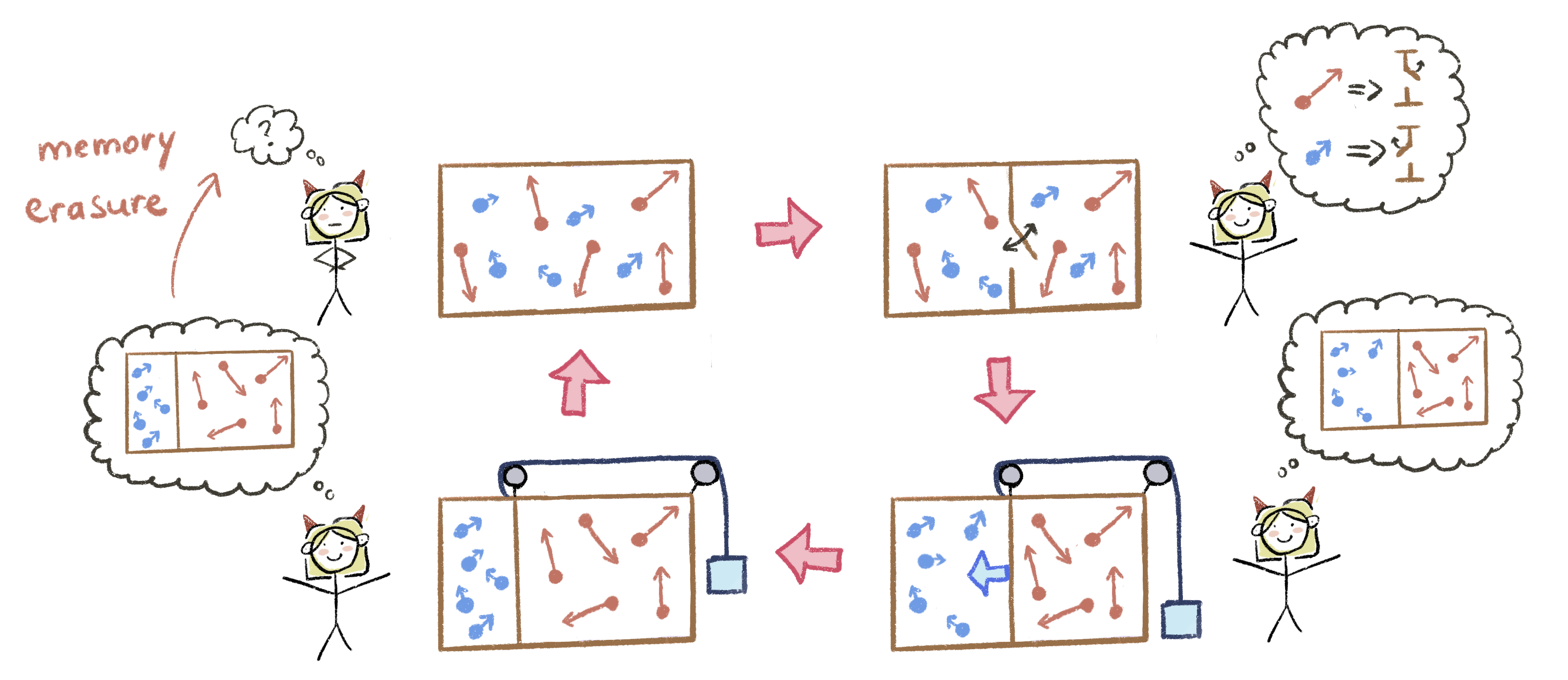}
    \caption[Maxwell's demon]{\textbf{Maxwell's demon.} Throughout the manuscript, we often refer to Maxwell's demon, a thought experiment in which an agent (the demon) has a fine-grained microscopic view and control over an ideal gas. The demon can  control a trapdoor between two gas chambers and open it precisely to allow fast molecules to flow in one direction, and slow ones in the  other~\cite{Maxwell_2001}. This way one chamber is gradually heated up, and the other one cooled down. This temperature difference can be used to extract work, by expanding the hot gas. Thus, naively, it looks like the demon extracts work for free from a gas at a single temperature, contradicting the second law of thermodynamics. This contradiction is resolved when one considers the  demon, or, more accurately, their memory, as a thermodynamic system as well. In order for the process to be cyclic globally, the demon must also reset their memory (of the position and velocity of the gas particles they measured in order to know when to open the door). This memory reset has a cost that at least offsets the work gained in the gas expansion~\cite{Landauer_1961, Bennett1982}. The information the demon gains about the particles in the chamber is physical. Another way to look at this thought experiment is as an example of how two observers (a human and the demon) can model the same physical system at different levels of coarse-graining and description (micro- versus macroscopically), and have access to different processes in practice. Indeed, even if the human can also open and close the trapdoor with a precision of nanoseconds, they do not have the information about the system necessary to use that mechanism to transform the gas to a distinguishable state: they would not know when to open the door so that only fast particles flow to the right compartment.}
    \label{fig:maxwell_demon}
\end{figure}

\paragraph{Starting point.} We start from the perspective of an agent, who is able to manipulate some physical systems through a series of processes; the agent may have their own model for the state space of the systems involved (more or less detailed), and would like to know whether their description is sufficient to recover thermodynamics, or if their model might be  missing out on essential degrees of freedom (like Maxwell's demon's memory, see \cref{fig:maxwell_demon}). The first step is therefore to spell out the agent's model of systems, states and processes, and see if they satisfy basic assumptions needed for thermodynamics. Formally, we define a phenomenological thermodynamic theory through  a triplet $(\Omega, \mathcal P^{\mathrm{phys}}, \mathcal B)$ of systems $S \subseteq \Omega$, physical processes $p\in \mathcal{P}^{\mathrm{phys}}$, and conserved charges $B \in \mathcal B$, specified by the user of the framework when applying it to a physical setting.\footnote{This generalises the definition in~\cite{Kammerlander_2020, thermo_thesis}, which only considers one conserved charge, energy.} Everything else will follow from these building blocks. 

\subsection{Systems}
\begin{figure}[t]
    \centering
    \includegraphics[width=0.7\textwidth]{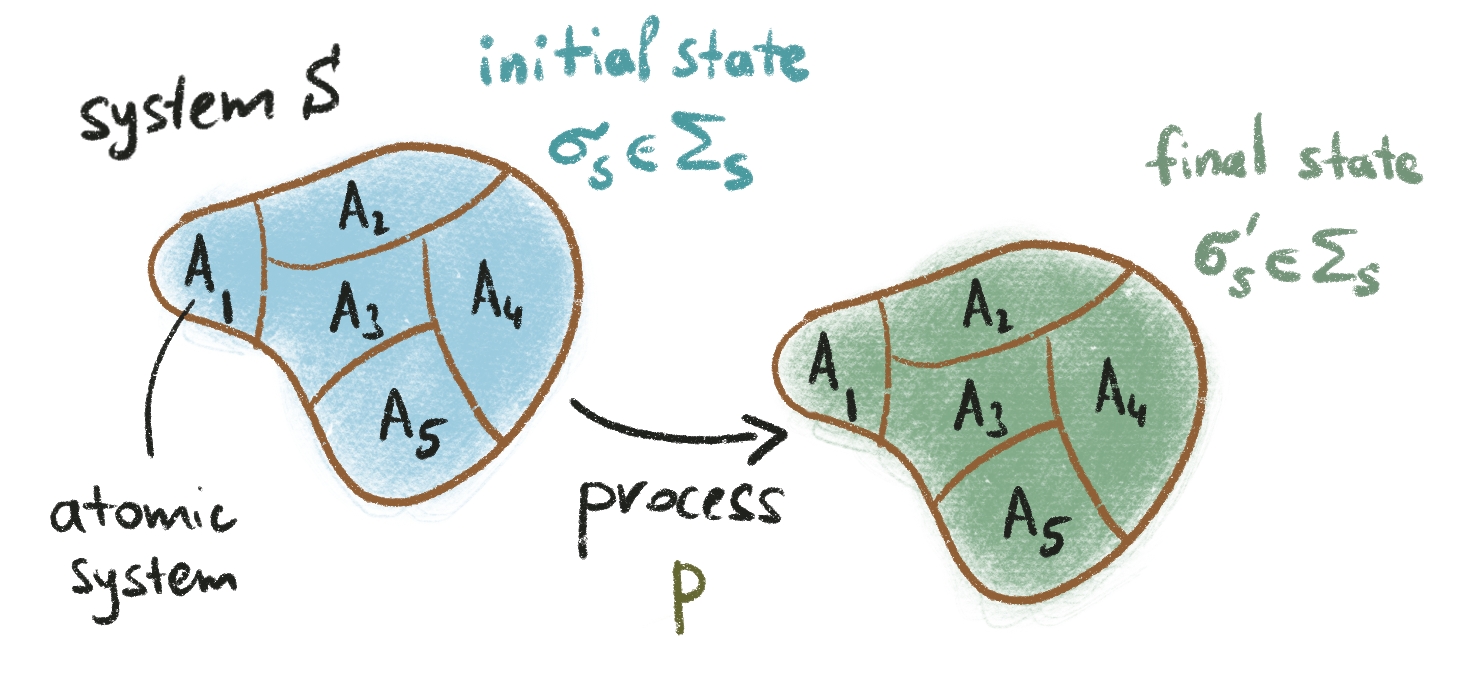}
    \caption[Systems and processes]{\textbf{Systems and processes.} A system $S$ is represented as a set of subsystems, whose individual elements (here $A_1,A_2,A_3,\dots$) are called \emph{atomic systems}. This is a subjective notion defined by the user to describe which systems they consider  indivisible for practical purposes: for example,  an atomic system could be a container filled with one mole of an ideal gas for a macroscopic observer, a single qubit for a quantum scientist, or a black hole for an astronomer. A process $p$ specifies the initial and final states of all systems $S$ involved in the process; here, the process $p$ takes the system $S$ from the state $\sigma_S$ to the state $\sigma'_S$. The thermodynamic state space of the system, $\Sigma_S$, is the collection of all such states for all the processes acting on it, and intuitively can be seen as the collection of equilibrium states of the system. We do not model how the state of the system evolves in time \emph{during} the process; in particular, it could bring the system outside of equilibrium (and outside the thermodynamic state space $\Sigma_S$)  before returning for the final state. We will revisit this notion in \cref{sec:continuous} when we introduce quasi-static processes.}
    \label{fig:processes_def}
\end{figure}

\begin{figure}[t]
    \centering
    \includegraphics[width=0.8\textwidth]{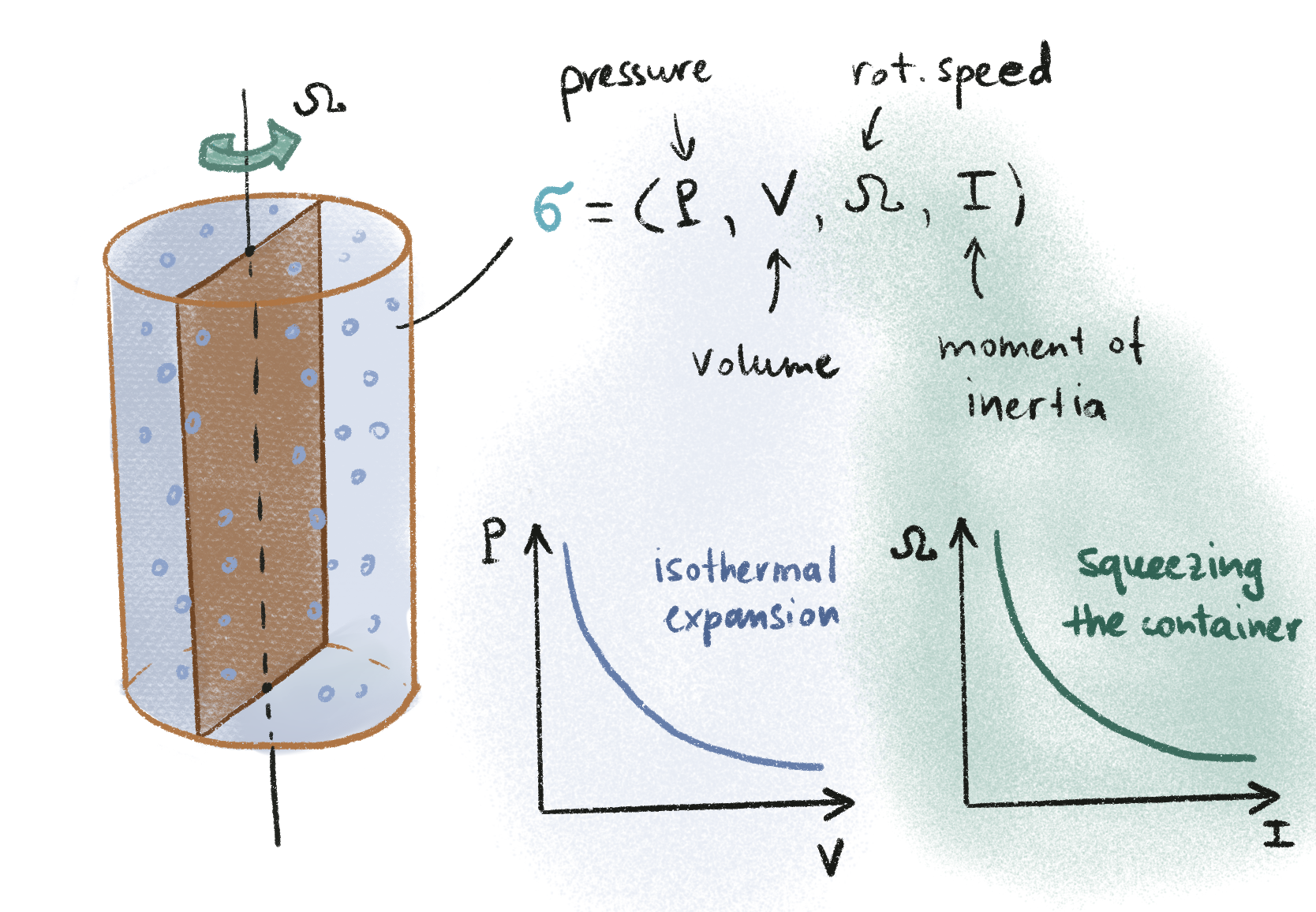}
    \caption[Ideal rotating gas]{\textbf{Ideal rotating gas.}
    One of the simplest setups which allows us to illustrate the framework introduced in the manuscript is an example of an ideal rotating gas, located inside a cylinder of variable height and radius, for which we can consider two conserved charges: energy and angular momentum. We parametrise the thermodynamic state $\sigma = (P,V,\Omega,I) \in \mathbbm{R}_{>0}^4$  of the gas cylinder by its pressure $P$, its volume $V$,  the rotational speed $\Omega$ of the gas, and its moment of inertia $I$. Agents can perform work on the gas via a paddle inserted in the cylinder; we assume that the gas rotates slowly, so that centrifugal forces do not affect the density profile of the gas, and that it rotates like a solid body. For simplicity, we allow only for rotation in one direction.  The amount of gas in the cylinder is kept constant. Additionally, we illustrate two different processes for the gas: the first one only affects its volume and pressure (isothermal expansion along the axis of rotation, implemented by connecting the system to a reservoir at temperature $T$), while the second one affects its rotation (deforming the container, implemented by squeezing or stretching the cylinder). This example is discussed in more detail in \cref{sec:rotating-gas}. 
    }
    \label{fig:rot_res}
\end{figure}

The user might find it convenient to split the accessible physical degrees of freedom into subsystems. 
The smallest systems are called \emph{atomic}: this does not mean that they are physically indivisible, simply that for practical purposes the user will not split them into subsystems. This is a subjective notion, as one observer could consider a gas container atomic, while another (with access to better instruments) could be able to fine-grain it into individual particles. 
See \cref{fig:processes_def} for a simple illustration, and \cref{fig:rot_res} for an example with an ideal rotating gas inside a cylinder.

\begin{definition}[Thermodynamic systems (adapted from~\cite{Kammerlander_2020,thermo_thesis})]\label{pos:thermo:systems}
We denote the \emph{thermodynamic world} by a set~$\Omega$ of elementary systems (or atomic systems), defined by the user. 

\begin{itemize}
    \item \textbf{Systems:} The set of thermodynamic systems is given by the finite and non-empty subsets of the thermodynamic world $\mathcal{S} = \{S \subseteq \Omega:  \ 0 < |S| < \infty\}$.

    \item \textbf{System composition:}  The \emph{composition} of finitely many systems $\{S_i\}_{i=1}^N$  is also a system, defined by the set union $\bigcup_i S_i$.\footnote{Going forward, we will often use juxtaposition and leave $\cup$ implicit.} Every non-atomic system can be described in terms of its atomic parts, $S = \bigcup_{i\in I} A_i$, with all $A_i \in \Omega$ and $I$ a finite set of indices, for example $I=\{1, 2,\dots, N\}$. 
    
    \item \textbf{System intersection:} If the intersection of two systems $S, R$ is empty, $S\cap R = \emptyset$, we say that the systems are \emph{disjoint}; else their intersection is also a system $S \cap R$.  
    
    \item \textbf{Subsystems:} We say that a system $R$ is a subsystem of another system $S$ if $R\subseteq S$. 
\end{itemize}
\end{definition}

\paragraph{Thermodynamic state space.} An intuition for the thermodynamic state space is that it includes the states that would be considered ``equilibrium states'' in traditional thermodynamics.  It does not necessarily include all the possible physical states of a system --- only those where we can let the system rest between processes. It is coarse-grained to the resolution relevant to the user --- for example they could define a state to be ``a cup of tea at temperature $T$'', which for another, more discerning observer could correspond to a set of compatible microscopic states~\cite{delRio2015}.  It could also be a microscopic description like ``a qubit $S$ in state $\ket0_S$''. It need not  strictly be a static description of the system at a given instant in time: for example, Maxwell's demon (\cref{fig:maxwell_demon}) could describe the state of a gas via their knowledge of the initial state and equations of motion --- this is invariant, and the demon could then check their internal clock to compute the position and velocity of the particles at any given moment.

\begin{definition}[Thermodynamic state space] \label{def:thermodynamic_states}
Each atomic system $A \in \Omega$ is associated with a \emph{thermodynamic state space}, which is a set $\Sigma_A$ defined by the user.  We call each $\sigma_A \in \Sigma_A$ a possible state (or thermodynamic state, or rest state) of $A$, and may omit the subscript when the system is clear from context.

\begin{itemize}
    \item \textbf{Composed states: } The thermodynamic state space of a non-atomic system $S=\bigcup_{i=1}^N A_i$ is given by the \textbf{Cartesian product} $\Sigma_S \coloneqq \Sigma_{A_1} \times \dots \times \Sigma_{A_N}$, with states $\sigma_S = (\sigma_{A_1}, \dots, \sigma_{A_N})$, where each $\sigma_{A_i} \in \Sigma_{A_i}$.   
    
    \item \textbf{Reduced local states:}  If  $R= \bigcup_{i \in J} A_i$ is a subsystem of  $S = \bigcup_{i \in I} A_i$, then given a state  $\sigma_S = (\sigma_{A_i})_{i \in I} \in \Sigma_S$, we say that the \emph{local state} (or reduced state) of $R$ is $ \sigma_R = (\sigma_{A_i})_{i \in J} \in \Sigma_R$.
\end{itemize}

\end{definition}

\paragraph{Correlations.}
Because this framework was originally developed with the thermodynamics of macroscopic systems in mind, the thermodynamic state space cannot describe correlations between systems. Entangled states, for example, can be valid physical states, but cannot be described here as ``equilibrium'' states: that is, a process implementation could temporarily correlate two systems, leaving the thermodynamic state space, but it should return the systems uncorrelated upon completion.  An indirect way to describe correlations  (quantum or otherwise) in this framework is to group up the correlated subsystems into a single atomic system. In particular, this also implies that processes that exploit correlations between systems~\cite{delRio2011} cannot be directly studied by this framework, except through the artifice of considering the two a single atomic system. As the present framework already allows us to recover the central results of classical thermodynamics, we leave the generalisation to explicit descriptions of correlations as future work. What might seem like a bug is also a feature: if the user applies our framework to a physical setting and finds a violation of thermodynamic laws, this could be a warning sign that the user's model is neglecting relevant degrees of freedom and their correlations with the modelled systems. For example, if a model of Maxwell's demon does not include the demon's memory (which is correlated with the state of the gas), it allows for the creation of perpetual motion engines. Nevertheless, our framework allows us to treat the gas and the memory as a single atomic system (whose state space includes correlations between the two), recovering the second law.

\paragraph{Parametrising the state space.} Informally, if an agent chooses to parametrise the state space of a complex physical system through a small number of properties, we may say that their level of description is \emph{macroscopic} or \emph{coarse-grained}~\cite{delRio2015}. An example is the box of ideal gas in Maxwell's thought experiment~\cite{Maxwell_2001}, where a macroscopic 
observer may only be able to distinguish states up to a handful of macroscopic parameters like $(P,V, N)$ or $(P,V,T)$;  this observer can apply the machinery of phenomenological thermodynamics at that level, parametrising  equilibrium states through those properties. On the other hand, Maxwell's demon has access to a more fine-grained description of the same physical system, up to the position and momentum of every particle in the gas; the demon can choose at which level of coarse-graining they prefer to parametrise the gas, and apply our phenomenological  framework at that level. See~\cite{delRio2015} for details on how to map between different levels of description: as a rule of thumb, a macroscopic equilibrium state like $(P,V,N)$ corresponds to a subset of compatible microscopic states (e.g., an equivalence class over some properties), sometimes equipped with a probability distribution. We can also talk about the \emph{canonical microscopic representative} of a macroscopic equilibrium state: for example, in  quantum thermodynamics, the description ``system $S$ is in equilibrium at temperature $T$'' is canonically represented by the Gibbs state $\rho_S= e^{-H_S/k_B T}/Z$, which is a probabilistic mixture of microscopic quantum states.  More generally,  in convex microscopic state spaces, the canonical representative of a macroscopic ``equilibrium'' state can be obtained following Jaynes' principle~\cite{Jaynes_1957_1}: it is the microscopic state that encodes a probability distribution meant to represent the maximal ignorance of the macroscopic observer of fine details, given their knowledge of some coarse properties. As we will see ahead, many traditional thermodynamic properties, like operational notions of temperature and heat capacity, only emerge for macroscopic descriptions, or for a special subset of microscopic states (usually the canonical representatives of equilibrium states). Nevertheless, the resource-theoretical consequences of the framework apply at all levels of description. 

We now define formally what it means for a state $\sigma$ to have a certain \emph{property}, like the gas occupying a certain volume. Conversely, we also define how these properties are used to parametrise the state space, like how a state of an ideal gas is often specified by $(P,V, N)$.

\begin{definition}[State properties and parametrisation] 
    Let $S\in \mathcal{S}$ be a system. We may call any  partial or global  state function
    \begin{align*}
        A_i: \quad 
        \Sigma_S^i \subseteq \Sigma_S &\to   \mathcal A_i \\ 
        \sigma_S &\mapsto A_i(\sigma_S)
    \end{align*}
    a property of some (or all) states, or a thermodynamic state variable with range $\mathcal A_i$. We denote the subspaces associated with fixed values or intervals of some properties as 
    \begin{align*}
        \Sigma_S|_{A_i=a_i, A_j\in \mathcal A'_j, \dots } \coloneqq \left\{ \sigma_S \in \Sigma_S: \ A_i(\sigma_S) = a_i \in \mathcal A_i, \ A_j(\sigma_S)\in \mathcal A'_j \subseteq \mathcal A_j,\ \dots\right\} \subseteq \Sigma_S.
    \end{align*}

    We say that the description of  $S$ is \emph{fully parametrised} by a set of $N$ global properties  $\vec A = (A_0, A_1, \dots, A_{N-1})$, if 
       \begin{align*}
           \mathbbm A_S: \quad    \Sigma_S  &\to 
           \mathcal A_0 \times \mathcal A_1 \times \dots \times \mathcal A_{N-1}\\
           \sigma_S &\mapsto (A_0(\sigma_S), A_1(\sigma_S), \dots , A_{N-1}(\sigma_S) ) 
       \end{align*} 
   is an injective function. In this case, and when the parametrisation is clear from context, we may for simplicity denote states directly by their properties,  $\sigma_S = (a_0, a_1, \dots , a_{N-1})_S \coloneqq \mathbbm A_S^{-1}(a_0, a_1, \dots , a_{N-1})$, the only element in the subspace $\Sigma_S|_{A_0=a_0, A_1=a_1, \dots, A_{N-1}=a_{N-1}}$.   

\end{definition}

\subsection{Processes}
\begin{figure}
    \centering
    \includegraphics[width=.9\textwidth]{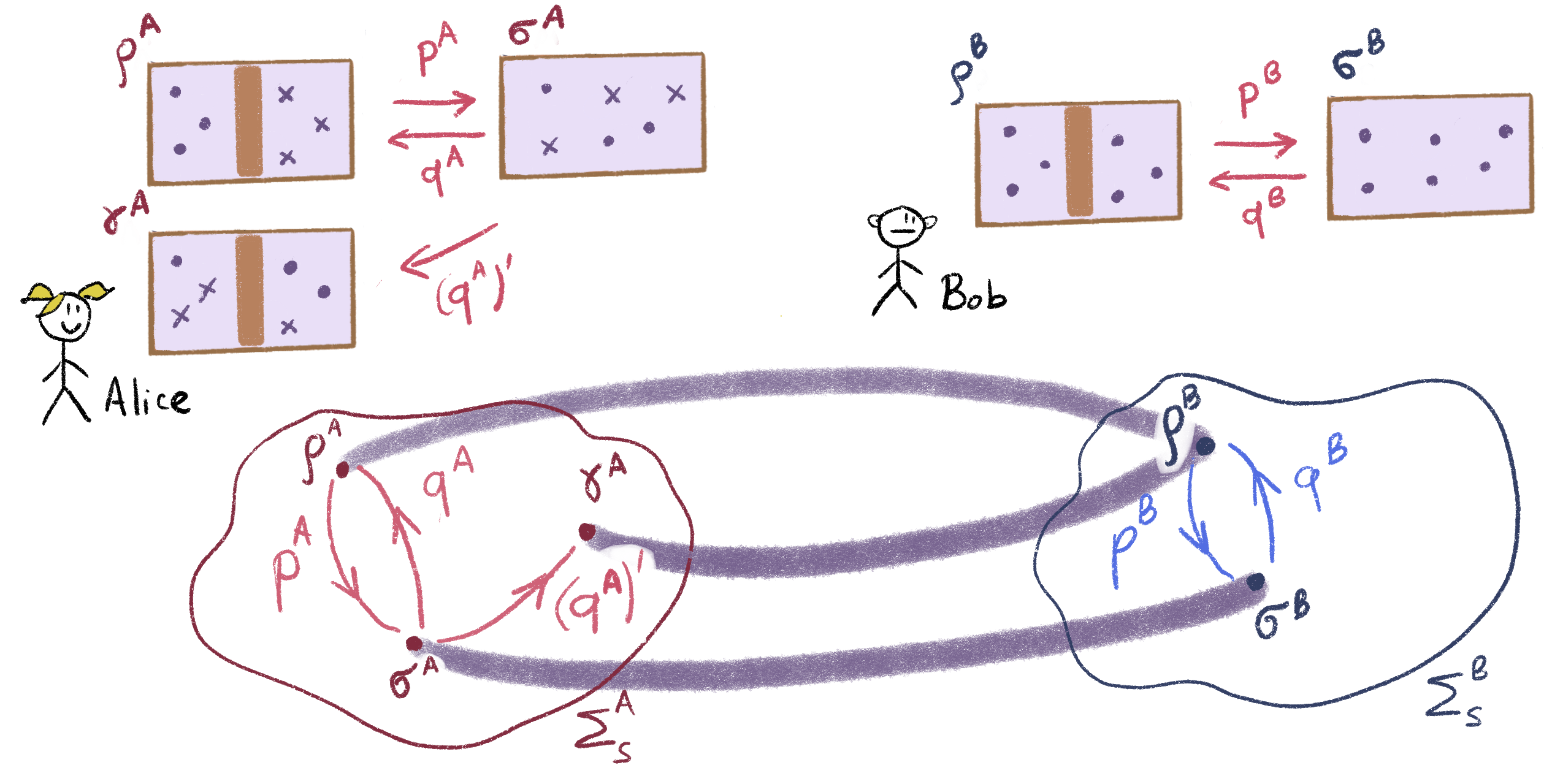}
    \caption[
    Gibbs paradox and concatenation of processes]{\textbf{Gibbs paradox and concatenation of processes.} The Gibbs paradox~\cite{Gibbs_1875,Jaynes_1992} is a puzzling thought experiment where mixing two identical gases seems to increase the entropy of a system with no changes in its physical description. Consider a container split by a removable wall into two equal compartments, each holding the same amount of gas (at the same temperature and pressure). If the gases are different, removing the wall lets them mix and the entropy rises by the non-zero entropy of mixing; if they are identical, nothing changes macroscopically and so the entropy change is zero. However, the physical operation is the same in both cases, and so the entropy jumps from a non-zero value to zero as the gases become indistinguishable. It thus seems like entropy depends on what an observer can distinguish rather than on the physical states themselves.
    This paradox can be resolved by considering the process's descriptions by two observers: Alice, who sees the gases as different, and Bob, who cannot tell them apart. In Alice's description, the gases in the two compartments are different; for Bob, the two gases are indistinguishable, i.e., he is not able to tell them apart with his instruments. The purple lines show which states in the state space $\Sigma^{A}_S$ of Alice are identified with which states in the state space $\Sigma^{B}_S$ of Bob. Because Alice has a finer resolution than Bob, a state from Alice's perspective is mapped to exactly one state from Bob's, but not necessarily the other way around. Removing the wall between the compartments corresponds to processes $p^A$ and $p^B$ from Alice's and Bob's perspective respectively. For Alice, the entropy of the final state of $p^{A}$ is larger than that of the initial state, while for Bob, the entropy of the joint system does not change. The reason is their difference in description. To see this, consider the processes that undo the mixing for each party. For Bob, reinserting the wall, the process~$q^B$, restores the initial state. For Alice, reinserting the wall is the process $(q^A)'$, which ends in the state $\gamma^A$ where the gases are still mixed. Thus, this process undoes the mixing only from Bob's perspective. To undo the mixing from Alice's perspective, she needs to use her tools that allow her to distinguish the two species: semi-permeable membranes, which are walls that are permeable to one species but not the other. Using these membranes together with a heat reservoir she can undo the mixing, the process $q^A$. In summary, for Bob the mixing can be undone by acting on the gas alone, whereas for Alice a heat reservoir is necessary. Furthermore, some processes concatenatable from Bob's point of view are not concatenatable from Alice's: for example, Alice cannot concatenate $p^A$ with $(q^A)'$, while Bob can, since for him $(q^A)'$ corresponds to ${q^B}$.
    } 
    \label{fig:gibbs}
\end{figure}

Processes in thermodynamics --- like heating a gas, tuning a magnetic field, throwing a massive object into a black hole, an adiabatic expansion, and so on --- are the driving elements of the framework~\cite{Kammerlander_2020,thermo_thesis}. In principle there are many options to parametrise physical processes; we specify each \emph{physical process} a user can perform by the recipe they execute to perform it. For example, a physical process $p$ could be the recipe $p = $ ``lifting the stone $S$ from \unit[0]{m} to \unit[1]{m}''. For thermodynamics, important aspects of this recipe are the initial state of the stone $\initial{p}{S}  = \unit[0]{m}$ and the final state $\final{p}{S}= \unit[1]{m}$. Processes with compatible initial and final states should be concatenated in the intuitive way~\cite{Kammerlander_2020,thermo_thesis}, and this is a critical condition that the user must test empirically. Indeed, if the user finds that two processes, of which one in theory ends on the state on which the other starts, cannot be concatenated in practice, it could be a sign that the level of description of the model is not sufficient, as for example in the Gibbs paradox (\cref{fig:gibbs}). For each system $S$, we classify some processes as \emph{local on $S$}; these are the processes that we model as acting only on $S$, not involving other systems, so that, intuitively, they will not dissipate heat from $S$ to neighbouring systems, as we formalise ahead. In the literature, these are often called \emph{adiabatic processes}; we note that the notion of adiabatic, or non-dissipative, is relational, between a process and a system of interest, and not an absolute property of a process.\footnote{Processes local on a system $S$ were called \emph{work processes on the system $S$} in~\cite{Kammerlander_2020,thermo_thesis}; we find the term local more intuitive.}  

\begin{definition}[Physical processes (generalised from~\cite{Kammerlander_2020, thermo_thesis})]\label{pos:processes}
The set of \emph{physical processes} of the theory is a set $\mathcal{P}^{\mathrm{phys}}$ that satisfies the following conditions:  
\begin{enumerate}
    \item \textbf{Involved systems:} Each physical process $p \in \mathcal P^{\mathrm{phys}}$ specifies a system $S \in \mathcal S$ on which this process is local; $\mathcal{P}^{\mathrm{phys}}_S \subseteq \mathcal P^{\mathrm{phys}}$ denotes the set of \emph{processes local on~$S$}.

    \item \textbf{Initial and final states:}\label{pos:processes:def} Each physical process $p \in \mathcal P^{\mathrm{phys}}_S$ specifies two states of~$S$, 
    \begin{align*}
        \mathcal{P}^{\mathrm{phys}}_S &\to \Sigma_S \times \Sigma_S\\
        p &\mapsto (\initial pS, \final p S).
    \end{align*} 
    We say that $\initial pS$, $\final p S$ are the \emph{initial and final states} of $p$ in $S$, respectively. We sometimes denote a process by $ \initial pS \pto p \final p S$.
    
    \item \textbf{Existence of identity processes:} For every thermodynamic state $\sigma$ of every system~$S \in \mathcal{S}$, there is a process $i_\sigma \in \mathcal{P}_S^{\mathrm{phys}}$ local on~$S$, called an \emph{identity process}, which satisfies
    \begin{align*}
        \initial{i_\sigma}S = \final{i_\sigma}S = \sigma_S.
    \end{align*}
    
    \item \textbf{Existence of concatenated processes:} For two processes $p_1, p_2 \in \mathcal P^{\mathrm{phys}}_S$ local on the same system $S$ such that $\initial {p_2}{S} = \final {p_1} S$ there exists the \emph{concatenated process} $p= p_2 \circ p_1 \in \mathcal P^{\mathrm{phys}}_S$ that is local on $S$ and $\initial {p_1}S \pto{p} \final {p_2} S$. 

    \item \textbf{Local connectivity:}\label{pos:processes:connectivity} For any system $S$, every pair of states $\sigma_S,\sigma_S' \in \Sigma_S$ is connected through an undirected path of processes local on $S$. That is, there exists a finite sequence of processes $(p_i)^{N-1}_{i = 0} \subseteq \mathcal{P}^{\mathrm{phys}}_S$ and a sequence of states $(\rho_0, \dots, \rho_N)$ such that $\rho_0 = \sigma_S,\rho_N = \sigma_S'$ and
    \begin{equation*}
        \forall \ 0 \leq i \leq N-1: \ (\rho_i = \initial{p_i}{S} \land \rho_{i+1} = \final{p_i}{S}) \quad \lor \quad (\rho_i = \final{p_i}{S} \land \rho_{i+1} = \initial{p_i}{S}).
    \end{equation*}

    \item \textbf{Global view of processes local on a system:} Every process local on a system~$S$ can be trivially extended to any other disjoint system $R$, by composing it with an identity process on~$R$,
    \begin{gather*}
        S, R \in \mathcal S , \   S \cap R = \emptyset \implies
        \forall \ p \in \mathcal P^{\mathrm{phys}}_S, \ \forall \ \sigma_R \in \Sigma_R, \ 
        \exists \ p\times i_\sigma \in \mathcal P^{\mathrm{phys}}_{SR}: \\
        \begin{aligned}
            \initial{p\times i_\sigma}S &= \initial p S, &\qquad
            \final {p\times i_\sigma}S &= \final p S, \\
            \initial{p\times i_\sigma}R &= \sigma_R, &\qquad
            \final {p\times i_\sigma}R &= \sigma_R.
        \end{aligned}
    \end{gather*}
    We may call $p\times i_\sigma$ the \emph{global view} of  process $p$ on $S$ and $R$, given local state $\sigma$ on~$R$.
\end{enumerate}

Given a set of processes $\mathcal P^{\mathrm{phys}}$ satisfying the above conditions, we can define the following terms, which do not constitute extra conditions on $\mathcal P^{\mathrm{phys}}$. 
\begin{itemize}
    \item \textbf{Notation for systems in relation to processes:}
    We say that a system $R$ is \emph{not involved} in a process $p \in \mathcal P^{\mathrm{phys}}_S$ if $ R \cap S= \emptyset$; else we say that $p$ acts on $R$ (or on the subsystem  $R \cap S$), or that $R$ is involved in $p$.  
    
    \item \textbf{Local initial and final states:} For every process $p \in \mathcal P^{\mathrm{phys}}_S$ and each subsystem $R\subseteq S$ we can define the local initial and final states of $p$ in $R$ as the reduced  states of those in $S$, 
    \begin{align*}
        \initial pS = \sigma_S \implies  \initial pR \coloneqq \sigma_R, \qquad
        \final pS = \rho_S \implies  \final pR \coloneqq \rho_R.
    \end{align*}
     
\end{itemize}

\end{definition}

\paragraph{On the condition of local connectivity.} The local connectivity condition, which plays a role in deriving the first law,\footnote{A stronger version of the local connectivity condition was dubbed ``first law'' in~\cite{Kammerlander_2020,thermo_thesis}.} is perhaps the strongest constraint we impose on the user's model of processes, subsystems and states: there is an undirected path of processes between any two states. Often, for example in~\cite{Giles_1964,Lieb_1999,Lieb_2002,Lieb_1998,Lieb_2014,Kammerlander_2020,thermo_thesis}, a directed version of local connectivity is required, i.e., there is a directed path of processes in at least one direction between any two states. However, we find this to be too restrictive. The first reason is that in some physical situations, it could be that from states $\rho$ and $\sigma$ we can reach $\tau$, but there is no way to go from $\rho$ to $\sigma$ or back, see \cref{fig:internal-energy-generalised}. For a prosaic intuition, imagine that in a theory of economics $\rho$ and $\sigma$ are two cars of roughly equal value: you can sell either of them for an amount $\tau$ lower than their buying cost, but you cannot directly sell one car and buy the other due to the difference in cost and yield of these goods (for details, see the discussion on currencies in resource theories in~\cite{Kraemer2021}). In physics, consider the study of multipartite entanglement: we could have $\rho$ be an entangled state shared by  Alice and Bob, $\sigma$ a state entangled between Charlie and Denise, and have our processes be local operations and classical communication (LOCC). We can take either $\rho$ or $\sigma$ and turn it into a fully separable state $\tau$, but we cannot transform $\rho$ into~$\sigma$ or $\sigma$ into~$\rho$. The second reason is that requiring a directed path is not robust under the composition of systems, i.e., there could be two disjoint systems $S_1$ and $S_2$ which each satisfy the directed local connectivity condition, but the system $S_1 S_2$ does not necessarily. For example, suppose that the state spaces of $S_1$ and~$S_2$ both only have two states, i.e., $\Sigma_{S_i} = \{\sigma_{S_i},\rho_{S_i}\}$, and for each system there are processes $p_i \in \mathcal{P}^{\mathrm{phys}}_{S_i}$ such that $ \rho_{S_i} \pto {p_i} \sigma_{S_i}$, but not the other way around. In particular, both systems satisfy the directed local connectivity condition. However, it is not clear that the joint system $S_1S_2$ does, as there needs to exist a process $p \in \mathcal{P}^{\mathrm{phys}}_{S_1S_2}$ such that $(\rho_{S_1},\sigma_{S_2} )\pto {p} (\sigma_{S_1},\rho_{S_2})$ or $(\sigma_{S_1},\rho_{S_2} )\pto {p} (\rho_{S_1},\sigma_{S_2})$, but our conditions on $\mathcal{P}^{\mathrm{phys}}$ do not ensure that $p$ exists. In contrast, our undirected local connectivity condition is guaranteed to be satisfied as 
\begin{equation*}
    (\rho_{S_1},\sigma_{S_2} )\pto {p_1 \times i_{\sigma_{S_2}}} (\sigma_{S_1},\sigma_{S_2}) \pfrom {i_{\sigma_{S_1}} \times p_2} (\sigma_{S_1},\rho_{S_2}).
\end{equation*}
Indeed, this can be shown to hold generally.\footnote{We leave this proof as an exercise to the reader.} Finally, if the user finds that there are states in their description of a system which do not satisfy the local connectivity condition, one option is to remove them from the thermodynamic state space, and derive the thermodynamics of the connected subspace of thermodynamic states (those which are connected through processes local on the system). If instead the user finds that they must always include an auxiliary system $A$ in order to implement a given state transition on a system $S$, one option is to model $SA$ as a single atomic system. 

\subsection{Conserved charges and work} 
For a given physical implementation of thermodynamics, the user will care about some \emph{conserved charges}, also known as conserved quantities, like energy, angular momentum, particle number, and so on, which can depend on the physical setting. The user will also want to account for the amount of \emph{work} of each type necessary to implement a given process: for each charge $B$, we think of $B$-work as a form of this charge that can be controlled perfectly by an agent, for example a lifted weight for potential energy, or a collection of tuned spins for angular momentum. 
To encode this in our framework, the user defines a $B$-work function $\QuantSystem WB{}$ according to the relevant setting and physical theory, like quantum mechanics or electrodynamics.  The framework imposes only  a few restrictions on $\QuantSystem WB{}$, which ensure that it  captures the notion of thermodynamic work and later allow us to explicitly model work-storage systems, like batteries.\footnote{While charges like energy traditionally have one ``useful direction'' for work (having more energy stored in a battery is better for the user), others, like angular momentum, could in principle have two ``useful'' directions (it may be useful to have a turntable spinning clockwise, and one spinning anticlockwise,  or we can use as a resource a collection of spins all pointing up or all down, see also \cref{sec:rotating-gas}). We leave it up to the user to define for each charge a work function that reflects the usefulness of a resource (including which ``direction'' is best).}  

\begin{restatable}[Conserved charges and work (generalised from~\cite{Kammerlander_2020,thermo_thesis})]{definition}{postulatefour}
\label{pos:work}
    The user of the theory defines the set $\mathcal B$ of \emph{conserved charges}.  Each conserved charge $B\in \mathcal B$ is specified by the user through a $B$-\emph{work} function on processes and systems, which expresses how much work of $B$-type is done by a process in a system, 
    \begin{align*}
    \QuantSystem WB{}:  
        \mathcal P^{\mathrm{phys}} \times \mathcal{S} &\to \mathbbm R\\
        (p, S) &\mapsto \W B S p, 
    \end{align*}
    satisfying the following conditions, for all systems $S, R$, all processes $p, p'$, and all conserved charges $B$:
    \begin{enumerate}
        \item \textbf{Work cost on non-involved systems:} Work is zero for systems not involved in a process, 
        \begin{equation*}
            p \in \mathcal P^{\mathrm{phys}}_S , \   R\cap S = \emptyset  \implies \W BRp=0.
        \end{equation*}

        \item \label{pos:work:identity} \textbf{Work cost of an identity process:} An identity process $i_{\sigma} \in \mathcal{P}^{\mathrm{phys}}_S$ has no work cost, i.e., for all systems $S' \subseteq S$ it holds that $\W{B}{S'}{i_{\sigma}} = 0$.
        
        \item \label{pos:work:path}\textbf{Path independence of work:} For every sequence of processes $(p_i)^{N-1}_{i = 0} \subseteq \mathcal{P}^{\mathrm{phys}}_S$ forming an undirected path through the states $(\rho_0, \rho_1, \dots, \rho_N)$, as in condition~\ref{pos:processes:connectivity} of \cref{pos:processes}, the sum
        \begin{equation*}
            \sum_{i = 0}^{N-1} s(p_i)\W BS{p_i}
        \end{equation*}
        depends only on the endpoints $\rho_0$ and $\rho_N$.
        Here $s(p_i) = 1$ if the path follows $p_i$ from its initial to its final state, i.e., $\rho_i = \initial{p_i}{S}$ and $\rho_{i+1} = \final{p_i}{S}$, and $s(p_i) = -1$ otherwise.

        \item \label{pos:work:additivity} \textbf{Additivity of work:} Work is additive over compositions of two disjoint systems $R,S$ and concatenation of processes, and trivial extensions do not change work:
        \begin{align*}
        p \in \mathcal P^{\mathrm{phys}}  &\implies  \ \W B{RS}p =  \W B{R}p + \W B S p,\\
        p, p', p\circ p' \in \mathcal P^{\mathrm{phys}}  \ &\implies \W B S {p \circ p'} = \W B S p + \W B S {p'},\\
        p \in \mathcal P^{\mathrm{phys}}_S, \sigma \in \Sigma_R, S' \subseteq S, R' \subseteq R \ &\implies \W B {S'} {p\times i_{\sigma}} = \W B {S'} p  \text{ and } \\
        &\phantom{{}\implies{}} \W B {R'} {p\times i_{\sigma}} = 0.
        \end{align*}
    \end{enumerate}

    We use the sign convention that $\W BSp$ is positive if $B$-work is done \emph{on} $S$ while executing $p$. That is, $\W BSp<0$ means that the process extracts $B$-work from $S$.
\end{restatable}

\paragraph{Deterministic work \emph{vs} fluctuations and work as an observable.} The reader versed in microscopic thermodynamics, and quantum thermodynamics in particular, may rightly protest that in general, work is not a deterministic quantity, but a random variable, and more deeply an approximation of an observable on explicit quantum ``battery'' systems, such as harmonic oscillators, and that demanding processes to have a fixed, real work cost is quite the stretch~\cite{Jarzynski_1997,Crooks_1999,Talkner_2007,Aberg_2013,Skrzypczyk_2014}. Indeed, this is one of the compromises deriving from the fact that this framework was developed with the thermodynamics of large uncorrelated systems in mind. It can be applied to stochastic or quantum settings in the limit where work fluctuations are negligible. This is typically the case when the system is large and weakly correlated. Another option is to think of each of our processes as representing many independent repetitions of the same process, and the deterministic work cost as the average cost of those. We will not be able to say much about fluctuations, but we recover thermodynamics of repeated and cyclic processes (analogously to finding the law that one will always lose money on average playing roulette, despite lucky fluctuations).  We cover the case of explicit ideal batteries later in this manuscript; to study the single-shot behaviour of realistic quantum batteries, which may become correlated with other systems of interest, this framework is not the most practical tool. One solution would be to model the battery and the systems it is used on as a single atomic system, but at that point we do not know how cumbersome the framework would become. It is also possible to apply a probabilistic layer on top of the existing framework --- for example by adding uncertainty to the deterministic work cost of each process: uncertainty on which exact process was applied, or which was the initial state of the system. Some tools for adding probabilistic mixtures and coarse-grainings to a deterministic resource theory are laid out in~\cite{delRio2015}.

\paragraph{Thermodynamically equivalent processes.} 
Recall that a physical process $p \in \mathcal{P}^{\mathrm{phys}}$ corresponds to an entire recipe for how it is implemented. However, for almost all thermodynamic considerations, only a few aspects of the implementation matter: the initial state $\initial{p}{S}$, the final state $\final{p}{S}$ and the work cost $\W{B}{S}{p}$ of the process on the systems $S$ the process acts on. For example, when lifting a stone from \unit[0]{m} to \unit[1]{m} with a rope it does not matter for thermodynamic considerations whether we use a red or a blue rope to do so, but these two processes are different physical processes. To remove this redundancy, we define an equivalence relation on processes that identifies two such processes.

\begin{definition}[Thermodynamically equivalent processes]\label{def:thermal_equivalence}
   Two processes $p,p' \in \mathcal{P}^{\mathrm{phys}}_S$ are \emph{thermodynamically equivalent}, written $p \sim_{\mathrm{th}} p'$, if
    \begin{equation*}
        \initial{p}{S} = \initial{p'}{S}, \final{p}{S} = \final{p'}{S}, \text{ and } \forall \ B \in \mathcal{B}, S' \subseteq S: \ \W{B}{S'}{p} = \W{B}{S'}{p'}.
    \end{equation*}
\end{definition}
Because the definition of $\sim_{\mathrm{th}}$ is via equalities it is an equivalence relation. We thus define the set of \emph{thermodynamic processes} as the set of equivalence classes of physical processes under $\sim_{\mathrm{th}}$. This quotient identifies all processes which are equivalent for the thermodynamic considerations ahead. Finally, we show in \cref{lemma:thermal_equivalence} that all operations we have defined above, like the concatenation of processes or the work cost defined on the set of physical processes, are still well-defined on the set of thermodynamic processes. 

\begin{definition}[Thermodynamic processes]\label{def:thermodynamic_processes}
    We define the set of \emph{thermodynamic processes local on $S$} as 
    \begin{equation*}
        \mathcal{P}_S \coloneqq \mathcal{P}_S^{\mathrm{phys}}/\sim_{\mathrm{th}}
    \end{equation*}
    and the set of all \emph{thermodynamic processes} as $\mathcal{P} \coloneqq \bigcup_{S \in \mathcal{S}}  \mathcal{P}_S$.
\end{definition}

\paragraph{Cyclic and reversible processes.}
On the set of physical processes, no process $p$ is reversible in the sense that there is a second process $p^{-1}$ such that $p^{-1} \circ p$ is the identity process. The reason is that the recipe $p^{-1} \circ p =$ ``first execute the recipe $p$ and then execute the recipe $p^{-1}$'' is different from the recipe $i_{\sigma} = $ ``keep the system in state $\sigma$''. Nevertheless, these two processes can be thermodynamically equivalent. This leads us to the following definition of reversible processes. 

\begin{definition}[Reversible processes]\label{def:reversible}
    We say that a process  $p\in \mathcal P_S$ is \emph{reversible} if there is another process $p^{-1} \in \mathcal P_S$ (called the \emph{reverse} of $p$) such that
    \begin{equation*}
        \exists \ \sigma,\rho \in \Sigma_S: \ p\circ p^{-1} = i_{\sigma} \quad \text{and} \quad p^{-1} \circ p  = i_{\rho}.
    \end{equation*}
\end{definition}

It can be shown that, if it exists, the reverse process $p^{-1}$ of a process $p$ is unique (\cref{lemma:reverse_unique}) and is compatible with concatenation in the usual way, i.e., $(p \circ q)^{-1} = q^{-1} \circ p^{-1}$ (\cref{lemma:reversible_concatenation}).

Often we will also use a weaker notion than the identity process, \emph{cyclicity}, where a process also has the same initial and final states, but not all systems on which the process acts must be left invariant, and work can be done on systems, even if their state is left invariant by the process. Furthermore, we will call these systems \emph{catalysts} for the process.

\begin{definition}[Cyclic processes (adapted from~\cite{Kammerlander_2020,thermo_thesis})]\label{def:cyclic} 
    A process  $p \in \mathcal P_S$ is said to be \emph{cyclic} on a subsystem $C \subseteq S$ if $\initial p C = \final p C$ and we say $C$ is a catalyst for $p$. We say that $p$ is globally cyclic (or just cyclic) if it is cyclic on $S$. 
\end{definition}

\paragraph{Parallel composition of processes local on disjoint systems.} Note that the initial and final states of a process  $p$ are not defined for systems not involved in $p$, so it may appear difficult to compare and concatenate processes acting on different systems.   However, our \cref{pos:processes} allows us to have a global view of processes local on a single system: any such process can be trivially extended to a process on more systems, simply by adding an identity process on those extra systems (``I do this process on system $S$, and I do nothing on system $R$''). This will give us the functionality needed to analyse complex experiments with processes local on different systems. One immediate reward is that we can define parallel composition $p \times p'$ of two arbitrary processes in disjoint systems, through concatenation of trivial global extensions. Note that this parallel composition is only well-defined on the set of thermodynamic processes but not on the set of physical processes. The reason is that on the set of physical processes there are multiple protocols for implementing $p \times p'$. For example, one can first do $p$ on $S$ and then $p'$ on $R$, or the other way around. 

\begin{restatable}
[Parallel composition of processes]{lemma}{lemmaparallelprocesses}
Let $S$ and $R$ be two disjoint systems, i.e., $S \cap R=\emptyset$, and let $p \in \mathcal P_S$, $p' \in \mathcal P_R $ be processes local on $S$ and on $R$, respectively.  Then the \emph{parallel composition} of the two processes, defined as the global process
\begin{align*}
    p \times p' 
    \coloneqq& \   (p \times i_{\final{p'}R} )\ \circ \ (i_{\initial{p}S} \times p')  \
    =\ (i_{\final{p}S} \times p' ) \ \circ \ (p \times i_{\initial{p'}R}),
\end{align*}
is well-defined, and $p \times p' \in \mathcal P_{SR}$.
\end{restatable}

\subsection{Internal energy, generalised}  
\begin{figure}
    \centering
    \includegraphics[width=0.4\linewidth]{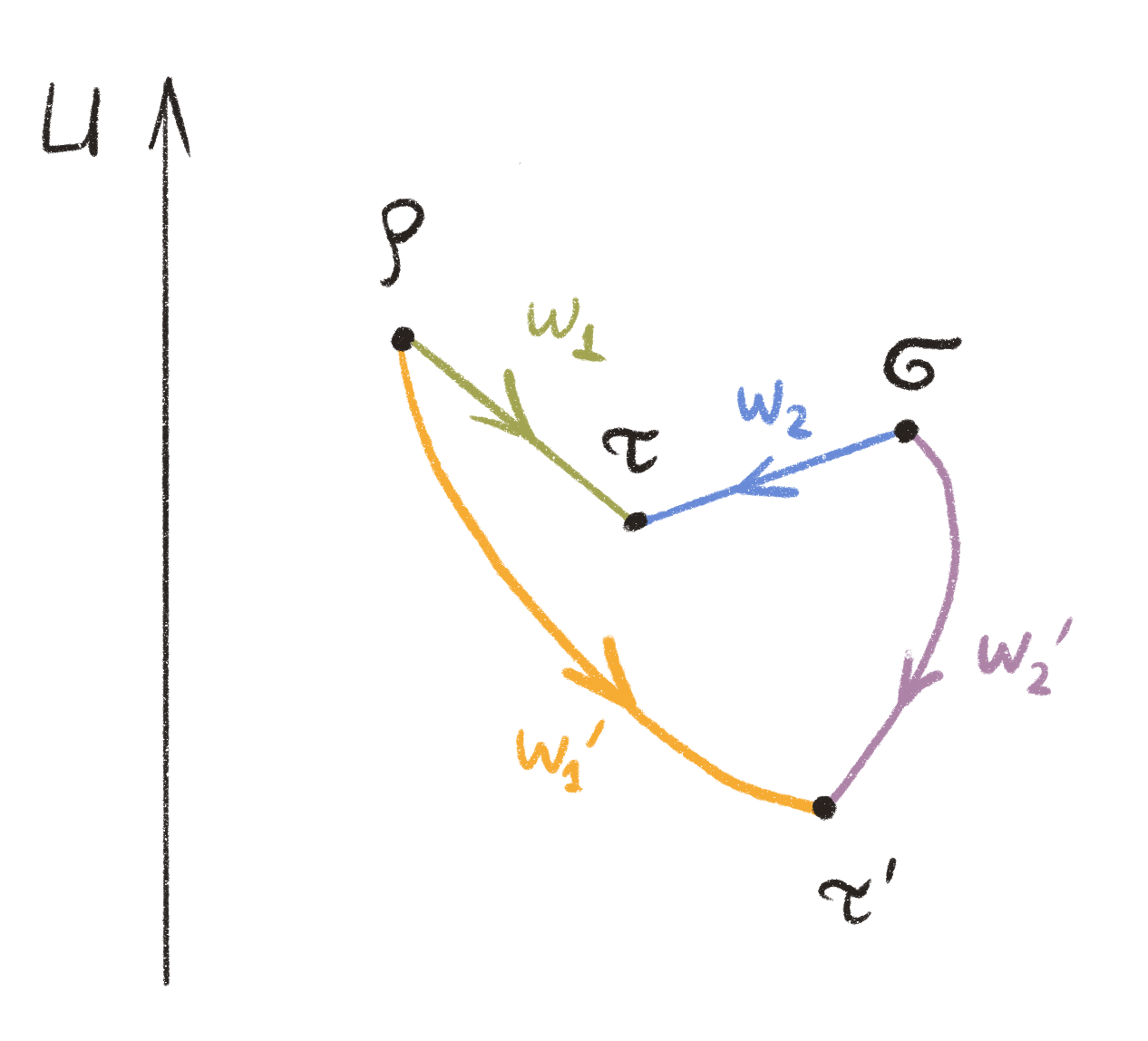}
    \caption[Defining internal energy and other internal charges]{\textbf{Defining internal energy and other internal charges.} By fixing a reference state $\sigma^0$, we define the internal $B$-charge of an arbitrary state $\sigma$ of the system $S$ as the reference value plus the signed sum of the $B$-work costs for an undirected path of processes local on $S$ linking $\sigma^{0}$ and $\sigma$. For example, consider the two states $\tau$ and $\tau'$: if we choose the path $(\tau', \rho, \tau)$, then their internal charge difference is $\U{B}{S}{\tau}-\U{B}{S}{\tau'} = -w'_1 + w_1$. Note that condition~\ref{pos:work:path} of \cref{pos:work} ensures that this is independent of the chosen path, i.e., $\U{B}{S}{\tau}-\U{B}{S}{\tau'} = -w'_1 + w_1 = - w_2' + w_2$.}
    \label{fig:internal-energy-generalised}
\end{figure}

The local connectivity condition in \cref{pos:processes} together with the path independence condition in \cref{pos:work} constrains the set of conserved charges $B \in \mathcal B$, processes and thermodynamic states to those for which the user can define a work function $\QuantSystem WB{}$ satisfying the framework's definitions.  It ensures that every system $S$ and every charge $B$ have a well-defined ``internal energy'' function. This function is constructed by fixing a \emph{reference state} $\sigma^0$ for each system, assigning it an arbitrary reference value $\QuantSystem UB0$, and defining the internal charge of another thermodynamic state $\sigma$ as this reference value plus the signed sum of the $B$-work of an undirected path of processes local on $S$ linking $\sigma^{0}$ and $\sigma$. The work cost of a process contributes positively or negatively to this sum depending on its direction, see \cref{fig:internal-energy-generalised}. Note that because of condition~\ref{pos:work:path} of \cref{pos:work}, the value of this sum is independent of the chosen path between $\sigma^{0}$ and $\sigma$. 

\begin{restatable}[Internal $B$-charge (adapted from~\cite{Kammerlander_2020,thermo_thesis})]{definition}{internalQuantity}\label{thermo:def:internal_Quantity}
    For every system $S \in \mathcal{S}$ the user can choose a single arbitrary \emph{reference state} $\sigma_S^0 \in \Sigma_S$, and a set of reference values $\{ \QuantSystem UB0 \in \mathbbm R\}_{B \in \mathcal B}$ associated with $\sigma_S^0$ for each conserved charge $B\in \mathcal B$. The \emph{internal $B$-charge} of any state $\sigma_S \in \Sigma_S$ is the state function given by
    \begin{equation*}
        \U BS{\sigma_S} \coloneqq \sum_{i = 0}^{N-1} s(p_i)\W BS{p_i} {} + \QuantSystem UB0,
    \end{equation*}
    where $(p_i)^{N-1}_{i = 0} \subseteq \mathcal{P}_S$ is a sequence of processes as in condition~\ref{pos:processes:connectivity} of \cref{pos:processes} for a sequence of states $(\rho_0 = \sigma^{0}_S, \rho_1, \dots, \rho_N = \sigma_S)$, and $s(p_i)$ is as in condition~\ref{pos:work:path} of \cref{pos:work}.
    The \emph{change in internal $B$-charge} induced by a process $p\in \mathcal P$ on a system $S$ is defined as\footnote{Technically, this is not always well-defined when some atomic systems that are part of $S$ are not involved in $p$. In this case we compose the process with an appropriate identity process, i.e., $p \times i_{\sigma}$. We use the same convention whenever this case occurs.}
    \begin{align*}
        \Delta \U BSp \coloneqq \U BS{\final{p}{S}} - \U BS{\initial{p}{S}}.
    \end{align*}
    The \emph{range of $\QuantSystem UB{}$} in a system $S$ is the set $\QuantSystem {\mathcal U}BS \coloneqq \{ u: \exists \ \sigma_S \in \Sigma_S: \ \U BS\sigma = u \} $. 
\end{restatable}

\subsection{Heat}
More generally, processes can involve several systems, for example connecting $S$ to a heat reservoir $R$. In this case, the $B$-work done by a process $p$ on $S$ can depend on global properties of $p$, while the change in internal $B$-charge depends only on the local endpoints $\initial p S, \final p S$. The difference between the two values is what we call the \emph{$B$-heat} flowing into~$S$ during the process. This definition allows us to formulate the first law in a more standard way, $\Delta \U BSp = \Q BSp + \W BSp$, which here is not a condition on the theory, but the definition of heat.  

\begin{definition}[$B$-heat (adapted from~\cite{Kammerlander_2020,thermo_thesis})]
\label{def:heat}
 Let $p \in \mathcal{P}$ be a process acting on a system $S$, and $B$ a conserved charge. Then the $B$-heat flowing into the system $S$ through the process $p$ is defined as 
 \begin{equation*}
     \Q BSp \coloneqq \Delta \U BSp - \W BSp.
 \end{equation*}
\end{definition}

The following lemma should be understood as a consistency check on our definitions: it is indeed the case that if a process $p$ is local on $S$, no heat flows into $S$ during the process $p$.

\begin{restatable}{lemma}{lemmalocalnoheat}\label{lemma:no_heat_local_processes}
    For any $B \in \mathcal{B}$ and $p \in \mathcal{P}_S$ it holds that $\Q BSp = 0$, or equivalently, $\Delta \U BSp = \W BSp$.
\end{restatable}

\paragraph{Additivity of thermodynamic quantities.}  $B$-work, heat and internal charge are additive over subsystems, parallel processes and concatenations (\cref{lemma:additivity,lemma:additive_costs_parallel,lemma:additive_heat_parallel}). For simplicity, when only two systems are involved, we can say that a process makes heat \emph{flow} from one to the other; however, when three or more systems are involved, the directions of heat flows are not always well-defined, nor are they always a useful abstraction.

\paragraph{Processes that only affect a subset of charges.} So far, we considered processes that can in principle involve all conserved charges. It will be useful to single out processes that change only a subset of charges $\mathcal{B}'$ or even just a single charge $B$: for example, allowing us to change the energy of a system without affecting its angular momentum, or vice versa. If they exist, these processes can be used to find good $B$-work-storage systems.

\begin{definition}[$\mathcal{B}'$-processes] 
    A process $p \in \mathcal{P}_S$  is called a $\mathcal{B}'$-process local on $S$ if it only affects the subset of charges $\mathcal{B}' \subseteq \mathcal B$. That is, for all other conserved charges $B \notin \mathcal{B}'$ it holds that 
    \begin{equation*}  
        \forall \ S'\subseteq S: \ \Q{B}{S'}p =  \W{B}{S'}p = 0.
    \end{equation*}
    We denote the set of these $\mathcal{B}'$-processes that are local on $S$ by $\mathcal P^{\mathcal{B}'}_S$. 
    We denote the global set of  $\mathcal{B}'$-processes by $\mathcal{P}^{\mathcal{B}'}  =\bigcup_{S\in \mathcal S} \mathcal P^{\mathcal{B}'}_S$.\footnote{To remove clutter from notation, we will write $\mathcal{P}^{B}$ for the set of $\{B\}$-processes and call them $B$-processes, and $\mathcal{P}^{BB'}$ for the set of $\{B,B'\}$-processes.} 
\end{definition}

\paragraph{When charges are not independent.} Even for different conserved charges $B, B'\in \mathcal B$, the sets $\mathcal{P}^B_S$, $\mathcal{P}^{B'}_S$ overlap. Examples are the identity processes on the system $S$, which do not exchange any charges. It may also be the case that  $B$ and $B'$ are not independent charges in a given system: for example, momentum and energy  can be related, and in quantum mechanics charges may not commute. In these situations, the user may decide on a different parametrisation or choice of conserved charges. We will encounter, and comment on, this problem when we apply our framework to the rotating gas in \cref{sec:rotating-gas}.  

\newpage
\section{Thermodynamic resources: heat  reservoirs, catalysts, batteries and engines}
\label{sec:resources}
\begin{center}
\begin{tikzpicture}[
  >=Latex,
  every node/.style={font=\small},
  arr/.style={->, thick},
  box/.style={draw, rounded corners=2pt, inner sep=4pt, anchor=center, align=center},
  bracket/.style={decorate, decoration={brace, amplitude=6pt, mirror}, thick},
  note/.style={font=\scriptsize\itshape},
]

\node[box,Blue] (unb) at (4.7,0) {Unbounded resources must be completely passive {$\bigl[$2\textsuperscript{nd} law$\bigr]$}\\(Lemma~\ref{lemma:meaningless})};

\node[box,Blue] (hr)  at (4.7,-1.75)  {Heat reservoir\\(Def.~\ref{def:heat_reservoir})};
\node[box,Blue] (te)  at (4.7,-3.5)  {Heat engine\\(Def.~\ref{def:engines})} ;
\node[box,Blue] (lb)  at (1.75,-3.5)  {Landauer box\\(Def.~\ref{def:landauer_box})};
\node[box,Blue] (lcc) at (3.225,-5.25)  {Landauer-Carnot process\\(Def.~\ref{def:Landauer-Carnot_processes})};
\node[box,BrickRed] (trt) at (8.75,-3.5) {Thermally reversible system\\(Def.~\ref{def:motile_theory})};

\draw[arr] (lb.south)  -- (lb.south |- lcc.north);
\draw[arr] (hr.south)  -- (te.north);
\draw[arr,rounded corners=8pt] (hr.west)  -| (lb.north);
\draw[arr] (te.south) -- (te.south |- lcc.north);
\draw[arr,rounded corners=8pt] (hr.east)  -| (trt.north);
\draw[arr] (hr.north |- unb.south) -- (hr.north);

\node[box,Blue] (cat) at (11.4,0)  {Catalysts\\(Def.~\ref{def:catalysts})};
\node[box,Blue] (bat) at (13.95,0)  {Battery\\(Def.~\ref{def:battery})};
\node[box,Blue] (mot) at (12.675,-1.75)  {Motile theory\\(Def.~\ref{def:motile_theory})};

\draw[arr] (bat) -- (mot);
\draw[arr] (cat) -- (mot);

\end{tikzpicture}
\end{center}

\paragraph{Ideal resources.} In this section, we define thermodynamic resources and systems with special properties, which we later use as building blocks for formulating the second law for multiple conserved charges, deriving entropy and generalisations of free energies. These resources include \emph{heat reservoirs} (coarse-grained idealisations of systems from which one can extract arbitrary amounts of heat, but no work), \emph{batteries} (whose charge can be quantified and whose state space is ordered), \emph{heat engines} (which can extract work from two reservoirs), and \emph{Landauer/Szilard boxes} (degenerate systems that are nevertheless ordered, storing what we usually call \emph{information}, but not conserved charges like energy). We also introduce tools of motility of a thermodynamic theory: that is, physical and modelling properties of the physical systems that allow us to describe some systems implicitly or explicitly (for example, talking about work stored in batteries, or abstractly about extracted work). 

\paragraph{Relevance of ideal archetypes in practical settings.}
In practice, agents  do not need to have access to ideal resources (like infinite heat reservoirs, well-behaved batteries, or perfect Carnot heat engines) to apply the results of this approach. These idealisations allow us to determine bounds for what agents can do within a thermodynamic world; the actual efficiency of their engines, for example, will depend on how well their resources approximate ideal archetypes. 

\subsection{Basic resources: heat reservoirs and Landauer boxes}

\paragraph{Degenerate systems.}
The following notion formalises what we intuitively think of as a system that is degenerate in energy, angular momentum, or other conserved charges. Note that \emph{degenerate} is in the eye of the beholder: a system may be modelled as fully degenerate by a user who takes a macroscopic view, whereas someone who explicitly models microscopic degrees of freedom as conserved charges may see a lift in the degeneracies across the same set of states of the system. We can also take two identical physical systems and consider different subsets of micro- or macroscopic states (for example, in one selection we take all microscopic states, and in the other only states in an energy shell); in this case the different selections are modelled as different thermodynamic systems  (and only the second one is degenerate in energy).

\begin{definition}[Degenerate system] \label{def:degenerate}
    We say that a system $S$ is \emph{degenerate} in a subset of conserved charges $\mathcal B' \subseteq \mathcal B$ if all processes local on $S$ involve zero work, for all those conserved charges,
    \begin{align*}
        \forall \ p\in \mathcal P_S,\  B \in \mathcal B': \ \W B{S}p=0.
    \end{align*}
If $\mathcal B' = \mathcal B$ we say that $S$ is \emph{fully degenerate}. 
\end{definition}

\paragraph{Ordered systems.}
Like in resource theories, the set of processes local on a system imposes a pre-order structure on the state space, reflecting which states can be converted into each other through processes local on that system. We define that order below; it requires the system to have two (not necessarily unique) special states we call \textit{source} and \textit{sink}, which can always be connected to any state of interest by a process. Intuitively, the source is the most valuable state in the system, from which we can reach all others at no work cost, and the sink the least useful one. 

\begin{definition}[Ordered systems, sink and source states]
\label{def:sink_source}
A system $S$ is said to have an \emph{ordered} state space if one can find two states $\sink{}, \source{} \in \Sigma_S$ such that 
\begin{itemize}
    \item $\forall \ \sigma \in \Sigma_S,   \ \exists \ p, p' \in \mathcal P_S, \ \forall \ B\in\mathcal B: \ \source{} \pto p  \sigma \pto{p'}  \sink{}, \ \W BSp, \W BS{p'} \leq 0,$ and
    \item if a process $p'' \in \mathcal P_{SC}$ is such that $\sink{}  \pto {p''}   \source{}$, is cyclic on a system $C$ disjoint from $S$ and satisfies $\forall \ B \in \mathcal{B}: \ \W{B}{C}{p''} = 0$, then 
    \begin{equation*}
        \forall \ B\in\mathcal B: \ \W BS{p''} \geq 0 \quad \text{and} \quad \exists \ B^{*} \in \mathcal B: \ \W {B^*}S{p''} > 0.
    \end{equation*}
\end{itemize}
We call $\sink{}$ and $\source{}$ the \emph{sink} and \emph{source} states of $S$; these are not necessarily unique; in the following we assume that the user chooses one state for each. 
\end{definition}

\begin{figure}
\centering
    \includegraphics[scale=0.27]{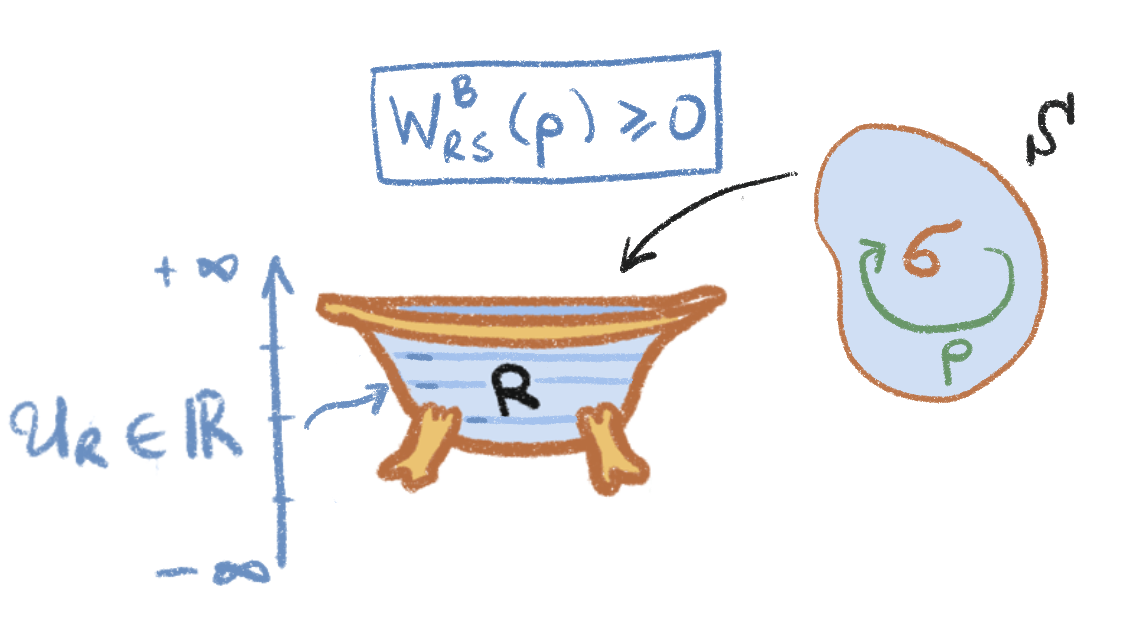}
     \caption[Heat reservoir]{\textbf{Heat reservoir.} Heat reservoirs are systems described by simple parameters, which we will see correspond to their temperature(s). They are for all practical purposes inexhaustible, in that we can draw as much heat from them as desired; however, one cannot extract work from a lone heat reservoir (even if we add a catalyst, like $S$ in the picture). That constraint, \emph{complete passivity}, is necessary for all unbounded resources we allow into our model, and encodes the key ingredient of the second law. Indeed, an unbounded resource that is not completely passive would trivialise the thermodynamics by enabling perpetual motion engines. 
     }
    \label{fig:heat-reservoir}
\end{figure}

\paragraph{Idealisations of heat reservoirs.}
We can now generalise the notion of an ideal heat reservoir (also known as heat baths) in macroscopic thermodynamics (\cref{fig:heat-reservoir}). Firstly, these are bodies that the user describes very coarsely, even if they are physically large and complex systems: for example systems like  ``the air in the lab'' or ``the ocean cooling a nuclear reactor'' are modelled by few parameters, for example as ``a reservoir at temperature $T$''. We will later see that if a system acts as a reservoir for $N$ conserved charges, it can be described through $N$ different ``temperatures''.  Secondly, reservoirs should be completely passive, in that one cannot extract work from a single reservoir alone, even if one is allowed to use a catalyst. Thirdly, they are for practical purposes idealised as inexhaustible, compared to the other thermodynamic systems: we assume  one can extract arbitrary amounts of heat from them.  The reader might object that asking heat reservoirs to be completely passive is already encoding the second law of thermodynamics; we will see ahead that instead, this is just a necessary property of any inexhaustible resource brought into any resource  theory; any other infinite resource that is not completely passive would render the theory trivial. This property is discussed thoroughly after the definition.

\begin{definition}[Heat reservoir (generalised from~\cite{Kammerlander_2020,thermo_thesis})]\label{def:heat_reservoir}
    A system $R \in \mathcal{S}$ is called a \emph{$\mathcal B_R$-heat reservoir} (or bath) for a subset of conserved charges $\mathcal B_R
    \subseteq \mathcal B$ if it satisfies all the following properties. We call a heat reservoir $R$ \emph{universal} if $\mathcal B_R = \mathcal{B}$ and a \emph{$B$-reservoir} if $B \in \mathcal{B}_R$.
    \begin{enumerate}
        \item \textbf{Simplicity:} The state space $\Sigma_R$ of the reservoir is fully parametrised by the internal charges $(\QuantSystem UBR)_{B \in \mathcal B_R}$. The reservoir is degenerate in all other charges, $B' \in \mathcal B \setminus \mathcal B_R$. 
        
        \item \textbf{Boundlessness:} The internal charges have unlimited range in the state space of the reservoir, $\QuantSystem {\mathcal U}BR = \mathbbm R$ for all $B \in \mathcal B_R$. In addition, the state ordering is such that it is always possible to perform work on the reservoir to increase its internal charge, 
        \begin{align*}
            \forall \ w\geq 0,\   B \in \mathcal B_R,  \ \sigma  \in \Sigma_R, 
            \ 
            \exists \ p \in \mathcal P^B_R: \ 
            \initial p R = \sigma, \ \W BRp = w. 
        \end{align*}
        
        \item \textbf{Complete passivity:} It is not possible to extract any work from the reservoir, through processes that are local on $R$ and another system $S$, are cyclic on $S$ and exchange only one charge with the reservoir, that is\footnote{Note that this definition allows $\W{B}{R}{p}$ to be negative. We have not fully explored the consequences of this choice, because we will mainly consider processes where $\W{B}{R}{p} = 0$.}
        \begin{align*}
            \forall \ B \in  \mathcal B_R, \   p \in \mathcal P_{RS}:  \ 
             &\left( \initial p S = \final p S  
            \ \land  \
            \forall \ \bar B\neq B: \ \W {\bar B}Rp= \Q {\bar B}Rp  =  0
            \right) \nonumber \\
            &\implies
            \left( 
            \forall \ B' \in \mathcal B: \ \W {B'}{RS}p  \geq 0
            \right) .
        \end{align*} 
        
        \item \textbf{Translational invariance:} For any thermodynamic process $p$ that changes the internal $B$-charges of $R$ by amounts  $\{\Delta \U BRp\}_{B \in \mathcal B_R}$, there are equivalent processes that act identically on all other systems, and may act on shifted states of $R$,  
        \begin{align*}
            \forall \ S: \ S\cap R = \emptyset , \  &\forall \ p \in \mathcal P_{RS}, \
            \forall \ \sigma_R \in \Sigma_R , \ 
            \exists \ p' \in \mathcal P_{RS}, \  \forall \ B \in \mathcal{B}: \nonumber \\
            & \qquad \initial {p'} R =   \sigma_{R}, \nonumber \\
            & \qquad \initial {p'}S = \initial pS , \quad 
            \final {p'}S = \final pS, \nonumber \\
            & \qquad \Delta\U BR{p'}  =  \Delta \U BRp, \\
            & \qquad \forall \ S' \subseteq S, R' \subseteq R: \\ & \qquad \qquad \W B {S'} {p'} = \W B {S'} {p}  , \quad 
            \W B {R'} {p'} = \W B {R'} {p}.
        \end{align*} 
    \end{enumerate}
\end{definition}

\paragraph{Why infinite reservoirs must be completely passive.} Much like in other resource theories, complete passivity is the property that allows us to have a resource that can be unbounded without rendering the theory trivial.
For example, in microscopic approaches to quantum thermodynamics, the Gibbs state is the only state that, no matter how many copies we are given, is still passive, a property called \emph{complete passivity}.\footnote{We use the term \emph{complete} passivity both in this sense (as making the reservoir unbounded corresponds to being able to take many copies, and indeed the zeroth law (\cref{theorem:zeroth_law}) implies that two heat reservoirs at the same temperature(s) together again satisfy the complete passivity condition; we leave the proof as an exercise to the reader), and also in the sense used for instance in \emph{completely positive maps} from quantum information theory  (in that the resource is still passive when a catalyst is involved).} Similarly, in theories of quantum entanglement, separable states are a resource that can be made available without making the theory trivial~(see~\cite{Lostaglio_2019,Horodecki_2009} for reviews, respectively).
Indeed, to find the Gibbs form of quantum thermal states, first we impose conservation laws on finite systems, by allowing agents to apply only unitary operations that conserve energy (i.e., commute with the global Hamiltonian), and then we ask: is there any unbounded resource that we could bring into the theory which would not render it trivial? By demanding complete passivity of heat reservoirs, we find that their thermal states must have the exponential form of Gibbs distributions~\cite{Lenard_1978,Pusz_1978}. Here we do not concern ourselves with the microscopic model of the heat reservoir, but also demand complete passivity as an entry condition for unbounded resources. 
This necessity can be proved explicitly: if we consider a system which is simple, boundless, and translationally invariant, but is not completely passive for some charge, then we can extract unbounded work from it. 

\begin{figure}
    \centering
    \includegraphics[width=0.74\linewidth]{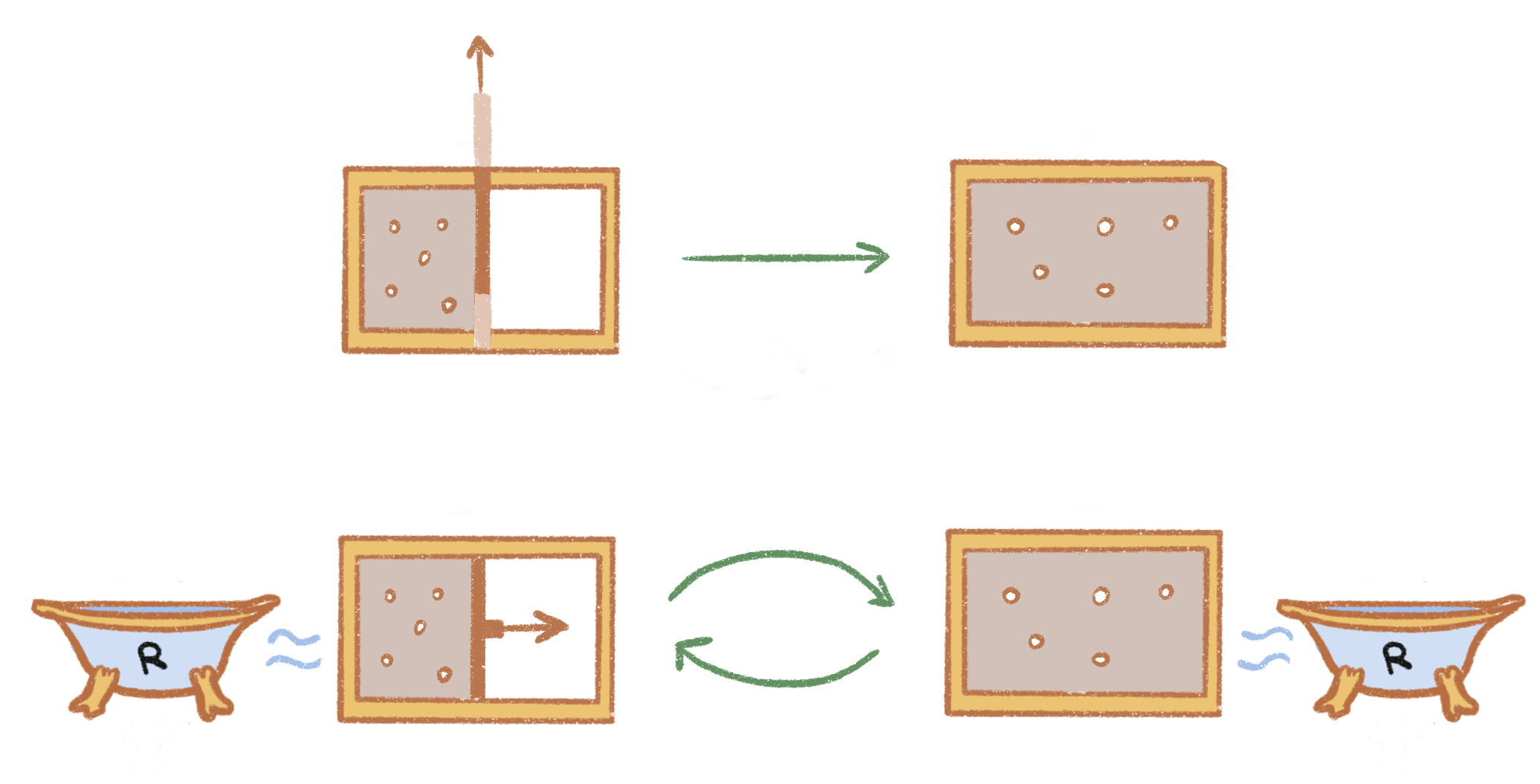}
    \caption{\textbf{Szilard box.} A \emph{Szilard box}~\cite{Szilard_1929} is a box filled with an ideal gas (Szilard considered a single-molecule gas), with two possible states given by the position of a piston: the maximally compressed box (left side), or the fully expanded box (right side). The only non-trivial process local on this box is the one that removes the piston keeping the gas on the left side (top row). Removing the piston does not cost any work, so both states have the same internal charges. In other words, the box is degenerate in all charges. Furthermore, the state space is ordered with the maximally compressed box as the source state and the fully expanded box as the sink state. The fully expanded box can be reversibly brought back to the source state (bottom row) by compressing (or further expanding) the gas in the box with the piston until it has reached the temperature of a reservoir, then compressing it in contact with the reservoir, and finally expanding (or compressing) the gas until it is in the source state again.}
    \label{fig:Szilard}
\end{figure}

\begin{restatable}[Non-completely passive unbounded resources make work meaningless]{lemma}{lemmameaningless}
\label{lemma:meaningless}
    If there exists a system $S$ that fulfils simplicity, boundlessness, and translational invariance of~\cref{def:heat_reservoir} for a subset of conserved charges $\mathcal B_S
    \subseteq \mathcal B$, and is completely passive for all charges in $\mathcal B_S$ except for $B^* \in \mathcal B_S$ that violates it, then we can extract arbitrary amounts of $B^*$-work from it. That is, for every $w \in \mathbbm{R}$, there exist a catalyst $C$ and a process $p \in \mathcal{P}_{SC} $ that is cyclic on $C$ and satisfies
    \begin{equation*}
        \W {B^*} {SC}p  \leq w, \quad  \forall \ \bar{B} \in \mathcal{B} \setminus \{B^*\}: \ \W {\bar{B}} {SC}p = 0.
    \end{equation*} 
\end{restatable}

\paragraph{What if there are unbounded resources that are not completely passive?}
If some physical setting and choice of conserved charges allow for the existence of such unbounded resources that are not completely passive, then the theory allows for perpetual motion engines; in such a world indeed the second law does not apply to the affected charges. This is a sign that the user should not pick them as conserved charges when applying the framework. One example would be if the user had picked ``negative energy'' as a conserved charge, instead of energy (that is, counting work spent as work extracted and vice versa); in that case the user would find that traditional heat reservoirs would allow for extracting unbounded ``negative-energy-work'', concluding that perhaps ``negative energy'' was not a useful quantity on which to build a thermodynamic study of Nature. In another example, consider a setting where agents are restricted to local operations and classical communication, but have access to unbounded sources of energy --- in this setting, energy is not a relevant charge to study, and indeed such scenarios are created to study the resource value of non-local correlations, independently of energetic considerations. Prosaically, thermodynamics is an accounting framework that allows us to study the relative value of resources --- and in settings with free taps, it is not useful to treat water as a conserved resource, or to expect the second law to apply to it. We will see a derivation of the fully-fledged second law ahead; for now it is sufficient to remember that demanding unbounded resources to be completely passive is a necessary condition to derive it. Note that if anything, it is remarkable that there exist systems in Nature that we can access and use as heat reservoirs for practical purposes, like water masses and the air around us. This is of course an idealisation that works for small-scale experiments, as few resources are truly unbounded; for example, if the air inside a large room is not renewed, its temperature will increase after being used to dissipate heat from a computer; as the Earth's atmosphere heats up, finding cool reservoirs may prove increasingly difficult. 

\begin{figure}
\centering
    \includegraphics[scale=0.3]{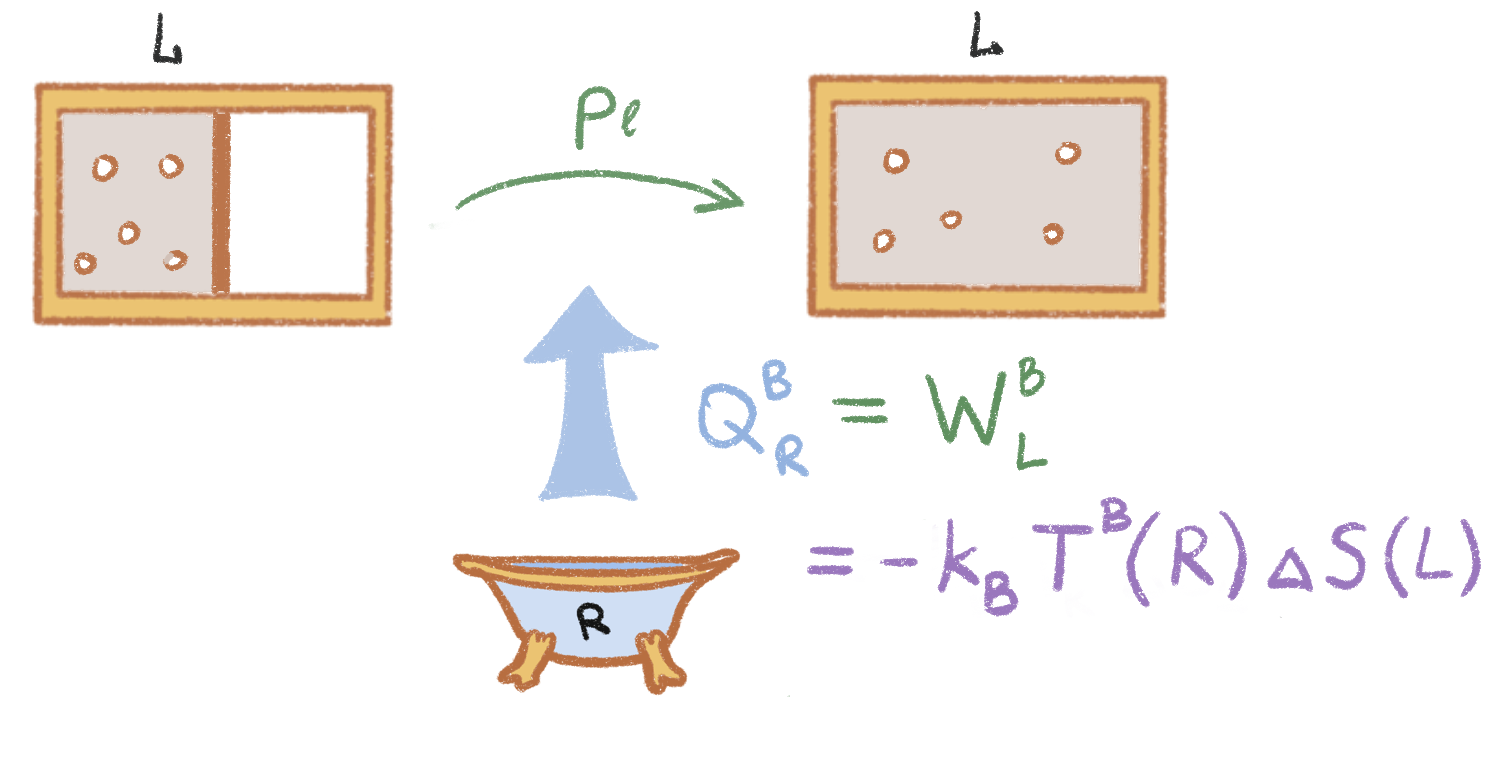}
    \caption[Landauer process]{\textbf{Landauer process.} 
    A \emph{Landauer box} is a generalisation of a Szilard box (\cref{fig:Szilard}): an ordered system that is degenerate in all conserved charges and can reversibly exchange heat with every heat reservoir (for all conserved charges). Landauer processes reversibly take the state of the Landauer box $L$ from its source state $\sigma_{\mathrm{source}}$  (for a Szilard box, the maximally compressed box or its ``maximal information'' state) to its sink state $\sigma_{\mathrm{sink}}$ (the fully expanded box or its ``maximal entropy'' state). The process does not perform any work on the reservoir $R$, and an amount of work is extracted (corresponding to the $k_B  T \ln 2$ work per bit of information lost in Szilard boxes).}
    \label{fig:landauer}
\end{figure}

\paragraph{Landauer boxes: generalising Szilard boxes.} In traditional thermodynamics, Szilard boxes (\cref{fig:Szilard}) are degenerate systems that store not energy but only ``information'', and allow us to reversibly convert that information into work with the help of any heat reservoir, through the reverse of Landauer erasure processes (\cref{fig:landauer}); the conversion rate is given by the temperature of the reservoir, through Landauer's famous relation, $W = k_B T \Delta S$, where $\Delta S$ is the entropy change of the box~\cite{Landauer_1961,Bennett1982,Szilard_1929}. Here we generalise this notion by considering fully degenerate systems that can be brought from source to sink states using any reservoir. We will see that these \emph{Landauer boxes} allow us to convert between different charges and to define entropy and free energies.

\begin{definition}[Landauer box and Landauer process] \label{def:landauer_box}
We call a fully degenerate and ordered atomic system $L$ a  \emph{Landauer box} (or a \emph{degenerate universal battery}) if for every conserved charge $B\in \mathcal B$ and every $B$-reservoir $R$ there exist reversible processes  $\landauer  \in \mathcal P^B_{LR}$, called \emph{Landauer processes}, satisfying 
    \begin{align*}
        \initial{\landauer}L = \source{}, \quad
        \final {\landauer}L = \sink{} , \quad \W B R\landauer =0  .
    \end{align*} 
\end{definition}

\subsection{Heat engines}
\begin{figure}[t]
\centering
\begin{subfigure}{0.50\textwidth}
    \centering
    \includegraphics[width=\linewidth]{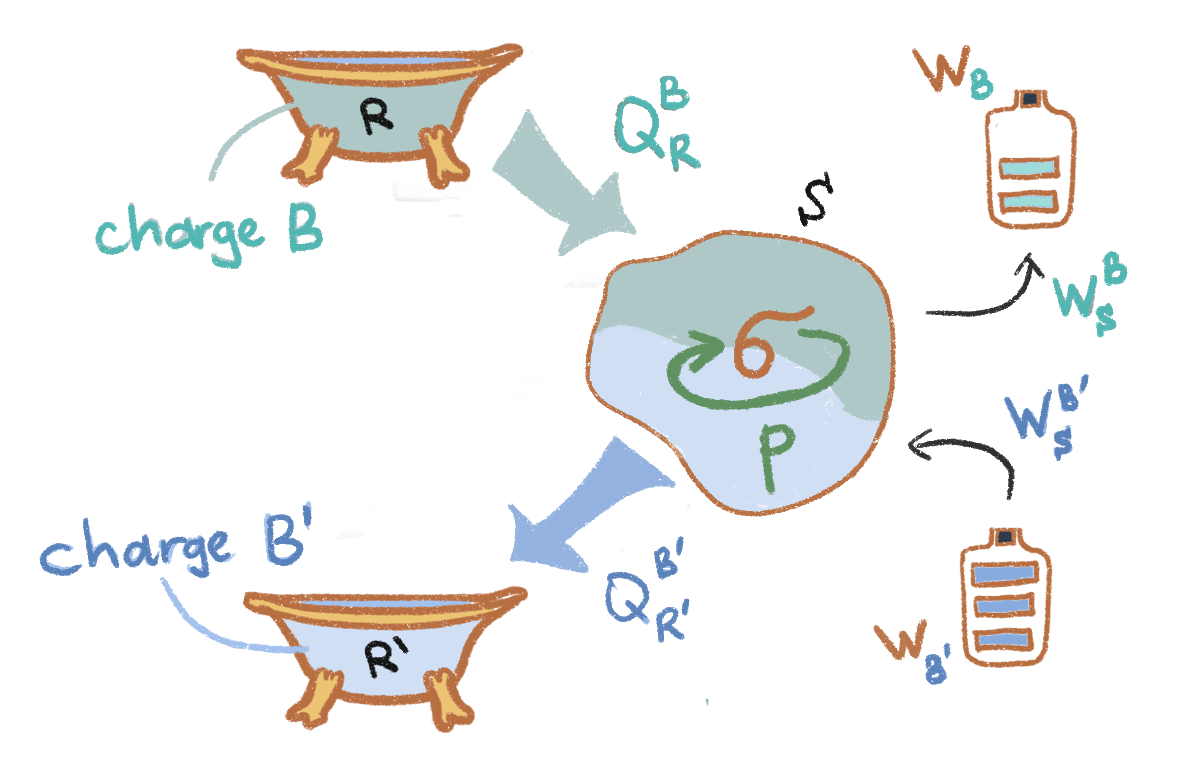}
    \caption{\textbf{Heat engine.} A heat engine is a cyclic process on the system $S$ (the engine), which includes reservoirs $R$ and $R'$, but does not perform work on them. We also explicitly include batteries $W_B$ and $W_{B'}$, which store the work for charges $B$ and $B'$.}
    \label{fig:carnot}
\end{subfigure}
\hfill
\begin{subfigure}{0.455\textwidth}
    \centering
    \includegraphics[width=\linewidth]{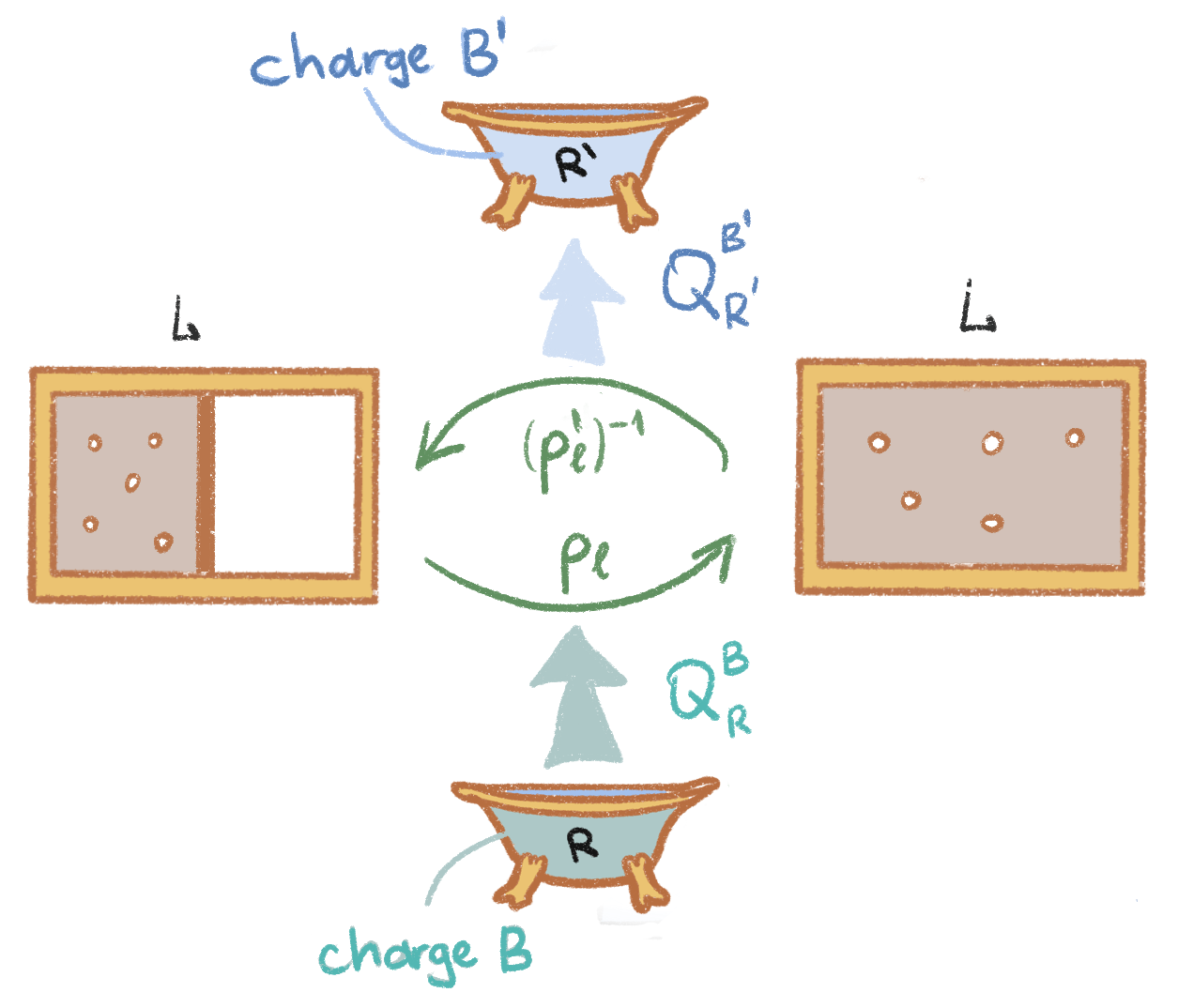}
     \caption{\textbf{Landauer-Carnot engine.} A Landauer-Carnot engine is a special case of a heat engine where the cyclic process is done on a Landauer box $L$.
     }
    \label{fig:landauer-carnot}
\end{subfigure}
\caption[Heat engines]{\textbf{Engines.} Heat engines are used to convert heat into work by means of a process, which involves using two different heat reservoirs (which can correspond to different conserved charges). The process can be performed on any system, including a Landauer box, in which case we call the engine a \textit{Landauer-Carnot engine}.}
\end{figure}

A heat engine is a system which converts heat into work. Traditionally, the conserved charge in question is the energy, and the system is connected to a cold and a hot reservoir. Here, we expand the definition of heat engines to arbitrary conserved charges; the cold and the hot reservoirs can correspond to different conserved charges. See \cref{fig:carnot} for an intuitive description. Later on we will be able to generalise this notion to processes that exchange several charges with each reservoir, namely with the Clausius theorem in \cref{sec:results}. 

\begin{definition}[Heat engines and Carnot processes (generalised from~\cite{Kammerlander_2020,thermo_thesis})] \label{def:engines}
Let $B$ and $B'$ be two conserved charges. Let $R$ and $R'$ be disjoint $B$- and $B'$-reservoirs, respectively, and let $S$ be another disjoint system.

We say that a global process $p \in \mathcal{P}^{BB'}_{SRR'}$ is a \emph{heat engine} between these charges if:
\begin{enumerate}
    \item $p$ is cyclic on $S$, i.e., $\initial p S = \final p S$, 
    \item $p$ does not perform work on the reservoirs, only on system  $S$, i.e., $0= \W B R p =  \W {B} {R'} p = \W {B'} {R} p = \W {B'} {R'} p$, and
    \item $p$ does not cross heat flows, i.e.,  if $B\neq B'$ then $0=\Q B {R'} p = \Q {B'} R p$. 
\end{enumerate}
We call $S$ the \emph{catalyst system}, or the \emph{(heat) engine} if it is clear from context that we are referring to the system and not the process.  

If $p$ is reversible, we call it a \emph{generalised Carnot process} and may refer to the whole setting (or to $S$) as a \emph{generalised Carnot engine}. We may refer to $p$ or $p^{-1}$ as a choice of the \emph{direction} of work of the Carnot engine.  

If all the heat and work flows are zero, we say that the engine is \emph{trivial}. 

\end{definition}

We can show that all Carnot processes between the same two reservoirs are equivalent, in the sense that the ratio between the heat flowing into the two reservoirs is identical. This fact will play an important role for many of the upcoming definitions, like the temperature of a reservoir or the entropy.

\begin{restatable}[All Carnot engines are equivalent] {lemma}{lemmaequivalencecarnotengines} \label{lemma:equivalence_carnot_engines}
Let $p \in \mathcal{P}^{BB'}_{SRR'}$ be a non-trivial heat engine involving a $B$-reservoir $R$, a $B'$-reservoir $R'$, and an engine $S$, with the reservoirs labelled such that $\Q {B'}{R'} p>0$. Let $p' \in \mathcal{P}^{BB'}_{S'RR'}$ be a generalised Carnot process involving the same two reservoirs and an engine $S'$ disjoint from $S$, with its direction chosen such that~$\Q {B'}{R'} {p'}>0$. Then  
\begin{align*}
      \frac{- \Q B R p   } { \Q {B'} {R'} p } \leq \frac{ - \Q B R {p'}   } {  \Q {B'} {R'} {p'} } , 
\end{align*}
with equality if $p$ is also reversible. 
\end{restatable}

\paragraph{Landauer-Carnot engines.} 
If the catalyst system of a heat engine is a Landauer box, then we call the process a Landauer-Carnot process, and the whole setting a Landauer-Carnot engine (\cref{fig:landauer-carnot}). We run a cycle that uses up the box using a reservoir, and resets it using another reservoir, possibly for a different charge. This will be an important building block for resource conversion. 

\begin{definition}[Landauer-Carnot process] \label{def:Landauer-Carnot_processes}
Let $B$ and $B'$ be two conserved charges. Let $R$ be a $B$-reservoir, $R'$ a disjoint $B'$-reservoir, and $L$ a Landauer box.\footnote{Note that due to \cref{lemma:box_not_bath}, a Landauer box and a reservoir must be two disjoint systems.} 
Consider two Landauer processes, between $L$ and each of the reservoirs, $\landauer \in \mathcal P^B_{LR}$ and  $\landauer' \in \mathcal P^{B'}_{LR'}$. Then we call the two concatenated processes
\begin{align*}
 p_{\ell^{-1}\ell'}&\coloneqq  \left( \landauer^{-1} \times i_{\final {\landauer'}{R'}}\right)  \ \circ \ \left(  i_{\final {\landauer}{R}} \times  \landauer' \right),\\ 
 p_{\ell\ell'^{-1}}&\coloneqq  \left( \landauer\times i_{\initial {\landauer'}{R'}}\right)  \ \circ \ \left(  i_{\initial {\landauer}{R}} \times  \landauer'^{-1}  \right)
\end{align*} 
\emph{Landauer-Carnot} processes. 
\end{definition}

\begin{restatable}
[Landauer-Carnot processes are reversible heat engines] {lemma}{lemmalc}\label{lemma:landauer_carnot_engines}
Landauer-Carnot processes are reversible heat engines, that is, they are generalised Carnot processes. 
\end{restatable}

\paragraph{Converting resources and perpetual motion engines.}
Now, using generalised Carnot processes, we can modify the result obtained in \cref{lemma:meaningless}: if a system $S$ satisfies all properties of a reservoir except that it is not completely passive for one of the charges $B^*$, and also there is a Carnot engine between the reservoirs of $B^*$ and some other charge $B$, then we can extract any amount of $B$-work from $S$.

\begin{restatable}
[Non-completely passive unbounded resources can make work meaningless for all charges]{corollary}{corollarymeaningless} 
\label{corollary:meaningless}
Suppose that there exists a system $S$ that fulfils all the conditions to be a $\mathcal B_{S}$-reservoir (simplicity, boundlessness, complete passivity and translational invariance), except that it is not completely passive for one of the charges $B^*\in \mathcal B_S$. Let $C^{*}$ be a system with which $S$ violates complete passivity.

Then, for any charge $B\in \mathcal B$ for which there exists a non-trivial Carnot engine $p\in \mathcal P_{S'RR'}^{BB^*}$ between $B$ and $B^*$ using the reservoirs $R,R'$ and the system $S'$ all disjoint from $SC^{*}$, we can extract arbitrary amounts of $B$-work from $S$. That is, for every $w \in \mathbbm{R}$, there exist a catalyst $C$ and a process $q \in \mathcal P_{SCRR'} $ that satisfy
\begin{equation*}
        \W {B} {SC}q  \leq w, \quad  \forall \ \bar{B} \in \mathcal{B}\setminus \{B\}: \ \W {\bar{B}} {SC}q \leq 0.
\end{equation*} 

\end{restatable}

\subsection{Tools of thermodynamic motility of a theory}

Depending on which resources and systems are implicitly considered as freely available in the theory, the theory can be motile in different ways. For example, batteries for different charges can be in abundance.

\paragraph{Equivalent(ish) processes.}
Two processes can describe the same physical transformation, but at different scales or from the points of view of different systems, similarly to the notion of dilation in quantum systems. In our framework, we introduce several classes of so-called \textit{replacement processes}, which are different system-wise extensions of the original process on one system.

\begin{definition}[Dilations and replacement processes]    
    Two processes $p, \tilde p \in \mathcal P$  \emph{implement the same state transformation} in a system $S \in \mathcal S$ if $\initial p S = \initial {\tilde p} S$ and  $\final p S = \final {\tilde p} S$. 

    If in addition $p\in \mathcal P_{S}$, $\tilde p \in \mathcal P_{SA}$ for disjoint systems $A,S\in\mathcal S$,  we say that  $\tilde p$ is: 
    \begin{itemize}
        \item a \emph{thermal replacement} process for $p$ if $A=R_1 \cup R_2 \cup \dots $ is a composition of heat reservoirs;
        \item a \emph{reversible replacement} process for $p$ if $\tilde p$ is reversible; 
        \item a \emph{dilation} of $p$ if 
     $\W B {S'} {p} = \W B {S'} {\tilde p}$ and  $\Q B {S'} p = \Q B {S'} {\tilde p}$ for all subsystems $S' \subseteq S$ and all conserved charges $B\in \mathcal B$.
    \end{itemize}
\end{definition}

\begin{figure}[ht]
    \centering
    \includegraphics[width=0.95\linewidth]{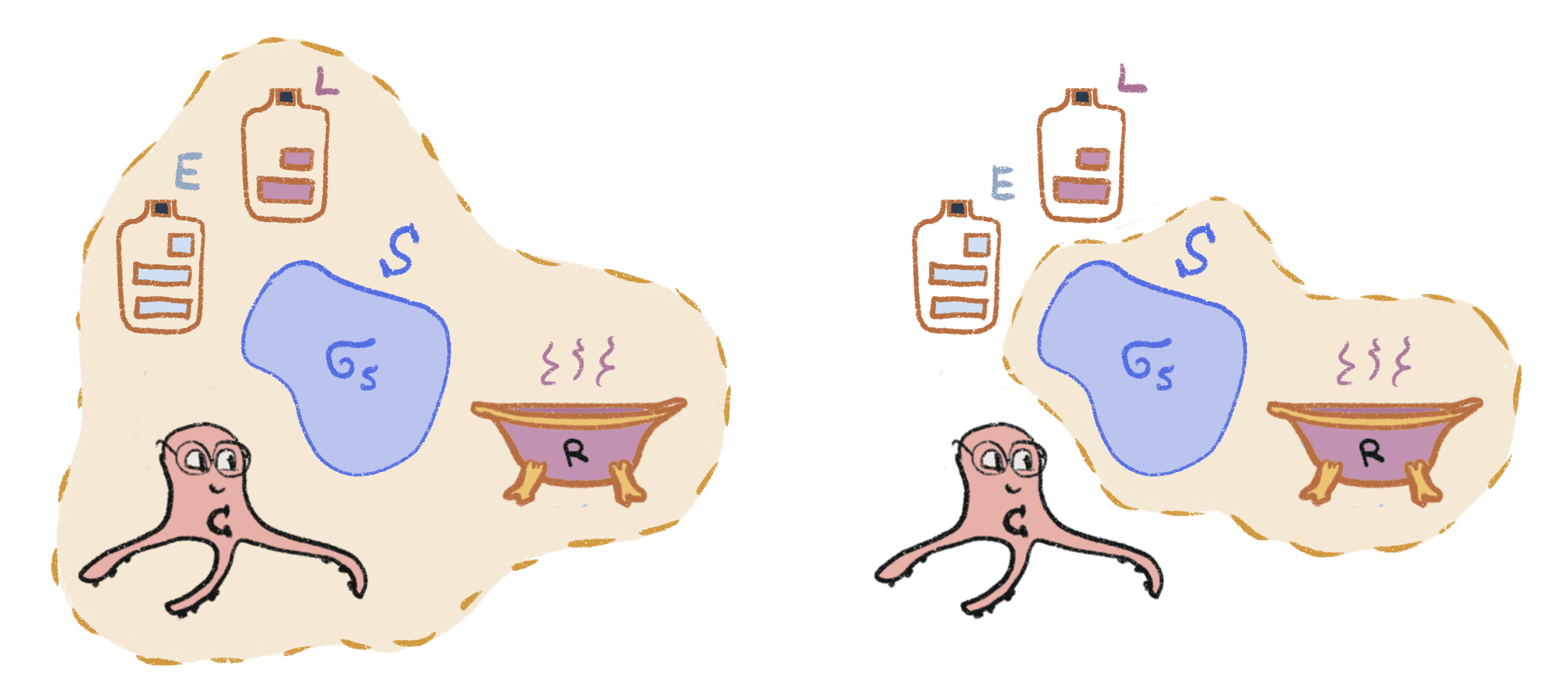}
    \caption{\textbf{Motile theory.} In a work- and catalyst-motile theory, there may be two different descriptions of the laboratory procedure as a process. On the left-hand side, the process $\tilde{p}$ explicitly includes the work-neutral catalyst and the batteries for charges $E$ and $L$. The batteries supply the work for the process, so that the process $\tilde{p}$ does not require any work. On the right-hand side, the process $p \in \mathcal{P}_{SR}$ does not describe the catalyst and the batteries. Instead, the process $p$ requires the amount of work that the batteries supplied in $\tilde{p}$. }
    \label{fig:dilation}
\end{figure}

The processes described in \cref{fig:Szilard} are an example of a process and (the reverse of) its reversible thermal replacement process. In \cref{fig:dilation} we give an example of a dilation of a process.

\begin{figure}
\centering
    \includegraphics[scale=0.35]{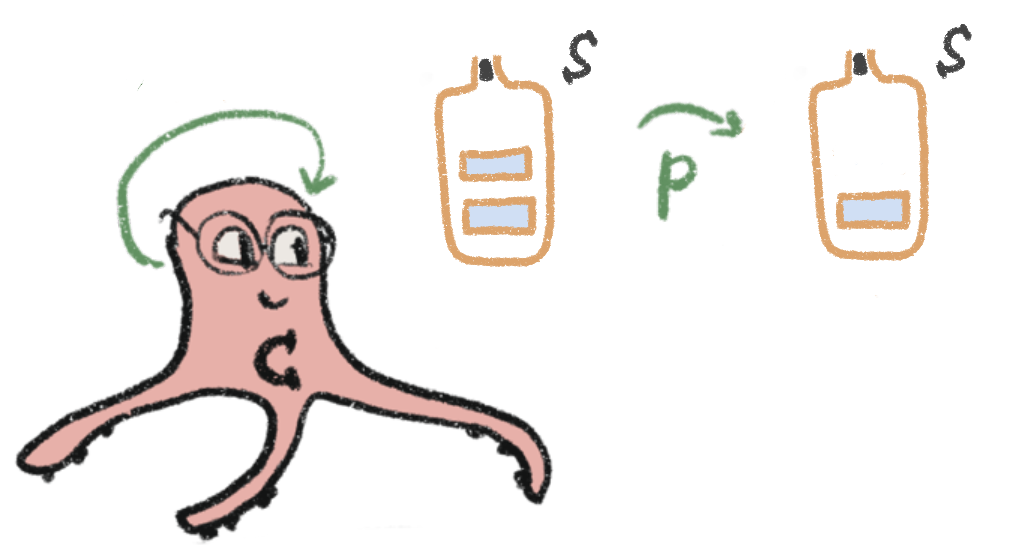}
     \caption[Catalysts]{\textbf{Catalysts.} A catalyst is a resource that is involved in the process $p$, but is untouched by it, that is, the process $p$ is cyclic on the catalyst. Catalysts can be \textit{work-neutral}, if no work is performed on them, and \textit{essential}, if the process cannot be carried out without them.}
    \label{fig:catalyst}
\end{figure}

\paragraph{Catalysts.} Like in chemical reactions, we can add resources --- catalysts --- which help the process (make it realisable, or speed it up), while the process leaves these resources unconsumed and untouched (\cref{fig:catalyst}). For example, the engine part of the Carnot engine, the system $S$ operating between two heat reservoirs, can also be seen as a catalyst, as only the states of the reservoirs change for the Carnot process.

\begin{definition}[Catalysts (adapted from~\cite{Kammerlander_2020,thermo_thesis})]\label{def:catalysts}
    Let $C,S\in \mathcal S$ be disjoint systems. We say that $C$ acts as a \emph{catalyst} in a global process $p\in \mathcal P_{SC}$ if $p$ is cyclic on $C$, i.e.,  
    $\initial {p} C=\final {p} C$. 
    In addition, we say that $C$ is:
    \begin{itemize}
        \item  a \emph{work-neutral catalyst} for $p$ if $\forall \ B \in \mathcal B: \ \W B C {p} =0$; 
        \item  an \emph{essential catalyst} for $p$ if we cannot perform an equivalent process without it, that is, there exists no process $p'\in \mathcal P_S$ such that $p$ is a dilation of $p'$. 
    \end{itemize}   
\end{definition}

\paragraph{Batteries.} We can also add consumable resources which help us run the process --- batteries. Below we give a definition for a battery of a single charge. Note that in this definition we consider batteries that can store in principle an unrestricted amount of charge. It can be weakened to allow for finite batteries by also bounding the charge range in the second property from above and modifying the last property accordingly. 

\begin{definition}[Single-charge battery]\label{def:battery}
    A system $W \in \mathcal{S}$ is an \emph{ideal $B$-battery}, or  a work-storage system for a conserved charge $B\in \mathcal B$, if it satisfies all the following properties. 
  \begin{enumerate}
        \item \textbf{Simplicity:} The state space $\Sigma_W$ is fully parametrised by the internal $B$-charge $\QuantSystem UBW$. The battery is degenerate in all other conserved charges, $B' \in \mathcal B \setminus \{B\}$. If the battery is in state $\sigma$, we say that the battery is charged by $\U B W\sigma$.
        
        \item \textbf{Lower-bounded charge range:} The internal $B$-charge can take any non-negative value, $\QuantSystem {\mathcal U}BW = \mathbbm R_{\geq 0}$. 
        
        \item \textbf{Heat insulation:} No heat can flow into or from the battery, for any process local on the battery or on a system containing it,
        \begin{align*}
           \forall \ p \in \mathcal P, \ B' \in \mathcal B: \ \Q {B'}Wp  = 0.
        \end{align*} 
      
        \item \textbf{Translationally invariant work source:} 
        For any $B$-process $p$ that is local on another system $S$ disjoint from the battery $W$ and does $B$-work $w$ on $S$, if $W$ is charged by at least $w$, then there is a dilation of $p$ in $W$ that is globally $B$-preserving, i.e.,
        \begin{align*}
            \forall \ S \in \mathcal S: \ S\cap W = \emptyset, \ \forall \ p \in \mathcal P^B_S,  \quad &\\  \forall \ \sigma \in \Sigma_W: \ \U B W \sigma \geq \W BS p,\ 
            \exists \ \tilde p \in \mathcal P^B_{SW}: 
            \ 
            & \tilde p \text{ dilation of } p, \ 
            \initial {\tilde p}W = \sigma,\\
            &\Delta \U  BS{p} = \Delta \U  BS{\tilde p} = - \Delta \U BW{\tilde p}.
        \end{align*} 
    \end{enumerate}   
\end{definition}

\paragraph{Moving the ``Heisenberg cut'' of the theory.}
Resources like catalysts and single-charge batteries allow us to sweep some workings of the theory, irrelevant to the final state of the target system, under the rug, introducing an analogue of the \textit{Heisenberg cut}. In quantum theory, the Heisenberg cut denotes the separation between the quantum and classical parts of the considered system; this choice of where to draw the cut can be in principle up to the user of the theory. In thermodynamics, we may also be able to move the boundary between the set of explicitly modelled physical systems, and those that are implicitly considered in the description of processes (such as catalysts or cyclic engines).
Given the available resources, we can classify theories of thermodynamics by whether they choose to include the resources explicitly or leave them in the implicit background.

\begin{definition}[Motile theory]
\label{def:motile_theory}
We say that a theory is: 

\begin{itemize}
    \item \emph{Catalyst-motile} if it contains no essential work-neutral catalysts (in other words, if work-neutral catalysts can always be implicitly included in the description of a process).
    
    \item \emph{Work-motile} if it contains ideal batteries $W_B \in \mathcal S$ for all conserved charges.
    
    \item \emph{Reversibly motile} if  every  process $p \in \mathcal P$ has a reversible dilation. 

    \item \emph{Thermally reversible} if every process $p \in \mathcal P$ has a reversible thermal replacement process, whose reservoirs can be chosen to be disjoint from any given system $\tilde S \in \mathcal{S}$. 
\end{itemize}
We say that a \emph{system $S$ is thermally reversible} if every process $p \in \mathcal{P}_S$ has a reversible thermal replacement process, whose reservoirs can be chosen to be disjoint from any given system $\tilde S \in \mathcal{S}$.
\end{definition}

\paragraph{Abundance of thermodynamic resources.} We will use heat reservoirs, Landauer boxes and Carnot engines to characterise the thermodynamics of a system. Conversely, the heat reservoirs, Landauer boxes and Carnot engines are themselves thermodynamic systems. Thus, to characterise their thermodynamics we must assume that there are multiple instances of them, so that they can characterise each other. More precisely, we assume that for every system $S \in \mathcal{S}$, there is a universal heat reservoir $R$ such that $S \cap R = \emptyset$. Similarly, if a theory contains a Landauer box, then for every system $S \in \mathcal{S}$, there is a Landauer box~$L$ such that $S \cap L = \emptyset$. For the same reason, we have a disjointness condition for thermally reversible theories and systems (\cref{def:motile_theory}) and will impose such conditions when we define theories that are Landauer-scalable, Carnot-scalable and continuous in temperature (\cref{def:scalable_theories}). Note that these resources do not all need to exist as physical systems; it suffices if one can imagine them. Further, this abundance assumption is made implicitly in all textbook treatments of thermodynamics.

\newpage
\section{Operational results: temperature, potentials, entropy, Clausius and Carnot}
\label{sec:results}

\begin{center}
\begin{adjustbox}{center}
    \begin{tikzpicture}[
  >=Latex,
  every node/.style={font=\small},
  arr/.style={->, thick},
  dbl/.style={<->, thick},
  box/.style={draw, rounded corners=2pt, inner sep=4pt, anchor=center,align=center},
  bracket/.style={decorate,
    decoration={brace, amplitude=6pt, mirror}, thick},
  note/.style={font=\scriptsize\itshape},
]

\node[box,Blue] (elb)  at (0,0)    {Entropy range of \\ Landauer boxes (Def.~\ref{def:entropy_range_Landauer_boxes})};

\node[box,Blue] (tr)   at (0,-1.75)  {Temperature of reservoirs \\ (Def.~\ref{def:temperature_reservoirs})};
\node[box,Blue] (gbc)  at (5.6,-1.75)  {Generalised Boltzmann \\ constants (Def.~\ref{def:generalized_boltzmann})};

\draw[arr] (elb.south) -- (tr.north);
\draw[arr] (tr.east)   -- (gbc.west);

\node[box,BrickRed] (sct)  at (0,-5.25)  {Scalable \& continuous \\theories (Def.~\ref{def:scalable_theories})};

\node[box,BrickRed] (trt) at (1.35,-9.625) {Thermally reversible \\ system (Def.~\ref{def:motile_theory})};

\node[box,Blue] (temp) at (5.6,-3.5)  {Temperature in \\ Carnot engines (Thm.~\ref{theorem:temp_carnot_engines})};

\draw[arr] (tr.south) -- (sct.north);

\node[box,Blue] (lfp)  at (10.6,-1.75)  {Landauer potential \\ (Def.~\ref{def:landauer_free_potential})};
\node[box,Blue] (oe)   at (10.6,-3.5)  {Operational entropy \\ (Def.~\ref{def:entropy})};

\draw[arr] (gbc.east) to[out=0,in=180] (lfp.west);
\draw[arr] (lfp.south)  -- (oe.north);

\node[box,Blue] (pe)   at (5.6,-8.75)  {Process entropy \\ (Def.~\ref{def:entropy_processes})};
\node[box,Blue] (se)   at (5.6,-10.5)  {State entropy \\ (Def.~\ref{def:state_entropy})};

\draw[arr,rounded corners=8pt] (oe.east) -- ++(0.5,0) |- ([yshift=-2mm]se.east);
\draw[dbl] (pe.south)   -- (se.north);

\draw[arr,BrickRed] (trt.east) to[out=0,in=180] ([yshift=2mm]se.west);
\draw[arr,BrickRed] (trt.east) to[out=0,in=180] ([yshift=-2mm]pe.west);

\node[box,Blue] (zl)   at (1.55,-3.5)  {$0\textsuperscript{th}$ law \\(Thm.~\ref{theorem:zeroth_law})};
\node[box,Blue] (ce)   at (7.8,-5.25)  {Carnot efficiency \\(Cor.~\ref{cor:carnot_efficiency})};
\node[box,Blue] (slw)   at (5.6,-7)  {$2\textsuperscript{nd}$ law, work version \\ (Thm.~\ref{theorem:second_law})};

\node[box,Blue] (cl)   at (10.6,-7)  {Clausius theorem \\ (Thm.~\ref{thm:Clausius})};

\node[box,Blue] (sl)   at (10.6,-8.75)  {Traditional $2\textsuperscript{nd}$ law\\ (Thm.~\ref{thm:entropy_traditional})};

\draw[arr] (temp.south) -- (slw.north);
\draw[arr] (temp.west) -- (zl.east);
\draw[arr] (slw.east) -- (cl.west);
\draw[arr] ([xshift=15mm]temp.south) -- ([xshift=15mm]temp.south |- ce.north);
\draw[arr] (cl.south) -- (sl.north);
\draw[arr,rounded corners=8pt] (cl.east) -- ++(0.42,0) |- ([yshift=2mm]se.east);
\draw[arr] (pe.east) -- (sl.west);
\draw[arr] (gbc.south) -- (temp.north);

\draw[arr,BrickRed] ([xshift=12mm]sct.north) -- ([xshift=12mm]sct.north |- zl.south);
\draw[arr,BrickRed] ([xshift=8mm]sct.south) to[out=-90,in=180] (slw.west);
\draw[arr,BrickRed,rounded corners=8pt] (sct.south) |- ([yshift=2.8mm]pe.west);
\draw[arr,BrickRed,rounded corners=8pt] ([xshift=-12mm]sct.south) |- ([yshift=-2.8mm]se.west);

\end{tikzpicture}
\end{adjustbox}
\end{center}

\subsection{Defining temperature from Landauer erasure}
\paragraph{Paths to temperature.} In traditional derivations of thermodynamics, we define the operational temperature of reservoirs directly from the efficiency of Carnot engines~\cite{Fermi1956,Feynman_1963} running between two reservoirs. This can also be done in the case of several conserved charges, though it may get a little cumbersome given the complexity of combining reservoirs of different resources. There is a simpler way, though, which requires only one reservoir, and gives an immediate operational interpretation to the Boltzmann constant(s) as conversion rates between different types of work. The idea is to use Landauer's principle, expending a type of work to fill a Landauer box; we can then use that box to extract work of a different type. In quantum thermodynamics and other information-theoretical approaches, this would be called converting work into information, or trading between work and entropy.  Our approach here generalises Landauer's relation connecting work and entropy, $W= k_B  T \Delta S $, and in fact uses it to define the temperature of the different reservoirs. Later, we will show that these definitions are consistent with all the usual thermodynamic quantities.

\begin{figure}[t!]
\centering
    \begin{subfigure}{0.9\textwidth}
    \centering
    \includegraphics[width=\textwidth]{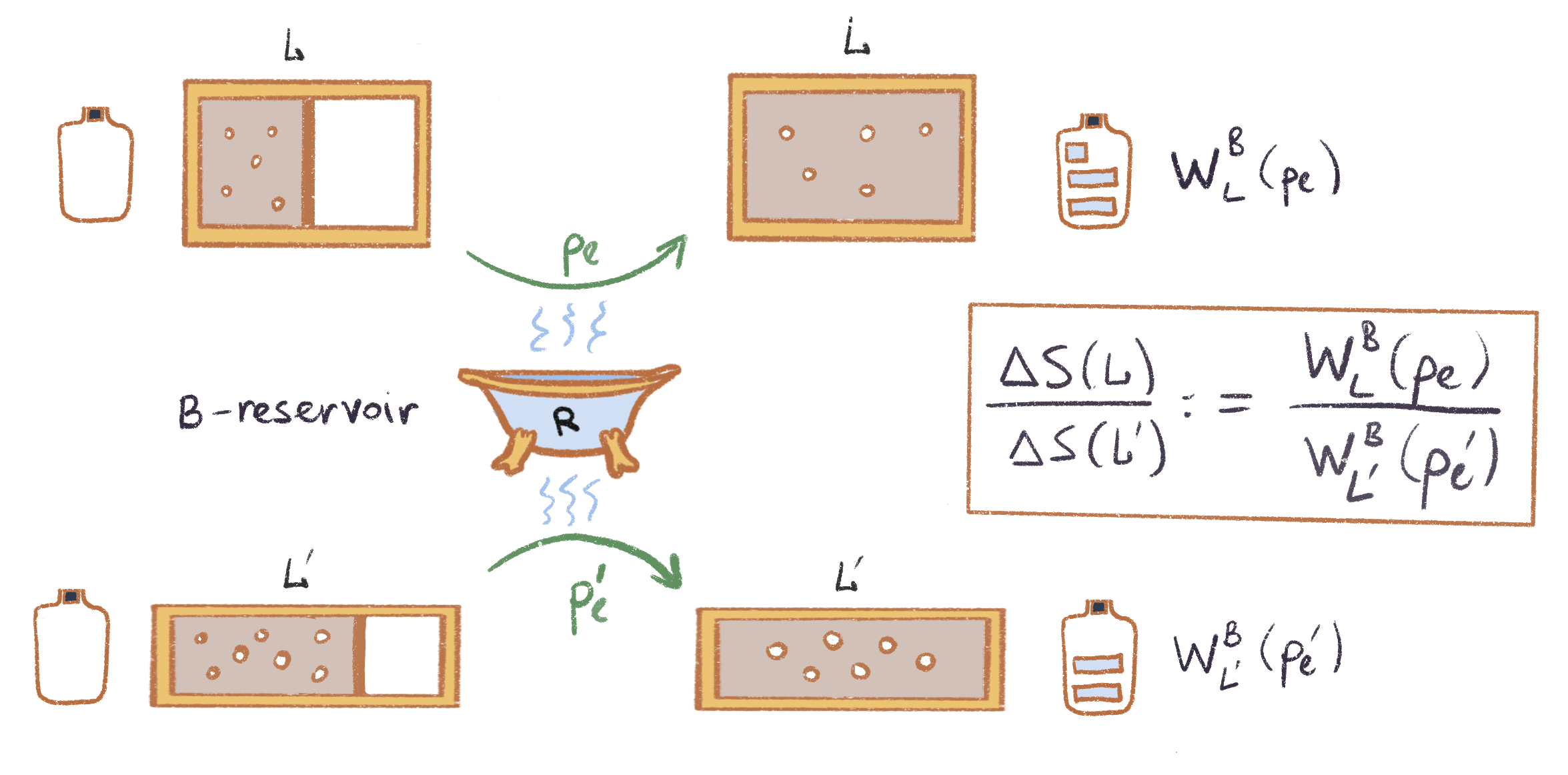}
         \caption{\textbf{Entropy of Landauer boxes.} For two Landauer boxes $L$ and $L'$ we can define the relative entropy range between them by the ratio of works extracted from them via Landauer processes with the same reservoir (\cref{def:entropy_range_Landauer_boxes}).}
         \label{fig:box-entropy}
    \end{subfigure}
    \\
    \begin{subfigure}{0.9\textwidth}
    \centering
    \includegraphics[width=\textwidth]{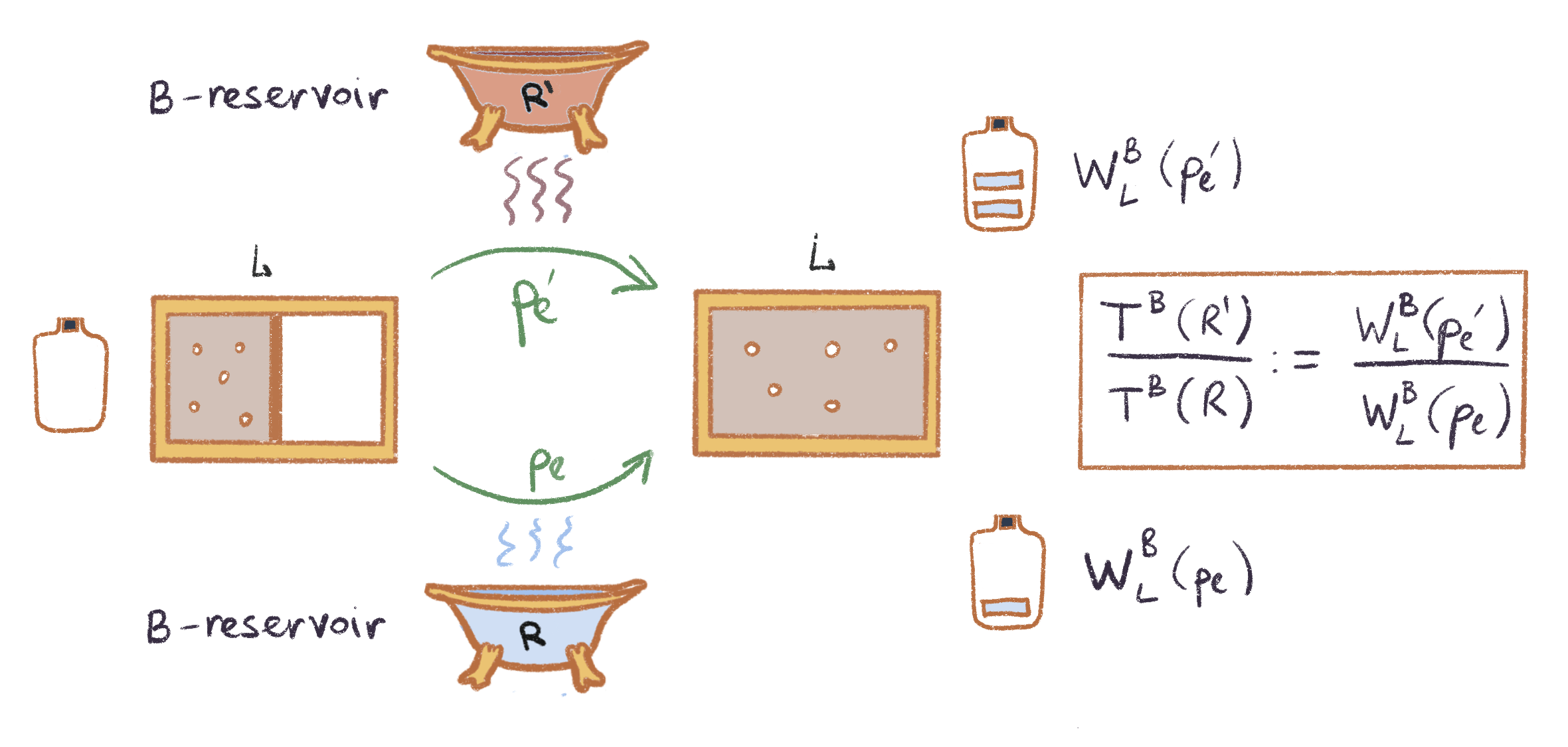}
         \caption{\textbf{Reservoir temperature.} The ratio of two $B$-reservoir temperatures is defined as the ratio of works extracted from processes involving the same Landauer box and each reservoir (\cref{def:temperature_reservoirs}).}
         \label{fig:reservoir-temperature}
    \end{subfigure}
    \caption[Defining temperature from Landauer erasure.]{\textbf{Defining temperature from Landauer erasure.} We define the $B$-temperature of a reservoir by first classifying and calibrating the entropy range of Landauer boxes, and then comparing the extracted work using the same Landauer box and different reservoirs of the same conserved charge $B$. This approach is consistent with traditional approaches to finding temperature from the efficiency of Carnot cycles~\cite{Joule_1854,Feynman_1963}.}
    \label{fig:landauer_temperature}
\end{figure}

\paragraph{Calibrating Landauer boxes.} The first step is to verify that Landauer processes are optimal for work extraction, without losses that would obfuscate the properties of the reservoirs we want to measure. Then we can calibrate different boxes by connecting them to the same reservoir and seeing how much work they extract (\cref{fig:box-entropy}); for example, an ideal qubit could be used as a Landauer box to extract $W= k_B  T \ln 2 $ work by going from a pure state to a fully mixed one in a quasi-static process at temperature $T$, while a 5-qubit degenerate system could make a box that extracts a maximum of  $W= 5 k_B  T \ln 2 $ work in an analogous process. The ratio of the two is the ratio of the entropy ranges of the boxes (in this case, the difference in entropy between the best state (the source, a pure state) and the worst state (the sink, here a fully mixed state)). In quantum thermodynamics, this is sometimes called the size of an information battery~\cite{Faist_2015}. For now, we only define the entropy range for Landauer boxes; later, we will recover the usual definition of entropy for arbitrary systems.

\begin{restatable}[Landauer processes are optimal for work extraction]{lemma}{corlandaueroptimal}
    \label{cor:Landauer_optimal} If $L$ is a Landauer box and $R$ a $\mathcal{B}_R$-reservoir, then for every charge $B \in \mathcal{B}_R$, Landauer processes $\landauer \in \mathcal P^B_{LR}$ (see \cref{def:landauer_box}) are optimal for work extraction, even when using auxiliary systems as catalysts, that is
    \begin{align*}
        \forall \ S \in \mathcal S: \ S\cap L = S \cap R = \emptyset,  \\  \forall \ p\in \mathcal P^B_{LRS}: \ \initial {p}S=\final {p}S &\implies  \W B{L} {\landauer} = \W B{LR} {\landauer} \leq  \W B {LRS} p .
    \end{align*} 
\end{restatable}

\begin{definition}[Entropy range of Landauer boxes] \label{def:entropy_range_Landauer_boxes}
    Let $L,L'$ be two Landauer boxes, and~$R$ a $B$-reservoir. Let $\landauer \in \mathcal P^B_{L R}$ and $\landauer' \in \mathcal P^B_{L' R}$ be Landauer processes on $R$ and boxes $L$ and $L'$ respectively.  We can define the relative \emph{entropy range} between the two Landauer boxes as 
    \begin{align*}
        \frac{\Delta S(L)}{\Delta S(L')} \coloneqq \frac{\W B{L} {\landauer}} {\W B{L'} {\landauer'}}.
    \end{align*}
\end{definition}

\begin{restatable}[Entropy range of Landauer boxes]{lemma}{entropylandauerdefined}\label{lemma:entropy_landauer_defined}
    The relative entropy range $\smash{\frac{\Delta S(L)}{\Delta S(L')}}$ of two Landauer boxes $L,L'$ is well-defined, i.e., for every Landauer process $\landauer$, $\W B L\landauer \neq 0$ and the ratio $\smash{\frac{\W B{L} {\landauer}} {\W B{L'} {\landauer'}}}$ is independent of the choice of processes $\landauer, \landauer'$ satisfying the requirements of \cref{def:entropy_range_Landauer_boxes}.
\end{restatable}

\paragraph{Temperature from information-to-work conversion rates.} Now we can compare heat reservoirs of the same charge directly, by checking how much work a Landauer process can extract from each of them, using the same box, following the intuition of Landauer's relation, $W \propto T \Delta S $ (\cref{fig:reservoir-temperature}). The ratio of temperatures of the two reservoirs is defined as the ratio of work extracted. 

\begin{definition}[Temperature of reservoirs]\label{def:temperature_reservoirs}
    Let $L$ be a Landauer box, let $B$ be a conserved charge, let $R$ and $R'$ be $B$-reservoirs. Let $\landauer \in \mathcal P^B_{L R}$  and $\landauer' \in \mathcal P^B_{L R'}$ be Landauer processes involving $R$ and $R'$ respectively. We define the $B$-temperature ratio between the two $B$-reservoirs as 
    \begin{align*}
        \frac{\T B {R}}{\T B{R'}} \coloneqq \frac{\W B{L} {\landauer}} {\W B{L } {\landauer'}}.
    \end{align*}
\end{definition}

\begin{restatable}[Temperature of reservoirs]{lemma}{temperaturereservoirdefined}\label{lemma:temperature_reservoir_defined}
    The temperature ratio $\smash{\frac{\T B {R}}{\T B{R'}}}$ of two reservoirs  $R,R'$ is well-defined, i.e., the ratio $\smash{\frac{\W B{L} {\landauer}} {\W B{L} {\landauer'}}}$ is independent of the choice of processes $\landauer, \landauer'$ satisfying the requirements of \cref{def:temperature_reservoirs}.
\end{restatable}

\paragraph{Choice of references.} The user can choose a \emph{reference Landauer box} $L_\refs$ and set $\Delta S(L_\refs) = 1$. This fixes the entropy range of all other Landauer boxes.
For each conserved charge $B$ the user may freely choose a \emph{reference $B$-reservoir} $R^B_\refs$ and set $\T B  {R^B_\refs} = 1$. This fixes the $B$-temperature of all other $B$-reservoirs.

\paragraph{Conversion constants between charges.}
We can also define a generalised version of the Boltzmann constant, which is usually understood as the proportionality factor that relates the energy of the system to its temperature. In the general case, one also has to take into account the entropy of the Landauer box involved in the process. The Boltzmann constants act as a trading rate between different types of work gained through Landauer processes. 

\begin{definition}[Generalised Boltzmann constants]\label{def:generalized_boltzmann}
    We can define the Boltzmann constant $k_B$ for any conserved charge $B$. Taking any $B$-reservoir $R$, any Landauer box $L$, and $\landauer\in \mathcal{P}^B_{L R}$ to be a Landauer process between $L$ and $R$, we define the positive constant
    \begin{align*}
        k_B \coloneqq \frac{- \W B{L} {\landauer} }{\Delta S(L) \ \T B R}.
    \end{align*}
\end{definition}

\begin{restatable}[Boltzmann constants as trading constants]{lemma}{lemmaboltzmanntrading}
    The Boltzmann constants are well-defined and act as a trading rate between different types of work gained through Landauer processes. That is, take a Landauer box $L$, two conserved charges $B, B'\in \mathcal B$, take $R$ and $R' $ to be a  $B$-reservoir and a $ B'$-reservoir respectively, and take $\landauer \in \mathcal P^B_{L R}$, $\landauer' \in \mathcal P^{B'}_{L R'}$  to be the corresponding Landauer processes. Then 
    \begin{align*}
        \frac{k_B}{k_{B'}} = \frac{\W B{L} {\landauer}} {\T B {R}} \ \frac {\T {B'}{R'}} {\W {B'}{L} {\landauer'}}.
    \end{align*}
\end{restatable}

\paragraph{Scalable theories \emph{vs} finite-size effects.}
While  resources can be abundant, their entropies, heats or temperatures might only be able to take a bounded or discrete set of values. To capture this limitation, we define scalable and continuous theories for different parameters. 
If useful, one could analogously introduce $\epsilon$-continuous theories, where the values are met up to an error of $\epsilon$, bringing them arbitrarily close to the desired value. 

\begin{definition}[Scalable and continuous theories]
\label{def:scalable_theories}
\phantom{ } \newline \vspace{-0.5cm}
    \begin{itemize}
        \item We say that the theory is \emph{continuously Landauer-scalable} (or just Landauer-scalable) if for all systems $A \in \mathcal{S}$ and $s > 0$ there is a Landauer box $L_s\in \mathcal S$ satisfying 
        $\Delta S(L_s) = s$ and $A \cap L_s = \emptyset$.
    
        \item We say that the theory is \emph{continuously Carnot-scalable}  (or just Carnot-scalable) if for every $h>0$, every $B, B'\in \mathcal B$, $B$-reservoir $R$ and disjoint $B'$-reservoir $R'$, and system $S$ it is possible to find a generalised Carnot engine, $S'$ and $p \in \mathcal P^{BB'}_{RS'R'}$, satisfying $\Q {B'} {R'} p=h$ and $S \cap S' = \emptyset$. 
    
        \item We say that the theory is \emph{continuous in temperature} if for every set of conserved charges $\mathcal B'\subseteq \mathcal B$, and for every $\{ t_B > 0 \}_{B\in \mathcal B' }$ and system $S \in \mathcal{S}$ there exists a $\mathcal B'$-heat reservoir $R$ with $\T B R = t_B$ for all $B\in \mathcal B'$ and $R \cap S = \emptyset$. 
    
        \item We say that a theory is \emph{Carnot-continuous} if it is both continuous in temperature and Carnot-scalable, and \emph{Landauer-continuous} if in addition it is Landauer-scalable.
    \end{itemize}
\end{definition}

The following lemma is a direct consequence of the definitions of Landauer- and Carnot-scalability.
\begin{restatable}[Carnot-scalability from Landauer-scalability]{lemma}{lemmascalability}
    If a theory is Landauer-scalable, it is Carnot-scalable.
\end{restatable}

None of our definitions ahead will use that a theory is continuous in temperature. This is contrary to many textbook treatments of thermodynamics which make this assumption implicitly. However, in the applications, we will need reservoirs of any temperature.

\subsection{Thermodynamic potential and entropy}
\begin{figure}[t!]
    \centering
    \includegraphics[width=0.9\textwidth]{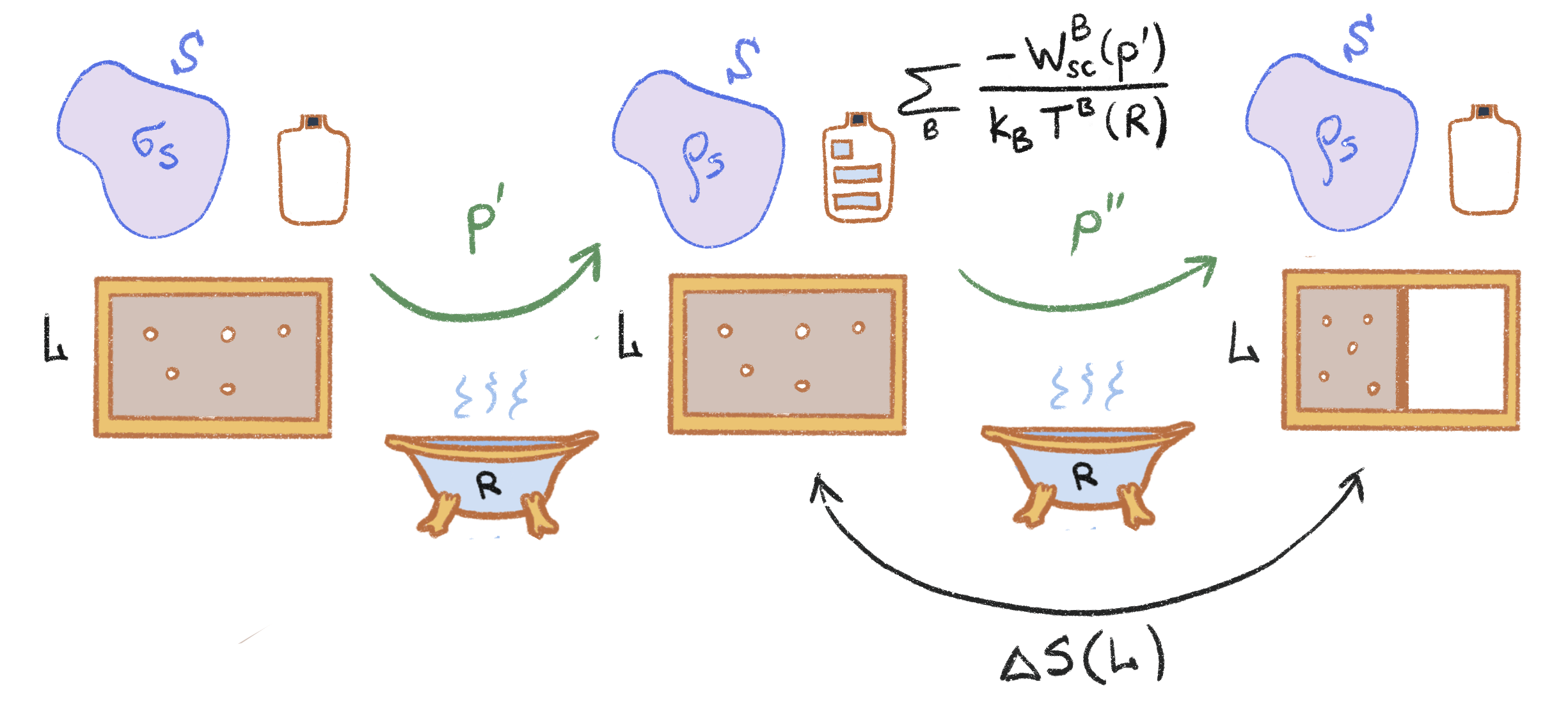}
    \caption[A way to understand and calculate the Landauer potential]{\textbf{A way to understand and calculate the Landauer potential.} Formally, the Landauer potential between any two states $\sigma_S$ and $\rho_S$ is the entropy range $\Delta S(L)$ of the largest Landauer box $L$ that can be filled through a globally work-neutral process in the presence of a universal heat reservoir $R$. This can be done, for example, in two steps by using a battery for each charge. In the first step (process $p'$ on $S,R$ and potentially a catalyst $C$), the state of the system is transformed from $\sigma_S$ to $\rho_S$, with all work extracted for each charge stored in the respective battery; in the second step (process $p''$) this work is used to fill the Landauer box $L$, without disturbing the state of the system $\rho_S$.
    }
    \label{fig:landauer-potential}
\end{figure}

\paragraph{Landauer potential.}  We will introduce a natural generalisation of free energy potentials (e.g., the Helmholtz free energy, or \emph{exergy}~\cite{Rant1956}) to settings with multiple conserved charges (for quantum systems, see the free entropy of~\cite{Guryanova_2016}). The Landauer potential represents the maximum work that the agent can extract in a state transformation, in the presence of a given reservoir. In order to avoid comparing apples to oranges (or energy to spin), we use Landauer boxes to translate between the different resources. Essentially, the Landauer potential asks how large a Landauer box we can reset while performing the state transformation (or, if the transformation is costly, what is the smallest Landauer box we need to use up to achieve it). We allow for the use of catalysts and a reservoir, see \cref{fig:landauer-potential}. 
As usual, reversible processes are optimal and attain this maximum.  The difference between the work that is actually extractable, measured by the Landauer potential, and the difference in internal charges of the initial and final state gives us the operational thermodynamic entropy difference between the initial and final states (weighted by the temperatures of the reservoir, which act as conversion rates between charges and entropy).

\begin{definition}[Landauer potential]\label{def:landauer_free_potential} 
The operational, catalysis-accessible \emph{Landauer potential} between two states $\sigma_S, \rho_S \in \Sigma_S$, in the presence of a universal heat reservoir~$R$ disjoint from $S$, is the entropy range of the largest Landauer box $L$ that can be filled through a globally work-neutral process that starts on $\sigma_S$, is cyclic on an arbitrary catalyst~$C$ and can exchange heat with $R$,
     \begin{align*}
         \A S R {\sigma_S }{\rho_S}  \coloneqq  \sup_{C, L\in \mathcal S,\   p \in \mathcal  P_{SCLR}}  &
         \begin{cases}
              \Delta S(L ), & \text{if } \initial pL= \sink{}, \final pL = \source{}, \\
              0, & \text{if } \initial pL= \source{}, \final pL =\source{}, \\
              - \Delta S(L ), & \text{if } \initial pL= \source{}, \final pL =\sink{},
         \end{cases} \\
         \text{subject to: } \quad 
         & L \text{ Landauer box disjoint from $S$}, \\
         &\initial p {S} = \sigma, \ 
         \final p {S}= \rho,  \\
         &\initial p {C} = \final p {C}, \\
        &\forall \ B \in \mathcal B: \ \W B {SCLR} p = \W B R p= 0.
     \end{align*}  
\end{definition}

\textit{Note.} In principle, we could use a $\mathcal B'$-reservoir, where $\mathcal B'$ is the set of conserved charges that change between initial and final state, that is, such that $\U B S \rho \neq \U B S \sigma$ for all $B \in \mathcal B'$. But if the reservoir is too restrictive (for example, only an energy-heat reservoir when the initial and final states have different spins), then there may not be a process that satisfies the constraints (because we would have nowhere to absorb the excess spin).

\begin{restatable}[Reversible processes attain the maximum]{lemma}{lemmarevoptimal}\label{lemma:revoptimal}
    In a Landauer-scalable theory, if $S$ is a thermally reversible system, then all reversible processes that satisfy the conditions of  \cref{def:landauer_free_potential} attain the supremum, and $\A S R {\sigma_S }{\rho_S} = -\A S R {\rho_S} {\sigma_S } $. 
\end{restatable}

\begin{restatable}[Landauer potential expresses extractable work]{theorem}{lemmalandauerpotentialwork}\label{lemma:landauer_potential_work} In a Landauer-scalable theory, if $S$ is a thermally reversible system, then the Landauer potential is the maximal amount of work that can be extracted from $S$ by transforming it from $\sigma_S$ to $\rho_S$, in the presence of reservoir~$R$. That is,
    \begin{align*}
        \A SR {\sigma_S}{\rho_S}  = \max_{C\in\mathcal S,\  p \in \mathcal P_{SCR}}  
        \ & \sum_{B \in \mathcal B} \frac{-\W B {SC} p  }{k_B\  \T B R}, \\
        \text{subject to: } 
        &\initial p {S} = \sigma_S, \ 
        \final p S = \rho_S, \\
       & \initial p {C} = \final p {C}, \\
        &\forall \ B\in \mathcal B: \ \W B R p =0.
    \end{align*}
The maximum is achieved by reversible processes, whose catalyst $C$ can be chosen disjoint from any given system.
\end{restatable}

\paragraph{Entropy.} We can now define the entropy  change through the gap between the work we would naively expect to extract going from initial to final state (if we looked only at their internal charges) and the work that we can actually extract. 

\begin{definition}[Operational entropy difference]\label{def:entropy} 
 Let $S$ be a system. The  \emph{operational entropy difference} between two states  $\sigma_S, \rho_S \in \Sigma_S$ in the presence of a universal heat reservoir $R$ is defined as the difference
 \begin{align*}
    \Delta \EntR SR {\sigma_S \to \rho_S}   \coloneqq \A SR {\sigma_S}{\rho_S} -\left( \sum_{B \in \mathcal B} \frac{\U B S  {\sigma_S} -\U B S  {\rho_S}  } {k_B \ \T B R}  \right) .
\end{align*}
\end{definition}

The following lemma is a basic consistency check: it shows that the entropy range of a Landauer box is equal to the operational entropy difference between its source and sink states.

\begin{restatable}[Entropy difference of Landauer boxes]{lemma}{lemmaentropylandauerbox}
    In a Landauer-scalable theory, if $L$ is a Landauer box of entropy range $\Delta S (L)$, then for all universal heat reservoirs $R$
    \begin{equation*}
        \Delta \EntR LR {\source{} \to \sink{}} = \Delta S (L).
    \end{equation*}
\end{restatable}

\begin{restatable}[Entropy is independent of the reservoir]{lemma}{lemmaentropytempindependent}\label{lemma:entropy_independent}
    In a Landauer-scalable theory, if $S$ is a thermally reversible system and $R$ is a universal heat reservoir, then the entropy difference $\Delta \EntR SR {\sigma_S \to \rho_S}$ is independent of the reservoir $R$. 
    
    Furthermore, it is a two-state function and $\Delta \EntR SR {\sigma_S \to \rho_S} = \Delta \EntR SR {\sigma_S \to \rho'_S} + \Delta \EntR SR {\rho'_S \to \rho_S}$ for any $\rho'_S,\rho_S, \sigma_S \in \Sigma_S$.
\end{restatable}

The above lemma shows that the entropy difference $\Delta \EntR SR {\sigma_S \to \rho_S}$ is independent of the reservoir $R$ relative to which it is defined and that it is a difference of a state function evaluated at $\rho_S$ and $\sigma_S$. We define the state entropy as this state function.

\begin{definition}[State entropy]\label{def:state_entropy}
    In a Landauer-scalable theory, we define the entropy of a thermally reversible system $S$ in state $\rho_S$ relative to a reference state $\sigma_S^{0} \in \Sigma_S$ with user-defined reference entropy $\Ent S {\sigma_S^0}$ as
    \begin{equation*}
         \Ent S {\rho_S} \coloneqq \Delta \EntR SR {\sigma_S^0 \to \rho_S} + \Ent S {\sigma_S^0}
    \end{equation*}
    for some universal heat reservoir $R$ disjoint from $S$.
\end{definition}

\paragraph{Choice of reference for entropy.} 
It is up to the user to choose a reference state and its entropy for each system; where possible, we recommend doing this in a way such that the entropy is non-negative for all states in the system. For example, for a thermally reversible Landauer box $L$ we could fix $\Ent L{\source{}} = 0$.

\paragraph{Operational thermodynamic entropy \emph{vs} information entropy.}
So far we have an operational definition of entropy, which expresses how much of the internal charge (energy, spin, etc.)\ is locked in a system, and cannot be extracted as work by the agent (i.e., the user of the theory). This may depend for example on the agent's level of detail in their description of the system: the familiar example is when a macroscopic agent and Maxwell's demon (\cref{fig:maxwell_demon}) assign different operational entropies to the same physical state, or how in quantum thermodynamics a mixed state has higher entropy than a pure coherent state of the same average internal energy.  Note however that this operational thermodynamic entropy is not exactly the same as the information-theoretical entropy, which depends only on the level of description of an agent; here the processes accessible to the agent play a crucial role. For example, an agent who can see the microscopic details of a particle gas (like Maxwell's demon) but does not have access to the fine-tuned control of a microscopic gate, only to coarse-grained macroscopic operations, may assign the same operational thermodynamic entropy to the state as the macroscopic observer. If the agent cannot access heat reservoirs for one of the conserved charges (e.g., angular momentum), they may also be limited in their ability to extract work of that charge, and therefore assign a higher operational entropy than an agent with access to those reservoirs, even if they are able to describe the angular momentum of the system. The familiar connection between information and operational thermodynamic entropy found in the literature~\cite{Weilenmann_2016,Brandao_2013} requires that the level of description matches the level of control over a system, so that the two quantities are equal. Whenever there is a discrepancy between the two, it is likely related to a mismatch between the agent's knowledge of a system and the operations they are able to carry out on it.  

\begin{figure}[h!]
\centering
    \begin{subfigure}{0.55\textwidth} 
    \centering 
        \includegraphics[width=\textwidth]{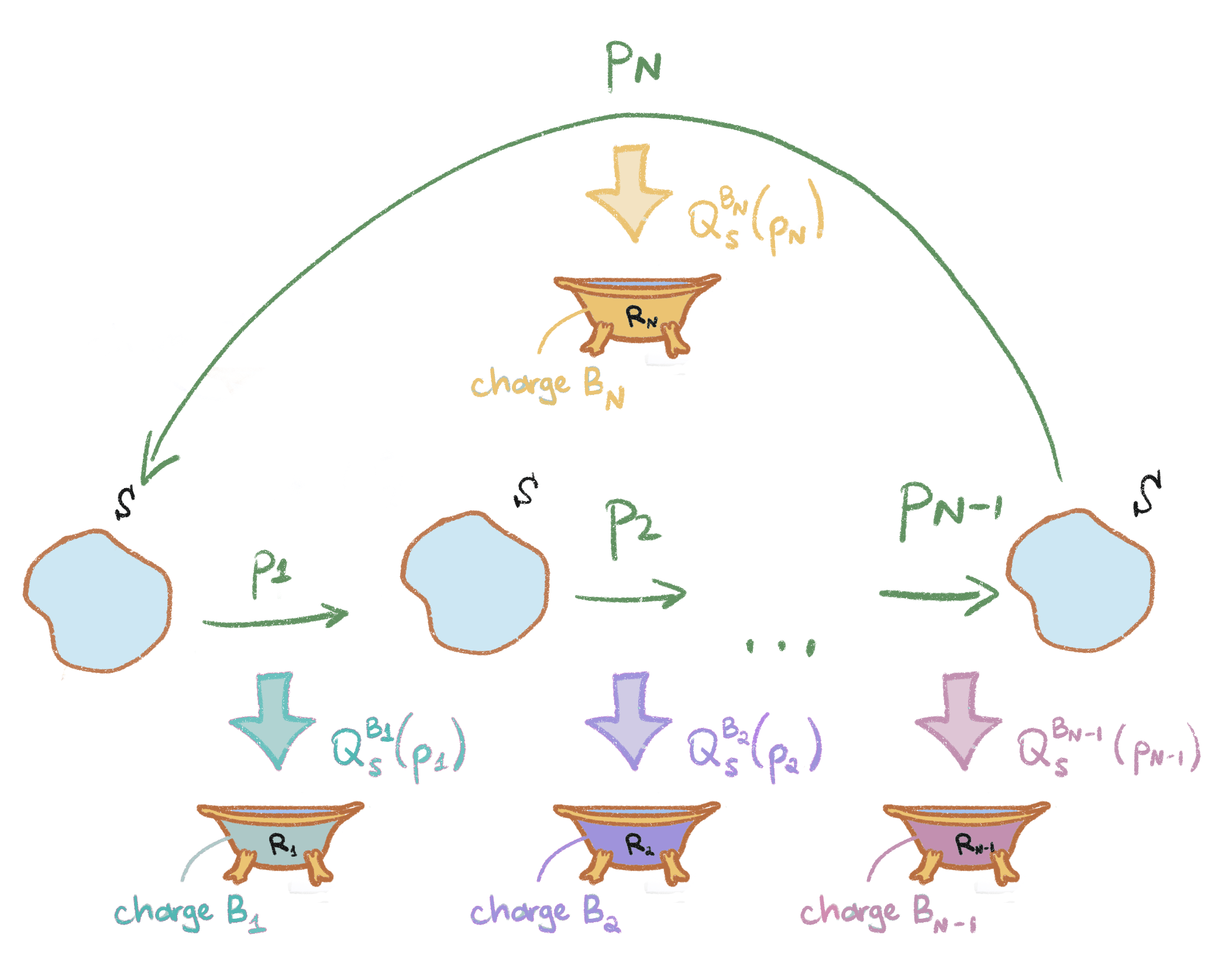} 
        \caption{\textbf{The Clausius theorem} (\cref{thm:Clausius}).}
        \label{fig:clausius}
    \end{subfigure}
    \
    \begin{subfigure}{0.4\textwidth} 
    \centering
        \includegraphics[width=\textwidth]{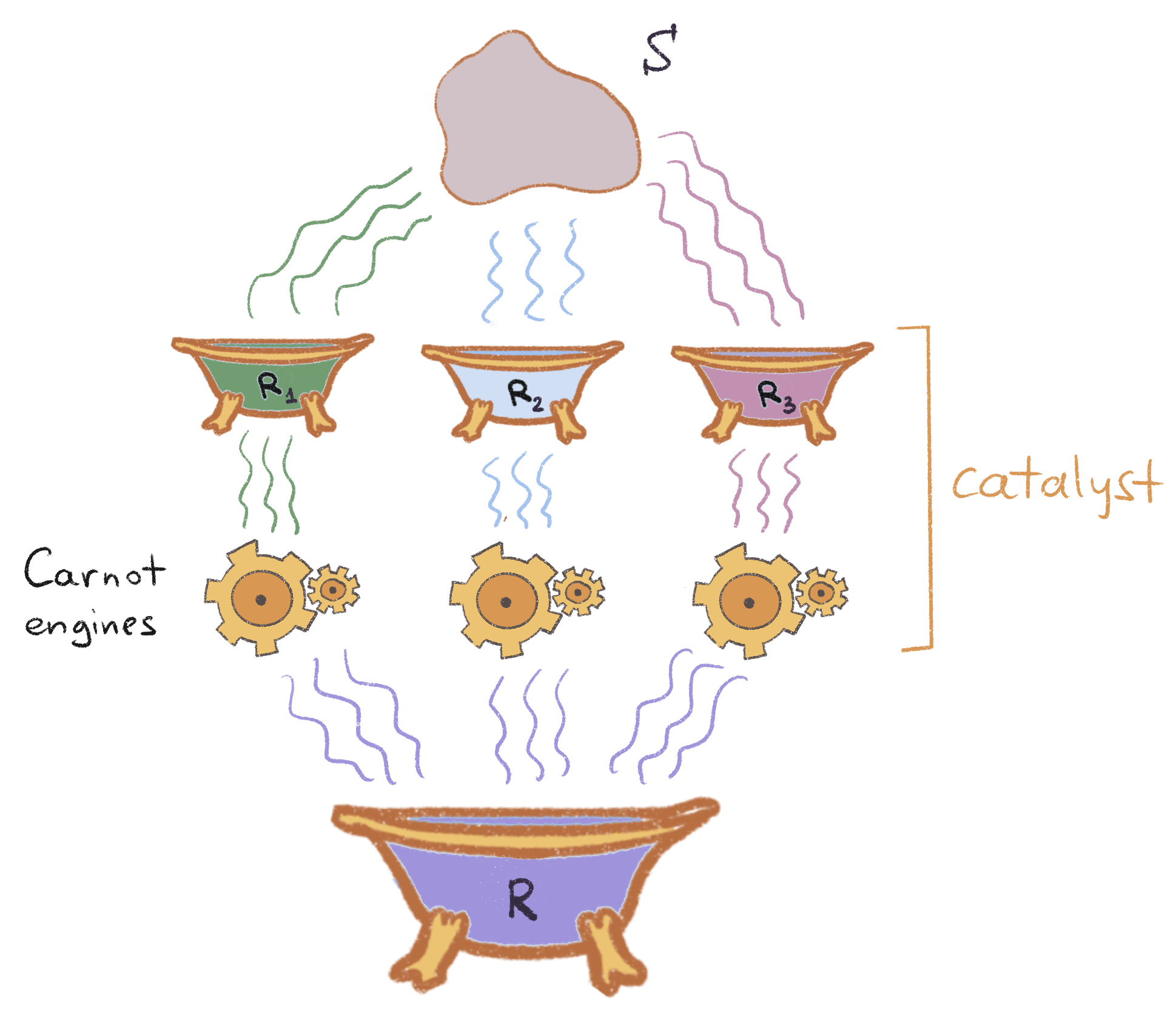}
        \caption{\textbf{Reduction to a single reservoir} (\cref{thm:one_reservoir_to_rule_them_all}).}
        \label{fig:oneres}
     \end{subfigure}
     \caption[Multi-step processes]{\textbf{Multi-step processes.} We recover two results for multi-step processes that involve the use of several reservoirs. In panel~(\subref{fig:clausius}), the Clausius theorem bounds heat production in a series of processes (\cref{thm:Clausius}). In panel~(\subref{fig:oneres}), we show that we can reduce any sequence of processes with several reservoirs to a process with a single reservoir, by adding dual-charge Carnot engines that restore the original reservoirs, and therefore allow us to include them in a catalyst (\cref{thm:one_reservoir_to_rule_them_all}). Therefore our results for a single reservoir also apply to settings where multiple reservoirs are used.}
    \label{fig:clausius+one-reservoir}
\end{figure}

\paragraph{Recovering traditional entropy, the second law and the Clausius theorem.}
Now we will see that for well-behaved, scalable models, the notion of entropy reduces to the usual expression. These models assume that the range of Landauer boxes is continuous, and that there are always reversible processes on the system and heat reservoirs connecting two states (\cref{lemma:reversible_between_states}); both are implied by the usual assumptions in thermodynamics. \Cref{thm:entropy_traditional} shows this reduction to the usual expression, and in addition proves that the entropy of a system $S$ cannot decrease under processes local on~$S$ --- the traditional second law. We also give the work-based form of the second law (\cref{theorem:second_law}; see~\cite{Guryanova_2016} for the analogous version in quantum thermodynamics with multiple conserved charges), and the Clausius theorem~\cite{Clausius_1865,Clausius_1854} (\cref{thm:Clausius}). In the appendix, we show that we can reduce processes that use multiple reservoirs to a process using a single reservoir by using Carnot engines to restore the original reservoirs (\cref{thm:one_reservoir_to_rule_them_all} and \cref{fig:clausius+one-reservoir}). 

\begin{definition}[Process entropy]\label{def:entropy_processes}
In a Landauer-scalable theory, let $p \in \mathcal P_S$ be a process local on a thermally reversible system $S$. 
We define the process entropy of $p$ as
\begin{align*}
    \Delta \Ent S p \coloneqq  \sum_{B \in \mathcal B} \frac{-\Q B {R} {p'}}{k_B\ \T B {R}} ,
\end{align*}
where $p'\in \mathcal P_{SRC}$ is a reversible process with the same initial and final states as $p$ on $S$, that is cyclic on the catalyst $C$ and performs no work on the universal heat reservoir $R$ disjoint from $S$.
\end{definition}

\begin{restatable}[The second law of thermodynamics: traditional version]{theorem}{lemmaentropytraditional} \label{thm:entropy_traditional}
In a Landauer-scalable theory, let $p \in \mathcal P_S$ such that $\initial{p}{S} = \sigma, \final{p}{S} = \rho$ be a process local on a thermally reversible system $S$. 
Then the process entropy of $p$ corresponds to the entropy difference of $p$'s endpoint states, and is non-negative,
\begin{align*}
    \Delta \Ent S p =   \Ent S \rho  - \Ent S \sigma \geq 0,
\end{align*}
with equality if $p$ is reversible. That is, the entropy of $S$ cannot decrease under processes local on $S$. In particular, the process entropy of $p$ is independent of the choice of the reversible process $p'\in \mathcal P_{SRC}$, the catalyst $C$ and the reservoir $R$ in \cref{def:entropy_processes}.
\end{restatable}

 \begin{restatable}
[The second law of thermodynamics: work version]  {theorem}{thmsecondlaw} 
\label{theorem:second_law}
    In a Carnot-scalable theory,
    let $S$ be a system and $R$ a disjoint $\mathcal B_R$-heat  reservoir, with $\mathcal B_R\subseteq \mathcal B$.
    
    Then for all processes $p\in \mathcal P_{SR}$ that are cyclic on $S$ and do not perform work on the reservoir, $\forall \ B \in \mathcal B: \ \W BRp =0$, we have 
    \begin{align*}
        \sum_{B\in \mathcal B_R} \frac{\W B S p}{k_B \ \T B R} \geq 0, 
    \end{align*}
    with equality if $p$ is reversible. In addition, $\W BSp =0$ for $B \notin \mathcal B_R$. 
\end{restatable}

 \begin{restatable}
[Generalised Clausius theorem] {theorem}{thmclausius} \label{thm:Clausius}

In a Carnot-scalable theory, let $S\in \mathcal S$ be a system and $\{R_i\}_{i=1}^{N}$ be reservoirs all disjoint from $S$, such that $R_i$ is a $\mathcal B_i$-reservoir, with $\mathcal B_i \subseteq \mathcal B$ (these reservoirs can coincide or not, that is, there could be $i\neq j$ such that $R_i=R_j$). 
Let there be $N$ processes $\{ p_j \in \mathcal P_{S R_j}\}_{j=1}^{N}$ each involving only $S$ and reservoir $R_j$, which do not perform any work on $R_j$ and such that $ \final {p_j}S = \initial {p_{(j\!\!\!\mod N) + 1}}S .$
Then
\begin{align*}
    \sum_{j=1}^{N} \sum_{B \in \mathcal B_j} \frac{-\Q B S {p_j}}{k_B\ \T B {R_j}} \geq 0,
\end{align*}
with equality if all processes $\{p_j\}_{j=1}^{N}$ are reversible.  
\end{restatable}

\paragraph{Other thermodynamic potentials.} Traditional thermodynamics has introduced us to a plethora of thermodynamic potentials: Helmholtz free energy, Gibbs free energy, enthalpy, the grand potential, exergy, and so on. Many of these potentials can be derived from the Landauer potential, by maximising  the extractable work over an accessible subspace for the final state, constrained by macroscopic properties. For example, the Gibbs free energy of a state $\sigma_S$ is the maximum work that can be extracted at constant temperature and pressure. 

\begin{definition}[Thermodynamic potential under restrictions]
  Let $S, R\in \mathcal S$ be an arbitrary system and a disjoint universal heat reservoir respectively, and let $\vec A= (A_0, A_1, \dots)$ be some state properties on $S$. The \emph{thermodynamic potential of a state $\sigma_S \in \Sigma_S$ at constant~$\vec A$ and in the presence of $R$} is defined as 
  \begin{align*}
      A_{S | {R, \vec A} }(\sigma_S) 
      \coloneqq \sup_{\rho_S \in \Sigma_S|_{\vec A = \vec A (\sigma_S)} } \  \A S R {\sigma_S}{\rho_S},
  \end{align*}
  where $\Sigma_S|_{\vec A = \vec A (\sigma_S)}$ is the subspace  of states that share the properties in $\vec A$ with the properties  $\vec A (\sigma_S)$ of the initial state $\sigma_S$.
\end{definition}

\subsection{Consistency checks: Carnot efficiency, temperatures, the zeroth law}
The following results tell us that our notions of temperature are consistent with traditional thermodynamics, and in particular that we recover Carnot efficiency.  Note that if for some reason it is impossible to define Landauer boxes in the theory (for example, if the physics does not allow for the existence of systems that are degenerate in the charges of interest), we can use reversible heat engines to define the temperature of reservoirs, as in traditional methods~\cite{Carnot_1824,Joule_1854,Feynman_1963,Kammerlander_2020,thermo_thesis}. The following result is the natural generalisation of that to multiple conserved charges.

 \begin{restatable}
[Temperature in Carnot engines]  {theorem}{thmcarnottemperature} \label{theorem:temp_carnot_engines}
    Let $p \in \mathcal{P}^{BB'}_{SRR'}$ be a non-trivial heat engine between a $B$-reservoir $R$, a $B'$-reservoir $R'$ and an engine $S$. 
    Consider without loss of generality the case $\Q {B'}{R'} p >0$.  
    Then, 
    \begin{align*}
        \frac{ k_B \ \T B R}{k_{B'}\ \T {B'} {R'}  } \geq \frac{-  \Q B R p   } { \Q {B'} {R'} p },
    \end{align*}
    with equality if $p$ is reversible.
\end{restatable}

 \begin{restatable}
[Carnot efficiency for single-charge heat engines]  {corollary}{corcarnotsingleefficiency} \label{cor:carnot_efficiency}
In the setting of \cref{theorem:temp_carnot_engines}, and in the special case where $B=B'$ and the engine produces work, i.e., $\W B S p < 0$, the traditional single-charge efficiency $\eta(p)$ of a heat engine satisfies
\begin{align*}
    \eta(p) \coloneqq \frac{ \W B S p}{\Q B {R}p } \leq 1 - \frac{\T B {R'}}{\T B {R} }, 
\end{align*}
with equality if $p$ is reversible, that is, for Carnot processes. Furthermore, $R$ is the hot reservoir and $R'$ the cold reservoir, that is, $\T B R > \T B {R'}$.   
\end{restatable}

\paragraph{Zeroth law.}
In the literature, the zeroth law is often phrased as ``thermal equilibrium is transitive''. In this framework, we do not define when two systems are in thermal equilibrium. Using its tools, we could define it as: two reservoirs are in thermal equilibrium if heat can be exchanged between them reversibly without any work being performed. \Cref{theorem:zeroth_law} then shows that this is possible if two reservoirs have the same temperature, and it follows from \cref{theorem:temp_carnot_engines} that this is not possible if the reservoirs have different temperatures. Therefore, two reservoirs are in equilibrium if and only if they have the same temperature, making thermal equilibrium transitive. Furthermore, the zeroth law is derived in this way, rather than postulated, showing that it is a redundant postulate~\cite{Kammerlander_2018}.

 \begin{restatable}
[Generalised zeroth law of thermodynamics]  {theorem}{thmzerolaw} 
\label{theorem:zeroth_law}
In a Carnot-scalable theory, let $B, B'\in \mathcal B$ be conserved charges, let $R$ be a $B$-reservoir and $R'$ a disjoint $B'$-reservoir such that $k_B \T B R = k_{B'} \T {B'} {R'}$. 

Then for any $h\in \mathbbm R$ there exist a system $S$ and a reversible engine $p \in \mathcal P^{BB'}_{RSR'}$ such that 
\begin{align*}
    h &= -\Q B R p = \Q {B'} {R'} p,  \\
    \forall \ \tilde B \in \mathcal B: \ 0 &=  \W  {\tilde B} R p = \W  {\tilde B} {R'} p,\\ 
    \forall \ \tilde B \in\mathcal B \setminus \{B,B'\}: \ 0&= \Q  {\tilde B} R p  = \Q  {\tilde B} {R'} p,  \\
    0&= \Q {B'} R p = \Q B {R'} p , \quad \text{if } B \neq B' .
\end{align*}
If $B\neq B'$ then $ h = -\W B Sp = \W {B'} S p $. If $B=B'$ then $\W B Sp=0$ --- that is, system $S$ is a work-neutral catalyst for this process.

In particular, if the theory is catalyst-motile, we recover the traditional zeroth law of thermodynamics: for $B=B'$, if $\T B R = \T B{R'} $  then for all $h \in \mathbbm R$ there exists a reversible process $p \in \mathcal P^{B}_{RR'}$ such that 
\begin{align*}
    h   &= - \Q B R p = \Q {B} {R'} p, \\
    \forall \ \tilde B \in \mathcal B: \ 0 &= \W {\tilde B} R p = \W {\tilde B} {R'} p, \\
    \forall \ \tilde B \in\mathcal B \setminus \{B\}: \ 0&= \Q  {\tilde B} R p  = \Q  {\tilde B} {R'} p. 
\end{align*}
\end{restatable}

\newpage
\section{Recovering textbook thermodynamics: \texorpdfstring{$S$-$\vec T$}{S-T} diagrams and Maxwell relations}
\label{sec:continuous}
\begin{center}
\begin{tikzpicture}[
  >=Latex,
  every node/.style={font=\small},
  arr/.style={->, thick},
  dbl/.style={<->, thick},
  box/.style={draw, rounded corners=2pt, inner sep=4pt, anchor=center, align=center},
  bracket/.style={decorate,
    decoration={brace, amplitude=6pt, mirror}, thick},
  note/.style={font=\scriptsize\itshape},
]

\node[box,Blue] (ot)   at (0,-1.95)  {Operational temperature\\(Def.~\ref{def:operational_temperature})};

\node[box,Blue] (std)  at (0,-3.9) {$S$-$\vec{T}$ diagrams\\(Def.~\ref{def:S-T_diagram})};

\node[box,BrickRed] (ep) at (0,0)  {Elementary processes \\(Def.~\ref{def:elementary})};

\node[box,BrickRed] (qsp) at (4.7,-1.95) {Quasi-static processes \\(Def.~\ref{def:quasi-static})};

\node[box,Blue] (de)   at (0,-5.85) {Differential extensions\\(Sec.~\ref{subsec:diff_extensions})};

\node[box,BrickRed] (ctm) at (-4.7,-5.85) {Continuous extension\\(Def.~\ref{def:extension_charges})};

\node[box,BrickRed] (stf) at (-4.7,-3.9) {Simple thermal form\\(Def.~\ref{def:simple_thermal_form})};

\draw[arr] (ot.south) -- (std.north);

\draw[arr,BrickRed] (ctm.east) -- (de.west);
\draw[arr] (std.south) -- (de.north);

\node[Blue] (tdS)  at (4.7,-3.8) {$\delta Q = T\,\mathrm{d}S$};
\node[Blue] (mxw)  at (4.7,-4.5) {coordinate changes};
\node[Blue] (coch) at (4.7,-5.2) {Maxwell relations};
\node[Blue] (hc)   at (4.7,-5.9) {heat capacities};

\node[draw, thick, rounded corners=4pt,
      fit=(tdS)(mxw)(coch)(hc),
      inner sep=8pt,
      label={[font=\small\itshape, rotate=0, anchor=south]above:single charge}] (singch)
     {};

\draw[arr,BrickRed] (ep.south) -- (ot.north);
\draw[arr,BrickRed,rounded corners=8pt] (qsp.west) -- ++(-0.41,0) |- (std.east);
\draw[arr,BrickRed,rounded corners=8pt] (ep.east) -| (qsp.north);

\draw[arr,BrickRed] (stf.south) -- (ctm.north);
\draw[arr] (std.west) -- (stf.east);

\draw[arr] (de.east) -- (de.east -| singch.west);

\end{tikzpicture}
\end{center}

\paragraph{What do we mean by textbook thermodynamics?} So far, we managed to derive everything up to the second law, entropy, and Carnot efficiency from only a handful of operational, testable conditions: local connectivity (reaching all states in a system through processes local on that system) and thermal reversibility (being able to connect any two states reversibly using heat reservoirs) were the main ones. To saturate bounds and find optimal processes we also asked that the model be scalable, that is, that we can build fine-grained Carnot engines, able to extract work in very small increments. Apart from that, all the processes used were discrete, and the space of equilibrium states could in principle be discrete too. In the following, we will look into the parts of traditional thermodynamics where it is taken for granted that we have a continuous state space, and can talk about differential work and heat. We will see that we need to add more conditions, progressively less operational, in order to recover familiar textbook notions like $S$-$T$ diagrams, coordinate transformations, Maxwell relations or heat capacities. The first step will be to check when we can assign a temperature to an arbitrary system, which may not be a heat reservoir. Curiously, in order to do that, we first need to define elementary and quasi-static processes. 

\paragraph{Quasi-static processes.} In traditional thermodynamics, quasi-static processes are idealisations of processes implemented as slowly and gently as possible, through many infinitesimal changes in the systems involved, such that systems are kept in equilibrium (with respect to parameters like temperature or pressure). The intuition is that by moving through the thermodynamic state space in small steps we minimise heat losses and optimise the work cost of transformations: for example the optimal performance of heat engines can be reached by using quasi-static processes.  This intuition carries over to quantum thermodynamics, where even if all systems and processes are necessarily discrete, heat losses are ameliorated by breaking down a state transformation into many small intermediate steps~\cite{Skrzypczyk_2014}. In our operational approach, we leave it as a subjective choice for the user to decide how much to fine-grain their processes. That is, the user defines a subset of all processes they consider to be \emph{elementary processes}. 
These are meant to embody the intuition of the smallest changes possible: for example, in a continuous state space these could correspond to arbitrarily small steps, which approximate pushing a piston by~$\mathrm{d}x$. A quasi-static process is then a sequence of elementary processes.
If the user makes counter-intuitive choices, like labelling as ``elementary'' a whole Carnot cycle, or in general processes that they know how to break down into smaller steps, then some of the notions defined ahead, like temperature, will not be stable.\footnote{One example is if the user labels as ``elementary processes'' the whole procedure of ``adiabatically expanding a gas by any volume, thermalising it at temperature $T$ and then adiabatically compressing it to any volume''. This would allow the user to say that any ideal gas container is at temperature $T$ using our definition ahead, because it is always possible to connect two states of the ideal gas container through these processes. The key is that indeed these multi-step procedures should not be ``elementary'' processes. If they are the only processes that the user has access to, as a black box, then it would not make sense to define temperature of states.} We can offer subjective guidelines to choose elementary processes: they should cause only small changes in the systems involved, perform minimal amounts of work, be easy to concatenate, and be the simplest way for the user to implement a given state transformation. As far as we can tell, there is no way to impose this intuition of simplicity at the abstract level without imposing a preferred parametrisation of the state space, such as $(P, V)$.  Instead, we can see parametrisations as emerging from the user's perception of what is a simple, small step. For example, it is because it is easy to alter the volume of a gas in small steps by pushing a piston that $V$ becomes an intuitive parameter to characterise the state of the gas. 

\begin{definition}[Elementary processes] 
    \label{def:elementary}
    The user defines a subset of all processes they consider to be \emph{elementary processes}, under the constraints that this set should:
    \begin{enumerate}
        \item include all identity processes;
        \item be closed under parallel composition with identity processes (that is, if $p$ is an elementary process, then $p \times i_{\sigma}$ is also an elementary process); and
        \item be closed under reversal (that is, if a reversible process $p$ is elementary, then $p^{-1}$ is also elementary).
    \end{enumerate}
    
    In particular, we say that a reversible elementary process $p \in \mathcal P_{SR}$ on a system $S$ and a disjoint $B$-reservoir $R$ is \emph{(non-trivially) $B$-isothermal} if it has a non-trivial $B$-heat flow to the reservoir, that is,  $\Q B R {p}  \neq 0$.
 \end{definition}
 
 \begin{definition}[Quasi-static processes]
     \label{def:quasi-static}
    A \emph{quasi-static process} $p$ is a (finite)\footnote{Don't be funny. You cannot expand a gas so slowly and precisely that you would be able to stop at any point in $\mathbbm R$.} sequence $(p_1, \dots, p_N)$ of elementary processes concatenatable into a single process we also call $p$. We write $p \in \mathcal{P}_A$ for a system $A$ if $p_i \in \mathcal{P}_A$ for each elementary component $p_i$. We also call a process quasi-static if it is the concatenation of such a sequence. In particular:
    \begin{itemize}
        \item  We say that a quasi-static process $p \in \mathcal P_{SR}$ on a system $S$ and a disjoint $B$-reservoir $R$ is \emph{(non-trivially) $B$-isothermal} if each of its elementary components $p_i$ in the sequence is $B$-isothermal. 
        \item We say that a quasi-static process $p$ is \emph{quasi-statically reversible} if all its elementary components $p_i$ are individually reversible. 
        \item We say that a quasi-static process $p \in \mathcal P_{SR_1 \dots R_m}$ on a system $S$ and disjoint heat reservoirs $R_1, \dots, R_m$ is \emph{thermal} if each of its elementary components $p_i$ is the trivial extension of an elementary process on $S$ and one of the reservoirs $R_j$ (these could be the same or different reservoirs for the different steps). 
    \end{itemize}
\end{definition}

\subsection{Operational temperature}
\begin{figure}[t]
    \centering
    \includegraphics[scale=0.4]{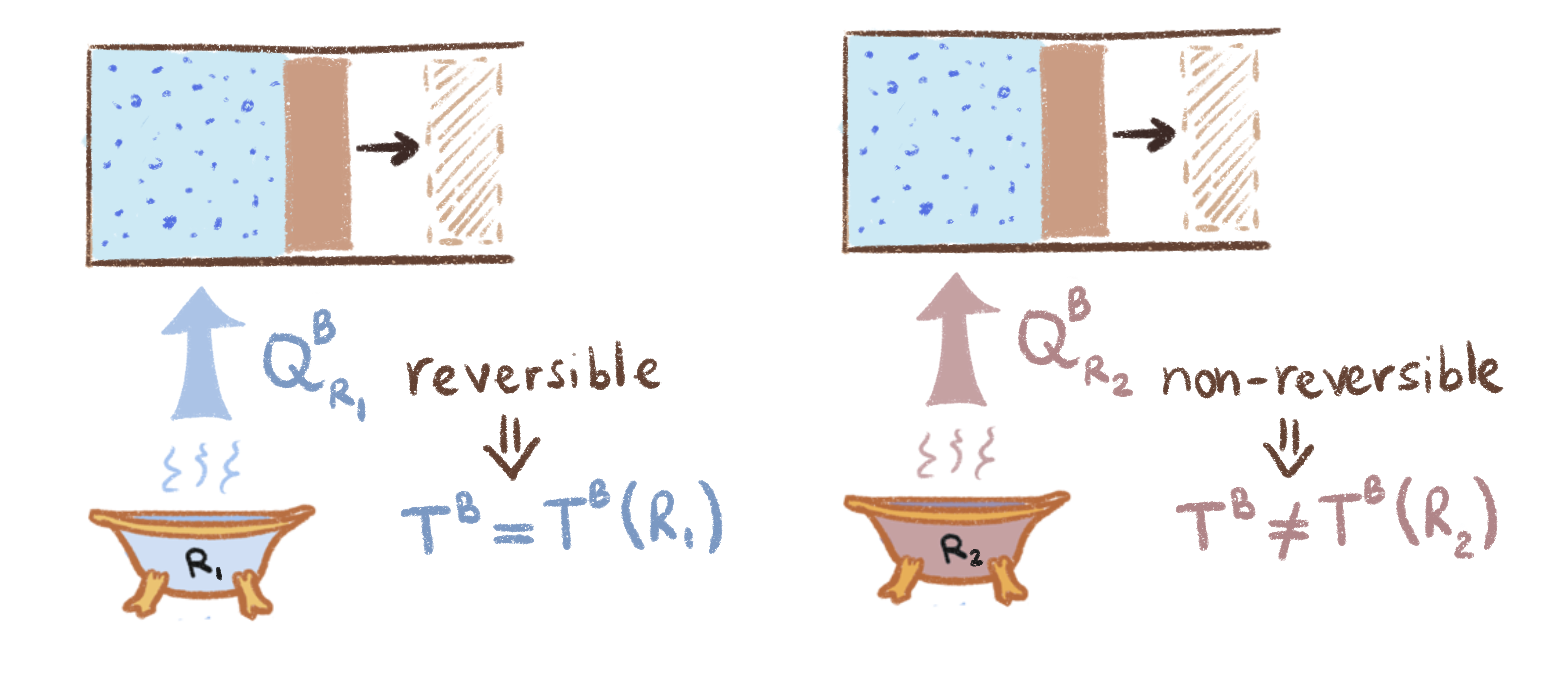}
    \caption[Defining temperature of states]{\textbf{Defining temperature of states.} We can define the temperature of a system as the temperature of the reservoir which allows for elementary isothermal reversible processes involving the reservoir and the system. For example, think of the familiar isothermal expansion: we can expand this gas reversibly and isothermally only if it is connected to a reservoir of a particular temperature; this tells us the operational temperature of the gas.
    }
    \label{fig:system-temperature}
\end{figure}

\paragraph{Temperature of states.} 
So far we have only defined the temperature of a reservoir, but not of an arbitrary system. In general, it is not possible to define a temperature for all systems. For example, consider the case where a system is in a state where part of it is a block of ice and another part is a pot of boiling water --- such a system does not have a uniform temperature. So in order to define a temperature we need to make more assumptions about the system. An example of a system where it is possible to define temperature is a container filled with an ideal gas, which has the available processes of isothermal and adiabatic expansion and compression, in contact with a heat reservoir. Then the isothermal expansion for a certain state of the ideal gas is only reversible for a reservoir of a specific temperature --- the one in equilibrium with our gas. Expanding the gas while it is in thermal contact with a reservoir of a different temperature will result in a non-reversible process, see \cref{fig:system-temperature}. Our definition generalises this intuition; we limit ourselves to the use of elementary isothermal processes to rule out pathological examples (e.g., complex reversible processes that only use thermal contact for some of the steps should not be defined as elementary by the user). We follow (albeit from afar) the spirit of~\cite{Kammerlander_2020,thermo_thesis}; there the authors explicitly parametrise the state space before defining temperature, whereas our operational definition does not require the state space to have any particular structure.

\begin{definition}[Operational temperature] \label{def:operational_temperature}
       Let $S$ be a system. We say that a state $\sigma_S \in \Sigma_S$ has the \emph{operational $B$-temperature}  $\T B {\sigma_S}$ if:
       \begin{enumerate}
           \item There is a reversible elementary $B$-isothermal process $p \in \mathcal P_{SR}$, where $R$ is a  $B$-reservoir of $B$-temperature $ \T B R=\T B {\sigma_S}$, satisfying  $\initial p S = \sigma_S$,  and 
           \item There are no reversible elementary $B$-isothermal processes $p' \in \mathcal P_{SR'}$ that act on $S$ and a $B$-reservoir $R'$ of a different $B$-temperature satisfying  $\initial {p'} S = \sigma_S$. 
       \end{enumerate}
       In this case, we say that $\sigma_S$ is in operational equilibrium with the reservoir $R$. 

       The subset of all states which have operational $B$-temperatures for all conserved charges $B \in \mathcal B$ is called the set of \emph{thermal states} of $S$, $\Sigma_S^{\mathrm{th}} \subseteq \Sigma_S$. 
       We may define an \emph{operational temperature function} on the subset of thermal states,
       \begin{align*}
           T: \quad \Sigma_S^{\mathrm{th}} \times \mathcal B &\to \mathbbm R_{>0} \\
           (\sigma_S, B) &\mapsto \T B {\sigma_S},
       \end{align*}
       and a thermodynamic equivalence relation between thermal states with the same operational temperature, 
       \begin{equation*}
           \sigma_S \sim_T \tau_S  \ \iff \  \forall \ B \in \mathcal B: \ \T B {\sigma_S} = \T B{\tau_S}.
       \end{equation*}
\end{definition}

\paragraph{Extreme examples.} 
Suppose the user regards the reversible exchange of heat between heat reservoirs as an elementary process. Then, by the zeroth law (\cref{theorem:zeroth_law}), a $B$-reservoir has the same operational $B$-temperature for all its states (and if it is also  a reservoir for another charge $B'$, then all states will have the same $B'$-temperature as well). In general, a state may have several operational temperatures, one for each conserved charge; it could also have a temperature for one charge but not for another. On the other hand, if Landauer processes are elementary, the sink and source states of Landauer boxes do not have an assigned temperature, as they can be reversibly connected via Landauer processes between the box and reservoirs of any temperature.  

\paragraph{Subjective temperature: examples.} In a pathological example, suppose that we have three physicists acting on the same physical system $L$, but who are limited in different ways in the available processes through which they can interact with $L$ --- we will see that they may actually assign different temperatures to the same physical state. Each of them deems the processes available to him as elementary. The first physicist has a modern lab with access to all the processes that allow him to treat $L$ as a Landauer box. Therefore, he cannot assign a temperature to its sink and source states, given that there are reversible processes involving $L$ and reservoirs of any temperature. The second physicist has older lab instruments such that the interaction between the box and a heat reservoir only becomes reversible for a special (energy) temperature $T$. For hotter and colder reservoirs there are some leaks in the mechanism that make the processes irreversible; therefore he will assign the box's states temperature $T$. The third physicist is in a similar situation, but his instruments are fine-tuned to a different temperature $T'$; he would assign the box's states temperature $T'$! In general, if a user has access to strictly more processes than another (like the first versus the second physicist), they will either agree on the temperature of a state or one of them may assign a specific temperature while the  other will realise that they cannot assign it. However, if two users have access to different sets of processes, they may assign different temperatures to the same state.  Other possible sources for discrepant temperature assignments could be a different coarse-graining of the state space by different users (like in the case of Maxwell's demon), or a mix of the two (different descriptions of the states and access to different sets of processes).

\paragraph{Subjective temperature: conclusions.} Our view is not that incompatible temperature assignments mean that one of the users is wrong in an ``objective'' sense. Rather, this phenomenon illustrates  that we should keep in mind that, whenever we assign temperatures to a system, we are limited by our knowledge and the processes through which we interact with it. If the system starts behaving as a much colder or hotter body in contact with a new environment, one  potential reason is that the environment is interacting with it through processes out of our reach, which access degrees of freedom that are unknown to us. For instance, suppose that you measure the temperature of an optical cavity driven by a laser such that each photon carries energy $\epsilon$; however, you do not know about the laser and only have access to one type of atom to probe the cavity. It turns out that  the energy levels of your atoms are separated by multiples of a larger gap $\delta$, such that the laser is unable to excite them; after several experiments, you may assign the cavity a low temperature, as for all practical purposes it acts as a cold body towards your probes. But now imagine that by accident a sample of another species of atom falls in, and these start getting excited by the laser, because their energy gaps are precisely $\epsilon$. Then for this second species of atoms, the cavity behaves as a body of higher temperature. Through this accident you discover that there was more complexity than you thought in your system (the presence of a laser) and that the temperature your probe ``feels'' in the cavity is not the same as the temperature other substances feel.\footnote{There might exist more common examples in chemistry!} 

\paragraph{Equations of state.} For a specific physical model,  equations of state are a compact way to express relevant information about the variables we can control, the thermodynamic processes available, and how they relate to known thermodynamic quantities. For example, the behaviour of a container filled with an ideal gas is modelled by the simple equation of state $P V = n_G R T$, where $P$ is the pressure in the container, $V$ its volume, $n_G$ the amount of substance and $R$ the universal gas constant.  As we mentioned,  $T$ corresponds to the operational temperature of the gas: the reservoir temperature at which there are non-trivial reversible processes between the container and a reservoir.   This equation of state then tells us that slow reversible processes at constant temperature that increase the volume will decrease the pressure and vice versa (but not increase both simultaneously); on the other hand, if we perform the compression or expansion disconnected from a heat reservoir (adiabatically) then both the pressure and the operational temperature of the gas may change. The equation also conveys that pressure and volume are useful variables, in the sense that we can manipulate them easily in experimental settings. A description of the thermodynamic processes and derivation of the entropy of an ideal gas can be found in \cref{sec:rotating-gas}, where we treat the more general case of an ideal rotating gas. 

\subsection{Entropy-temperature(s) diagrams}
\begin{figure}[ht]
    \centering
    \includegraphics[width=\textwidth]{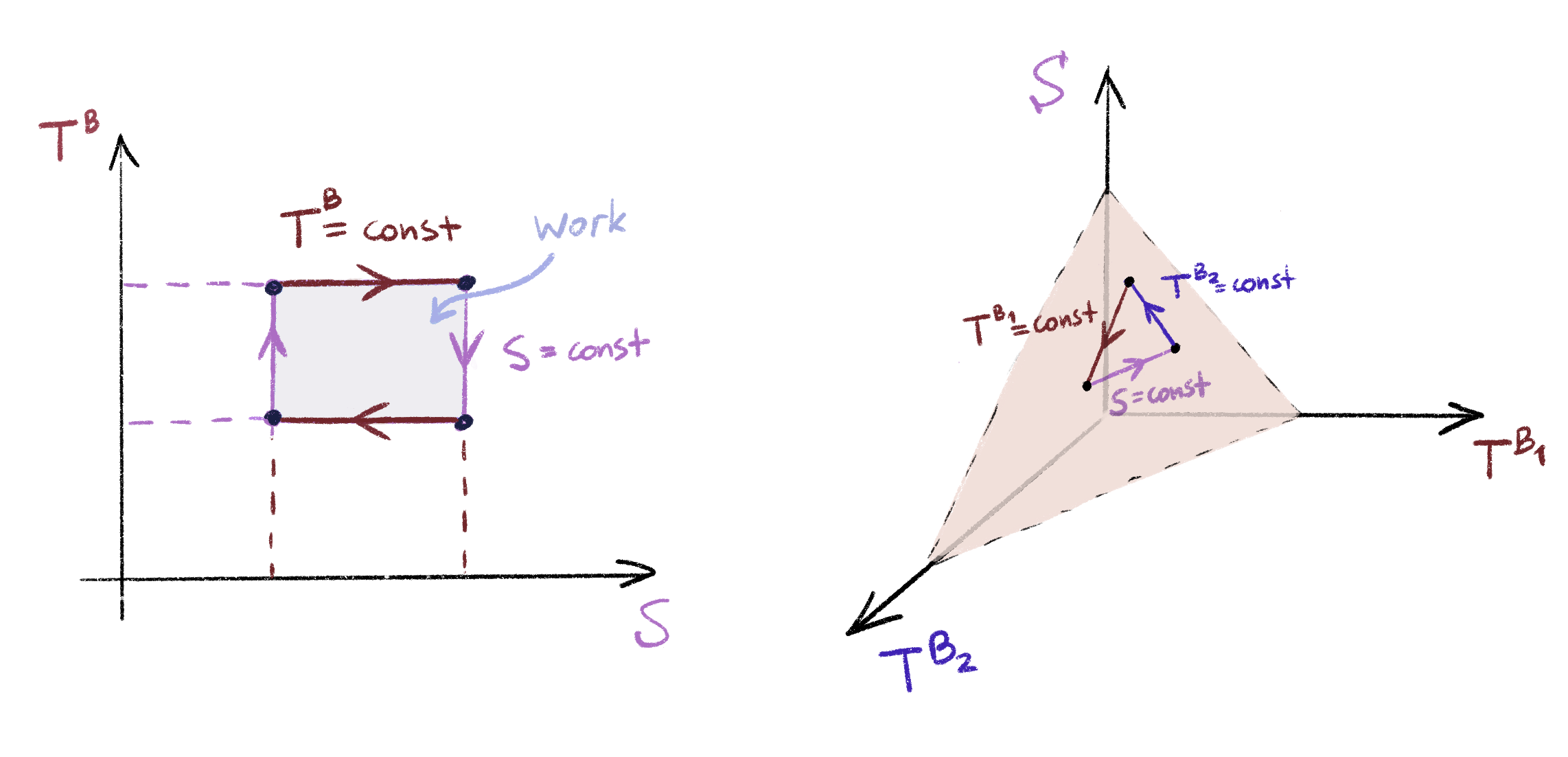}
    \caption[Elementary processes on an  $S$-$\vec{T}$ diagram]{\textbf{Elementary processes on an  $S$-$\vec{T}$ diagram.} On the left, we give an example of elementary reversible processes for one conserved charge $B$ which form a Carnot cycle; the enclosed area gives us the work extracted in the cycle. In the case of the ideal gas, vertical lines correspond to adiabatic expansion and compression, where the piston is slowly moved without contact with a heat reservoir, and horizontal lines represent isothermal expansion and compression, where the piston is moved while the gas is in contact with a reservoir. On the right, we draw some elementary reversible processes for two conserved charges $B_1$ and $B_2$. Note that all elementary reversible processes keep at least one of the coordinates in the diagram constant (see \cref{lemma:qs_ST_diag}). 
    }
    \label{fig:s-t-example}
\end{figure}

We may now consider the subset of thermal states of a system $S$, and plot them in an entropy-temperature(s) diagram. If there are $N$ conserved charges in $\mathcal B$, then this will be a plot with $N+1$ dimensions: one axis for each temperature $T^B$, and one axis for the state entropy $S$. For this entropy to be well-defined we assume throughout the rest of \cref{sec:continuous} that the systems are thermally reversible and the theory is Landauer-scalable. Quasi-static processes whose elementary steps always stay in the subspace of thermal states can be drawn on the diagram as the concatenation of the individual steps (\cref{fig:s-t-example}).  

\begin{definition}[$S$-$\vec T$ diagram] \label{def:S-T_diagram}
    An \emph{$S$-$\vec T$ diagram} for a system $S$ in a theory with $N$ conserved charges $\mathcal B$ is an $(N+1)$-dimensional plot in $\mathbbm R_{> 0}^{N+1}$, where:
    \begin{itemize} 
        \item The coordinate axes, each on $\mathbbm R_{>0}$, are denoted by the entropy $S$ and each of the $N$ operational temperatures $T^B$. 
        
        \item Each thermal state $ \sigma_S \in \Sigma_S^{\mathrm{th}}$ is represented by the coordinates corresponding to the state's entropy and operational temperatures, that is, through the map
        \begin{align*}
            R^{S\vec T}:  \quad \Sigma_S^{\mathrm{th}} &\to  \mathbbm R_{>0}^{N+1} \\
            \sigma_S &\mapsto (\Ent S {\sigma_S}, (\T B {\sigma_S})_{B \in \mathcal B}).
        \end{align*}
        
        \item Elementary processes $p \in \mathcal P$ that connect thermal states in $\Sigma_S^{\mathrm{th}}$ can be represented as a straight line in the diagram connecting the representation of the initial and final states,  $R^{S\vec T}(\initial p S), R^{S\vec T}(\final p S)$.
        
        \item A quasi-static process $p$ composed only of elementary processes that connect thermal states in $\Sigma_S^{\mathrm{th}}$ can be represented by a path $\gamma_p$ that is the ordered concatenation of the lines for individual elementary processes in $p$.
    \end{itemize}
We assume that the user chooses a reference value for entropy such that the entropy axis takes only positive values.\footnote{In examples like the ideal gas, this is not possible in the ideal setting. But under the physically reasonable assumption that the parameters that the user can influence, like the pressure and volume, come from a compact set it is possible.} Points may be degenerate, in that several states may share the same coordinates. 
\end{definition}

\paragraph{Ruling out hidden degrees of freedom.} Next we would like to recover the operational value of $S$-$\vec T$ diagrams, which in traditional thermodynamics allow us to read something useful from the depictions of processes, for example ``the area inside a cyclic process is the work extracted''. We would also like to be able to find meaningful transformations to other familiar coordinates, like $(P,V)$. In order to do this, we need to ensure that thermal states really act as such, and that they do not hide other relevant degrees of freedom. Consider for example the case where the user models as a single system a weight combined with a container filled with an ideal gas. Then moving the weight up and down changes the internal energy of the system but not its entropy or temperature. Indeed, this process would occupy just one point in the $S$-$\vec T$ diagram, which means that not much information about, say, its work cost, could be read from the diagram. This usually happens when there is an operational subsystem structure that should be decoupled, to lift problematic degeneracies in the diagram. On the other hand, some extra degrees of freedom might be harmless for these purposes: for example, we could have a box filled with an ideal gas that could either be pink or blue and has a flag on top that the user could flip left or right at no work cost, in a way that these two extra properties (flag and colour) have no thermodynamic consequences. Then even if there is a degeneracy in the $S$-$\vec T$ diagram, we can still derive the relevant properties of processes and states from their representation in the diagram.  To formalise this intuition, we say that a system has simple thermal form if we can recover the internal charges of thermal states from the $(S,\vec T)$ coordinates, independently of extra properties of those states. This resembles the principle that heat reservoirs have simple descriptions: extraneous degrees of freedom of thermal states should have no thermodynamic implications (otherwise the state is not really thermalised), and could in principle be dropped from the description. We will see that this condition suffices to recover most traditional thermodynamics results. 

\begin{definition}[Simple thermal form] \label{def:simple_thermal_form}
    We say that a system $S$ has \emph{simple thermal form}  
    if the coordinates in the $S$-$\vec T$ diagram of all thermal states in $ \Sigma_S^{\mathrm{th}}$ fully determine all its internal charges. That is, degenerate points in the diagram have the same internal charges.
    Formally, the system has simple thermal form if
    \begin{gather*}
     \forall \ \rho_S, \sigma_S \in \Sigma_S^{\mathrm{th}}: \ \left(  [\Ent S  {\rho_S} = \Ent  S {\sigma_S}] \  \land \ [ \forall \ B \in \mathcal B: \ \T B {\rho_S} = \T B {\sigma_S} ] \right) \\
      \implies 
      \ 
      \forall \ B \in \mathcal B: \ \U B S  \rho = \U B S \sigma.
    \end{gather*}

\end{definition}

\paragraph{Properties of \texorpdfstring{$S$-$\vec{T}$}{S-T} diagrams.} We can now start to explore depictions of quasi-static processes on $S$-$\vec{T}$ diagrams. The first thing to observe is that, although we are used to seeing processes depicted as arbitrary curves in thermodynamic diagrams, if we look closely enough, each reversible elementary step preserves at least one coordinate. For example, in theories with only one conserved charge, all quasi-statically reversible processes are composed of vertical and horizontal segments, corresponding to their elementary steps, with no diagonal segments. An example of such a process is depicted in the left panel of \cref{fig:s-t-example}. The right panel of \cref{fig:s-t-example} depicts a possible process when considering multiple charges. Of course, the user could have access to arbitrarily small elementary steps, in which case we would approximate the traditional ``every curve in the diagram corresponds to a valid quasi-static process'' arbitrarily well. 

\begin{restatable}[Directions of elementary processes in $S$-$\vec T$ diagrams]{lemma}{lemmaSTdiag}\label{lemma:qs_ST_diag}
Any reversible elementary process $p\in \mathcal P_{SR}$, where $R$ is any heat reservoir disjoint from $S$, $p$ performs no work on $R$, and $p$ maps between thermal states in $S$ (that is, $\initial p S, \final p S \in \Sigma_S^{\mathrm{th}}$), keeps at least one of the coordinates in the $S$-$\vec T$ diagram constant. 

In particular, if the process does not exchange any heat with the reservoir, then $S$ is constant. On the other hand, if the process exchanges $B$-heat, then it is $B$-isothermal and~$T^B$ is constant. 
\end{restatable}

\paragraph{Reading heat and work from diagrams for one conserved charge.}  

Restricting to one conserved charge, for any process $p$ concatenated out of elementary processes which connect thermal states we can draw the process in the $S$-$T$ diagram as a curve in $\mathbbm{R}^{2}$, where one entry specifies the entropy of the system at that point and the other the temperature. Naturally, this provides a visualisation of the process in a representation of state space, but why should we choose this representation and not some other? We can use the mathematical structure introduced by $\mathbbm{R}^2$ to answer this question. With this structure, it is possible to formulate line integrals, for example 
\begin{equation*}
       k_B \int_{\gamma_p} T \, \mathrm{d}S,
\end{equation*}
which is just the line integral of the one-form $k_B T \, \mathrm{d}S$ along the path traced out by process~$p$. In the $S$-$T$ diagram, this is just the area under the curve, if we see the temperature~$T$ of the system during the process as a function of $S$. The following theorem shows that this integral has a thermodynamic meaning: it is the heat that is flowing into the system during the process $p$, if the process $p$ satisfies some conditions.

\begin{restatable}[Work and heat as areas in $S$-$T$ diagrams]{theorem}{diffheat}\label{thm:diff_heat}
    In a theory with only one conserved charge, $B$, let $S$ be a system and $R_1,\dots,R_{m}$ be $B$-reservoirs disjoint from $S$ (possibly with different temperatures). 
    Let $p \in \mathcal{P}_{SR_1 \dots R_{m}}$ be a quasi-static process such that each elementary process contained in $p$ is the trivial extension of a reversible elementary process on $SR_i$ for some $i \in \{1,\dots,m\}$, performs no work on $R_1 \dots R_{m}$, and the initial and final states of all elementary processes are thermal states. 
    Then 
    \begin{equation*}
        \Q B S p = k_B \int_{\gamma_p} T \, \mathrm{d}S.
    \end{equation*}
    If, additionally, the process $p$ is cyclic on $S$, then
    \begin{equation*}
        \W B S p  = - k_B \int_{\gamma_p} T \, \mathrm{d}S.
\end{equation*}
\end{restatable}

To simplify the notation in this section, we will, from now on, choose the temperature of the reference reservoirs such that $k_B = 1$ for all charges $B$.

\paragraph{Area under a curve as extracted work.}
A geometric interpretation of the formula $\Q B S p = \int_{\gamma_p} T \, \mathrm{d}S$ is the area under the curve of the process $p$ if it is plotted in the $S$-$T$ diagram. If the process $p$ is cyclic on $S$, the work is the negative of the area enclosed by the loop in the $S$-$T$ diagram. This suggests that it should be possible to find new coordinates for the $S$-$T$ diagram such that in these coordinates the work would be the area under the curve. To discuss coordinate changes, we need to consider continuous extensions of the thermodynamic state space.

\subsection{Differential extensions of heat and work}
\label{subsec:diff_extensions}

\paragraph{Filling the gaps: theoretical models for continuous extensions of the state space.} 
If we stick to the practical, operational information obtained from the lab, users can only ``know'' the internal charges and entropy of a finite number of states (those on which they have experimentally tested the necessary thermodynamic protocols). Nevertheless, generally, we make theoretical models to extend our finite observations to a larger state space: from filling the gaps between known data points with a continuous model to speculating about physical properties in regimes that cannot yet be experimentally tested. In particular, continuous extensions can be very useful in thermodynamics to perform coordinate changes, recover notions of heat capacities, thermodynamic potentials, and the Maxwell relations. These models lead to predictions that can in principle be falsified experimentally and adapted depending on new results. For example, if a user Olaf only had access to experiments at temperatures below $-10^{\circ}$C and atmospheric pressure, he might have concluded that ice and snow would continue to behave similarly \href{https://www.youtube.com/watch?v=UFatVn1hP3o}{at higher temperatures}, and missed out on the rich thermodynamic properties and phase diagram of water; his model would have to be revised after data outside the regime he tested became available. For a less fictional example, the Rayleigh-Jeans law was a classical theoretical model for thermal electromagnetic radiation based on limited data, and black-body radiation experiments disproved its validity in low-temperature regimes, leading to the discovery of quantum physics. From this point on, we leave strictly operational data and consider theoretical models proposed by the user to extend the state space to untested regimes, knowing that the user can always revise their model given new data. In particular, we will focus on continuous, positive extensions of $S$-$\vec T$ diagrams that match existing experimental data and have nice (differentiable) properties. 

\begin{definition}[Continuous extension of internal charges] \label{def:extension_charges}
In a theory with $N$ conserved charges and a system $A$ with simple thermal form, a \emph{continuous extension of internal charges} is a set of $N$ functions  
\begin{align*}
    U_A^B: \quad \mathbbm R_{>0}^{N+1} &\to \mathbbm R \\
    (S, \vec T) &\mapsto U_A^{B} (S, \vec T), 
\end{align*}
such that each function $U_A^B$ is smooth in the coordinates $(S, \vec T)$, and coincides with  $\U B A {\sigma}$ in the points where there is a thermal state $\sigma_A \in \Sigma_A^{\mathrm{th}}$ with those temperatures and entropy. This extension may be non-unique. 
\end{definition}

\paragraph{Differential charge.} For every point on the $S$-$\vec T$ diagram and each conserved charge,  we can now find the total differential of the internal charge,\footnote{For mathematical completeness, this total differential over the $S$-$\vec T$ diagram is a \emph{one-form}, $
    \mathrm{d} U_A^B: \mathbbm R_{>0}^{N+1} \to T^*\mathbbm R_{>0}^{N+1}$.
    } 
\begin{align*}
    \mathrm{d} U_A^B (S, \vec T) = \frac{\partial U_A^B (S, \vec T)}{\partial S} \, \mathrm{d}S  + \sum_{B'} \frac{\partial U_A^B (S, \vec T)}{\partial T^{B'}} \, \mathrm{d}T^{B'}.
\end{align*}
In particular, if we integrate this total differential over the curve $\gamma_p$ corresponding to a quasi-static process $p$, we obtain the difference between initial and final internal charge, $
         \Delta \U B A {p} = \int_{\gamma_{p}} \mathrm{d} U_A^B$. 

\begin{definition}[Differential extensions of heat and work] \label{def:differential_heat_work}

Let $A$ be a system for which the continuous extension of the internal charges is given by $\{U^{B}_A\}_{B \in \mathcal{B}}$. For each elementary process $p$ between thermal states, we say a one-form defined on the curve of the process
$ \delta Q^B_A (p):  \gamma_p \to T^*\mathbbm R_{>0}^{N+1}$
is a \emph{differential extension of the heat cost} $\Q BAp$ if it satisfies
\begin{enumerate}
    \item The total heat cost of the process corresponds to the integral on the curve:  
    \begin{align*}
         \Q B A {p} = \int_{\gamma_{p}} \delta Q^B_{A}(p),
    \end{align*}
    \item If $p$ is local on $A$ ($p\in \mathcal P_A$), then the integrated heat is zero for any segment of the curve,  
    \begin{align*}
        \forall \ \gamma'\subseteq \gamma_p: \ 0= \int_{\gamma'} \delta Q^B_{A}(p). 
    \end{align*}
\end{enumerate}
The \emph{differential work extension} is then defined on the curve $\gamma_p$ as the one-form satisfying a differential version of the first law, 
\begin{align*}
    \delta W^B_A(p)  = \mathrm{d} U_A^B - \delta Q^B_{A}(p) .
\end{align*}
\end{definition}

\begin{restatable}[Quasi-static work]{theorem}{quasistaticwork} \label{thm:quasistatic_work}
    Under the conditions of \cref{def:differential_heat_work}, any quasi-static process $p= p_N\circ \dots \circ p_1$ satisfies 
    \begin{align*}
        \W B A {p}  = \sum_{i=1}^N  \left(\int_{\gamma_{p_i}} \delta W^B_{A}(p_i)\right).
    \end{align*}
\end{restatable}

\subsection{Theories with one conserved charge}
In this section, we consider only theories with a single charge, i.e., the set $\mathcal{B}$ has only a single element. Therefore, we will omit the superscripts indicating the charge. In \cref{sec:continuous_multiple_charges}, we generalise some of the results of this section to multiple conserved charges.

\paragraph{Why is \texorpdfstring{$\delta Q_A = T \, \mathrm{d}S$}{δQ = T dS}?} This equality is often stated to be the differential heat exchanged during a process. But, given that differential heat can depend on the process, it is not clear why it should be true. We show that this is a valid choice for the differential heat, if the process $p$ is quasi-statically reversible. If the process $p$ is not quasi-static then the process does not have an associated path $\gamma_p$ in the $S$-$T$ diagram. Therefore, it is not even clear what is meant by the differential heat. If it is quasi-static but not quasi-statically reversible, then the concept of differential heat still makes sense, but the expression $\delta Q_A  = T \, \mathrm{d}S$ may be wrong: in general, the entropy only increases during a non-reversible process local on~$A$, but as the process is local on $A$ there is no heat flow. 

\begin{restatable}[Differential heat as $T \, \mathrm{d}S$]{theorem}{differentialheatTdS} \label{thm:TdS}
   In a theory with only one conserved charge, let $A$ be a system for which the continuous extension of the internal charges is given by $U_A$ and $R$ be a reservoir disjoint from $A$. Then, for any reversible elementary process $p \in \mathcal{P}_A \cup \mathcal{P}_{AR}$ such that the initial and final states are thermal states and which performs no work on $R$,
    \begin{align*}
        \delta Q_A(p) = T \, \mathrm{d}S
    \end{align*}
    is a valid choice of $\delta Q_A(p)$ according to \cref{def:differential_heat_work}.
\end{restatable}

\paragraph{What about \texorpdfstring{$\delta W_A = -P \, \mathrm{d}V$}{δW = -P dV}?} For an ideal gas, it is often said that the differential work is given by $\delta W_A = -P\,\mathrm{d}V$. In the light of our framework, this raises many questions: Under which conditions on the process is this relation true for the ideal gas? Does only the ideal gas have a universal work relation or are there similar expressions also for other systems? As a partial answer to the first question, one can consider the case where a cylinder of ideal gas is heated with a resistor, work is done, but the volume does not change. Therefore, the differential work of this process cannot be given by $- P \, \mathrm{d}V$. This shows that the differential work is not given by $-P\,\mathrm{d}V$ for every quasi-static process. The second question is harder to answer, because it is not clear what degrees of freedom should take the role of pressure and volume. Generally, in thermodynamics, one has many degrees of freedom that characterise a state. For example, when considering the ideal gas, besides temperature and entropy there are also the pressure, volume, and internal energy. Not all of these degrees of freedom are independent. Again in the example of an ideal gas, the state can be specified either by its entropy and temperature or by its pressure and volume. The key to defining a process-independent differential work relation is to view these different specifications of the states of a system as different coordinates of the $S$-$T$ diagram. Concretely, we show that there is a set of coordinates $(x,Y)$, in which for all quasi-statically reversible processes the differential work has the form $x \, \mathrm{d}Y$. The coordinates $x$ and $Y$ play, for a general system, the same role as (negative) pressure and volume for the ideal gas. 

\begin{restatable}[Differential work]{theorem}{xdY}\label{thm:xdY}
   In a theory with only one conserved charge, let $A$ be a system for which the continuous extension of the internal charges is given by $U_A$. Then for every point $(S,T)$ where $\mathrm{d}U_A \neq T \, \mathrm{d}S$ there is a neighbourhood $\Gamma \subseteq \mathbbm R_{>0}^2$ of $(S,T)$ and a smooth function
    \begin{align*}
        \begin{split}
            (x,Y): \quad \Gamma &\to \mathbbm{R}^2 \\
            (S,T) &\mapsto (x,Y)
        \end{split}
    \end{align*}
    such that for any heat reservoir $R$ disjoint from $A$ and reversible elementary process $p \in \mathcal{P}_A \cup \mathcal{P}_{AR}$ where the initial and final states are thermal states and which performs no work on $R$ and whose curve $\gamma_p$ lies in $\Gamma$, the differential work for the choice $\delta Q_A(p) = T \, \mathrm{d}S$ is given by
    \begin{align}\label{eq:diff_work}
        \delta W_A(p)  = x \, \mathrm{d}Y.
    \end{align}
    In particular, $\delta W_A(p)$ depends neither on the reservoir $R$ nor on the specific reversible process $p \in \mathcal{P}_A \cup \mathcal{P}_{AR}$.  
    This means that we can define a differential work as 
    \begin{align*}
        \delta W_A  \coloneqq x \, \mathrm{d}Y,
    \end{align*}
    where it is implicitly understood that this is the differential work for reversible processes acting on the system and an arbitrary reservoir.
\end{restatable}

One may wonder why so much can be said when the process is reversible. The reason is that for reversible processes, the entropy change of the system during the process specifies how much heat has flowed into the system. Together with the change in internal charge, this can be used to find the work. In contrast, for irreversible processes, there is no function relating the heat flowing into the system to the entropy change.

\begin{figure}
    \centering
    {\phantomsubcaption\label{fig:ref-change-ideal-gas-a}}
    {\phantomsubcaption\label{fig:ref-change-ideal-gas-b}}
    \includegraphics[width=0.9\linewidth]{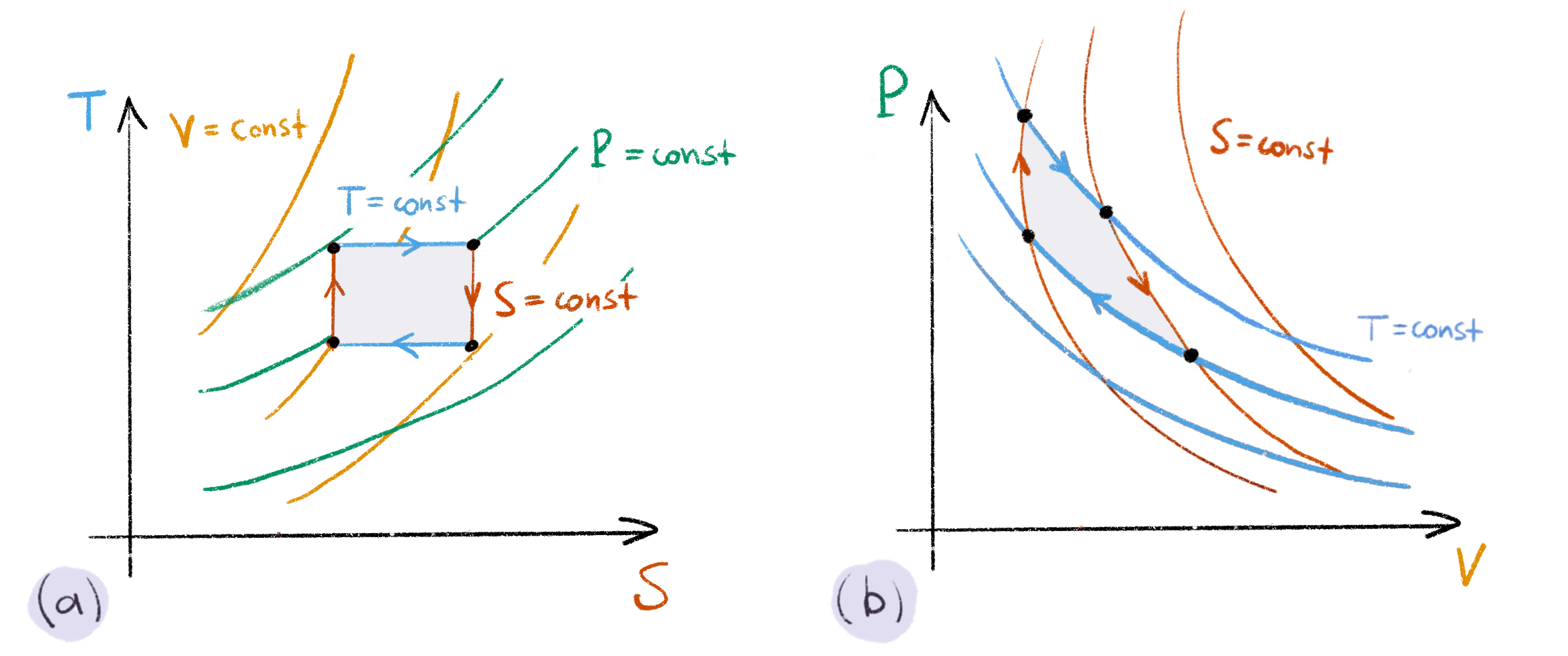}
    \caption[Coordinate change in the ideal gas]{\textbf{Coordinate change in the ideal gas.} In panel~(\subref{fig:ref-change-ideal-gas-a}), we have the $S$-$T$ diagram, where the green and orange lines represent processes at constant pressure and constant volume, respectively; the Carnot cycle is depicted as before. In panel~(\subref{fig:ref-change-ideal-gas-b}), we transformed to the $P$-$V$ coordinates, and the red and blue lines depict processes at constant entropy and constant temperature, respectively.  The work extracted in the Carnot cycle is the size of the shaded area enclosed by the cycle, which is unchanged in the coordinate transformation.
    }
    \label{fig:ref-change-ideal-gas}
\end{figure}

\paragraph{Example: coordinate change in the ideal gas.} Let us now explicitly check the claim that the coordinates defined by \cref{thm:xdY} correspond to pressure and volume in the ideal gas. This answers a question we posed in the previous paragraph: The differential work of the ideal gas is given by $- P \, \mathrm{d}V$ when the process is quasi-statically reversible.

As we will derive in \cref{sec:rotating-gas}, the internal energy of a monatomic ideal gas, which we call system $A$, can be expressed as
\begin{equation*}
    U_A(S,T) = \frac{3}{2} n_G R T,
\end{equation*}
where $R$ is the universal gas constant and $n_G$ a parameter for the amount of gas that is contained in the system.  The work one-form for the ideal gas can be calculated as 
\begin{equation*}
    \delta W_A \coloneqq \mathrm{d}U_A - T \, \mathrm{d}S =\frac{3}{2} n_G R \, \mathrm{d}T - T \, \mathrm{d}S.
\end{equation*}
To find a convenient coordinate change, we follow \cref{thm:xdY}, and need two functions $x(S,T), Y(S,T)$ such that 
\begin{align*}
        \delta W_A  = x \, \mathrm{d}Y.
\end{align*}
From experience, we know that we are looking for (negative) pressure and volume to fill the roles of $x$ and $Y$. 
Massaging the equations of state and the entropy of the ideal gas, we can express $P$ and $V$ as functions of $S$ and $T$,
\begin{align}
    P(S,T) &= (n_G R T)^{\frac{5}{2}} \exp{\left(\frac{-S+S_0}{n_G R}\right)}, \nonumber \\ \label{eq:volume}
    V(S,T) &= (n_G R T )^{- \frac{3}{2}} \exp{\left(\frac{S-S_0}{n_G R}\right)},
\end{align}
where $S_0$ is the reference entropy.
From here, it is a simple calculation to show that 
\begin{equation*}
    - P \, \mathrm{d} V = \frac{3}{2} n_G R \, \mathrm{d}T - T \, \mathrm{d}S = \delta W_A.
\end{equation*}
This shows  that the functions $-P,V$ fulfil the conditions of \cref{thm:xdY}. The coordinate change from $S$-$T$ to $P$-$V$ is visualised in \cref{fig:ref-change-ideal-gas}.

\paragraph{Physical interpretation of coordinates and ``natural'' choices.}
The choice of coordinates $(x,Y)$ is justified by their application in \cref{eq:diff_work}, $\delta W_A = x\,\mathrm{d}Y$. However, \cref{thm:xdY} does not give us any further information about $(x,Y)$; there is some freedom in the choice of these variables, which the user applying the theory should exercise, to find desirable coordinates. In particular, it is not  \emph{a priori} given that $x$ and $Y$ can be easily and independently controlled by an experimentalist; this would be convenient, in order to infer the work cost of a process from the change in those variables. In the example of an ideal gas, $Y$ corresponds to the volume occupied by a gas, which can be controlled via a piston and directly measured. In addition, \cref{eq:diff_work} only defines $(x,Y)$ up to an invertible smooth function $g$. Concretely, $(x/g'(Y), g(Y))$ is another valid choice. If we would like to link the new coordinates to physical procedures where $x$ and~$Y$ can be measured individually (like pushing a piston and measuring the volume of gas), then our measurement units constrain the ``natural'' choice of $g$.  Finally, note that a short calculation shows that the Jacobian determinant of $(x,Y)$ is $1$ on all of $\Gamma$, which implies, by the inverse function theorem, that the function $(x,Y)$ is locally invertible. In the following, we will fix one possible $(x,Y)$ and consider only cases where the coordinates $(x,Y), (S,Y),(x,S),(T,Y),(x,T)$ are injective on the entirety of $\Gamma$ and not only locally.

\paragraph{Maxwell relations.}
\Cref{thm:xdY} allows us to formulate Maxwell relations in this framework, which relate $x,Y, S$ and $T$.

\begin{restatable}
    [Maxwell relations]{theorem}{MaxwellRelations}\label{thm:maxwell_relations}
    In a theory with only one conserved charge and a system $A$ satisfying the conditions of \cref{def:extension_charges}, let 
    \begin{align*}
        \begin{split}
            (x,Y): \quad \Gamma &\to \mathbbm{R}^2 \\
            (S,T) &\mapsto (x,Y)
        \end{split}
    \end{align*}
    be as in \cref{thm:xdY}, and let $(S,T) \mapsto (S,Y)$ be injective with a smooth inverse. Then it holds that 
    \begin{equation*}
        \left.\frac{\partial T}{\partial Y}\right|_{S} = \left.\frac{\partial x}{\partial S}\right|_{Y}.
    \end{equation*}
    Additionally, we find that if we express $U_A$ as a function of $(S,Y)$ it holds that
    \begin{equation*}
         \left.\frac{\partial U_A}{\partial S}\right|_{Y} = T \quad \text{and} \quad \left.\frac{\partial U_A}{\partial Y}\right|_{S} = x.
    \end{equation*}
\end{restatable}

The last equation shows that $U_A$ is what is commonly called a thermodynamic potential: the other thermodynamically relevant variables of the system not specifying the state, $T$ and $x$, can be found via derivatives with respect to the ones specifying the state, $S$ and~$Y$.   

\paragraph{Example: Maxwell relations for the ideal gas.} Remember that for the ideal gas we have identified $x$ to be $-P$ with $P$ the pressure and $Y$ to be the volume $V$. Applying the result of \cref{thm:maxwell_relations}, we find the familiar Maxwell relation for the ideal gas,
\begin{equation*}
    \left.\frac{\partial T}{\partial V}\right|_{S} = - \left.\frac{\partial P}{\partial S}\right|_{V}.
\end{equation*}
Expressing the internal energy as a function of $(S,V)$, we find 
\begin{equation*}
    U_A(S,V) = \frac{3}{2} \exp\left(\frac{2}{3}\frac{S-S_0}{n_G R}\right) V^{-\frac{2}{3}}.
\end{equation*}
Taking the derivative with respect to $S$ and applying \cref{thm:maxwell_relations} we find
\begin{equation*}
    T(S,V) =  \frac{1}{n_G R} \exp\left(\frac{2}{3}\frac{S-S_0}{n_G R}\right) V^{-\frac{2}{3}},
\end{equation*}
which is consistent with \cref{eq:volume}.

\paragraph{Heat capacities and phase transitions.}\label{par:heat_capacities}
Intuitively, the heat capacity of a system measures the ratio between the amount of heat that flows into a system and its temperature change. This ratio can depend on the range of processes considered: for a reversible process where the system exchanges heat with just one reservoir, the temperature of the system does not change while there is heat flowing into the system. This happens, for example, when we expand a gas while slowly heating it, so it keeps the same temperature.  The reader may be familiar with heat capacities at constant pressure, volume or magnetic field for different types of materials and contexts. These quantities are useful if we have a family $\mathcal F$ of processes exchanging heat with other systems (for example, in the ideal gas, quasi-static processes at constant pressure) for which $\frac{Q_A(p)}{\Delta T}$ is the same for all processes $p\in \mathcal F$: then we define this ratio as the heat capacity for this family, $c_{\mathcal F}$. Often, we see heat capacities defined as some limit of the form  $\frac{\delta Q_A}{\delta T}|_{\mathcal F}$, but note that in cases where this limit varies and is different from the simple ratio, the resulting heat capacity may not be a very useful quantity. For practical applications, engineers and scientists appreciate tables of heat capacities of different materials in relatively large and stable regimes. If the phase diagram of the material is so complicated that the heat capacity varies with every small change (meaning that the families $\mathcal F$ would have to be very small), then it is not very helpful for calculations to keep track of it.  Depending on the nature of each family with a stable $c_{\mathcal F}$, it could be that the heat capacities figure in equations of state, Maxwell relations, and so on: for example, in the ideal gas, we are interested in the heat capacity for processes that keep one of the coordinates constant in the $P$-$V$ diagram. In materials science, heat capacities are used as a tool to characterise the state space: for example, a discontinuity in the heat capacity of a system can indicate a phase transition in the material.  The assumption is that we start from a well-behaved family of processes (like compression or the tuning of a magnetic field), and we characterise a \emph{phase} as a region in which emerging properties like the heat capacity do not change abruptly. If a practical microscopic model for a given class of materials is an approximation of non-interacting quasi-particles (like a Fermi gas), the behaviour of the heat capacity at low temperatures encodes information about those quasi-particles, from which other material properties can be deduced.

\paragraph{Further potentials, further assumptions.}
In many standard treatments of thermodynamics, after introducing internal energy as a function of $S,Y$ one introduces more functions of the other combinations of coordinates of state space. For example, for the combination $T,Y$, the resulting function is usually called the free energy. These functions also have the property that partial derivatives with respect to one of the variables give another possible coordinate of the state space. For example, the partial derivative of the free energy with respect to $T$ gives us $-S$.  Mathematically these functions are defined via a Legendre transformation of the internal energy as a function of $S$ and $Y$ with respect to one of the variables.\footnote{For a pedagogical introduction to the motivation behind Legendre transforms, we strongly recommend~\cite{Zia2009}.} For this construction to work, it must be possible to define the internal energy as a function of $(S,Y)$, and the internal energy must be convex in these two variables. 
The first assumption is usually not justified, and it is not obvious that it is true for every system. For the pet example of the ideal gas, it holds, and it is possible that it applies to uncorrelated microscopic models more generally (we leave this as future work). This assumption is also more technical than any other assumptions made thus far, as it is not clear what the operational meaning of $Y$ and $x$ is for an arbitrary system --- it depends on the physics of the setting. The second assumption is justified by equilibrating two systems which are smaller in size than the system under consideration, such that together they are as large as the original system. This argument needs more structure than we have provided in this framework: we would need to define a notion of scaling a system and a notion of equilibration, which again may only be justified for specific physical settings. In summary, textbook thermodynamics makes many technical assumptions on the state space and set of processes. It is not clear to us if these can be captured operationally in this framework, and we leave it as future work.
These potentials are used for two different purposes in textbooks. Firstly, they are used to derive further Maxwell relations. Secondly, they are used to derive conditions for the state after two systems have equilibrated under restrictions like constant total volume and temperature. The first application has no operational meaning and is unproblematic in our framework: if the Legendre transformation is defined, then Maxwell relations associated with these potentials can be derived. The second application is directly linked to a process, \emph{equilibration}, which we have not explicitly defined in this framework; we leave that as future work. Furthermore, it is not clear whether the restrictions needed to define these potentials are physically relevant for arbitrary new settings. For example, the analogue of volume is coordinate $Y$, but depending on the system, this coordinate could correspond to different physical properties (for instance, a material's magnetisation or angular momentum). The physics of the problem may not always allow us to find accessible processes that hold $Y$ constant --- in which case it would be fruitless to define a free energy or heat capacity at constant $Y$. 

\subsection{Theories with multiple conserved charges}\label{sec:continuous_multiple_charges}

\paragraph{When only one charge is traded as work.} 
If we consider arbitrary multi-charge theories, the number of degrees of freedom scales in a way that renders the $S$-$\vec T$ diagrams less useful --- in general it is not possible to find nice coordinate systems to read work and heat costs from. However, many familiar scenarios have helpful restrictions on the conserved charges, allowing us to generalise our approach. One of these cases is when the processes only perform work of a single kind --- for all other conserved charges, processes only incur heat exchanges. For example, 
in any standard textbook of thermodynamics, the formula $\mathrm{d} U = T \, \mathrm{d}S -P \, \mathrm{d}V + \mu \, \mathrm{d}N$ appears when an ideal gas can exchange particles with its environment. In this scenario, we have two conserved charges --- energy $E$ and particle number $N$ --- so the $S$-$\vec T$ diagrams are three-dimensional. The reason why this is never made explicit in traditional thermodynamics is that the processes considered do not perform any particle-work, only energy-work. That is, all particle-number exchanges usually considered are formally of heat form (for example, by letting particles pass through semi-permeable membranes), and $W_A^N(p)=0$. In this case, we give explicitly a choice for heat flow into the system that satisfies the conditions of \cref{def:differential_heat_work}.

\begin{restatable}[Differential heat for processes that only trade one type of work]{theorem}{DiffHeatOneType}\label{thm:diff_heat_one_type}
    Consider a system $A$ satisfying the conditions of \cref{def:extension_charges} and a disjoint universal heat reservoir $R$. We consider the reversible elementary processes $p \in \mathcal{P}_A \cup \mathcal{P}_{AR}$ between thermal states that perform no work on the reservoir and, on $A$, only work of one charge $E \in \mathcal B$, that is,
    \begin{equation*}
        \forall \ B \in \mathcal B: \ \W {B}{R}{p} = 0, \qquad \text{and} \qquad \forall \ B\neq E: \ \W {B}{A}{p} = 0. 
    \end{equation*}
We assume that the continuous extension of the internal charges is chosen such that, for every such process, the relations that hold between the endpoints also hold along the curve $\gamma_p$, i.e.,
\begin{enumerate}
    \item $U_A^B$ is constant for every charge $B \neq E$ with $\Q B A p = 0$,
    \item if $\Q E A p = 0$, then $\mathrm{d}S = \sum_{B\neq E} \mathrm{d} U_A^B / T^B$.
\end{enumerate}
Then, for every such process $p$, we can choose the differential heats as 
\begin{align*}
\forall \ B\neq E: \ \delta \Q B A p &= \mathrm{d} U^B_A ,\\
    \delta \Q E A p &=  T^E \, \mathrm{d}S - \sum_{B\neq E}  \frac {T^E}{T^B} \, {\mathrm{d} U_A^B} .
\end{align*}
\end{restatable}

With this theorem, it is now possible to write the $E$-work as 
\begin{equation*}
    \delta \W{E}{A}{p} = \mathrm{d}U^E_A + \sum_{B\neq E}  \frac {T^E}{T^B} \, {\mathrm{d} U_A^B} -   T^E \, \mathrm{d}S,
\end{equation*}
which is independent of the process $p$. But because the $S$-$\vec T$ diagram is higher-dimensional, it is not clear that there always exists a change of coordinates such that $\delta \W{E}{A}{p} = x \, \mathrm{d}Y$. In a special case, we can still make a statement: Consider a process $p$ acting on a system $A$ and a disjoint reservoir $R$. Suppose that $p$ is composed of reversible elementary processes $p_{i} \in \mathcal{P}_{AR}$ as in \cref{thm:diff_heat_one_type} such that for each conserved charge $B \neq E$ it holds that $\Q B A {p_i} \neq 0$ and the initial and final states are thermal states. Then this process only changes the entropy and the $E$-temperature. For these processes, the state space can be effectively reduced to the $S$-$T^{E}$ plane. Therefore, by the same argument as in \cref{thm:xdY}, there are coordinates $(x, Y)$ of this plane, such that $\delta \W{E}{A}{p} = x \, \mathrm{d}Y$. 

\newpage
\section{Application to an ideal rotating gas}
\label{sec:rotating-gas}
As an example of an application of this framework, where multiple conserved charges are relevant, we consider a container of ideal gas, where the gas inside can also rotate. We will show that this setting satisfies the conditions of our approach, and use it to calculate the internal energy, angular momentum and entropy of the system.

\paragraph{System.}
We consider a cylinder filled with a monatomic ideal gas. We build the cylinder so that we can change its radius and height (expanding and compressing the gas). Furthermore, the cylinder together with an inner paddle can rotate and push the gas into rotating motion (\cref{fig:rot_res}). That way, we can perform energy- and angular-momentum-work on the gas. For simplicity, we assume that the gas in the cylinder rotates slowly, so that centrifugal forces do not affect the density profile of the gas, and that it rotates like a solid body. Here ``slowly'' means that the speed of the cylinder wall, and thus also of the gas at the cylinder wall, is small compared to the speed of sound in the gas. 

\paragraph{State space.} We call the system consisting of the cylinder filled with the rotating gas $G$ and parametrise its state space with the volume $V$, the pressure $P$, the moment of inertia $I$, and the absolute value of the angular velocity $\Omega$. We assume that the gas rotates only in the anticlockwise direction, and we use the convention that systems rotating in the clockwise direction have positive angular momentum.\footnote{This choice of direction is arbitrary. We discuss the case where the gas can rotate in both directions at the end of this section.}
A state of $G$ is then given by
\begin{equation*}
    \sigma = (P,V,\Omega,I) \in \mathbbm{R}_{>0}^4.
\end{equation*}
In our setting, the total amount of gas will be conserved by all processes. Therefore, we do not need to treat the number of moles of substance $n_G$ as a state variable or a conserved charge; instead, we treat it as a characteristic of the system. 

\paragraph{Equilibrium with heat reservoirs.} To be in equilibrium with the gas inside the cylinder, a heat reservoir should match both its energy-temperature and its angular-momentum-temperature. That is, the reservoir's temperatures $T^E, T^L$ should satisfy\footnote{\label{fn:angular_momentum_direction}%
Here it is important that the direction relative to which we count angular momentum is opposite to the direction of rotation of the reservoir. If this were not the case, then the angular-momentum-temperature would be negative and, thus, such a reservoir would not be completely passive.}
\begin{align*}
    P V = n_G R T^E, \qquad
    T^L = \frac{T^E}{\Omega}, 
\end{align*}
where, to simplify the notation in this section, we choose the temperature of the reference reservoirs such that the generalised Boltzmann constants of energy and angular momentum are $k_E = k_L = 1$. In particular, the rotational speed of the reservoir is equal to that at which the gas, paddle, and cylinder turn. 
These expressions for the equilibrium temperatures of reservoirs come from experimental evidence: one tries to apply non-trivial processes involving a system and a reservoir, and finds that they are only reversible for reservoirs whose temperature(s) match these expressions (\cref{def:operational_temperature}).  

\paragraph{Processes.} We consider the usual processes applied to the ideal gas, like expansion and compression of the cylinder, plus others that affect the rotational degrees of freedom, like spinning the gas with a paddle or changing the cylinder's proportions. We do not consider processes that inject or remove gas (thus changing $n_G$). We consider both adiabatic processes, i.e., processes that are local on the gas, and processes that exchange heat with a reservoir. For familiarity's sake, we will work already in the continuous extension of the state space and consider differential versions of all the processes in their quasi-static limit.\footnote{Note that the ideal rotating gas does not have simple thermal form, as the shape of the container captured by $I$ enters as a parameter that cannot be captured by $S, T^{E}, T^{L}$, but, as we will see, the internal angular momentum depends on it. We thus consider the rotating gas itself as a continuous model with the state space $\mathbbm{R}_{>0}^4$.} The important aspects of the processes considered here are summarised in \cref{tab:rotating_gas_processes}. The curves, work costs and reversibility of these processes are input to our framework, like the temperatures above. We discuss this in more detail in \cref{sec:magnetocaloric}.

\begin{figure}[tb!]
     \centering
         {\phantomsubcaption\label{fig:rotating-gas-processes-a}}
         {\phantomsubcaption\label{fig:rotating-gas-processes-b}}
         {\phantomsubcaption\label{fig:rotating-gas-processes-c}}
         {\phantomsubcaption\label{fig:rotating-gas-processes-d}}
         \includegraphics[width=\textwidth]{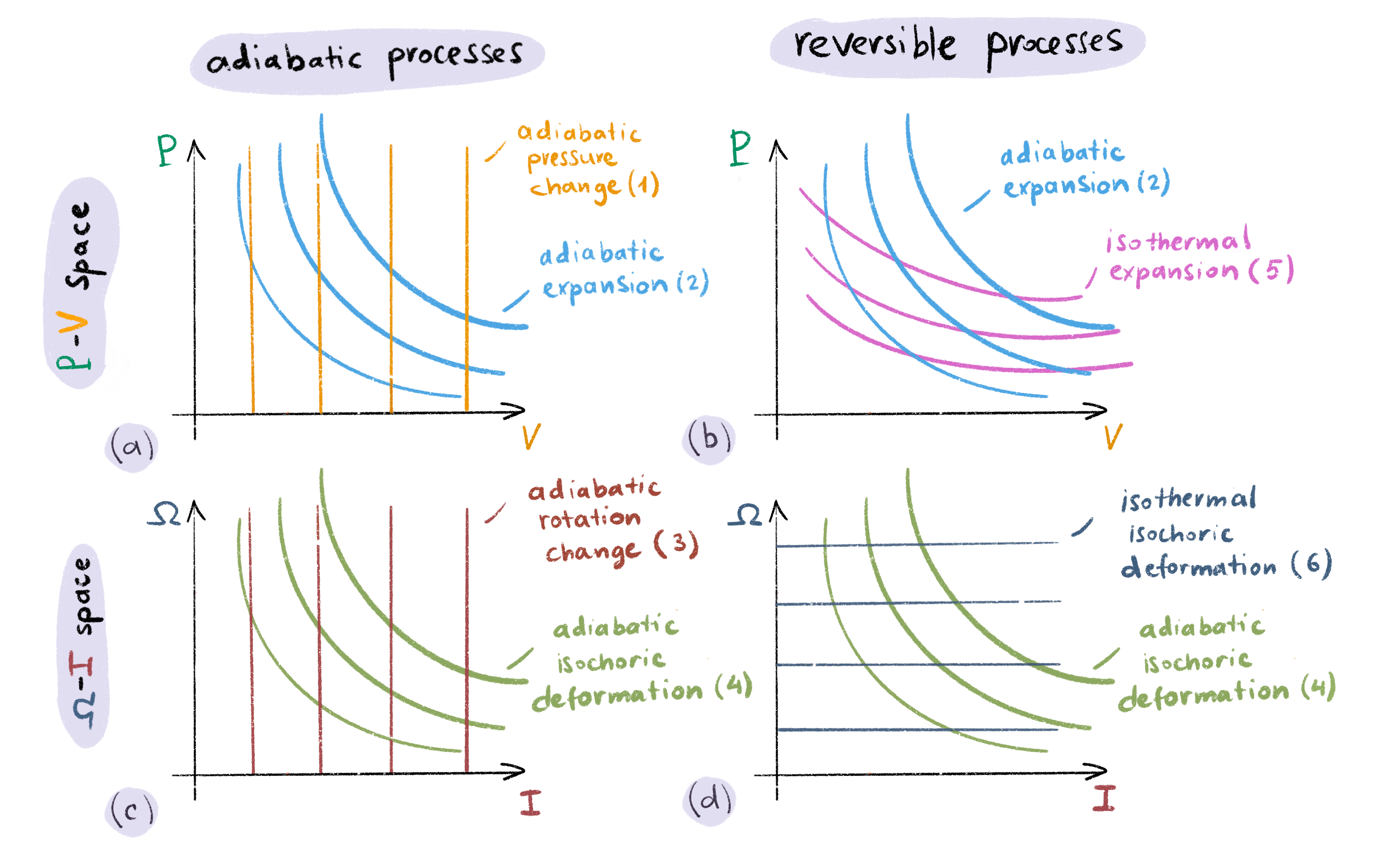}
        \caption[Exploring the state space of an ideal rotating gas]{\textbf{Processes that affect pressure and volume, and rotational speed and moment of inertia of an ideal rotating gas.} Curves of the processes on the $(P,V)$ and $(\Omega,I)$ planes of state space. Processes in (\subref{fig:rotating-gas-processes-a}) and (\subref{fig:rotating-gas-processes-b}) correspond to adiabatic and reversible processes, respectively, in the $(P,V)$ plane, and processes in (\subref{fig:rotating-gas-processes-c}) and (\subref{fig:rotating-gas-processes-d}) correspond to the same kinds of processes as in (\subref{fig:rotating-gas-processes-a}) and (\subref{fig:rotating-gas-processes-b}) but in the $(\Omega,I)$ plane. The more detailed descriptions of the processes can be found in the text, and the summary is provided in \cref{tab:rotating_gas_processes}.
        }
        \label{fig:rotating-gas-processes}
\end{figure}

\begin{table}[t]
    \centering
{ 
\renewcommand{\arraystretch}{1.2}
\rowcolors{1}{white}{lightorange}
\small
\makebox[\textwidth][c]{%
\begin{tabular} 
    {m{0.03\textwidth} 
    m{0.25\textwidth}
    m{0.06\textwidth}
    m{0.06\textwidth} 
    >{\centering} m{0.2\textwidth}  
    >{\centering} m{0.25\textwidth}  
    m{0.15\textwidth}} 
 \# & Process & Loc. \ & Rev. & Curve & Differential work & Conditions\\
 \bottomrule
        1 & Adiabatic \newline pressure change
        & Yes & No  
        &  $V=V_0$, $\Omega=\Omega_0$, $I=I_0$ 
        & $\delta W^{E}_1= \frac{3}{2} V\,\mathrm{d}P$, \newline $\delta W^{L}_1=0  $ 
        &$P\geq P_0$ \\ 
        2 & Adiabatic \newline expansion 
        & Yes & Yes 
        & $P V^{5/3} = P_0  V_0^{5/3}$, $\Omega=\Omega_0$, $I=I_0$ 
        & $\delta W^{E}_2= -P \, \mathrm{d}V$, \newline $\delta W^{L}_2=0  $ 
        &  \\ 
        3 & Adiabatic \newline rotation change
        & Yes & Yes
        & $P=P_0$, $V=V_0$, $I=I_0$
        & $\delta W^{E}_3= \Omega I \, \mathrm{d}\Omega$, \newline $\delta W^{L}_3= -I \, \mathrm{d}\Omega  $ 
        & \\
        4 & Adiabatic \newline isochoric deformation
        & Yes & Yes
        & $P=P_0$, $V=V_0$, $\Omega I = \Omega_0 I_0$
        & $\delta W^{E}_4= \Omega I \, \mathrm{d}\Omega + \frac{\Omega^2}2 \, \mathrm{d}I$, \newline $\delta W^{L}_4= 0  $ 
        & \\
        5 & Isothermal \newline expansion
        & No & Yes
        & $PV=P_0 V_0$, $\Omega=\Omega_0$, $I= I_0$
        & $\delta W^{E}_5= -P \, \mathrm{d}V $, \newline $\delta W^{L}_5= 0  $ 
        & reservoir at \newline $T^{E} = \frac{PV}{n_G R}$, \newline $T^{L} = \frac{T^{E}}{\Omega}$  \\
        6 & Isothermal \newline isochoric deformation
        & No & Yes
        & $P=P_0$, $V= V_0$, $\Omega=\Omega_0$
        & $\delta W^{E}_6= -\frac{\Omega^2}2 \, \mathrm{d}I $, \newline $\delta W^{L}_6= 0  $ 
        & reservoir at \newline $T^{E} = \frac{PV}{n_G R}$, \newline $T^{L} = \frac{T^{E}}{\Omega}$ \\
\bottomrule
\end{tabular}}%
\renewcommand{\arraystretch}{1}}
    \caption[Thermodynamic processes for the ideal rotating gas]{\textbf{Some thermodynamic processes for the ideal rotating gas.} These processes transform an initial state $(P_0, V_0, \Omega_0, I_0)$ to a final state  along the $(P,V,\Omega, I)$ curves described in the fourth column. The remaining columns indicate whether each process is local on the gas and whether it is reversible, its work costs, and the conditions on the states and heat reservoir(s) used. }
\label{tab:rotating_gas_processes}
\end{table}

\begin{enumerate}
\item  \textbf{Adiabatic  pressure change.} We slowly heat the gas by friction, increasing its pressure while keeping constant all other state variables. That is, this process transforms a state $(P_0, V_0, \Omega_0, I_0)$ to  $(P, V_0, \Omega_0, I_0)$, along the curve described by $V=V_0, \Omega=\Omega_0, I=I_0$, under the condition $P\geq P_0$ (\cref{fig:rotating-gas-processes-a}). 
 The differential energy- and angular-momentum-work applied during this process is given respectively by 
\begin{equation}
    \delta W^{E}_1 = \frac{3}{2}V\,\mathrm{d}P, \qquad \delta W^{L}_1 =0.
\label{process:ideal-1}
\end{equation}
Note that no angular-momentum-work is performed. This is an irreversible and quasi-static process local on the gas.

\item \textbf{Adiabatic expansion.} We slowly change the height of the cylinder, so that the gas inside it expands or compresses. That is, this process transforms a state $(P_0, V_0, \Omega_0, I_0)$ to  $(P, V, \Omega_0, I_0)$, along the curve described by $P V^{5/3}= P_0 V_0^{5/3}$, as the gas does not exchange any heat with the environment (\cref{fig:rotating-gas-processes-a,fig:rotating-gas-processes-b}). The differential work needed for this process is given by 
\begin{equation*}
    \delta W^{E}_2 = - P \, \mathrm{d}V, \qquad \delta W^{L}_2 = 0.
\end{equation*}
Again, no angular-momentum-work is done during this process. It is a reversible and quasi-static process local on the gas.

\item \textbf{Adiabatic rotation change.} We slowly change the rotational speed of the paddle and the cylinder, increasing or decreasing the angular momentum of the gas.  This process transforms the state $(P_0,V_0,\Omega_0,I_0)$ to  $(P_0,V_0,\Omega,I_0)$, along the curve described by $P=P_0, V=V_0, I=I_0$ (\cref{fig:rotating-gas-processes-c}).  The differential work needed for this process is given by\footnote{Recall that $\Omega$ is the rotational speed and that we assume the gas rotates anticlockwise whereas angular momentum is positive when a body rotates clockwise.} 
\begin{equation*}
    \delta W^{E}_3 = \Omega I \, \mathrm{d}\Omega, \qquad
    \delta W^{L}_3 =  -I \, \mathrm{d}\Omega.
\end{equation*}
This process is reversible, local on the gas and quasi-static.

\item \textbf{Adiabatic isochoric deformation.} We slowly deform the cylinder by increasing its radius while decreasing its height (or vice versa), so that the total volume remains constant. The initial state $(P_0, V_0, \Omega_0, I_0)$ is transformed to $(P_0, V_0, \Omega, I)$ along the curve $\Omega I = \Omega_0 I_0$, as the gas does not exchange any angular momentum with the environment (\cref{fig:rotating-gas-processes-c,fig:rotating-gas-processes-d}). 
The differential work needed for this process is given by 
\begin{equation*}
    \delta W^{E}_4 = \Omega I \, \mathrm{d}\Omega + \frac{\Omega^2}{2}\,\mathrm{d}I, \qquad  \delta W^{L}_4 = 0.
\end{equation*}
This process is reversible, local on the gas and quasi-static.

\item \textbf{Isothermal expansion.} We connect the cylinder to a heat reservoir in equilibrium with the gas, and slowly expand or compress the gas by changing the cylinder height. Unlike in the adiabatic expansion process, here equilibrium with the reservoir ensures that the product $PV$ is preserved. That is, the initial state $(P_0, V_0, \Omega_0, I_0)$ is transformed to $(P, V, \Omega_0, I_0)$ along the curve $PV = P_0 V_0$ (\cref{fig:rotating-gas-processes-b}). The differential work done by this process is given by
\begin{equation*}
    \delta W^{E}_5 = - P \, \mathrm{d}V, \qquad
    \delta W^{L}_5 = 0.
\end{equation*}
This is a reversible, quasi-static process, which is not local on the gas. 

\item \textbf{Isothermal isochoric deformation.}  We connect the system to an energy and angular momentum reservoir in equilibrium with the gas, and then we deform the cylinder by increasing its radius and decreasing the height (or vice versa), such that its volume stays constant. Unlike in the adiabatic isochoric deformation process, equilibrium with the reservoir ensures that $\Omega$ stays constant and only $I$ can change (\cref{fig:rotating-gas-processes-d}). That is, the initial state  $(P_0, V_0, \Omega_0, I_0)$ is transformed to $(P_0, V_0, \Omega_0, I)$.  The differential work cost of the process is given by
\begin{equation*}
    \delta W^{E}_6 = -\frac{\Omega^2}{2} \, \mathrm{d}I, \qquad
    \delta W^{L}_6 =0.
\end{equation*}
This is a reversible, quasi-static process, which is not local on the gas. 
\end{enumerate}

\paragraph{Exploring the state space through processes local on the gas.}
This model for an ideal rotating gas as a thermodynamic system satisfies the local connectivity condition for processes (\cref{pos:processes}), as we are able to connect any two states $\blue{\sigma_0}$ and $\green{\sigma_f}$ through processes local on the gas, and the total work cost of these is a function of the endpoint states (condition~\ref{pos:work:path} of \cref{pos:work}). Finding this connection will allow us to compute the internal charges (energy and angular momentum) of any state in the system. We can implement this by concatenating the first four processes. 
Let, without loss of generality, 
\begin{align*}
    \blue{\sigma_0} = (\blue{P_0, V_0, \Omega_0, I_0}), 
    \qquad
    \green{\sigma_f} = (\green{P_f, V_f, \Omega_f, I_f}), 
    \qquad 
    \blue{ P_0 V_0^{5/3}} \leq \green{P_f V_f^{5/3}}.
\end{align*}
Then we perform the four-step adiabatic quasi-static process\footnote{We hope that the colours help the reader keep track of the intermediate states. Burn a candle for the author who typed them, may she rest from \LaTeX\ macros.}
\begin{align*}
    &(\blue{P_0, V_0, \Omega_0, I_0}) \\*
    &\qquad\quad \Big\downarrow \ \text{adiabatic expansion} \\*
    &(\orange{P'}, \green{V_f}, \blue{\Omega_0, I_0}), 
    \quad \text{such that }
    \blue{P_0 V_0^{5/3}} 
    = \orange{P'} \green{V_f^{5/3}} \quad (\text{curve }\lambda_2),\\
    &\qquad\quad \Big\downarrow \ \text{adiabatic pressure change} \\*
    &(\green{P_f, V_f}, \blue{\Omega_0, I_0}),\\
    &\qquad\quad \Big\downarrow \ \text{adiabatic rotation change} \\*
    &(\green{P_f, V_f}, \orange{\Omega'}, \blue{I_0}), 
    \quad \text{such that } 
    \orange{\Omega'} \blue{I_0} = \green{\Omega_f I_f}
    \quad (\text{curve }\lambda_4),\\
    &\qquad\quad \Big\downarrow \ \text{adiabatic isochoric deformation} \\*
    &(\green{P_f, V_f, \Omega_f, I_f}).
\end{align*}
The total work costs of this process are given by the sums
\begin{align*}
    W^L 
    &= W^L_{2} + W^L_1 + W^L_3 + W^L_4 \\
    &= 0 + 0 - \int_{\blue{\Omega_0}}^{\orange{\Omega'}} \blue{I_0} \, \mathrm{d}\Omega +0 \\
    &= -\blue{I_0} (\orange{\Omega'} - \blue{\Omega_0}) 
    =-\blue{I_0} \left( \frac{\green{\Omega_f I_f}}{\blue{I_0}} - \blue{\Omega_0}\right) 
    = \blue{\Omega_0 I_0} -\green{\Omega_f I_f},
\end{align*}
and
\begin{align*}
    W^E 
    &= W^E_{2} + W^E_1 + W^E_3 + W^E_4 \\
    &=\int_{\lambda_2} -P \, \mathrm{d}V 
    +\int_{\orange{P'}}^{\green{P_f} } \frac 32 \green{V_f} \, \mathrm{d}P 
    +\int_{\blue{\Omega_0}}^{\orange{\Omega'}} \Omega \blue{I_0}\, \mathrm{d} \Omega  
    + \int_{\lambda_4} \left(\Omega I\,  \mathrm{d}\Omega + \frac{\Omega^2}2 \, \mathrm{d} I \right) \\
    &= \frac32  \blue{P_0 V_0^{5/3}} (\green{V_f^{-2/3}} - \blue{V_0^{-2/3}})
    + \frac32 \green{V_f} (\green{P_f}-\orange{P'})
    + \frac12 \blue{I_0} (\orange{\Omega'^2}-\blue{\Omega_0^2})
    + \frac12 \orange{\Omega'} \blue{I_0} (\green{\Omega_f} - \orange{\Omega'}) \\
    &= \frac32  \blue{P_0 V_0^{5/3}} (\green{V_f^{-2/3}} - \blue{V_0^{-2/3}})
    + \frac32 \green{V_f} \left(\green{P_f}- \blue{P_0} \frac{\blue{V_0^{5/3}}}{\green{V_f^{5/3}}}\right) \\*
    &\qquad + \frac12 \blue{I_0} \left(\frac{(\green{\Omega_f I_f})^2}{\blue{I_0^2}} -\blue{\Omega_0^2}\right)
    + \frac12 \green{\Omega_f I_f} \left(\green{\Omega_f} - \frac{\green{\Omega_f I_f}}{\blue{I_0}}\right) \\
    &= \left( \frac 32 \green{P_f V_f} + \frac12 \green{\Omega_f^2 I_f} \right) - 
    \left( \frac32 \blue{P_0 V_0} + \frac12  \blue{\Omega_0^2 I_0} \right).
\end{align*}

\paragraph{Internal energy and internal angular momentum.} From the calculation above we can write the internal charges of an arbitrary state $\sigma = (P,V, \Omega, I)$, up to the additive constants $U^{L}_{0}$ and $U^{E}_{0}$, as
\begin{align*}
    U^L (\sigma) = - I \Omega +  U^{L}_0, 
    \qquad
    U^E (\sigma) = \frac 32 P V + \frac{1}{2} \Omega^2 I + U^{E}_0.
\end{align*}
The internal angular momentum is consistent with the classical mechanics calculation for the angular momentum of a rotating solid body.
The internal energy is simply the sum of the internal energy of an ideal gas and that of a solid body in rotation.

\paragraph{Exploring the state space through reversible processes.} In order to compute the entropy of an arbitrary state, we first have to show that the system $G$ is thermally reversible, that is, that we can connect any two states through reversible processes acting only on the system and heat reservoirs (\cref{def:motile_theory}). Taking the same initial state $\blue{\sigma_0}$ and final state $\green{\sigma_f}$ as before, we concatenate four reversible processes to obtain the desired state transformation,
\begin{align*}
    &(\blue{P_0, V_0, \Omega_0, I_0}) \\*
    &\qquad\quad \Big\downarrow \ \text{adiabatic rotation change} \\*
    &(\blue{P_0, V_0}, \orange{\Omega'}, \blue{I_0}), 
    \quad \text{such that } 
    \orange{\Omega'} \blue{I_0} = \green{\Omega_f I_f}
    \quad (\text{curve }\lambda_4),\\
    &\qquad\quad \Big\downarrow \ \text{adiabatic isochoric deformation} \\*
    &(\blue{P_0, V_0}, \green{\Omega_f, I_f}), \\
    &\qquad\quad \Big\downarrow \ \text{adiabatic expansion} \\*
    &(\orange{P', V'}, \green{\Omega_f, I_f}), 
    \quad \text{such that } \begin{cases}
        \blue{P_0 V_0^{5/3}} 
    = \orange{P' V'^{5/3}} \quad &(\text{curve }\lambda_2) \\
    \orange{P' V'} 
    = \green{P_f V_f} 
    \quad &(\text{curve }\lambda_5)
    \end{cases}, \\
    &\qquad\quad \Big\downarrow \ \text{isothermal expansion} \\*
    &(\green{P_f, V_f}, \green{\Omega_f, I_f}). 
\end{align*}
Note that the last step involves a heat reservoir in equilibrium with the final state. 

\paragraph{Entropy.} Looking at the composed process above, there is no entropy change in the first three steps, since they are reversible and do not exchange heat with external systems. The total entropy change can be calculated following \cref{thm:entropy_traditional} as the entropy change through the last process, isothermal expansion, which concerns only the non-rotational degrees of freedom, $P$ and $V$, so that no angular-momentum-heat flows in this step. A calculation for the entropy difference in that step can be found in~\cite{thermo_thesis}. For completeness, we include it here. Note that for the last step of isothermal expansion, the reservoir is in equilibrium with the system, that is, $ n_G R T^E=\green{P_fV_f}=\orange {P'V'}$. We have
\begin{align*}
    \Delta S 
    &= \int_{(\blue{P_0, V_0, \Omega_0, I_0}) }^{(\green{P_f, V_f}, \green{\Omega_f, I_f})} \mathrm{d} S
    =  \int_{(\blue{P_0, V_0, \Omega_0, I_0}) }^{(\green{P_f, V_f}, \green{\Omega_f, I_f})}\frac{\delta Q^{E}}{T^E} 
    = \int_{(\orange{P', V'}, \green{\Omega_f, I_f})}^{(\green{P_f, V_f}, \green{\Omega_f, I_f})}  \frac{\delta Q^{E}}{T^E} \\
    &= \int_{(\orange{P', V'}, \green{\Omega_f, I_f})}^{(\green{P_f, V_f}, \green{\Omega_f, I_f})}  \frac{\mathrm{d}U^{E}}{T^E} +  \int_{(\orange{P', V'}, \green{\Omega_f, I_f})}^{(\green{P_f, V_f}, \green{\Omega_f, I_f})}  \frac{ P \, \mathrm{d}V }{T^E} \\
    &= \frac{1}{T^E} \left( \frac 32 \green{P_f V_f} + \frac12 \green{\Omega_f^2 I_f} - \frac 32 \orange{P'  V'} - \frac12 \green{\Omega_f^2 I_f} \right) 
    +  \int_{(\orange{P', V'}, \green{\Omega_f, I_f})}^{(\green{P_f, V_f}, \green{\Omega_f, I_f})}  \frac{ P \, \mathrm{d}V }{T^E} \\
    &= 0
    +  \int_{(\orange{P', V'}, \green{\Omega_f, I_f})}^{(\green{P_f, V_f}, \green{\Omega_f, I_f})}  \frac{ \green{ P_f V_f} \, \mathrm{d}V }{V T^E}  \qquad{(\text{because }\,  PV = \green{P_fV_f} \ \text{along } \lambda_5)} \\
    &= \frac{\green{P_f V_f}}{T^E} \ln \left(\frac{\green{V_f}}{\orange{V'}}\right) \\
    &= n_G R \left( \ln \green{V_f} - \ln \orange{V'}     \right) . 
\end{align*}
Now we use the relations for curves $\lambda_2$ and $\lambda_5$ to relate $\ln \orange{V'}$ back to known variables of our initial and final states, as
\begin{align*}
     \blue{P_0 V_0^{5/3}} 
     &= \orange{P' V'^{5/3}} 
     = \green{P_f V_f}  \orange{V'^{2/3}} \\
     \iff \quad 
     \orange {V'^{2/3}} 
     &= \frac{\blue {P_0}}{\green{P_f}} \frac{\blue{V_0^{5/3}}}{\green{V_f}} \\
     \iff \quad
     \frac 23 \ln \orange{V'} &= \ln \left( \frac{\blue {P_0}}{\green{P_f}} \right) + \frac 53 \ln \blue{V_0} - \ln \green{V_f} \\
     \iff \quad
     \ln \orange{V'} &= \frac32 \ln \left( \frac{\blue {P_0}}{\green{P_f}} \right) + \frac 52 \ln \blue{V_0} - \frac 32\ln \green{V_f} .
\end{align*}
Plugging this back into the calculation for the entropy, we obtain the familiar formula for ideal gases,  
\begin{align*}
    \Delta S 
    &=  n_G R \left(\frac52  \ln \left( \frac{\green{V_f}}{\blue{V_0}}\right)  +  \frac32 \ln \left( \frac{\green{P_f}}{\blue {P_0}} \right)      \right).
\end{align*}
Then the entropy of an arbitrary state $\sigma=(P, V,\Omega, I)$ is, up to the additive constant $S_0$, given by
\begin{align*}
    S(\sigma) &= \frac{n_G R}{2} \left( 5 \ln V + 3 \ln P\right) +  S_0. 
\end{align*}

\paragraph{Instructive example of entropy change with multiple conserved charges.}
As seen above, the entropy is independent of $I$ and $\Omega$. However, the sixth process (isothermal isochoric deformation) allows us to change $I$ and only $I$ reversibly while being non-trivially in contact with a reservoir. How could this be? When we just consider energy thermodynamics, reversibly exchanging heat with a reservoir inevitably changes the entropy of the system. However, when multiple charges are considered, this no longer needs to be the case, as we sum the heat exchange over the different charges. Therefore, the entropy contribution of the heat flow of one charge can cancel out the contribution of another charge. This situation occurs during the sixth process. The energy-heat flow during this process is given by
\begin{equation*}
    \delta Q^{E} = \mathrm{d}U^{E} - \delta W^E = \Omega^2 \, \mathrm{d}I,
\end{equation*}
while the angular-momentum-heat flow is given by 
\begin{equation*}
    \delta Q^{L} = \mathrm{d}U^L - \delta W^L = -\Omega \, \mathrm{d}I.
\end{equation*}
Recall that the angular-momentum-temperature is $T^E/\Omega$.
This means the  total entropy change during this process is given by 
\begin{equation*}
    \mathrm{d}S = \frac{\Omega^2 \, \mathrm{d}I}{T^E} - \frac{\Omega \, \mathrm{d}I}{\frac{T^E}{\Omega}} = 0.
\end{equation*}
In this example, we see explicitly that the contribution to the entropy of the angular-momentum-heat flow cancels the contribution to the entropy of the energy-heat flow, such that the total entropy change is zero, in agreement with our calculation of the entropy.\footnote{If we were to only consider energy as a conserved charge, then it seems like entropy would change by a non-zero amount.  Why does this not lead to problems in the usual thermodynamics with only one conserved charge? To avoid a blatant contradiction, the energy that the gas exchanges with the reservoir during the sixth process is accounted for as work and not as heat: the reservoir exerts a torque on the gas, so this energy is of mechanical nature. Therefore, no heat flows during this process, and the entropy of the gas does not change. However, this approach requires a problematic distinction between work and heat in the energy flowing from a reservoir into a system. In particular, this distinction requires a new definition of a heat reservoir that allows it to perform work on other systems.}

\paragraph{Rotation in both directions.}
\afterpage{%
\begin{figure}[t!]
    \centering
    \begin{subfigure}[t]{0.485\textwidth}
        \centering
        \raisebox{0.138\textwidth}{\includegraphics[width=\textwidth]{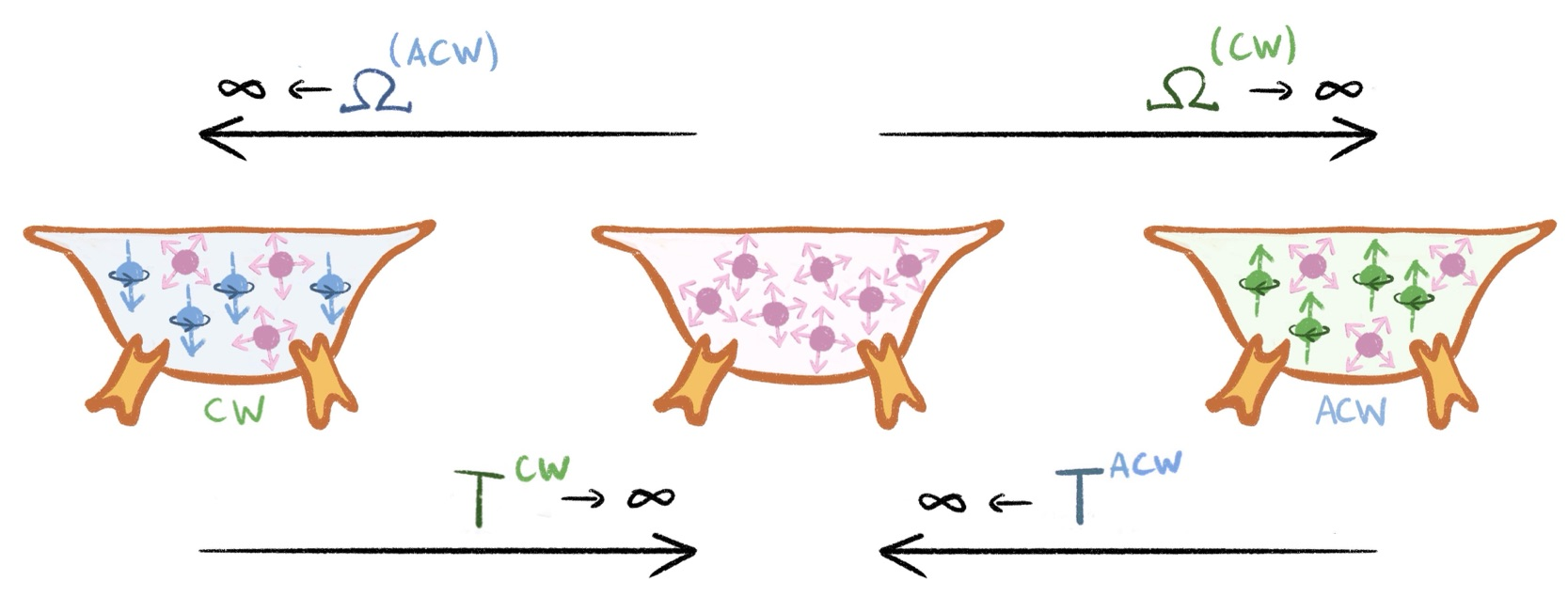}}
        \caption{\textbf{Reservoirs for clockwise and anticlockwise angular momentum.}}
        \label{fig:micro_rotate_reservoirs}
    \end{subfigure}
    \hfill
    \begin{subfigure}[t]{0.485\textwidth}
        \centering
        \includegraphics[width=\textwidth]{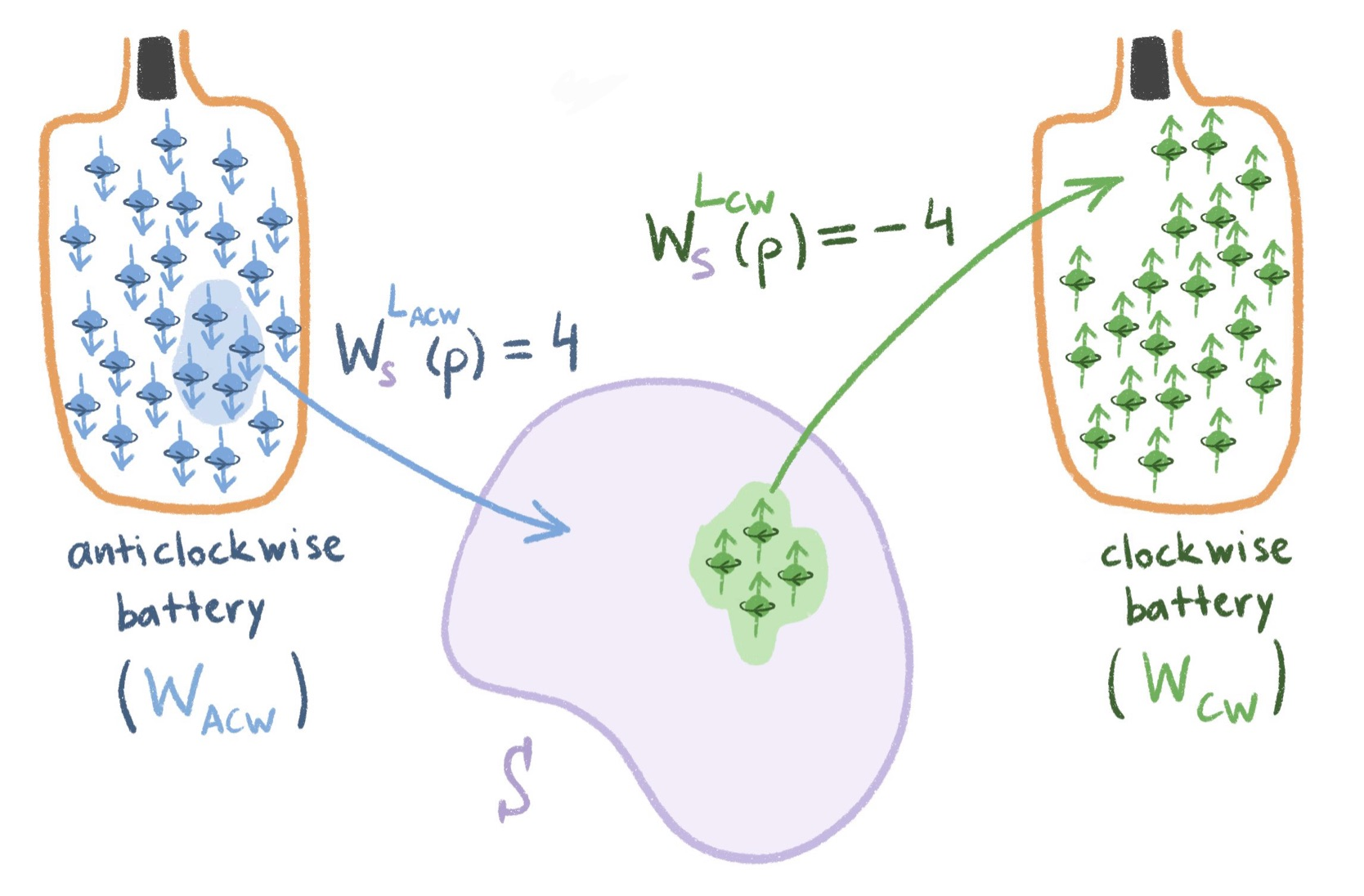}
        \caption{\textbf{Clockwise and anticlockwise work.}}
        \label{fig:micro_rotate_batteries}
    \end{subfigure}
    \caption[Angular momentum with two directions of rotation]{\textbf{Angular momentum with two directions of rotation.} The figure considers a microscopic model of a theory where systems can rotate in both directions: a system contains spin particles which rotate clockwise (arrow up, green) or anticlockwise (arrow down, blue),\protect\footnotemark{} or whose direction of rotation is unknown (broken spin, pink). On the right part of panel~(\subref{fig:micro_rotate_reservoirs}), we model a reservoir for anticlockwise angular momentum as a collection of spins rotating clockwise and broken spins, but only the proportion of broken ones is known, not which ones, and similarly for a reservoir for clockwise angular momentum. Because of this, it is not possible to extract these spins as work from the reservoir, but spins rotating anticlockwise can be dumped as work into the reservoir. A dumped spin and a spin rotating clockwise then form two broken spins, as it is no longer known in which direction they rotate. In this model, the temperature of an angular momentum reservoir is inversely proportional to its rotational speed. This can be understood as follows: the higher the temperature, the higher the proportion of spins which are broken, and thus the lower the total rotational speed. When the reservoir does not rotate, then no direction is preferred: the direction of rotation for all spins is unknown, and the rotation of the individual spins cancels out on average. In panel~(\subref{fig:micro_rotate_batteries}), the process $p \in \mathcal{P}$ changes the direction of four clockwise spins in the system $S$ to anticlockwise. It does so by replacing the clockwise spins with anticlockwise ones. The $L_{\mathrm{CW}}$-work (or $L_{\mathrm{ACW}}$-work) is then the number of clockwise (or anticlockwise) rotating spins that the user spends when performing the process. For this process, $\W{L_{\mathrm{ACW}}}{S}{p} = 4$ and $\W{L_{\mathrm{CW}}}{S}{p} = -4$. Note that on the batteries $W_{\mathrm{ACW}}$ and $W_{\mathrm{CW}}$ the work costs of the two charges are not functionally dependent: $\W{L_{\mathrm{ACW}}}{W_{\mathrm{ACW}}}{p} = -\W{L_{\mathrm{CW}}}{W_{\mathrm{CW}}}{p} = -4$, whereas $\W{L_{\mathrm{ACW}}}{W_{\mathrm{CW}}}{p} = \W{L_{\mathrm{CW}}}{W_{\mathrm{ACW}}}{p} = 0$.}
    \label{fig:micro_rotate}
\end{figure}
\footnotetext{Note that this convention is opposite to the usual right-hand rule.}%
}
So far, we have only considered rotation of systems and reservoirs in one direction, namely anticlockwise, and systems rotating in the anticlockwise direction have negative angular momentum. Treating systems and reservoirs rotating in both directions is not naively possible with just a single conserved charge: a reservoir that rotates in the clockwise direction can provide an arbitrary amount of (positive) angular momentum as work, violating complete passivity of the reservoir, i.e., that no work can be extracted from a reservoir and catalysts alone. Such a reservoir would be completely passive if we used the convention that systems rotating anticlockwise have positive angular momentum, but then reservoirs rotating in the anticlockwise direction would not be completely passive. 

One way to solve this conundrum is to consider two conserved charges: clockwise angular momentum $L_{\mathrm{CW}}$ and anticlockwise angular momentum $L_{\mathrm{ACW}}$. Of these two conserved charges, we have, so far, only considered $L_{\mathrm{CW}}$, and not $L_{\mathrm{ACW}}$, because we have counted rotation in the anticlockwise direction as negative. We illustrate this in \cref{fig:micro_rotate} for a microscopic model, inspired by spin reservoirs considered in the literature~\cite{Vaccaro_2011,Wright_2018,Croucher_2021}, in which systems consist of spins rotating either clockwise or anticlockwise. An important consequence of considering both clockwise and anticlockwise angular momentum is that there must be processes~$p$ and systems $S$ where $\W{L_{\mathrm{CW}}}{S}{p} \neq -\W{L_{\mathrm{ACW}}}{S}{p}$, contrary to the naive expectation that the two sides are equal because anticlockwise angular momentum is just clockwise angular momentum with the opposite sign. The reason is that the definitions of reservoirs and batteries require processes that only exchange one charge. The charges $L_{\mathrm{CW}}$ and $L_{\mathrm{ACW}}$ must also be conserved separately; in particular, they cannot cancel each other. To see why this is the case, suppose we have two rotating gases that are equal in all aspects except that one rotates clockwise and the other anticlockwise. Then this system has non-zero internal $L_{\mathrm{CW}}$- and $L_{\mathrm{ACW}}$-charge, even though the total angular momentum of this system is zero. This system is not equivalent to a non-rotating gas, which also has zero total angular momentum: bringing the gas that rotates anticlockwise to rest costs $L_{\mathrm{CW}}$-work, and bringing the other one to rest costs $L_{\mathrm{ACW}}$-work. 

\paragraph{Conclusion.} The ideal rotating gas is the most straightforward application of our framework to an example with multiple conserved charges. We have derived its internal energy and angular momentum as well as its entropy. Considering multiple conserved charges is crucial for this example: while the entropy only depends on the volume and pressure of the ideal gas, we saw that considering only energy-heat flow with a reservoir, while ignoring the angular-momentum-heat flow, would lead to inconsistencies.

\newpage
\section{Application to magnetocaloric materials}
\label{sec:magnetocaloric}
The magnetocaloric effect is a phenomenon where a paramagnetic material exhibits a temperature change when an external magnetic field is applied~\cite{Weiss_1917,Debye_1926,Giauque_1927,Pecharsky_1999,RomeroGomez_2013}. This can be exploited to generate work using magnetic fields, in a range of techniques called \emph{magnetocaloric energy conversion}. To this end, researchers subject a paramagnet to cyclic processes analogous to thermodynamic cycles like Carnot or Stirling cycles, but using varying magnetic fields in lieu of gas compression or expansion. Another point of connection with traditional ``ideal gas'' thermodynamics is that a microscopic description of the materials is not necessary for an analysis of the work yield and costs of the processes. In this section, we apply our operational framework to obtain a precise thermodynamic picture of these processes. As a reference for the materials' properties and some of the processes commonly used, we follow the review book \emph{Magnetocaloric Energy Conversion: From Theory to Applications}~\cite{Kitanovski_2015}.

\paragraph{Systems and state space.} We consider magnetic materials, usually solid and with constant mass, characterised by states of the form
\begin{align*}
    \sigma = (v,P,M,H),
\end{align*}
where $v$ and $M$ are the volume and magnetisation per unit of mass, $P$ is the pressure, and $H$ is the magnetic field. In practice, we will only need the pair
\begin{align*}
    \sigma = (M,H) \in \mathbbm{R}_{>0}^2,
\end{align*}
because the processes we explore do not change the other two parameters.
In the ranges of $H$ and $M$ for which the processes are described, we assume that the material is in a \emph{paramagnetic regime}. 

\paragraph{Conserved charges.} Energy is a conserved charge. In some settings, we could consider total magnetisation as a conserved charge, but in practical treatments, it is not considered so. This could be for one of two reasons: either it is proportional to energy and therefore redundant, or the user has free access to sources of magnetisation, and therefore it is not worth accounting for it. In this case, it is the latter: magnetisation is induced by an external field, and we do not keep track of this source. This is similar to how volume is treated for the ideal gas. In a setting where magnetisation is a limited resource, one would need to keep track of it. For familiarity, we will use~$W$ and $T$ to denote energy-work and energy-temperature.

\paragraph{Equilibrium with heat reservoirs.} In the following, we make use of Curie's law, the equation of state for an ideal paramagnet,
\begin{align*}
    M = \alpha \frac{H}{T},
\end{align*}
where $\alpha$ is a constant which depends on the properties of the material, and $T$ is a parameter that, as in the example of the ideal rotating gas, is determined experimentally: only when the reservoir has this temperature are there non-trivial reversible processes with the magnetic material and the reservoir. Thus, this temperature corresponds to the operational temperature defined in \cref{def:operational_temperature}. To simplify the notation in this section, we choose the temperature of the reference reservoir such that the generalised Boltzmann constant (\cref{def:generalized_boltzmann}) of energy $k_E$ is $k_E = 1$.

\begin{table}[t]
    \centering
{ 
\renewcommand{\arraystretch}{1.2}
\rowcolors{1}{white}{lightorange}
\small
\makebox[\textwidth][c]{%
\begin{tabular} 
    {m{0.03\textwidth} 
    m{0.2\textwidth}
    m{0.06\textwidth}
    m{0.06\textwidth} 
    >{\centering} m{0.18\textwidth}  m{0.27\textwidth}  
    m{0.2\textwidth}} 
 \# & Process & Loc. \ & Rev. & Curve & Differential work & Conditions\\
 \bottomrule
        1 & Isofield \newline magnetisation
        & No & Yes
        &  $H=H_0$ 
        & $\delta W_1= H_0 \,\mathrm{d}M$ 
        & each reservoir at \newline $T_i = \alpha \frac {H_0} {M_i}$ \\ 
        2 & Adiabatic \newline magnetisation
        & Yes & Yes 
        & \green{(const.~entropy)} $e^\frac{M^2-M_0^2}{2\alpha c_M} =  \frac{H M_0}{H_0 M}$  
        & $\delta W_2=\frac{M H_0}{M_0} \,  e^{\frac{M^2-M_0^2}{2 \alpha c_M}}\, \mathrm{d}M$ 
        &  \\ 
        3 & Isothermal \newline magnetisation
        & No & Yes
        & \green{(const.~temp.)} $\frac{M}{H}=\frac{M_0}{H_0}$  
        & $ \delta W_3= \frac {M H_0} {M_0} \,\mathrm{d}M$ 
        & reservoir at \newline $T=\alpha  \frac {H_0} {M_0}$\\
        4 & Isomagnetic \newline thermalisation 
        & No & No 
        & $M=M_0$ 
        & $\delta W_4=0$
        & reservoir at \newline $T= \alpha \frac {H_1} {M_0}$\\
        5 & Isomagnetic \newline field tuning
        & Yes  & No 
        & $M=M_0$
        & $\delta W_5 =\frac {c_M \alpha}M\,\mathrm{d}H$ 
        & $H\geq H_0$ \\
\bottomrule
\end{tabular}}%
\renewcommand{\arraystretch}{1}}
    \caption[{Thermodynamic processes for magnetocaloric materials.}]{\textbf{Some thermodynamic processes for magnetocaloric materials.}  These processes transform an initial state $(M_0, H_0)$ to a final state  along the $(M,H)$ curves described in the fourth column. The remaining columns indicate whether each process is local on the magnetic material and whether it is reversible, its work cost, and the conditions on the states and heat reservoir(s) used. In particular, the first process is reversible if it is implemented in the quasi-static limit of infinitely many steps. Each step $i$ starts at $(M_{i-1},H_{0})$, keeps the field at $H_0$ and uses a reservoir at the Curie-law temperature of the desired final state $(M_i, H_0)$ of that step. In the fourth process, the state converges to the state $(M_0,H_1)$ with the Curie-law temperature of the reservoir chosen.}
\label{tab:magnetocaloric_processes}
\end{table}

\paragraph{Processes.} In the case of the ideal gas in a cylinder with a piston, we could write the work of reversible processes as $\delta W = - P\, \mathrm{d}V$. Similarly, reversible processes on magnetocaloric materials will satisfy $\delta W= H\, \mathrm{d}M$~\cite[Eq.~(1.2)]{Kitanovski_2015}.\footnote{Note that~\cite{Kitanovski_2015} uses the convention that work is positive when the system performs it, that is, when one receives energy from the system. This is the opposite convention to ours. Furthermore, we have absorbed the vacuum permeability $\mu_0$ into the definition of $H$.} 
We follow standard treatments of magnetocalorics, which already consider a continuous extension of the state space within the parameter range of these materials. In particular, we will follow the processes introduced in the first chapter of the book~\cite{Kitanovski_2015}. The processes introduced in the following are summarised in \cref{tab:magnetocaloric_processes}.

\begin{enumerate}

\item \textbf{Isofield magnetisation.} This is a process which exchanges heat with a reservoir and transforms a state $(M_0,H_0)$ along the curve of constant magnetic field, $H=H_0$. It is implemented in thermal contact with a heat reservoir in equilibrium with the final state ($T= \alpha \frac {H_0} {M_1} $)~\cite[line b--c in Fig.~1.5, Eq.~(1.39)]{Kitanovski_2015}. If we concatenate a process from many small such steps, each using a different reservoir, then in the limit of infinitely many steps the process becomes reversible and the differential energy-work is given by 
\begin{align*}
    \delta W_1 = H\, \mathrm{d}M  = H_0 \, \mathrm{d}M. 
\end{align*}

\item \textbf{Adiabatic magnetisation.} This is a reversible process, local on the magnetic material, that transforms a state $(M_0,H_0)$ along the curve
\begin{align*}
    M^2-M_0^2 = 2\alpha c_M \ln\frac{H M_0}{H_0 M},
\end{align*}
where $c_M$ is a constant of the material (which we will see is a heat capacity)~\cite[line a--b in Fig.~1.5]{Kitanovski_2015}. We will see that this corresponds to a curve of constant entropy.\footnote{The ``usual'' derivation follows from $\delta Q=0$ for an adiabatic process: then $\mathrm{d}U = \delta W$, that is, $c_M \, \mathrm{d}T = H\,\mathrm{d}M = \frac{T}{\alpha} M \, \mathrm{d}M$.} The differential energy-work is given by
\begin{align*}
    \delta W_2 =  H\,\mathrm{d}M  =  M \frac{H_0}{M_0} \,  e^{\frac{M^2-M_0^2}{2 \alpha c_M}}\, \mathrm{d}M.
\end{align*}

\item \textbf{Isothermal magnetisation.} This is a reversible process which exchanges heat with a reservoir and transforms a state $(M_0,H_0)$  along the curve of constant Curie-law temperature, that is, $\frac{M}{H}=\frac{M_0}{H_0}$~\cite[line b--c in Fig.~1.6, Eq.~(1.42)]{Kitanovski_2015}. The process is implemented in thermal contact with a reservoir at that temperature, $T= \alpha \frac{H_0} {M_0} $,  and the differential energy-work is given by 
\begin{align*} 
    \delta W_3= H\,\mathrm{d}M = \frac{H_0}{M_0} M  \,\mathrm{d}M .
\end{align*}

\item \textbf{Isomagnetic thermalisation.} We thermalise the system with a reservoir at temperature $T$ to change the magnetic field towards $H_1 = \frac{M_0 T}{\alpha}$, along the curve of constant magnetisation $M=M_0$. This process is irreversible, not local on the magnetic material, and free, i.e., $\delta W_4 = 0$. In practice, this is a hard process to implement, as it requires very precise control of the environment~\cite[line a--b in Fig.~1.8]{Kitanovski_2015}. 

\item \textbf{Isomagnetic field tuning.} This is a new process that we propose, in analogy with an irreversible process local on the ideal gas: heating up the gas container by friction or with a resistor like in a kettle (that is, by applying work, as opposed to using a heat reservoir), described in \cref{sec:rotating-gas}, \cref{process:ideal-1}. 
This process transforms a state $(M_0,H_0)$  along the curve $M=M_0$, under the condition $H\geq H_0$; the process becomes irreversible if the inequality is strict. Analogously to the kettle, we heat the material by applying work while its magnetisation is kept constant, so that the field rises.\footnote {How to keep the magnetisation constant is a question for our experimentalist colleagues.} We suggest that the differential energy-work needed to implement it is
\begin{align*}
    \delta W_5 = \frac{c_M\,\alpha}{M}\,\mathrm{d}H.
\end{align*}
We hypothesise that this process would have the work cost we propose above, because it allows us to compute the energy of the material in a way consistent with experimental observations. However, it would be up to the experts in the field to test our prediction, either through experimental implementation of the process or through calculations within the theory for the behaviour of molecules within the material.
\end{enumerate}

\paragraph{Assumptions \emph{vs} derivations.}
It is now a good moment to use this example to comment on how our framework needs to be applied to a concrete system. 
In particular, we comment on the assumptions or inputs that are required from other considerations. 
Above we described five families of processes, by their differential work cost, their path in state space, the systems they act on and whether there is a reverse process. 
This information needs to be provided to our thermodynamic framework and cannot be derived from it. 
This input can come from multiple different sources: theoretical calculations in a different theory, for example, a microscopic model, or experiment. 
In this case, the source is a mix of experiments and the analogy with the ideal gas. 
Once a set of processes and their properties are found, we need to check that they satisfy the requirements of thermodynamic processes. 
For example, we need to check that any two points in state space are connected by an undirected path of processes local on the magnetic material. In the standard set of processes considered for magnetocalorics, this is not the case; that is why we had to add the additional process of isomagnetic field tuning to meet this condition. In~\cite{Kitanovski_2015}, the authors get around this problem by instead postulating the internal energy of a magnetocaloric system. 

\begin{figure}
    \centering
    \includegraphics[scale=0.19]{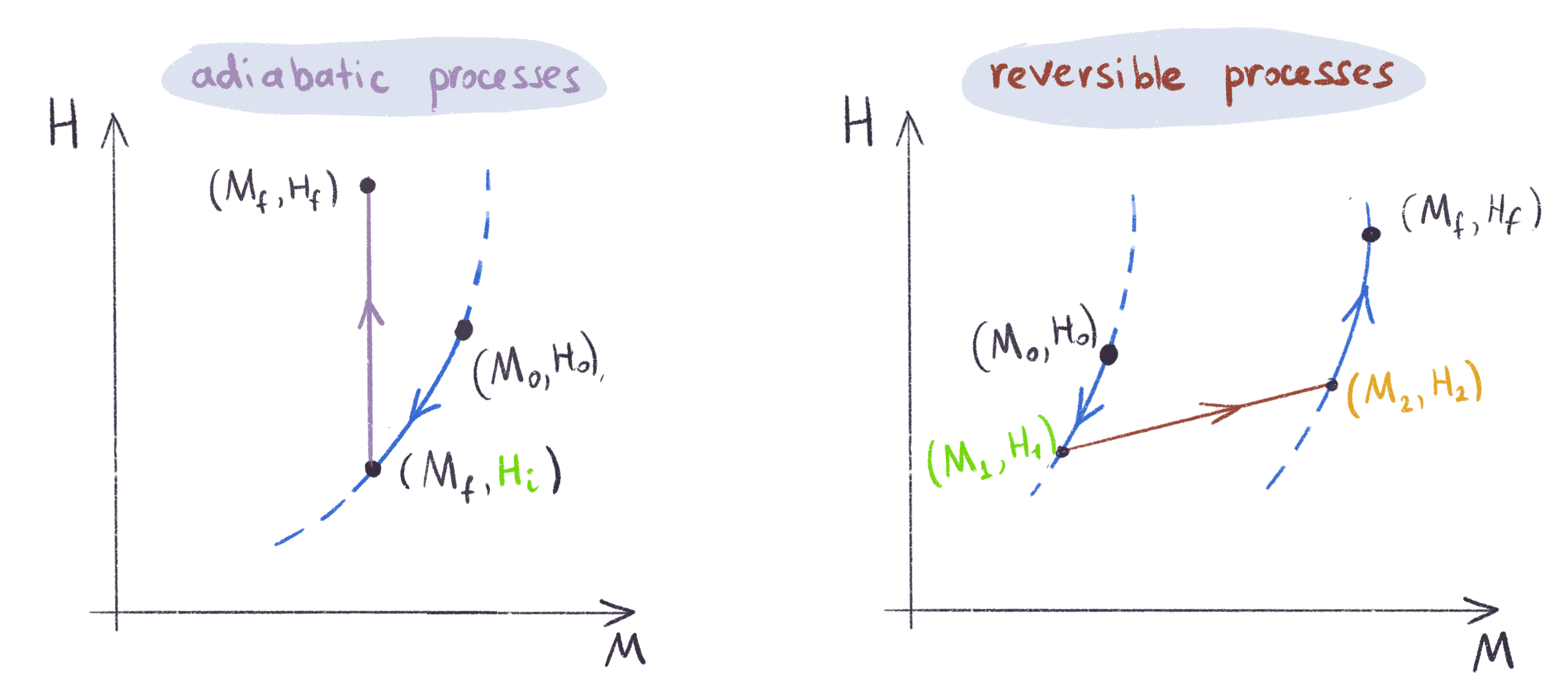}
    \caption[Exploring the state space of magnetocaloric materials]{\textbf{Exploring the state space of magnetocaloric materials. Left:} To compute the internal energy of any state, we explore the state space through processes \textit{local} on the magnetic material: \textit{adiabatic magnetisation} (curved arrow) brings us from any initial state $(M_0, H_0)$ to an intermediate state $(M_f, H_i)$, and \textit{isomagnetic field tuning}  (an irreversible process, represented by the vertical arrow) takes us from there to the final state $(M_f, H_f)$.  \textbf{Right:} To compute the entropy, we must link any two states through \textit{reversible} processes: Starting with an arbitrary initial state $(M_0, H_0)$, we use adiabatic magnetisation to link us to a first intermediate state $(M_1, H_1)$,  
    \textit{isothermal magnetisation} (a process not local on the magnetic material, represented by the straight arrow) to bring us to a second intermediate state $(M_2, H_2)$, and finally another step of adiabatic magnetisation takes us to the final state $(M_f, H_f)$.}
    \label{fig:magnet-internal-entropy}
\end{figure}

\paragraph{Exploring the state space through processes local on the magnetic material.} Our model for magnetic materials as thermodynamic systems satisfies the local connectivity condition for processes (\cref{pos:processes}), as we are able to connect any two states $\sigma_0$ and $\sigma_f$ through processes local on the magnetic material, and the total work cost of these is a function of the endpoint states (condition~\ref{pos:work:path} of \cref{pos:work}). We can achieve this through concatenations of the isomagnetic field tuning and adiabatic magnetisation processes, which allow us to derive notions of internal charge and heat for our conserved charge, energy. 

\paragraph{Internal energy.} To compute the internal charge of the material, we need to connect any two states  $(M_0,H_0) \to (M_f,H_f)$ through processes local on the magnetic material. 
We will do this via an intermediate state $(M_f,H_i)$ (\cref{fig:magnet-internal-entropy}), 
\begin{align*}
    (M_0,H_0) \xrightarrow{\text{adiabatic magnetisation}} (M_f,\green{H_i})   \xrightarrow{\text{isomagnetic field tuning}} (M_f, H_f), 
\end{align*}
where we choose the intermediate state to satisfy the adiabatic magnetisation condition,
\begin{align*}
    M_f^2-M_0^2 = 2\alpha c_M \ln\frac{\green{H_i}\, M_0}{H_0\,M_f}.
\end{align*}
Without loss of generality $H_f \geq H_i$, as the field tuning requires; otherwise we exchange the roles of the two states.
Through this sequence of processes local on the magnetic material, the work performed corresponds to the difference in internal energy, 
\begin{align*}
    \Delta U &= W_{2\,(M_0,H_0) \to (M_f,\green{H_i})} + W_{5 \,(M_f,\green{H_i}) \to (M_f,H_f) } \nonumber\\
    &= \int_{(M_0,H_0)}^{(M_f,\green{H_i})} H\,\mathrm{d}M + \int_{(M_f,\green{H_i})}^{(M_f,H_f)} \frac{c_M\alpha}{M} \, \mathrm{d}H \nonumber\\
    &= \int_{(M_0,H_0)}^{(M_f,\green{H_i})}  M \frac{H_0}{M_0}  e^{\frac{M^2-M_0^2}{2 \alpha c_M}} \, \mathrm{d}M + \int_{(M_f,\green{H_i})}^{(M_f,H_f)}  \frac{c_M\alpha}{M} \, \mathrm{d}H \nonumber\\
    &= c_M\alpha\left(\frac{\green{H_i}}{M_f} - \frac{H_0}{M_0}\right) + \frac{c_M\alpha}{M_f}(H_f-\green{H_i}) \nonumber\\ 
    &= c_M\alpha \frac{H_f}{M_f}-c_M\alpha \frac{H_0}{M_0}.
\end{align*}
Hence, the internal energy of an arbitrary state $(M,H)$ is, up to an additive constant $U_0$ determined by the internal energy of the reference state,
\begin{align*}
    U(M,H) = c_M\alpha \, \frac{H}{M} + U_0.
\end{align*}

\paragraph{Exploring the state space through reversible processes.} 
We can also connect any two points $\sigma_0, \sigma_f$  by composing a sequence of reversible processes, namely, the adiabatic magnetisation and isothermal magnetisation processes (\cref{fig:magnet-internal-entropy}),
\begin{align*}
    (M_0,H_0) \xrightarrow{\text{adiabatic magnet.}} (\green{M_1},\green{H_1}) 
    &\xrightarrow{\text{isothermal magnet.}} (\orange{M_2}, \orange{H_2})
     \xrightarrow{\text{adiabatic magnet.}} (M_f, H_f). 
\end{align*}
This means that the magnetic material is thermally reversible (see \cref{def:motile_theory}) and allows us to compute the entropy. 

\paragraph{Entropy.}
To compute the entropy, we use the above sequence of adiabatic and isothermal processes. 
There is no entropy change in the first and third steps (adiabatic magnetisation), as they are reversible and local on the magnetic material. The total entropy change can be calculated following \cref{thm:entropy_traditional} as the entropy change through the second step, isothermal magnetisation,
\begin{align*}
    \Delta S 
    &= \int_{(M_0,H_0)}^{(M_f,H_f)} \frac{\delta Q}{T} 
    =   \int_{(\green{M_1,H_1})}^{(\orange{M_2,H_2})} \frac{\delta Q}{T}\nonumber \\ 
    &= \int_{(\green{M_1,H_1})}^{(\orange{M_2,H_2})} \frac{\mathrm{d}U - H\,\mathrm{d}M}{T} \nonumber \\ 
    &= \frac{c_M\alpha}{T}\underbrace{\left(\orange{\frac{H_2}{M_2}}-\green{\frac{H_1}{M_1}}\right) }_{\blue{=0}} - \frac{1}{T}\int_{(\green{M_1,H_1})}^{(\orange{M_2,H_2})} H\,\mathrm{d}M\nonumber\\ 
    &= - \frac{1}{T} \int_{(\green{M_1,H_1})}^{(\orange{M_2,H_2})}\frac{MT}{\alpha}\,\mathrm{d}M \nonumber\\ 
    &= - \frac{\orange{M_2^2} - \green{M_1^2}}{2\alpha}.
\end{align*}
To relate this to the coordinates of our initial and final states, we use the condition for the two adiabatic steps, 
\begin{align*}
    \green{M_1^2}&=  M_0^2  + 2 \alpha c_M \ln\frac{\green{H_1} M_0}{H_0 \green{M_1}}, \qquad \qquad
    \orange{M_2^2} = M_f^2 -  2 \alpha c_M \ln\frac{H_f \orange{M_2}}{\orange{H_2} M_f}.
\end{align*}
Substituting in the above, we obtain 
\begin{align*}
    \Delta S  
    &= - \frac1 {2\alpha} \left( M_f^2 -  2 \alpha c_M \ln\frac{H_f \orange{M_2}}{\orange{H_2} M_f} -   M_0^2 - 2 \alpha c_M \ln\frac{\green{H_1} M_0}{H_0 \green{M_1}} \right) \nonumber\\
    &= - \frac{M_f^2 -  M_0^2}  {2\alpha}   +  c_M \ln   \frac{H_f M_0 }{M_f H_0} 
    + c_M  \ln 
\frac{\orange{M_2} \green{H_1} }{\orange{H_2} \green{M_1}} .
\end{align*}
Inserting now the condition for the isothermal magnetisation process, $\frac {\orange{M_2}}{\orange{H_2}} = \frac{\green{M_1}}{\green{H_1}}$, the last term vanishes ($\ln 1 = 0$), and we obtain
\begin{align*}
    \Delta S  &= -\frac{M_f^2}{2\alpha} + c_M\ln\frac{H_f}{M_f} -\left( -\frac{M_0^2}{2\alpha} + c_M\ln\frac{H_0}{M_0}\right).
\end{align*}
Hence, the entropy of a state $(M,H)$, up to the additive constant $S_0$ determined by the entropy of the reference state, is
\begin{align*}
    S(M,H) &= S_0 - \frac{M^2}{2\alpha} + c_M\ln\frac{H}{M}.
\end{align*}
It will be useful below to express the $H/M$ ratio as 
\begin{align*}
    \frac H M = e^{\frac{1}{c_M}\left(S-S_0+\frac{M^2}{2\alpha}\right)}.
\end{align*}

\paragraph{Temperature.} 
\Cref{thm:maxwell_relations} gives a second way to the operational temperature of a state, from $U$ and $S$. It can be applied in this case, as we consider only one conserved charge. As a sanity check, we compare the result with the temperature~$T$ that appears in Curie's law. To apply the theorem, let us express the internal charge as a function of entropy, 
\begin{align*}
    U(M,H)&= c_M\alpha \,\frac{H}{M} + U_0 \nonumber\\
    &=c_M\alpha \, e^{\frac{1}{c_M}\left(S-S_0+\frac{M^2}{2\alpha}\right)} + U_0.
\end{align*}
Then, thinking of $U$ as a function of $S$ and~$M$, we can apply~\cref{thm:maxwell_relations} with $Y = M$ and $x = H$, since $\delta W = H\,\mathrm{d}M$ for reversible processes, to obtain
\begin{align*}
    T &= \frac{\partial U (S,M)}{\partial S} \nonumber\\ 
    &=  \alpha e^{\frac{1}{c_M}\left(S-S_0+\frac{M^2}{2\alpha}\right)}  \nonumber\\
    &= \frac{U - U_0}{c_M} \nonumber\\
    &= \alpha \frac H M .
\end{align*}
This corresponds to the temperature from Curie's law.

\paragraph{Heat capacity.}
Let us show that the constant introduced before, $c_M$, corresponds indeed to a heat capacity at constant magnetisation $M$. We are looking for the quantity that characterises the ratio between the heat flow into the system and the change in temperature, $Q / \Delta T $, for a family of processes that exchange heat with a reservoir and keep $M$ constant. One such family of processes is the fourth one, isomagnetic thermalisation: because it has zero work cost, we have $\Delta U =  Q_4 $.  Therefore,  
\begin{align*}
    \frac {Q_4}{\Delta T} 
    &= \frac{\Delta U}{\Delta T}
    = \frac{c_M \,(T_f - T_0) }{(T_f - T_0)} 
    = c_M,
\end{align*}
where we plugged in the operational temperatures $T_0,T_f$ of the initial and final states of the process found above. 

\paragraph{Conclusion.} This was an application where we had only one charge, energy. While microscopic models of magnetic materials exist in certain regimes~\cite{Blundell_2001}, our thermodynamic treatment did not use them, illustrating that they \emph{are not needed} in order to apply phenomenological thermodynamics.

\newpage
\section{Application to black hole thermodynamics}
\label{sec:blackhole}
Having successfully applied our framework without using a microscopic model in the previous sections, it is now time to aim for something more ambitious: black hole thermodynamics. This is a perfect testing ground, as we do not have a complete model of the physics of the system, but neither do we need it in order to derive properties like entropy or temperature. What we do have is enough candidates for operational processes involving a black hole (like throwing an object at it, or letting its environment exchange heat with a reservoir), and a minimal characterisation of the system coming from general relativity and quantum field theory, which are fed as ingredients into the thermodynamics framework.

\paragraph{Goals and necessary knowledge.} For readers who may not be familiar with black holes, don't be afraid, we introduce the minimum building blocks below, similarly to how we did it for the other examples. To understand these, you do not need to be familiar with quantum field theory or general relativity. The goal of this section is to apply our phenomenological approach to thermodynamics to black holes, and derive black hole entropy, together with a new understanding of what it means.  

\subsection{The thermodynamics of black holes}
\paragraph{Black holes as thermodynamic objects.}
We follow Wallace's approach~\cite{Wallace_2017a} to model black holes as thermodynamic objects, which has a long tradition~\cite{Penrose_1969, Penrose_1971, Bekenstein_1973, Bekenstein_1974, Hawking_1975, Thorne_1986, Kaburaki_1991, Susskind_1993,Wald_2001,Belgiorno_2003caratheodory, Belgiorno_2003homogeneous, Belgiorno_2004a,Opatrny_2012, Curiel_2014, Wallace_2017a, Prunkl_2019}. The abstract thermodynamic system ``a rotating and electrically charged black hole $H$'' is modelled by just three parameters: the black hole's mass, angular momentum, and electrical charge. Physically, the system corresponds to the black hole together with an isolated cylindrical box around it, filled with radiation or particle gas, and rotating at the same speed as the black hole (\cref{fig:black_hole_motivation}; the motivation for this model is discussed ahead and in \cref{appendix:black-hole:thermo}). In this approach, agents can hypothetically interact with a black hole by either directly throwing objects at it in ways that affect the black hole's mass, angular momentum, and charge, or by manipulating the cylindrical box (putting it in contact with an outside reservoir or actively changing its rotational speed).  In the following, we summarise the state space and basic thermodynamic processes in this view. For a short review of black hole physics and the steps to model it as a thermodynamic object, see \cref{appendix:black-hole}.  We compare our framework to different historical approaches to black hole thermodynamics in \cref{sec:discussion_literature_holes}.

\paragraph{State space and conserved charges.} We model the state space of a charged, rotating black hole $H\in \mathcal S$ as\footnote{We use natural units, i.e., $G = c = \hbar = k = 4\pi\varepsilon_0 = 1$, and will choose the temperature of the reference reservoirs such that the generalised Boltzmann constants of all three charges are equal to one.
}
\begin{align*}
    \Sigma_{H} = \left\{(M,L, Q)_H: \quad   M>0, L \leq 0, Q \leq 0, \quad M^2 >  Q^2 + \frac{L^2}{M^2}  \right\}.
\end{align*}
The quantities $M, L,Q$ are given a physical meaning as the black hole's mass, angular momentum, and electrical charge\footnote{Notation:  historically, the letter $Q$ has been used to symbolise [\emph{Q}uantities of] both heat and electrical charge. Here we follow the convention of using $Q$ for electrical charge, and $\Q B S p$ for heat of conserved charge $B$ entering system $S$ through process $p$. 
For example, $\Q Q H p$ is the electrical heat entering the black hole.
} by what is known as the ADM formalism (after Arnowitt, Deser and Misner)~\cite{Arnowitt_2008,Regge_1974}. For us, it is important that this formalism ensures that these quantities of a black hole are well-defined (in particular, they can be measured by a static observer asymptotically far away from the black hole) and that they each obey a global conservation law~\cite{Wallace_2017a}. When ambiguous, we will refer to $M$ as the ADM mass of the black hole; it   
is the black hole energy $E$, up to a constant that depends on the choice of reference. We keep the symbol $M$ to be consistent with the literature, but it may be more intuitive for the reader to hear ``energy'' when reading ``mass''. Our conserved charges are $\mathcal B= \{E, L, Q\}$. For the same reason we discussed in \cref{sec:rotating-gas}, and analogously for the electrical charge, we restrict to black holes with non-positive angular momentum and non-positive charge. For scenarios with only one black hole, the angular momentum $L$ is parametrised by only one variable, as we assume without loss of generality that it is aligned with the $z$-axis of the coordinate system. In the following, all the processes that affect angular momentum do so along this direction. 

\begin{figure}[t]
    \centering
    \includegraphics[width=0.5\linewidth]{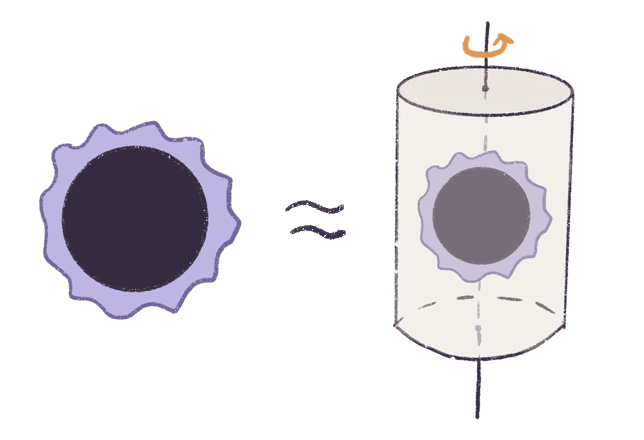}
    \caption[Black hole as a thermodynamic system]{\textbf{Black hole as a thermodynamic system.} In our approach to modelling the thermodynamics of black holes, we place them in a small cylinder filled with radiation. This has two reasons: First, the cylinder allows for an identity process, as it keeps the black hole from evaporating away. Second, the cylinder is a handle to perform processes with the black hole. For example, spinning the cylinder faster changes the angular momentum of the black hole.}
    \label{fig:black_hole_motivation}
\end{figure}

\paragraph{Operational properties of a black hole in equilibrium.}
For the black hole and the isolated cylinder around it to be modelled as a single atomic system, the cylinder needs to fulfil some properties to guarantee that it is in equilibrium with the black hole, despite black hole evaporation~\cite{Davies_1978,Gibbons_1978,Schumacher_1992}. In our framework, this is equivalent to saying that the global system ``black hole inside the cylinder'' must have an identity process, such that if we leave it in a thermodynamic state, parametrised by $(M, L, Q)_H$, we will still find it in that state sometime later. The prosaic physical explanation for why this is not straightforward is that, by itself, the black hole both emits Hawking radiation and absorbs particles that cross its event horizon; the two processes can affect the mass, angular momentum, and charge of the black hole, leading to changes in $(M, L,Q)_H$.  An equilibrium state is, therefore, one where the emission and absorption processes cancel each other out so that $(M, L,Q)_H$ remains constant on average. On the one hand, the emission rate of Hawking radiation depends on the state parameters and cannot be easily manipulated. On the other, we can control the absorption rate by tuning the density and speed of the particles in the cylinder, so that more or fewer particles reach the event horizon. We will also conserve the angular momentum of the black hole by setting the rotational speed of the cylinder such that the angular momentum does not change under the emission and absorption processes. More precisely, the cylinder is in equilibrium with a black hole in the state $(M,L,Q)$ if its temperature, angular velocity and electric potential equal the Hawking temperature~\cite{Hawking_1975,Hawking_1976,Davies_1978,Gibbons_1978}, 
\begin{align}
    T^E(M,L,Q) =  \frac{1}{2 \pi} \frac{\sqrt{M^2-L^2/M^2-Q^2}}{2M (M + \sqrt{M^2-L^2/M^2-Q^2})-Q^2},
    \label{eq:bh_temp}
\end{align}
angular velocity~\cite{Davies_1978,Gibbons_1978},\footnote{To be in line with the literature, we consider angular velocity in its signed version which indicates the direction and not just the absolute value as we did in \cref{sec:rotating-gas}.} 
\begin{align}
    \Omega(M,L,Q)= \frac{L}{2M^2 (M + \sqrt{M^2 - Q^2 - L^2/M^2})-M Q^2}, \label{eq:bh_omega}
\end{align}
and electric potential~\cite{Gibbons_1978}, 
\begin{align}
    \Phi(M,L,Q) = \frac{Q (M + \sqrt{M^2 - Q^2 - L^2/M^2})}{2M (M + \sqrt{M^2 - Q^2 - L^2/M^2})-Q^2},
    \label{eq:bh_phi}
\end{align}
of the black hole.\footnote{In particular, these expressions imply that any process that changes the state of the black hole also changes the radiation it emits. This is another reason why it is problematic to treat the bare black hole (without the surrounding radiation) as a system.} We will later see that these quantities can be connected to the notion of energy-, angular-momentum- and electrical-charge-temperature in our framework. 

\paragraph{Irreducible mass.} In addition, we may refer to the \emph{irreducible mass}  $M_{\mathrm{irr}}$  of a black hole~\cite{Christodoulou_1970,Christodoulou_1971}, which will be relevant for the implementation of some thermodynamic processes, and is a state function defined through 
\begin{align*}
 M^2 = \left(M_{\mathrm{irr}}  + \frac {Q^2}{4 M_{\mathrm{irr}} } \right)^2 + \left( \frac{L}{2 M_{\mathrm{irr}} }\right)^2 \quad \text{with} \quad \frac{L^2}{4 M_{\mathrm{irr}}^4} + \frac{Q^4}{16 M_{\mathrm{irr}}^4} \leq 1. 
\end{align*}  
Intuitively, $M_{\mathrm{irr}}$ represents the (rest) relativistic energy of the black hole: it is the lowest energy that the black hole can reach by reversibly slowing down its rotation and neutralising its electrical charge (through Penrose processes, described ahead, whose trajectories in state space can be visualised in \cref{fig:hole-plots-1}).

\paragraph{Reservoirs and Landauer boxes.} Heat reservoirs $R$ are defined abstractly in the framework and will be characterised by the temperatures $\T E R$,  $\T L R$ and $\T Q R$. The only relevant property is that they should be able to exchange heat with the cylinder gas around the black hole, so one commonly thinks of large radiation or particle reservoirs. Landauer boxes~$L$ are also defined abstractly and characterised by entropy ranges $\Delta S(L)$. We assume that enough of them are available so that we are in a Landauer-scalable theory.

\begin{figure}[t]
    \centering
    {\phantomsubcaption\label{fig:hole-processes-picture-a}}
    {\phantomsubcaption\label{fig:hole-processes-picture-b}}
    {\phantomsubcaption\label{fig:hole-processes-picture-c}}
    {\phantomsubcaption\label{fig:hole-processes-picture-d}}
    \includegraphics[width=1.1\textwidth]{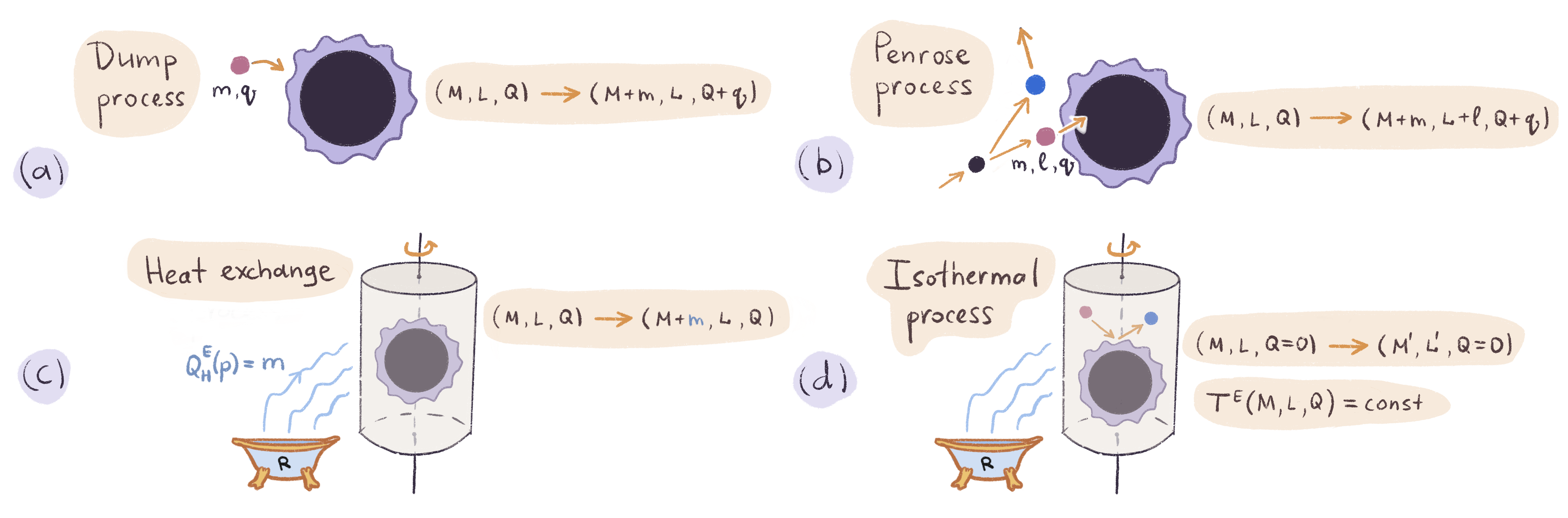}
    \caption[Thermodynamic processes on a black hole]{\textbf{Thermodynamic processes on a black hole.} Physical representation; see \cref{tab:black_hole_processes}  for a summary of properties. We explicitly draw the cylinder for processes where contact with a heat reservoir is important. \textbf{(\subref{fig:hole-processes-picture-a})} Dump process: dumping an object into the black hole in a way that preserves the hole's angular momentum. \textbf{(\subref{fig:hole-processes-picture-b})} Penrose process: throwing an object, engineered to decay into two near the event horizon with one part falling in and the other escaping. \textbf{(\subref{fig:hole-processes-picture-c})} Heat exchange: putting the surroundings of the black hole (a particle gas) in contact with a heat reservoir for a limited time. \textbf{(\subref{fig:hole-processes-picture-d})} An isothermal process, which combines the Penrose process with heat exchange processes with a reservoir such that the Hawking temperature is constant.
    }
    \label{fig:hole-processes-picture}
\end{figure}

\begin{figure}[t]
    \centering
\begin{subfigure}{\textwidth}
    \includegraphics[scale=0.2]{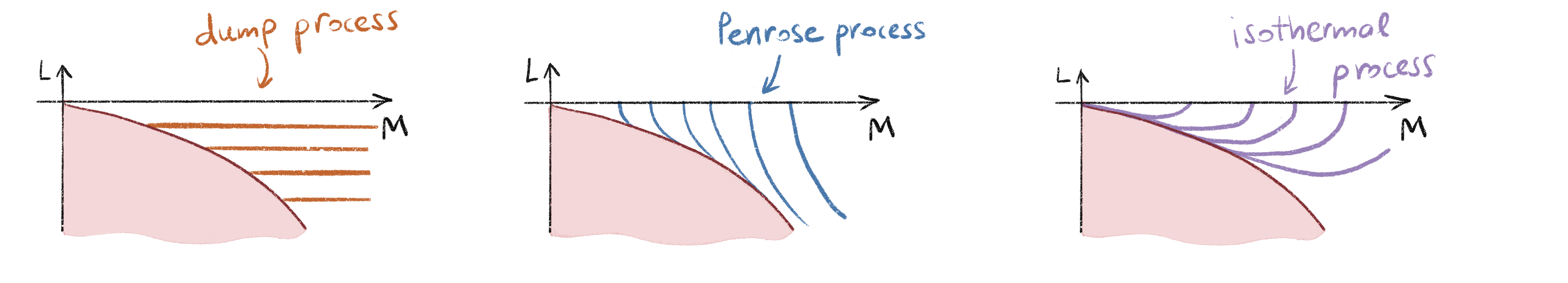}
    \caption{\textbf{State-space diagrams of black hole thermodynamic processes.} $L$-$M$ diagram of state changes under the dump process, Penrose process and isothermal process, for $Q=0$. For the Penrose processes, the point where the trajectory intersects the horizontal axis represents the irreducible mass $M_{\mathrm{irr}}$ for each initial state.}
    \label{fig:hole-plots-1}
\end{subfigure} 
\\
\begin{subfigure}{\textwidth}
    \centering
    \includegraphics[scale=0.25]{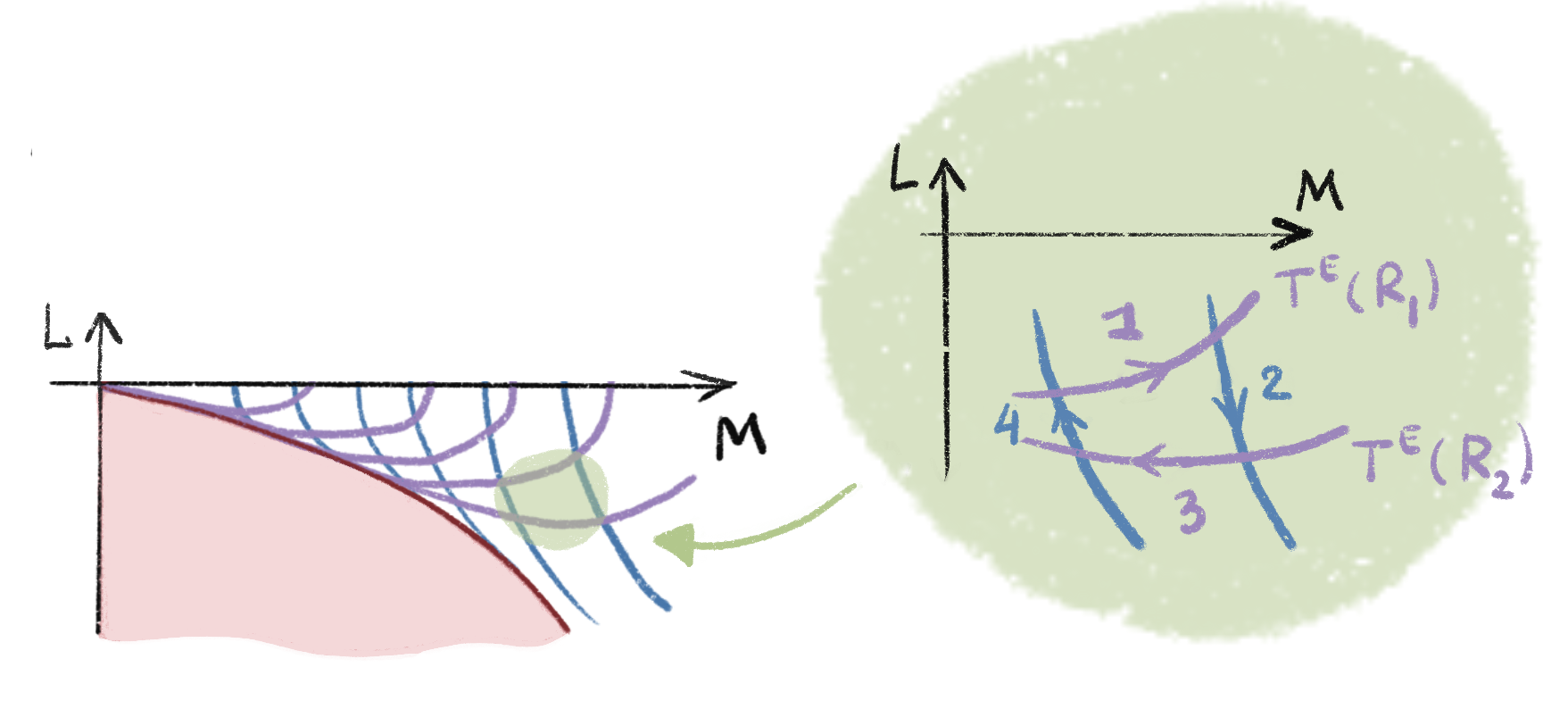}
    \caption{\textbf{Thermodynamic cycle on a black hole.} It is possible to reversibly connect any two points in the black hole state space through a combination of isothermal and Penrose processes. In particular, we can build a reversible heat engine by combining two isothermal processes (1 and 3, in purple) and two Penrose processes (2 and 4, in blue).
    }
    \label{fig:hole-plots-2}
\end{subfigure}
\caption[Exploring the black hole state space through thermodynamic processes]{\textbf{Exploring the black hole state space through thermodynamic processes.} The red shaded region indicates points in the $L$-$M$ half-plane with $L \leq 0$ that are not part of the black hole state space. 
}
\label{fig:hole-plots-lm}
\end{figure}

\paragraph{Thermodynamic processes.}
Let us now explore simple thermodynamic processes involving black holes~\cite{Penrose_1969,Christodoulou_1970, Christodoulou_1971,Penrose_1971,Kaburaki_1991}, and revisit them in the light of our approach. To visualise the physics of the processes see \cref{fig:hole-processes-picture}; a summary of properties and boundary conditions for each process can be found in \cref{tab:black_hole_processes}. Finally, to see the state-space trajectories induced by the dump, Penrose and isothermal processes, and by a reversible heat engine, see \cref{fig:hole-plots-lm}. Technical details and derivations can be found in \cref{appendix:black-hole:penrose}.

\begin{table}[t]
    \centering
{ 
\renewcommand{\arraystretch}{1.2}
\rowcolors{1}{white}{lightorange}
\small
\begin{tabular}{m{0.03\textwidth} m{0.12\textwidth}>{\centering}  m{0.07\textwidth}>{\centering} m{0.13\textwidth}>{\centering}  m{0.2\textwidth}>{\centering} m{0.1\textwidth}>{\centering}  c  >{\centering} m{0.1\textwidth}  c } 
 \# & Process & Syst. \ & Reversible? & Final state & $\W E H p$\ &$\ \W L H p$\ & $\ \W Q H p$ & Conditions\\
 \bottomrule
        1 & Dump & $H$ & No  & $(M+m, L, Q+q)$ & $m$ & $0$ & $q$ &   $\Delta M_{\mathrm{irr}}\geq 0$\\ 
        2 & Penrose & $H$ & Yes  & $(M+m, L+\ell, Q+q)$ & $m$ & $\ell$ & $q$ &   $\Delta M_{\mathrm{irr}}=0$\\ 
        2 & Penrose & $H$ & Yes  & $(M_{\mathrm{irr}}, 0, 0)$ & $M_{\mathrm{irr}}-M$ & $-L$ & $-Q$ &   $\Delta M_{\mathrm{irr}}=0$\\ 
        2 & Penrose & $H$ & No  & $(M+m, L+\ell, Q+q)$ & $m$ & $\ell$ & $q$ &   $\Delta M_{\mathrm{irr}}>0$\\
        3 & Heat \newline exchange & $H,R$ & No & $(M+m, L, Q)$ & $0$ &$0$ & $0$ & \eqref{eq:bh_heat_exchange}  \\
        4 & Isothermal & $H,R$ & Yes & $(M', L', Q)$ & \eqref{eq:work_isothermal}\ &$L'-L$ & 0 &  $\begin{gathered} \T E R = T^E \\ Q=0 \end{gathered}$\\
\bottomrule
\end{tabular}
\renewcommand{\arraystretch}{1}}
   \caption[Thermodynamic processes for black holes]{\textbf{Basic thermodynamic black hole processes.}  Summary of properties of the processes involving a black hole that we consider in this section.
   }
    \label{tab:black_hole_processes}
\end{table}

\begin{enumerate}
    \item \textbf{Dump processes.} The first family of processes consists of throwing an object of mass $m\geq 0$ and charge $q\in \mathbbm R$ into a black hole, in a way that it does not change the total angular momentum, and implements the state transformation $(M, L, Q) \pto{p} (M+m, L, Q+q)$, where the mass and charge of the object need to be chosen such that the final state is still in the state space and the irreducible mass does not decrease. For simplicity, we just consider objects without angular momentum (in principle the object falling into the black hole could also carry angular momentum). For $m>0$ these processes are generally irreversible and change the Hawking temperature of the black hole. Their energy-work cost corresponds just to the (rest) energy of the object thrown, $\W E H p= m$, the charge-work cost is the charge of the object, $\W Q H p= q$ and the angular-momentum-work cost is zero, $\W L H p=0$. Note that, implicitly, we also change the properties of the cylinder so as to match the new equilibrium state of the black hole.  This process can be seen as a special case of the Penrose processes described next.

    \item \textbf{Penrose processes.} The second family of processes are Penrose processes~\cite{Penrose_1969,Christodoulou_1970, Christodoulou_1971,Penrose_1971}, which may affect the mass, angular momentum and charge of a black hole as $(M, L, Q) \pto p (M+m, L+\ell, Q+q)$, where the parameters $m,\ell$, and $q$ are chosen such that the final state is still part of the state space. The physical intuition is to throw towards the black hole an object which is designed such that, close to the horizon, it decays into two objects, one of which escapes and the other falls into the black hole (\cref{fig:hole-processes-picture}). Penrose processes can only be reversibly implemented if they preserve the irreducible mass $M_{\mathrm{irr}}$ of the black hole, which imposes restrictions on $(m, \ell, q)$ and on the state-space trajectories that they implement.\footnote{See, however, recent work which casts doubt on whether Penrose processes can be executed reversibly~\cite{Ruffini2025a,Ruffini2025b}.} Irreversible versions of the Penrose process will always increase the irreducible mass.  Penrose processes affect the Hawking temperature of the black hole; it is implicit in this description that we also manipulate the cylinder such that it matches the final angular velocity and temperature of the black hole. 

\item \textbf{Heat exchange (with a reservoir).}
The third family of processes are processes which consist of connecting the 
rotating cylinder around the black hole with a heat reservoir $R$ for a set amount of time. In traditional thermodynamics, this family often includes the limiting case of the process of letting this heat exchange run indefinitely, so that the system is fully thermalised by the reservoir; we discuss ahead why we cannot include that limit in the case of black holes. 
For such a process $p$, some heat $Q_H^{E}(p) = m$ will flow from the reservoir into the black hole, while the cylinder around the black hole is controlled such that the angular momentum and the charge of the black hole remain constant, and no work is performed during this process. Thus, this process maps a state $(M, L, Q) \pto{p} (M+m, L, Q)$. During this process, a positive amount of heat can only flow into the black hole if the Hawking temperature of the black hole is lower than the temperature of the reservoir. Thus, this process is possible exactly if the inequality below holds for every $m'$ between $0$ and $m$:
\begin{equation}
    m \cdot (\T E R - T^E(M+m',L,Q)) \geq 0. \label{eq:bh_heat_exchange}
\end{equation}
It is important that the contact with the reservoir is only for a set amount of time. The reason is that the Hawking temperature of a black hole can become lower as heat flows into a black hole, and, conversely, the black hole can become hotter as heat flows into the reservoir~\cite{Hawking_1976}. In other words, keeping the black hole in contact with a reservoir can be an unstable situation. 
Note that, as for the other processes, the conditions on the process cannot be justified within our framework, but are based on input from another theory. In this case, it is quantum field theory on curved spacetime. Furthermore, while we call $T^E$ the ``Hawking temperature'', it is not yet to be understood as a temperature of the black hole, but just as a parameter that is useful to determine which processes are possible. However, we will later see that there are processes which connect it to the operational notion of temperature defined in this framework (\cref{def:operational_temperature}).

\item \textbf{Isothermal processes.} This process mimics a quasi-static isothermal gas expansion in classical thermodynamics. Recall that in the classical process, we first expand the gas by an infinitesimal volume $\mathrm{d}V$, which costs us some infinitesimal amount of work $\delta W$, and then let it rethermalise; we keep repeating these two steps until the gas has expanded by a total volume $\Delta V$, at an optimal work cost, because the process is done slowly and reversibly; the Landauer processes of classical Szilard boxes are an example. Black hole isothermal processes, as proposed by~\cite{Kaburaki_1991}, work similarly. In our construction, each small step consists of two parts. One is a reversible Penrose process that changes the black hole properties by only an infinitesimal amount, keeping the irreducible mass constant. The other is a heat exchange with the reservoir $R$, where the time for how long the black hole is in contact with the reservoir is chosen such that the Hawking temperature of the black hole is $\T E R$ again at the end of the step.\footnote{Recall that this process keeps the angular momentum and charge constant. This is analogous to keeping the volume of an ideal gas constant during its thermalisation.} The order in which the two processes are applied depends on whether the Hawking temperature of the black hole increases or decreases when its mass increases at constant angular momentum. When it increases, then we first perform the Penrose process and then the heat exchange, when it decreases the other way around.\footnote{This ordering is necessary. Otherwise, the process would violate the second law. Furthermore, if we are at the point along the process where the order of the Penrose  and the heat exchange process changes, one step needs to consist of a Penrose process, a heat exchange and a second Penrose process.} We repeat this enough times to implement a change in the thermodynamic state  $(M, L, Q = 0) \to (M', L', Q = 0)$ such that the Hawking temperature of the black hole is identical for the initial and final state. The heat exchange has no work cost, and the work cost of the Penrose process is found by differentiating the irreducible mass relation for $Q = 0$ and using that the irreducible mass is constant along each Penrose step
\begin{equation*}
    \mathrm{d}(M^2) = \mathrm{d}(M_{\mathrm{irr}}^2) + \mathrm{d}\left(\frac{L^2}{4 M^2_{\mathrm{irr}}}\right) \implies \mathrm{d}M = \frac{L}{4M M_{\mathrm{irr}}^2} \, \mathrm{d}L.
\end{equation*}
By integrating over all the steps, we find the work cost of the isothermal process to be
\begin{equation}
   \W E H p = M'-M +\T E R \left(\frac{2M'^2 \pi}{4\T E R \pi M'-1}-\frac{2 \pi M^2 }{4\pi \T E R \ M-1} \right).
    \label{eq:work_isothermal}
\end{equation}
Furthermore, in the limit of infinitely many infinitesimal steps, we assume the process becomes reversible. 
There is nothing special about the case $Q=0$, and we could easily introduce analogous isothermal processes for finite $Q$. However, this one suffices to be able to explore the whole state space, as we can change the electrical charge through other processes (like the Penrose process).\footnote{In practice, if we ever reach the point of implementing thermodynamic processes on black holes, it may be advisable to work directly with isothermal processes for arbitrary charges, rather than relying on Penrose processes to deplete and restore the electrical charge.}
\end{enumerate}

\paragraph{Exploring the state space through processes local on the black hole.} 
We can compute the internal charges of black holes, if we can connect any two states $\rho_H, \sigma_H \in \Sigma_H$ through processes local on the black hole $H$, and the total work cost of these is a function of the endpoint states. Indeed, we can achieve this through concatenations of the dump and Penrose processes; see \cref{fig:hole-plots-1} for an illustration of the state-space trajectories in the simple case $Q=0$.  This means that we can now derive notions of internal charge and heat for all our conserved charges.

\paragraph{Internal energy, angular momentum and charge.}
Utilising the black hole thermodynamic processes, we can calculate different thermodynamic properties of black holes, starting with the internal energy, angular momentum, and charge from \cref{thermo:def:internal_Quantity}. 
To do so, we use the processes local on $H$ we described above: the dump and the reversible Penrose processes.
Observe that in both of these processes, the mass changes exactly by the amount of energy-work, the angular momentum by the angular-momentum-work, and the charge by the charge-work we have performed. So we can conclude that the internal charges are
\begin{align*}
    \U{E}{H}{M,L,Q} = M + U^{E}_0, \qquad 
    \U{L}{H}{M,L,Q} = L + U^{L}_0, \qquad
    \U{Q}{H}{M,L,Q} = Q + U^{Q}_0,
\end{align*}
where $U^{E}_0,U^{L}_0,U^{Q}_0$ are the additive constants fixed by the internal charges of a reference state.

\paragraph{Exploring the state space through reversible processes.} 
We can also connect any two points $\sigma_H, \rho_H \in \Sigma_H$  by composing a sequence of reversible processes --- reversible Penrose processes and reversible isothermal processes. Note again that we do not need to consider isothermal processes when $Q \neq 0$, as we can always reversibly set $Q = 0$ by a reversible Penrose process. See \cref{fig:hole-plots-2} for a state-space diagram in the simple case $Q=0$. This means that the black hole $H$ is a thermally reversible system, which will help us compute black hole entropy. 

\paragraph{Entropy.} We can calculate the entropy using \cref{thm:entropy_traditional}. 
To compose a reversible process connecting any two states in the state space we can utilise a combination of the isothermal and Penrose processes. As seen in \cref{thm:entropy_traditional}, the entropy of a system $S$ is left unchanged by a reversible process local on the system $S$. This means that we can focus on calculating the entropy of states of the form $(M,0,0)$, as such a state can be reached from any other state via a reversible Penrose process.

Hence without loss of generality, we choose the start and end state to be $(M_1,0,0)$ and $(M_2,0,0)$ and assume that $M_1 \leq M_2$.
If $M_1 \neq M_2$, then these two states have different $T^E$, otherwise the identity process is reversible and the entropy difference between the two states is zero. 
To reach the end state $(M_2,0,0)$ with an isothermal process $p_{\mathrm{\mathrm{iso}}}$, we first need to apply a reversible Penrose process with a final state $(M, L,0)$ which has the same $T^E$ as the end state.  
So, this intermediary state $(M,L,0)$ has to fulfil the relations
\begin{align}\label{m_irr}
    M^2 &= M_1^2 + \frac{L^2}{4M_1^2}, \\ \label{temp}
    \frac{1}{8\pi M_2} &=  \frac{\sqrt{M^2-\frac{L^2}{M^2}}}{4 \pi M\left(M + \sqrt{M^2-\frac{L^2}{M^2}}\right)}.
\end{align}
Solving these equations for $M$, we find that the mass of the intermediary state must be
\begin{equation*}
    M = \frac{-\frac{M_1^2}{M_2}+\sqrt{\left(\frac{M_1^2}{M_2}\right)^2+8M_1^2}}{2}.
\end{equation*}

To find out the entropy difference, we calculate the heat flow into the black hole from the reservoir for the isothermal process $p_{\mathrm{\mathrm{iso}}}$, making use of \cref{eq:work_isothermal},
\begin{align*}
\begin{split}
    \MoveEqLeft \Ent H {M_2,0,0}- \Ent H {M_1,0,0} \\
    &=  \frac{\Q E H {p_{\mathrm{\mathrm{iso}}}}}{\T E R} \\
    &= \frac{\Delta \U E H {p_{\mathrm{\mathrm{iso}}}} - \W E H {p_{\mathrm{\mathrm{iso}}}}}{\T E R} \\
    &= \frac{(M_2-M)}{\T E R} - \frac{(M_2-M)}{\T E R} - \frac{2M_2^2 \pi}{4 \pi \T E R M_2-1}+\frac{2 \pi M^2 }{4\pi \T E R \ M-1} \\
    &=  4 \pi M_2^2  - 4 \pi M_1^2, 
\end{split}
\end{align*}
where the last line follows from \cref{m_irr,temp}.

To find the entropy difference between two arbitrary states, we concatenate the above process with reversible Penrose processes at the beginning and at the end (\cref{fig:hole-plots-2}). As a reversible Penrose process does not change the irreducible mass, we can express the entropy difference between two general states in terms of their irreducible masses
\begin{equation*}
    \Ent H {M_2,L_2,Q_2}- \Ent H {M_1,L_1,Q_1} = 4 \pi (M_{\mathrm{irr},2}^2  - M_{\mathrm{irr},1}^2).
\end{equation*}
Choosing the reference entropy such that the entropy of the black hole vanishes as $M \to 0$, we find that $S = 4 \pi M_{\mathrm{irr}}^2$, which is a quarter of the horizon area. This result matches the results of Bekenstein~\cite{Bekenstein_1973} and Hawking~\cite{Hawking_1975,Hawking_1976} for the entropy of a black hole, which were derived under very different assumptions and techniques. We compare the different approaches in \cref{sec:discussion_literature_holes}.

\paragraph{Landauer potential.}
Using the result of the entropy calculation, we can also calculate the Landauer potential of a black hole using \cref{def:entropy} and \cref{lemma:entropy_independent}:
\begin{align*}
   &\A HR {(M_1,L_1,Q_1)}{(M_2,L_2,Q_2)} \nonumber \\
   &\quad = \Delta \EntR HR {(M_1,L_1,Q_1) \to (M_2,L_2,Q_2)} \nonumber \\
   &\qquad + \left( \sum_{B \in \{E,L,Q\}} \frac{\U B H  {M_1,L_1,Q_1} -\U B H  {M_2,L_2,Q_2}  } {\T B R}  \right) \nonumber \\
   &\quad = 4 \pi (M_{\mathrm{irr},2}^2  - M_{\mathrm{irr},1}^2) + \frac{M_1 - M_2}{\T E R} + \frac{L_1 - L_2}{\T L R} + \frac{Q_1 - Q_2}{\T Q R}.
\end{align*}

\paragraph{Black holes as heat reservoirs?}
In the literature black holes have been studied both as a heat engine~\cite{Kaburaki_1991,Prunkl_2019} and as one of two heat reservoirs connected to a heat engine~\cite{Bekenstein_1973,Unruh_1982,Unruh_1983,Opatrny_2012,Curiel_2014} (for example, a box of radiation~\cite{Bekenstein_1973,Unruh_1982,Unruh_1983} was used as a working medium). Let us comment on the latter approach,  treating black holes as heat reservoirs. It is a matter of scale --- in the works cited above, the black hole is so much larger than the other systems involved that it is idealised to be a reservoir for practical purposes. Nevertheless, in our framework, we cannot rigorously treat black holes as heat reservoirs: they are finite objects and do not have the boundlessness and translational invariance properties of reservoirs. Indeed, we can easily see from the shape of the state space that the bounds on the parameters $M, L$ and $Q$ are not independent, so we cannot draw an arbitrary amount of one type of heat from them while leaving the other properties unchanged. For example, a black hole's angular momentum and charge cannot be arbitrarily increased in magnitude while its mass is kept constant, and its Hawking temperature changes as it increases in mass (unlike an ideal infinite reservoir, which keeps its temperature no matter how much heat is drawn from it). Consequently, after dumping mass into the black hole, it is no longer in equilibrium with the reservoir it was in equilibrium with before, so the same process cannot always be repeated, as demanded in the translational invariance assumption. What does this tell us about the approach used in the works cited? That it works for a single-shot process, where a small heat engine is connected to a large black hole, and its performance approximates that of an engine running at the operational temperature of the black hole (which we compute ahead). However, if the process were to be repeated, the operational temperature of the hole would change, affecting the performance of the heat engine. A heat engine connected to a finite reservoir (like a block of ice) will also eventually heat or cool the reservoir, and change its temperature.  

\paragraph{Black holes as heat engines.} This leaves us with the route of using the black hole as the heat engine system itself, following~\cite{Kaburaki_1991}.  We can use the processes introduced above to construct a reversible engine  (\cref{fig:hole-plots-2}). Starting with a neutral black hole ($Q=0$) of mass $M$ and angular momentum $L$, we can perform an isothermal process (arrow 1 in \cref{fig:hole-plots-2}), followed by a Penrose process (2). Penrose processes can in practice heat or cool black holes, since the temperature in \cref{eq:bh_temp} depends on $M$, $L$ and $Q$.  We then perform an isothermal process with a reservoir at a different temperature until the irreducible mass of the black hole has reached its initial value again (3). Finally, the black hole can be brought to its initial state using another reversible Penrose process (4). During each of these processes, we will perform some angular-momentum-work, but the total angular-momentum-work performed is zero, as no angular-momentum-heat is exchanged and the process is cyclic. On the other hand, the total amount of energy-heat that flows into the black hole is not zero and can be calculated. For this, we consider the heat flow into the black hole during each of the isothermal processes. As the temperature of the reservoir is constant, the heat flowing into the black hole during each of the isothermal processes is
\begin{equation*}
    \Q{E}{H}{p_{\mathrm{iso},i}} = \Delta \Ent {H}{p_{\mathrm{iso},i}} \T {E}{R_i} = - \Q{E}{R_i}{p_{\mathrm{iso},i}},
\end{equation*}
where $\T {E}{R_i}$ is the energy-temperature of the reservoir used in the isothermal process $p_{\mathrm{iso},i}$. The entropy change of $p_{\mathrm{iso},2}$ is exactly the reverse of the entropy change of $p_{\mathrm{iso},1}$, i.e., $\Delta S_H(p_{\mathrm{iso},1}) = -\Delta S_H(p_{\mathrm{iso},2})$, so we find that the ratio of the heat flows is 
\begin{equation*}
    \frac{\Q{E}{R_1}{p_{\mathrm{iso},1}}}{- \Q{E}{R_2}{p_{\mathrm{iso},2}}} = \frac{\Delta \Ent {H}{p_{\mathrm{iso},1}} \  \T {E}{R_1}}{\Delta \Ent {H}{p_{\mathrm{iso},1}}  \T {E}{R_2}} =  \frac{ \T {E}{R_1}}{\T {E}{R_2}},
\end{equation*}
which matches the performance of a reversible heat engine. 

\paragraph{Operational temperatures.}
We can determine the energy-temperature of a black hole directly from the definition of temperature for an arbitrary system (\cref{def:operational_temperature}). The only reversible process involving a reservoir that we have considered for a black hole is the isothermal process, where the temperature of the reservoir is given by $T^E$. We consider this process, and the two variants of it introduced below, to be elementary. This process then gives us the operational energy-temperature of the black hole. To be able to define an operational temperature for electrical charge and angular momentum, we need to introduce additional processes with a non-trivial heat flow between the black hole and a reservoir of the respective charge. One way such processes can be constructed is to consider a variation of the isothermal process we have discussed before. In the version we introduced above, we chose the cylinder in such a way that the angular momentum of the black hole only changes during the Penrose process and not during the heat exchange. We could also require the reverse property: the cylinder is connected to an angular momentum reservoir, and its temperature is controlled such that the mass of the black hole does not change while angular momentum is exchanged as heat, and the process is chosen such that $\frac{T^E}{|\Omega|}$ is identical for the initial and final state. By an argument analogous to the one for the isothermal process, this process is also reversible and the angular-momentum-temperature is $\frac{T^E}{|\Omega|}$. Similarly, we can also construct a process where we exchange non-trivial charge-heat with a charge reservoir and find that the electrical-charge-temperature of the black hole is~$\frac{T^E}{|\Phi|}$.\footnote{These temperatures diverge where $L=0$ and $Q=0$, respectively, but this does not pose any problems, as we only ever consider processes with non-trivial charge- and angular-momentum-heat flow when these temperatures are finite.}

Note that the operational temperatures we introduced are relative to the set of processes we considered.  If in the future a new process is discovered that can be performed reversibly with a black hole and a reservoir with a different temperature (à la Maxwell's demon), then it would no longer be possible to assign a temperature to the black hole using the full set of processes. Also note that for our derivation it was essential to have a reversible process where there is heat flow between a black hole and a reservoir. Otherwise, it is not possible to assign a thermodynamic entropy to a black hole. All our framework could say is that states which can be reversibly connected by processes local on the black hole have the same entropy. For two states where this is not the case, we could only say which one has the larger entropy, but not by how much. In our framework, it is thus essential that black holes do radiate to define the thermodynamic entropy for every state of a black hole.

\paragraph{Summary.} And so, we derived black hole entropy and temperature, by applying the same procedure as we did for a rotating gas or magnetocalorics.  The main innovation in our approach is the clarity on the phenomenological origins of the entropy --- we did not need a microscopic model of the black hole, or to ``count states'' as in some statistical derivations~\cite{Strominger_1996,Gibbons_1977,Wallace_2017b}. Instead, we can cleanly separate which ingredients come from the physical model for the black holes (from general relativity and quantum field theory), which from assumptions on the processes accessible to an agent, and which simply from cranking the machinery of phenomenological thermodynamics.  In order to appreciate the contribution of our approach, it is best to compare it to other black hole entropy derivations over the decades. We will do this next, ending with a summarising table (\Cref{tab:black_hole_approaches}).

\subsection{Comparison to other black hole entropy derivations}\label{sec:discussion_literature_holes}
\paragraph{Bekenstein's derivation.} In 1973,
Bekenstein~\cite{Bekenstein_1973} derived a formula for black hole entropy from a colourful assembly of semi-classical assumptions. This worked because, independently of the rigour of the implementation, Bekenstein had a pioneering intuition for the role of information in physics. To give some context, at the time Geroch had proposed a thought experiment suggesting that one could violate the second law of thermodynamics at the black hole horizon by creating engines that converted heat into work perfectly~\cite{Geroch1971}.\footnote{Briefly, in a Geroch process, an agent adiabatically lowers a box filled with black-body radiation to the horizon of a black hole; the box radiates a bit, losing some mass, and the agent pulls back the (now lighter) box. The overall work balance of the process would match exactly the mass lost as radiation heat, according to Geroch. One key element of his derivation was the idea that at the horizon the box would have vanishing energy, as seen by the agent, stationed asymptotically far away from the black hole. This fact can be derived from general relativity.} Bekenstein believed that instead, black holes would act like heat reservoirs of a fixed temperature, and that such engines would necessarily be bound by Carnot efficiency.

To show this, Bekenstein starts by considering classical black holes, and observing that the formula for the differential relation between mass, angular momentum, area and electrical charge resembles the first law of thermodynamics. The formula is 
\begin{align}
\mathrm{d}M= \Theta \, \mathrm{d}\alpha +  \Omega \, \mathrm{d} L + \Phi \, \mathrm{d} Q ,
\label{eq:bh_first_law}
\end{align} 
where, up to normalisations, $\alpha$ is proportional to the area, $\Theta$ takes the place of an energy-temperature, $\Omega$ is the angular velocity, which, as we saw, is inversely proportional to the operational angular-momentum-temperature,  and $\Phi$ is the electric potential, which, as we saw, is inversely proportional to the electrical-charge-temperature.  In classical thermodynamics, irreversible processes are characterised by the increase of entropy, so he sets off to find a state function that fulfils this role (increasing under irreversible processes). He believes it should be a function of the area, and justifies this intuition with the fact that the black hole area only increases in time by the area theorem~\cite{Hawking_1972} (this is only true in the classical treatment of black holes, as shortly after Hawking would show that quantum black holes can evaporate~\cite{Hawking_1974,Hawking_1975}, but it was a lucky first guess). He studies in particular the process of merging of two black holes, which he postulates to be irreversible. 

After trying the square root of the area (which is proportional to the hole's irreducible mass, and appears a more likely candidate, given how entropy scales in non-relativistic objects) and finding that it need not increase under mergers, Bekenstein notes that, again by Hawking's area theorem~\cite{Hawking_1972}, the area itself is monotonically increasing under mergers. He then hypothesises that the black hole entropy is proportional to its area, and his next step is to find the proportionality constant. To do this, he now considers an irreversible Penrose process, where a quantum particle is sent towards a black hole, and attempts an information-theoretical approach to statistical entropy. He postulates that an outside observer loses one bit of information for a minimal particle sent into the black hole. A modern version of this would be to say the observer loses a fixed $h$ bits of information per particle, which then scale linearly with the number of independent and identically distributed particles sent, without trying to justify the precise number (Bekenstein writes that the bit of information corresponds to the answer to the question ``does the particle exist or not?'', which we find vague at best). 

Bekenstein attempts to compute the minimal area increase induced by this particle, to get the relation between area and entropy increase. For this, he applies classical general relativity derivations of the increase in black hole area given the intake of a spherical classical object through optimised (almost-reversible) processes. To find the minimal radius of the smallest particle, he reasons that the closest to a point-like particle would be a quantum particle, whose effective radius is given by the Compton wavelength. Plugging this semi-quantum assumption into the classical calculation, the mass of the particle cancels out, and he obtains a formula for the area increase, and therefore the proportionality constant between area and entropy, independent of the properties of the inbound particle. By analogy with usual thermodynamics, Bekenstein defines a characteristic temperature of the black hole through $\frac{\partial S}{\partial E} = \frac{1}{T}$, although he emphasises that this temperature should not be regarded as ``the'' temperature of the black hole.

Bekenstein then tests the monotonicity of entropy\footnote{This is often called the \emph{generalised second law}~\cite{Bekenstein_1974,Bekenstein_1972}, i.e., the sum of black hole entropy and the entropy outside the black hole never decreases. This is a generalisation of the second law if one does not regard the entropy of a black hole as the entropy of an ordinary thermodynamic system.} through a series of semi-classical examples, in which thermal light and harmonic oscillators are sent into the black hole; these examples use the same assumptions as his derivation, so it is not particularly surprising that they corroborate his hypothesis. Armed with the formulas for entropy and temperature, Bekenstein goes on to show that Geroch's process does not violate the laws of thermodynamics and is indeed bounded by Carnot efficiency, if we consider the black hole to act as a heat reservoir at the derived temperature.\footnote{In particular, Bekenstein argues that the box must have a finite volume, and therefore cannot be considered to reach the horizon as a point particle. In his analysis, the difference in the box's energy before and after emitting radiation, as seen from infinity, depends on its radius and on the black hole's properties, expressed by the black hole temperature, leading to the Carnot bound.}  

In our subjective opinion, the paper is a mix of good ideas under a trench coat, hammering examples to drive home the message that black hole thermodynamics is relevant, at a time when no tools existed to prove it rigorously. 
Bekenstein himself commented on the flaws of his original paper in a 1980 popular science article, suggesting that some of the incongruities foreshadowed the discovery of Hawking radiation, and that indeed many examples do not constitute a proof~\cite{Bekenstein1980}. In physics, many discoveries start with a jumble of ideas stuck together with duct tape,\footnote{See graphene for a recent (and literal) example.} and it is up to those who come later to comb through them and find a cleaner derivation from first principles. We hope to have achieved this here, but it is important to remark that none of the further theory developments, including this manuscript, would have been possible without Bekenstein's pioneering efforts. 

\paragraph{Hawking's derivation.} Prompted by Bekenstein's claims, Hawking~\cite{Hawking_1974,Hawking_1975} considered quantum fields on curved spacetime to derive  a statistically thermal (Gibbs-like) distribution for the radiation emitted by a black hole. The exponential form of the distribution is parametrised by a number $T$, which depends on the black hole's mass, angular momentum and charge (\cref{eq:bh_temp}). The operational meaning of $T$ as a temperature is given by the black hole's macroscopic equilibrium with a particle gas at that (statistical) temperature, as described above. This provides the microscopic reason why the processes we introduced have the desired properties. Hawking also postulates that the energy of the black hole equals its mass. Then, in follow-up work~\cite{Hawking_1976}, to compute the black hole entropy, Hawking applies the usual thermodynamic formula $\frac{\partial S}{\partial E} = \frac{1}{T}$, without specifying the thermodynamic processes that lead to these changes in energy and entropy. In other words, he assumes that traditional thermodynamics applies to this object. Note, however, that without specifying how we can interact with the black hole, the energy and entropy derived do not have a thermodynamic meaning; they do not relate to concepts like heat or work. The difference in our approach is that we verify that the laws of thermodynamics do indeed apply to this model of black holes, by checking that we can explore the black hole state space through a variety of specific thermodynamic processes. That way, the entropy we derive directly relates to extractable work, heat, temperature and other operational quantities.   

\paragraph{Curiel's approach.} Curiel's 2014 work~\cite{Curiel_2014} argues that even classical black holes have a non-zero temperature. The opposite is often claimed, as black holes treated purely within classical general relativity do not emit Hawking radiation. Indeed, they are treated as perfect absorbers: according to classical treatments, a black hole inside a reflective box filled with thermal electromagnetic radiation would eventually absorb all this radiation, behaving like a zero-temperature heat reservoir~\cite{Bardeen1973,Carter1973,Wald_1999}. According to Curiel, this argument is flawed, and black holes are not actually perfect absorbers: it follows from general relativity that \emph{gravitational radiation} is emitted when a black hole is perturbed by the infalling electromagnetic radiation contained in the box. This gravitational radiation can be seen as a thermodynamic coupling of the black hole with the radiation in the box, and as a form of heat emitted by the black hole. Motivated by this observation, Curiel assumes that even in purely classical considerations black holes can behave as thermodynamic systems with a well-defined entropy and non-zero temperature, and proceeds to calculate them. 

For this calculation, Curiel states general definitions for thermal coupling, heat, and free energy, which can be applied to black holes. Heat flowing into a system during a process is defined as $Q=\Delta U - \Delta F$, the difference between the changes in internal energy $U$ and free energy $F$ of the system, before and after the process.\footnote{To see the difference between his and our definition, note that we allow work to be performed on a heat reservoir (which is then dissipated inside the reservoir and cannot be reused). According to Curiel's definition, this would count as heat. That is, his approach focuses on the system transforming under a process, while we start from what it costs the user to apply some process.} The entropy of a system is then defined as $\mathrm{d}S = \frac1T \, \delta Q$, the total differential arising when the inverse temperature is used as an integrating factor for the differential heat flowing into the system. To find the values of the so-defined entropy and temperature, one must consider a process where heat flows into the black hole. For this, Curiel considers an analogue of a Carnot cycle, based on the Geroch process. The general idea of this construction is to consider a thermodynamic system (Curiel chooses a fluid) lowered on a rope to some distance from the black hole and then dropped into the black hole, leading to heat flow into the black hole. The temperature of the fluid is chosen such that this process does not change the total entropy. This ``equilibrium'' temperature, adjusted for the redshift, is taken to be the temperature of the black hole. Using the fact that both the inverse temperature and the inverse of the surface gravity $\kappa$, which for the non-rotating, non-charged black holes Curiel considers is given by $\kappa = \frac{1}{4M}$, are integrating factors of the differential heat, the temperature and entropy of a black hole are found to be proportional to the surface gravity and the area of the black hole, respectively. 

This approach assumes that a black hole can be assigned an entropy and a temperature. However, Curiel's definition of temperature can be linked to ours \emph{only} when the considerations of \cref{sec:continuous} apply: in this case, the inverse temperature of a system is indeed the integrating factor of the differential heat flowing into a system during reversible processes, and together they form the total differential corresponding to the differential entropy. But to get to this point in our approach, we first needed to find processes that reversibly explore the state space of a black hole, so that we can assign it an entropy. However, these processes require a quantum treatment, because according to Hawking's area theorem~\cite{Hawking_1972}, the area of a classical black hole treated solely within general relativity cannot decrease --- hence, any process that increases the area is not reversible. Reversible processes are also essential for us to define the temperature of a black hole. Therefore, in our approach, classical black holes are neither hot nor cold; they do not have a temperature. Nevertheless, they can still be treated as systems within our thermodynamic framework.

\paragraph{Wallace's approach.} 
A strong source of inspiration for our black hole thermodynamics application is Wallace's 2018 paper~\cite{Wallace_2017a}. Wallace starts by characterising entropy in abstract phenomenological thermodynamics. His approach is easily explained in the language of resource theories, though the term is not used in the paper. Essentially Wallace considers a state space formed by the equilibrium states of systems (as we do), parametrised by state properties  $(U, X_1, X_2, \dots)$, where $U$ is the internal energy and $\{X_i\}_i$ are other (well-behaved) state parameters, like volume, particle number, angular momentum, charge and so on. 
Then the pre-order induced on these states by a set of allowed adiabatic state transformations (what we call processes local on a system) is considered. Each of these processes has a work cost or yield corresponding to the difference in internal energy induced on the global system involved. Now Wallace looks for a monotone $S$ on this pre-order with a few desired properties related to its scaling; any function satisfying these properties can be called entropy. The main desideratum is that the entropy changes smoothly with the state parameters, $\mathrm{d}S = \alpha \, \mathrm{d}U + \sum_i \alpha_i \, \mathrm{d} X_i$, which gives us the first law  ($\mathrm{d}U = T \, \mathrm{d}S + \sum_i \lambda_i \, \mathrm{d}X_i$) and the notion of conjugate variables and temperatures. Note that this restricts the scope of Wallace's approach: we can only apply it to physical situations where we already have a well-characterised state space, which implies that we are already familiar with the physics and manipulation of the system. The second desideratum is that the entropy be additive over several systems, which gives us the usual scaling.\footnote{Note that Wallace uses finite systems as heat reservoirs to construct Carnot engines, in the regime of an infinitesimal cycle; there are no idealised unbounded heat reservoirs needed in his framework.} 

Wallace applies this approach to phenomenological black holes to find an appropriate entropy monotone. According to this approach, Wallace describes the state space of a rotating and charged black hole by $(M,L,Q)$, where $M$ is the ADM mass. He also emphasises finding physical processes that can be described as adiabatic, considering Penrose processes, among others. Wallace applies his framework to both classical (non-radiating) black holes and black holes with Hawking radiation; we recommend his review of the properties of these objects. Similarly to Bekenstein, Wallace singles out the area as a monotone of adiabatic processes of a (classical) black hole. Together with the first law of (black hole) thermodynamics in \cref{eq:bh_first_law}, in his framework of thermodynamics, this justifies saying that the area plays the role of the entropy of the black hole and the surface gravity that of its temperature, but this construction fixes the entropy only up to a monotonic function. He, therefore, argues that classical black holes, in isolation, behave like thermodynamic objects. However, because they are perfect absorbers, there is no genuine notion of thermal contact with a classical black hole, which needs to exist for a thermodynamic object. 

Indeed, for Wallace, a crucial property of a thermodynamic object is that it can be brought into thermal contact with another thermodynamic object, leading to equilibration between the two objects. This becomes possible when quantum theory is taken into account as then black holes are predicted to radiate. Radiating black holes have the problem that they are not in equilibrium states. Wallace considers several ways to model radiating black holes to keep the notion of equilibrium states and describes possibilities for the gas cylinder that contains them. The simplest way Wallace describes to bring black holes into thermal contact is to place them all in one large box, which then fills with radiation. Alternatively, considering a radiating black hole allows constructing a process akin to thermally coupling two black holes out of a process which was initially considered by Unruh and Wald~\cite{Unruh_1982,Unruh_1983}. The constructed process decreases the entropy of one black hole while increasing the entropy of the other, which makes the process resemble putting them into thermal contact. Wallace uses this process, with a small box of radiation, to build a Carnot engine running between two black holes, finding it to run at Carnot efficiency.

Wallace's approach to phenomenological thermodynamics is different in that it starts from the internal energy and obtains the work from it, whereas we start from the work cost of processes and derive the internal energy. The two approaches also differ in how black holes are modelled as thermodynamic objects. First, for us the variables $(M,L,Q)$ are initially just parameters of the state space, and then we use the global conservation laws associated with them to determine how the state changes when, for example, a system with mass $m$ is dropped into the black hole; this then leads to the conclusion that $M$ is also the internal energy. In Wallace's framework, this is exactly the opposite way around: the thermodynamic internal energy of a black hole is defined to be its ADM mass, which obeys an energy conservation law, and then by invoking this conservation law, the work during a process with a certain change of ADM mass is defined, making this approach somewhat less operational. Second, contrary to Wallace, thermal contact is not a necessary requirement for us for an object to be thermodynamic. Indeed, it does not even appear as a concept in our framework. However, we do impose a requirement similar in spirit when we define entropy, as this requires us to find reversible processes, possibly including a reservoir, connecting any two states in state space. This means that to define the entropy of a system in our approach, it must be possible to exchange heat reversibly with a reservoir, which corresponds to a notion of thermal equilibrium with the reservoir.

\paragraph{Belgiorno's application of Carath\'eodory's approach.} 
One of the first axiomatic approaches to thermodynamics was proposed by Carath\'eodory in the early 20th century~\cite{Caratheodory_1909}. This approach postulates that the state space of a thermodynamic system is defined by several real variables, and that for reversible processes\footnote{In Carath\'eodory's  approach, a process is called ``reversible'' if during the process the system does not leave the state space.} there is a differential form $\delta Q_{\mathrm{rev}}$ on the state space, expressing the heat that  flows into the system during such a process. A second postulate, which is often said to be the analogue of the second law, states in informal language that for any state in the state space, there are neighbouring states which cannot be reached by adiabatic processes, that is, processes without a heat flow into the system. It can then be shown that for the differential form $\delta Q_{\mathrm{rev}}$, there exists an integrating factor $1/T$, i.e., $\delta Q_{\mathrm{rev}} = T \, \mathrm{d}S$. The integrating factor $1/T$ is interpreted as the inverse temperature, and the function~$S$ as the system's entropy. 

Carath\'eodory's approach was applied to black holes by Belgiorno, in part with Martellini, in 2003--2004~\cite{Belgiorno_2003caratheodory,Belgiorno_2003homogeneous,Belgiorno_2004a}. For example, in~\cite{Belgiorno_2003caratheodory}, it is argued --- by analogy with a rotating and charged gas --- that $\delta Q_{\mathrm{rev}}$ is given by 
\begin{equation*}
    \delta Q_{\mathrm{rev}} = \mathrm{d}M - \Omega \, \mathrm{d}L - \Phi \, \mathrm{d}Q,
\end{equation*}
where $\Omega$ and $\Phi$ are given by \cref{eq:bh_phi,eq:bh_omega} respectively. Belgiorno then calculates the integrating factor of $\delta Q_{\mathrm{rev}}$ to find the temperature and entropy of the black hole. This does not completely fix the entropy and the temperature, but Belgiorno finds that the entropy has the form $S_{\alpha} = c_{\alpha} A^{1/(2\alpha)}$, where $A$ is the area of the horizon and $\alpha, c_{\alpha}$ are constants to be determined. The temperature is then given by $\left(\frac{\partial S_{\alpha}}{\partial M}\right)^{-1}$. Identifying this temperature with the Hawking temperature fixes the constants $\alpha = \frac{1}{2}$ and $c_{1/2} = \frac{1}{4}$. 

This approach's assumptions are different to ours: there, the existence of the differential form $\delta Q_{\mathrm{rev}}$ is postulated, whereas we use our assumptions on heat reservoirs to show that the differential heat is the same for all reversible quasi-static processes. Furthermore, while also axiomatic, this approach defines entropy in a less operational way than ours. In particular, it is difficult to give physical meaning to the undetermined constant $\alpha$, as it arises from an ambiguity when finding the integrating factor of $\delta Q_{\mathrm{rev}}$.

\begin{table}[!ht]
    \centering
{ 
\renewcommand{\arraystretch}{1.2}
\rowcolors{1}{white}{lightorange}
\small
\setlength{\tabcolsep}{4pt}
\begin{tabular}{>{\raggedright}m{0.16\textwidth}>{\centering}  m{0.12\textwidth}>{\centering} m{0.18\textwidth}>{\centering}  m{0.19\textwidth}>{\centering\arraybackslash} m{0.25\textwidth}} 

 Framework & Hawking radiation? & Necessary properties of a thermodynamic system & What is entropy? & What is the black hole temperature? \\
\bottomrule
Bekenstein~\cite{Bekenstein_1973} & No & Unclear. & A state function, monotonic under processes. & Defined by $\frac{1}{T} = \frac{\partial S}{\partial E}$. \\
Hawking~\cite{Hawking_1975,Hawking_1976} & Yes & Unclear. & A state function that satisfies $\frac{\partial S}{\partial E} = \frac{1}{T}$. & Stat.~mech.~temperature of the Gibbs state of Hawking radiation, calculated through field theory. \\
Curiel~\cite{Curiel_2014}& No & Coupling to other thermodynamic systems.  & $\mathrm{d}S = \frac1T \, \delta Q$. & Temperature of the fluid falling into the black hole, such that the total entropy does not change. \\
Wallace~\cite{Wallace_2017a}& Yes & Thermal contact with other thermodynamic objects. & A function, monotonic under adiabatic processes.  & Defined by $\frac{1}{T} = \frac{\partial S}{\partial U}$. \\
Belgiorno's application of Carath\'eodory \cite{Belgiorno_2003caratheodory,Belgiorno_2003homogeneous,Belgiorno_2004a}& Yes, to fix constants & Heat can flow reversibly into a system. & $\mathrm{d}S = \frac1T \, \delta Q_{\mathrm{rev}} $. & Inverse temperature is the integrating factor of reversible heat. \\
This work& Yes & Processes local on the system that locally connect states; processes, local on the system and/or exchanging heat with a reservoir, that reversibly connect states (\cref{sec:systems,sec:resources}). & Expresses energy ``locked'' in a system, not extractable as work. Matches  $\Delta S=\frac{Q}{T}$, where $Q$ is the heat exchanged with a reservoir at temperature~$T$.  & Temperature of a reservoir that can reversibly exchange heat with the black hole. \\       
\bottomrule
\end{tabular}
\renewcommand{\arraystretch}{1}}
   \caption[Comparison of different derivations of black hole entropy]{\textbf{Black hole entropy derivations.} Comparison of different approaches.  By ``Hawking radiation'' we mean whether the black hole, as described within each approach, radiates or not; the latter is more common for purely classical treatments of black holes.}
    \label{tab:black_hole_approaches}
\end{table}
\newpage

\clearpage
\section{Conclusions}
\label{sec:conclusion}
\begin{comment}
\end{comment}
\begin{adjustbox}{center}
\begin{tikzpicture}[x=0.0095cm,y=-0.0095cm,
  font=\footnotesize,
  t/.style={anchor=west,inner sep=1pt,align=left},
  hdr/.style={anchor=west,Magenta,inner sep=1pt},
  note/.style={anchor=west,Magenta,inner sep=1pt,font=\scriptsize},
  ar/.style={-{Stealth[length=5pt]}}]

    \node[hdr] at (60,45)   {\underline{Ingredients}};
    \node[hdr] at (280,45)  {\hyperref[sec:systems]{Section~\ref*{sec:systems}}};
    \node[hdr] at (505,45)  {\hyperref[sec:resources]{Section~\ref*{sec:resources}}};
    \node[hdr] at (790,45) {\hyperref[sec:results]{Section~\ref*{sec:results}}};
    \node[hdr] at (1100,45) {\hyperref[sec:results]{Section~\ref*{sec:results}}};
    \node[hdr] at (1400,45) {\hyperref[sec:continuous]{Section~\ref*{sec:continuous}}};
    \node[hdr] at (1670,45) {\hyperref[sec:continuous]{Section~\ref*{sec:continuous}}};
    
    \node[t] at (50,125)  {\hyperref[pos:processes:connectivity]{Connectivity}};
    \node[t] at (50,195)  {\hyperref[pos:work]{Work}};
    \node[t] at (50,315) {\hyperref[lemma:meaningless]{Complete passivity}\\\hyperref[lemma:meaningless]{(of unbounded resources)}};
    \node[t] at (380,430) {\hyperref[def:motile_theory]{Thermal reversibility}};
    \node[t] at (515,525) {\hyperref[def:scalable_theories]{Scalable \& continuous theories}};
    \node[t] at (980,625) {\hyperref[def:quasi-static]{Quasi-static processes}};
    \node[t] at (1150,715) {\hyperref[def:extension_charges]{Continuous theoretical model}};
    \node[t] at (1520,805) {Well-behaved regimes};
    
    \node[t] at (320,145) {\hyperref[def:heat]{1st law}};
    
    \node[t] at (500,145) {\hyperref[lemma:meaningless]{2nd law}};
    \node[t] at (500,210) {\hyperref[def:engines]{Heat engines}};
    \node[t] at (500,295) {\hyperref[def:landauer_box]{Landauer}\\ \hyperref[def:landauer_box]{boxes}};
    
    \node[t] at (780,175) {\hyperref[def:temperature_reservoirs]{Temperature}\\ \hyperref[def:temperature_reservoirs]{(reservoirs)}};
    \node[t] at (780,245) {\hyperref[cor:carnot_efficiency]{Carnot eff.}};
    \node[t] at (780,305) {\hyperref[def:landauer_free_potential]{Potentials}};
    
    \node[t] at (1060,160) {\hyperref[def:state_entropy]{State entropy}};
    \node[t] at (1060,225) {\hyperref[def:entropy_processes]{Process entropy}};
    \node[t] at (1060,285) {\hyperref[thm:entropy_traditional]{Trad.\ 2nd law}};
    \node[t] at (1060,345) {\hyperref[thm:Clausius]{Clausius th.}};
    \node[t] at (1060,405) {\hyperref[theorem:zeroth_law]{0th law}};
    
    \node[t] at (1390,342) {\hyperref[def:operational_temperature]{Temperature}\\ \hyperref[def:operational_temperature]{(systems)}};
    \node[t] at (1395,435) {\hyperref[def:S-T_diagram]{$S$-$\vec{T}$ diagram}};
    
    \node[t] at (1680,325) {\hyperref[def:differential_heat_work]{$\delta Q$}};
    \node[t] at (1680,385) {\hyperref[def:differential_heat_work]{$\delta W$}};
    \node[t] at (1680,443) {\hyperref[thm:TdS]{$\delta Q = T\,\mathrm{d}S$}};
    \node[t] at (1680,525) {\hyperref[thm:xdY]{Coordinate}\\ \hyperref[thm:xdY]{changes}};
    \node[t] at (1675,620) {\hyperref[thm:maxwell_relations]{Maxwell rel.}};
    
    \draw (235,88)--(265,88)--(265,222)--(145,222);
    \draw[ar] (265,148)--(305,148);
    
    \draw (413,88)--(443,88)--(443,365)--(160,365);
    \draw[ar] (443,213)--(485,213);
    
    \draw (690,88)--(720,88)--(720,455)--(375,455);
    \draw[ar] (720,245)--(765,245);
    
    \draw (970,88)--(1000,88)--(1000,553)--(520,553);
    \draw[ar] (1000,285)--(1050,285);
    
    \draw (1305,88)--(1335,88)--(1335,650)--(960,650);
    \draw[ar] (1335,390)--(1375,390);
    
    \draw (1580,88)--(1610,88)--(1610,745)--(1130,745);
    \draw[ar] (1610,443)--(1660,443);
    
    \draw (1200,835)--(1890,835)--(1890,88)--(1850,88);
    \draw[ar] (1685,835)--(1685,880);
    
    \node[t,align=center] at (1450,930) {\hyperref[par:heat_capacities]{(Meaningful) heat capacities}\\ \hyperref[par:heat_capacities]{and phase transitions}};
    \end{tikzpicture}
\end{adjustbox}

\paragraph{Main contribution: when can we apply thermodynamics to a new setting?} This manuscript introduces a method to check which thermodynamic features a given physical model will exhibit, based only on operational conditions. For example, if there are \textbf{processes local on a system $S$ connecting all states of $S$}, we can find the equivalent of \textbf{internal energy}, for the charges of interest (like energy, angular momentum, or electrical charge; \cref{thermo:def:internal_Quantity}). If in addition there are processes by which several \textbf{systems interact}, we can define heat and satisfy the \textbf{first law} (\cref{def:heat}). If the setting allows for idealised \textbf{heat reservoirs} that can be used to \textbf{reversibly} implement any state transformation in the system, we can find the \textbf{second law}, build \textbf{heat engines} and define \textbf{entropy} (\cref{def:heat_reservoir,def:engines,def:entropy,thm:Clausius}). We provide examples of resources that the user can look for in order to convert between different types of work, like Carnot cycles built from Landauer boxes, which can be used to define the temperature of reservoirs (\cref{def:landauer_box,def:temperature_reservoirs,def:Landauer-Carnot_processes}). 
We found sufficient conditions to draw \textbf{$S$-$\vec{T}$ diagrams} (\cref{def:S-T_diagram}), and identified when it is useful to represent thermodynamic processes in them; for example, we saw when we can recover the \textbf{area under a process} as the associated heat, and \textbf{the area enclosed by a cyclic process} as the extracted work (\cref{thm:diff_heat}). Finally, we investigated when we can recover classical \textbf{textbook thermodynamics} tools like coordinate changes, the familiar $\delta Q_A = T \, \mathrm{d}S$ and Maxwell relations: we found that for these, we need a leap of faith to extend our theoretical model to a \textbf{continuous} space, beyond what is physically testable, in addition to other mathematical constraints like well-behaved degeneracies  (\cref{def:extension_charges,def:differential_heat_work,thm:quasistatic_work,thm:TdS,thm:xdY,thm:maxwell_relations}).  

\paragraph{A flexible, phenomenological framework.} Taking the work~\cite{Kammerlander_2020,thermo_thesis} of Kammerlander and RR as a starting point, we generalised the framework to the case of multiple conserved charges. In doing so, we have transformed the approach to become even more operational and substrate-independent, by relying on what is accessible and significant to individual agents. One of the most relevant tools introduced in this manuscript is the \textbf{Landauer potential}, a generalisation of Helmholtz free energy that encapsulates all the work that can be extracted from a system, across different charges (\cref{def:landauer_free_potential,lemma:landauer_potential_work}).  This led us to the definition of the \textbf{operational entropy} of a state: the difference between the total internal charges and the extractable Landauer potential (\cref{def:entropy,def:state_entropy}). 
Perhaps surprisingly, we found that the seeds for the \textbf{second law} must be integrated in the definition of a \textbf{heat reservoir} --- as soon as we introduce unbounded resources like idealised heat reservoirs, we need to impose that they be \textbf{completely passive}, otherwise their existence ``breaks'' the theory by trivialising the work costs of all transformations (\cref{corollary:meaningless}). Indeed, this requirement for complete passivity of unbounded resources can itself be interpreted as a formulation of the second law, from which all other versions of the law follow (\cref{thm:entropy_traditional,theorem:second_law,thm:Clausius}). This requirement will be familiar to readers coming from quantum resource theories: it is equivalent to saying that free resources must be completely passive so as not to trivialise the theory.  

\paragraph{Thermodynamics is an onion.} 
Our framework shows that whether a situation can be described by thermodynamics is not a binary question; rather, thermodynamic concepts come in layers: some concepts, like heat or internal charge, are at the core of thermodynamics. They require only minimal assumptions and therefore apply in a wide range of settings. Other familiar notions, like heat capacities or Maxwell relations, turned out to sit in the outer layers of the onion and apply only under many more assumptions. This makes them much less \emph{fundamental} than the former; see the diagram at the start of this section for all the layers we uncovered. Surprisingly, we found that most thermodynamic concepts do not require a continuous state space, contrary to what the standard treatment of thermodynamics suggests. Instead, they can be derived from a discrete set of states and  processes that an agent can perform on the system, placing them on firm operational ground. For example, differentials like $T\,\mathrm{d}S$ are not fundamental to thermodynamics. The minimality of the framework also clarifies which features of thermodynamic systems depend on which assumptions. It should thus not be surprising that concepts like the heat capacity, which are in the outer layers, may not have their usual properties when thermodynamics is applied outside a well-behaved regime. For example, non-negativity of the heat capacity relies on the assumption that certain quantities like internal energy and entropy are extensive (scaling with system size)~\cite[Ch.~8]{Callen_1985}. Black holes violate this assumption, as their entropy generally grows with the square of their mass (\cref{sec:blackhole}) and is thus not extensive, which can make their heat capacity negative, i.e., they may cool down while absorbing heat. If extensivity were instead already hard-coded into the framework, it would be impossible to even state this dependence.

\paragraph{Applications.} To illustrate how we can apply different layers and requirements of thermodynamics depending on the setting, we studied the examples of an ideal rotating gas (\cref{sec:rotating-gas}), magnetocalorics (\cref{sec:magnetocaloric}), and black holes (\cref{sec:blackhole}). In the case of the ideal rotating gas, the traditional assumption that heat reservoirs only exchange energy is too restrictive, and we must allow them to also exchange angular momentum; on the other hand we can apply the smooth continuous treatment to this example, recovering textbook thermodynamic properties. This was also the case for magnetocalorics, where, without using a microscopic mechanistic model for the behaviour of the material, we can still derive thermodynamic properties analogous to those of an ideal gas based on experimental evidence. Black holes admit the same treatment, but can exhibit properties that are very much not traditional, from a thermodynamic perspective: for example, they can have a negative heat capacity. Hence, even when put in contact with a heat reservoir for an arbitrarily long time, they do not reach a stable equilibrium~\cite{Hawking_1976}. It was thus crucial that we did not assume the existence of such an equilibrium with a reservoir.\footnote{See also the remarks on the zeroth law preceding \cref{theorem:zeroth_law} and on equilibration in \cref{sec:continuous}.} Instead, we merely assumed the existence of reversible processes (\cref{def:motile_theory}), which require contact with a heat reservoir only for a limited time. These processes suffice to assign an entropy to the black hole. If such a process is isothermal, we say that the black hole is in \emph{operational equilibrium} with the reservoir (\cref{def:operational_temperature}). This notion of equilibrium is all that is needed to assign a temperature to the black hole. To avoid repetition, more conclusions for each example can be found in the respective sections.

\subsection{Outlook and open questions} 
\paragraph{Thermodynamics as a guide to new theories.} Thermodynamics has not only survived the two big revolutions in physics that led to general relativity and quantum theory, respectively, but has also played a crucial role in testing the consistency of these theories. An example in general relativity is provided by Einstein's and Bondi's considerations. In Bondi's version, a bucket with excited atoms is lowered in a gravitational field and the light emitted by them (as well as the bucket with the now de-excited atoms) is sent back up. If there were no redshift, the light could excite the atoms again, completing the cycle --- and since the excited atoms are heavier than the de-excited ones, work could be extracted in each cycle, yielding a perpetual motion engine~\cite{Einstein_1911,Bondi_1986},~\cite[Sec.~7.2]{Misner_1973}. Also, considerations around black-body radiation and specific heats paved the way to the discovery of quantum theory~\cite{Planck_1901,Einstein_1905,Einstein_1907,Klein_1967}. A very prominent example is the role thermodynamics played in Bekenstein's work~\cite{Bekenstein_1972,Bekenstein_1973}, which in turn led to the discovery of Hawking radiation~\cite{Hawking_1974,Hawking_1975} (\cref{sec:discussion_literature_holes}).

The arguments about black holes were only possible because thermodynamic reasoning was able to consistently describe both classical and quantum processes. While the former alone allow for certain qualitative statements, such as the monotonic relation between the area and the entropy of black holes, the quantitative ones, e.g., about their temperatures, would not have been possible. In our framework, the reason is that classical processes are not enough to explore the entire state space reversibly. Indeed,  heat exchange processes, which require quantum physics, are needed to decrease the horizon area (for details, see the paragraph on operational temperatures in \cref{sec:blackhole}, and our remarks on Curiel's approach in \cref{sec:discussion_literature_holes}).

Given that thermodynamics was so powerful in helping us understand the interplay between general-relativistic and quantum effects around black holes, one may expect that it can yield further insights that advance our fundamental understanding of physics and help in the search for novel theories, notably a theory that unifies quantum theory and general relativity~\cite{Jacobson_1995,Bousso_2002}. In the following, we discuss some concrete questions that may benefit from further thermodynamic scrutiny, as well as potential extensions and applications of the present framework.

\paragraph{Dividing the world into subsystems.} One question concerns the splitting of the world into subsystems (mereology). Whenever we are applying physical reasoning to study objects, from quarks and atoms to pendulums and black holes, we need to single out these objects as subsystems from the rest of the world. However, the splitting is rather arbitrary~\cite{Zanardi_2004,Kraemer_2018,AliAhmad_2022}. For example, if we regard an atom as an excitation of underlying fields, we need to identify a particular excitation, which is challenging because the fields generally can have many indistinguishable excitations. In addition, we need to specify a level of detail. For instance, we may regard the degrees of freedom of the quarks in an atom as a separate subsystem from those of the electrons. The bottom line is that there is generally no clear-cut way to single out subsystems. For macroscopic objects such as parts of an engine or astrophysical objects, this question becomes even more difficult, as they inevitably interact with their environment (e.g., through the long-range gravitational interaction). More fundamentally, in gauge theories and in general relativity, spacelike separated regions are not separate subsystems in the usual sense, because constraints prevent their phase space from factorising~\cite{Donnelly_2016,Donnelly_2016_2}. Importantly, this is not an obstacle for thermodynamic considerations, as thermodynamics merely requires that the thermodynamic states can be chosen independently. 
Thermodynamics may thus serve as a more generous criterion for any proposed subdivision of the world into subsystems. As an illustration, a black hole together with the radiation in a cylinder is a valid subsystem (\cref{sec:blackhole,appendix:black-hole:thermo}). A bare black hole, in contrast, is hard to regard as one: its state determines the radiation it emits, so that there are no well-defined processes by which an agent could act on the black hole alone.

\paragraph{Correlations.} Related to the question of finding subsystems within a larger theory is the matter of how to address correlations between those systems.
Currently, the only way to describe correlations in our framework is to model two correlated physical systems as a single atomic thermodynamic system.  Otherwise, if the user models two systems, they are expected to be uncorrelated at the start and end of every process. This restriction is implicitly assumed in traditional, macroscopic thermodynamics, and the approach of ``one atomic system''  can in principle be applied to quantum systems as well. Nevertheless, it makes it very awkward to model settings where correlations play an important thermodynamic role. This includes for example correlations between an observer's memory and the system of interest, which can be leveraged to improve the work efficiency of thermodynamic processes~\cite{delRio2011} or the correlations built up after successive uses of the same 
heat reservoirs~\cite{Bera_2017}, which can lead to apparent violations of thermodynamic laws. As we explain ahead, it also makes it hard to model fluctuations in work costs and other non-classical settings. 
We believe that the next big step in developing our approach is to generalise it so that it can explicitly  model correlations between systems: classical, quantum or post-quantum. 

\paragraph{Non-deterministic work.} Although this is not treated here, our intuition is that the framework can be easily generalised (by which we mean within 2--4 years of work) to non-deterministic settings, where work costs of processes can fluctuate and are modelled by random variables~\cite{Jarzynski_1997,Crooks_1999}. One possible approach is to apply probability theory as a layer on top of the framework, for example as described in~\cite{delRio2015}; we would suggest trying that before building in probabilistic costs from scratch in the thermodynamic theory. We suggest this because probability is an information-theoretical tool designed to model agents' limited information, and is, in our understanding, rarely related to intrinsic physical properties of Nature: digging into the physical reason for non-deterministic work costs of processes, the blame usually lies in correlations formed between the batteries used, the systems of interest, and an environment that the user may or may not model explicitly. For example, in quantum treatments of thermodynamics, we can model explicit quantum batteries like harmonic oscillators where work is stored, and the single-shot ``work cost'' of a process can be measured through a measurement on this battery (which is hardly operational) or through how well the battery performs in further uses. Therefore a classical random variable might not be the best tool to model work costs that fluctuate for physical reasons. Quantum and classical batteries can already be modelled in the present framework for cases where we can neglect correlations between the battery and other systems --- but those are not the interesting cases. Therefore we believe that apart from the patch-up solution described above, the best way to describe non-deterministic work and fluctuations beyond the macroscopic limit of thermodynamics is through addressing correlations between systems directly in the framework.  This might require changing our definition of a process, as explained in the next paragraph.

\paragraph{Quantum processes and generalised process theories.} 
Despite our best efforts to justify and layer them, we  still wonder whether all the present assumptions of our framework are necessary. For example, in our definition, any process has a well-defined fixed initial state and a fixed final state (\cref{pos:processes}). This enforces determinism and, at first sight, seems not to allow for the treatment of stochastic dynamics. Note, however, that the underlying dynamics of a process may still be governed by stochastic or even quantum-mechanical laws. Indeed, it is standard to apply thermodynamics to processes that, at the microscopic level, are inherently quantum, such as black-body radiation, superconductivity and Hawking radiation. This is because the assumption of determinism only concerns macroscopic quantities, such as work, heat and the conserved charges. It is thus unproblematic within the usual domain of application of thermodynamic arguments. Nonetheless, one may be more ambitious and move to a ``fully quantum'' treatment, where even these charges are described by quantum theory. Charges might then, for instance, be non-commuting~\cite{Yunger_Halpern_2016,Guryanova_2016,Lostaglio_2017,Hinds_Mingo_2018,Popescu_2020,Majidy_2023} and thus could not simultaneously have definite values (even for an agent with maximal information). Also, because we defined internal charges (\cref{thermo:def:internal_Quantity}) via the work cost, the latter could no longer be deterministic (see  the discussion following \cref{pos:work}, as well as~\cite{Talkner_2007,Aberg_2013,Horodecki_2013,Perarnau_Llobet_2017,Aberg_2018}). One option to achieve a quantum treatment of processes (and beyond) is to follow the generalised process theory approach (for reviews on generalised process and probabilistic theories, known as GPTs, see for example~\cite{plavalaGeneralProbabilisticTheories2023,janottaGeneralizedProbabilityTheories2014b,selbyGeneralisedProcessTheories2025}). A potential starting point is to promote some observables in a process theory to charges of interest (analogous to angular momentum or energy), and verify whether the theory is compatible with systems that act as batteries for each charge. This is also a way to test a given GPT for physicality: does it respect thermodynamics? If we are being bold, we can try to weave an operational, thermodynamic constraint to simplify axiomatic derivations of quantum theory in the panorama of GPTs.

\paragraph{Multiple observers and agents.} Finally, another fundamental question relates to observers. Both in quantum theory and in gravity, it is natural to describe the world not from a hypothetical outside viewpoint, but from the viewpoint of an observer~\cite{Everett_1957,Gibbons_1977_2,Susskind_1993,Rovelli_1996,Fuchs_2014,Witten_2024_2,Hausmann_2025}. In quantum theory, this is suggested by considerations around Wigner's friend~\cite{Wigner_1961,Deutsch_1985,Frauchiger_2018,Brukner_2018,Bong_2020,Nurgalieva_2020,Schmid_2023}, and in gravity by the fact that nobody can probe a closed universe from outside~\cite{Chandrasekaran_2023,Witten_2024}, and by recent arguments that the Hilbert space assigned to such a universe is one-dimensional~\cite{Marolf_2020,McNamara_2020,Usatyuk_2024,Abdalla_2025,Harlow_2026}. If one has multiple observers, which is typical, this raises the question of how their views are related~\cite{Angelo_2011,Giacomini_2019,Nurgalieva_2019,Vilasini_2019,Vanrietvelde_2020,Krumm_2021,Hausmann_2026}. This question may be studied from a thermodynamic perspective~\cite{Hoehn_2023,DeVuyst_2025}. In the framework we presented, one can treat different observers as different ways to describe the world by a consistent thermodynamic theory. An example is the Gibbs paradox of \cref{fig:gibbs}~\cite{Gibbs_1875,Jaynes_1992}, where one description has a higher level of detail than the other. In this case, the two observers can still identify certain objects that are in their common description, such as the container and the gas in each of its compartments. However, this might not be the case in quantum settings where the Heisenberg cut varies dramatically across observers, like the Wigner's friend thought experiment, or in philosophical thought experiments in epistemology, like the Sleeping Beauty problem~\cite{Elga_2000,Lewis_2001}. It would thus be interesting to explore whether thermodynamic considerations still impose certain compatibility conditions between their descriptions. Since thermodynamic processes involve actions performed on a system rather than passive observations, we will speak of agents rather than observers here. To find such compatibility conditions, we are curious to extend  our framework to settings where several agents, with  access to different sets of processes and  descriptions of the same physical substrate, can communicate with each other. We can then study which physical constraints may prevent the agents  from building a perpetual motion engine by cooperating, even in cases where their descriptions cannot be combined into a single one.  

What all these questions have in common is that agents, and their actions on the world around them, play a crucial role. This operational approach, although only implicit in the original formulations of thermodynamics, may well be what made thermodynamics survive the big revolutions in physics. And it is a good reason to believe that thermodynamics will also survive the next ones.

\begin{center}
\vspace{0.7cm} 
\noindent\makebox[\linewidth]{\rule{0.7\textwidth}{0.4pt}}
\vspace{0.7cm}    
\end{center}

%-------------Appendix--------
\newpage
\appendix
\phantomsection
\addcontentsline{toc}{section}{Appendix}

\crefalias{section}{appendix}
\crefalias{subsection}{appendix}
% \addcontentsline{toc}{section}{\sc{Appendix}}

\section{Black hole physics, the fine print}
\label{appendix:black-hole}
In this appendix, we give a short review of basic black hole physics. This includes the description of the metrics for non-rotating (Schwarzschild solution) and rotating (Kerr-Newman solution) black holes.

\subsection{Schwarzschild metric}
\begin{figure}
    \centering
    \includegraphics{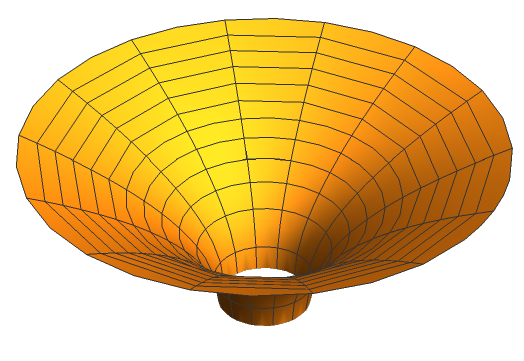}
    \caption[Flamm's paraboloid]{\textbf{Flamm's paraboloid.} Visualisation of the curvature of the Schwarzschild metric outside of the event horizon, called Flamm's paraboloid~\cite{Flamm_2015}.
    This visualisation considers Schwarzschild space for $t = \mathrm{const.}, \theta = \pi/2$; the height of the surface as a function of the remaining coordinates $r,\phi$ is given by $w = 2 \sqrt{r_s(r-r_s)}$. 
    This surface has the property that distances measured on the paraboloid correspond to distances measured in the Schwarzschild metric.}
    \label{fig:flamms_paraboloid}
\end{figure}

The Schwarzschild metric is the most general spherically symmetric, static, and asymptotically flat solution to the vacuum Einstein equation, and can be applied to describe the region outside a non-rotating, non-charged black hole~\cite{Schwarzschild_1916}. For the derivation of the Schwarzschild metric, see, for example,~\cite{wald1984general}. The curvature of the Schwarzschild metric can be visualised with Flamm's paraboloid (\Cref{fig:flamms_paraboloid})~\cite{Flamm_2015}.

Formally, the metric is given by\footnote{As in the main text, we use natural units, i.e., $G = c = \hbar = k = 4\pi\varepsilon_0 = 1$. The metric signature is $(-,+,+,+)$.}
\begin{align}
    \begin{split}
        \mathrm{d}s^2 &= 
        - \frac{r-2M}{r} \, \mathrm{d}t^2 + \frac{r}{r-2M} \, \mathrm{d}r^2 + r^2 \, \mathrm{d}\Omega_2^2,
    \end{split}
\end{align}
where $\mathrm{d}\Omega_2^2$ is the metric on the unit two-dimensional sphere in three-dimensional Euclidean space and $M$ is a parameter with units of mass. Note that $M$ at this point is simply a parameter of the solution and does not need to be the mass of the spherically symmetric body. Later we will see that one can indeed identify the parameter $M$ with the black hole mass, and there is a corresponding energy conservation law. A first indicator for this is that for $r \gg 2M$ the geodesic equation for a massive particle of mass $m$ reduces to the standard Newtonian equation of motion of a particle in the field of a spherically symmetric mass $M$: 
\begin{equation}
    m \ddot{\vec{x}} = -\frac{mM}{r^2}\vec{e}_{r}.
\end{equation}

\paragraph{Singularities.}

The Schwarzschild metric has two singularities (points where the metric coefficients diverge): $r = 0$ and $r = 2M$.
There are two distinct ways to explain the singularities of the metric. First, it may be that the chosen coordinates are not well-suited to adequately describe that region of spacetime. This is the case for the singularity at $r = 2M$, as there are no coordinate-independent quantities which diverge at that point.\footnote{For a choice of coordinates where there is no singularity at $r = 2M$ see~\cite{Harlow_2016,wald1984general}.} Second, the singularity can be real, i.e., lead to a divergence of a physical observable. As $r \to 0$, the tidal forces, characterised by the fully contracted Riemann tensor $R_{abcd}R^{abcd}$, diverge to infinity. This means that any object in the vicinity of $r = 0$ would be pulled apart.

Even though there is no spacetime singularity at $r = 2M$, the metric exhibits some interesting properties in that region.
At $r = 2M$ the coefficients corresponding to $\mathrm{d}r^2$ and $\mathrm{d}t^2$ change signs. This means that $r$ becomes \textit{timelike} and $t$ becomes \textit{spacelike}, and for $r < 2M$ one cannot prevent falling further into the black hole, just as one cannot prevent travelling further in time. Therefore, nothing can escape the surface $r = 2M$, not even massless particles such as light. In other words, no point inside the region bounded by the surface can send a signal to any observer outside. We call such a surface an \textit{event horizon}. For the Schwarzschild geometry of spacetime, its location is also commonly referred to as the \textit{Schwarzschild radius} $r_s = 2M$. If a spherically symmetric mass is compacted to a region of size smaller than its Schwarzschild radius, it becomes a black hole.

\paragraph{Redshift.}
Another important feature of the Schwarzschild metric is the gravitational redshift. Let us consider a spacetime curve with fixed $r$. The closer we are to the horizon $r \to 2M$, the shorter is the proper time $\Delta s$ corresponding to a fixed interval of coordinate time $\Delta t$. Therefore, an observer infinitely far away from the black hole will see the clocks of an observer at fixed $r$ run slower than his own, and the frequency of a light signal sent out from $r$ will be redshifted. More precisely, a signal of energy $E$ of an emitter at $r$ is redshifted, for an observer at infinity, to 
\begin{equation}\label{eq:bh_red_shift}
    \sqrt{\frac{r-2M}{r}} E = \alpha E, 
\end{equation}
where $\alpha = \sqrt{(r-2M)/r}$ is called the redshift factor.

\subsection{Kerr-Newman metric}

The black holes that are described by the Schwarzschild solution cannot rotate and have no charge. The rotating solutions were found by~\citet{Kerr_1963} and later generalised by~\citet{Newman_1965} to charged solutions.
These solutions are parametrised by three parameters $(M,L,Q)$ and given by 
\begin{align}
\begin{split}
     \mathrm{d}s^2 = &-\left(\frac{\Delta - (L^2/M^2) \sin^2(\theta)}{\Sigma}\right) \, \mathrm{d}t^2 - \frac{2L\sin^2(\theta)\left(r^2+L^2/M^2-\Delta\right)}{M\Sigma} \, \mathrm{d}t\,\mathrm{d}\phi \\&+ \left(\frac{\left(r^2+L^2/M^2\right)^2-\Delta (L^2/M^2) \sin^2(\theta)}{\Sigma}\right)\sin^2(\theta)\,\mathrm{d}\phi^2 + \frac{\Sigma}{\Delta} \, \mathrm{d}r^2 + \Sigma \, \mathrm{d} \theta^2,
\end{split}
\end{align}
where
\begin{align}
    \begin{split}
        \Sigma &= r^2 + (L^2/M^2) \cos^2(\theta),\\
        \Delta &= r^2 + L^2/M^2 + Q^2 - 2 Mr.
    \end{split}
\end{align}
Let us discuss some properties of these solutions.
In the case $L = Q = 0$, the Kerr-Newman metric reduces to the Schwarzschild metric. Additionally, this solution is stationary, axisymmetric, i.e., the solution is symmetric under rotations around the rotation axis of the black hole, and asymptotically flat, i.e., for $r \to \infty$ the spacetime geometry approaches Minkowski space in spherical coordinates~\cite{wald1984general}.

\paragraph{Singularities.}
The Kerr-Newman metric components diverge for $\Sigma = 0$ and $\Delta = 0$. Similarly to the singularities of the Schwarzschild solution, one of them ($\Delta = 0$) is an artefact of the choice of the coordinates, and the other ($\Sigma = 0$) is a real spacetime singularity. For $\Sigma = 0$, it can be shown that for every geodesic with $r\to 0$ and $\theta = \frac{\pi}{2}$ the curvature diverges~\cite{wald1984general,Hawking_1973}.

\paragraph{Ergosphere.}

The Kerr-Newman spacetime gives rise to the \emph{ergosphere}, which is a region outside the rotating black hole's event horizon. Physically, the ergosphere is the set of the points that cannot appear static with respect to an outside observer at a great distance. Formally, this is because the time-translation Killing field\footnote{A vector field on a Lorentzian manifold which preserves the metric.} $\frac{\partial}{\partial t}$ becomes spacelike in the region~\cite{wald1984general}:
\begin{equation}
    \left(\frac{\partial}{\partial t}\right)^{a} \left(\frac{\partial}{\partial t}\right)_a = \frac{(L^2/M^2) \sin^2(\theta) - \Delta}{\Sigma} > 0.
\end{equation}

\begin{figure}
    \centering
    \includegraphics[width=0.5\textwidth]{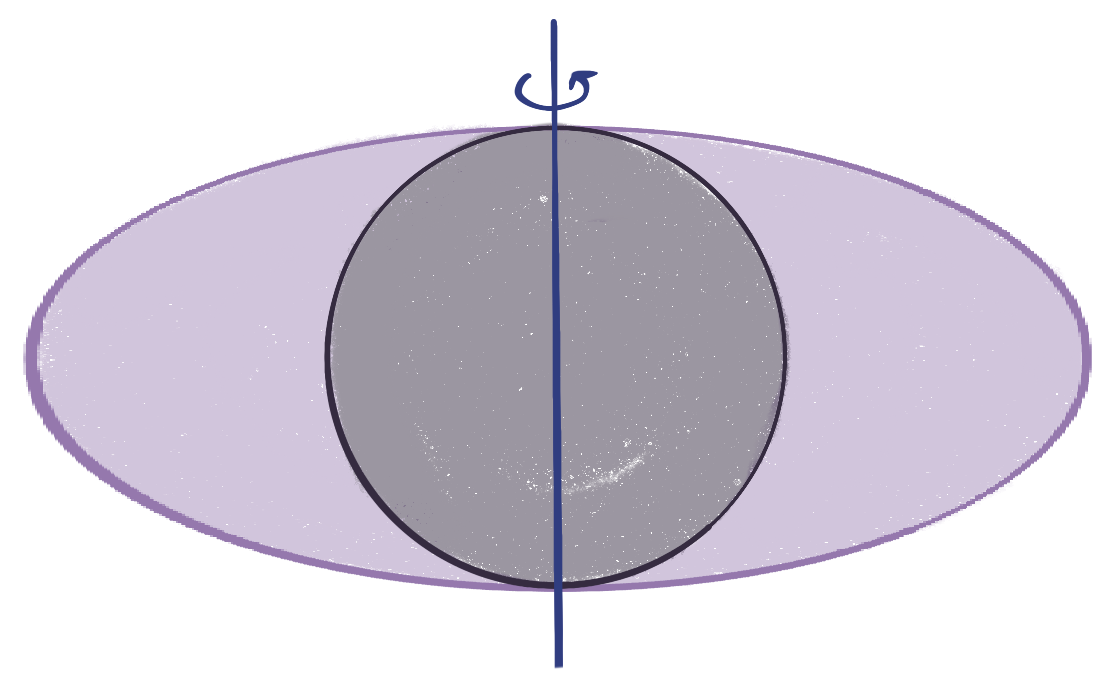}
    \caption[Ergosphere]{\textbf{The cross section of the ergosphere of a black hole.} The purple region is the ergosphere of the black hole and the grey region is the interior of the event horizon.}
    \label{fig:ergosphere}
\end{figure}

The ergosphere is thus the region parametrised by
\begin{equation}
     r_{+} \coloneqq M + (M^2 - L^2/M^2 - Q^2)^{1/2} < r < M + (M^2 - Q^2 - (L^2/M^2) \cos^2(\theta))^{1/2}.
\end{equation}
The radius $r_{+}$ is usually called the \emph{outer event horizon} (there is also an \emph{inner horizon}, but this horizon is not relevant for our considerations). The cross section of the ergosphere of a black hole can be seen in~\Cref{fig:ergosphere}.

The energy of a particle at infinity can be defined as the negative of the scalar product between $\frac{\partial}{\partial t}$ and the four-momentum of the particle $\mathbf{p}$; it is conserved along geodesics, and if a particle decays, the sum of the four-momenta of all decay products is equal to the four-momentum of the decaying particle. As $\frac{\partial}{\partial t}$ is spacelike in the ergosphere, the energy can become negative. This property will be important once we consider processes acting on the black hole, as this allows us to extract rotational energy from a black hole~\cite{Penrose_1971}.

\subsection{Black hole evaporation}
In the following, we want to give some insight into how Hawking radiation emerges, but we do not attempt to give a complete derivation, which can be found in~\cite{Hawking_1975,Harlow_2016}. 
We consider a scalar field quantum-mechanically on the Schwarzschild background. Physically speaking, fixing the background means that we treat the scalar field as a test field, i.e., we neglect its backreaction on the geometry. 

Let us consider the equation of motion for a massless free scalar field in a Schwarzschild background spacetime
\begin{equation}
    \frac{1}{\sqrt{-g}}\partial_{\mu}(\sqrt{-g} g^{\mu \nu} \partial_{\nu} \chi) = 0.
\end{equation}
We can write the field in modes
\begin{equation}
    \chi = \sum_n (f_n a_n + f_n^* a_n^{\dagger}),
\end{equation}
where $a_n$ and $a_n^{\dagger}$ are the annihilation and creation operators respectively.
As the Schwarzschild geometry is spherically symmetric, we can consider modes of the form 
\begin{equation}
    f_{\omega l m} = \frac{1}{r} Y_{lm}(\theta, \phi) e^{-i\omega t} \psi_{\omega l}(r).
\end{equation}
Now all the physics of the problem is described by $\psi_{\omega l}(r)$, which has to fulfil the effective Schr\"odinger equation 
\begin{equation}
    - \frac{\mathrm{d}^2}{\mathrm{d}r^2_*} \psi_{\omega l} + V(r) \psi_{\omega l}=\omega^2 \psi_{\omega l},
\end{equation}
where $r_{*} = r + \ln(|r-1|)$ is the \emph{tortoise coordinate}, and we move to rescaled units such that $r_s = 1$ for the discussion of the potential; from \cref{eq:bh_temp_rad} on, we return to the usual natural units. The potential $V(r)$ is given by 
\begin{equation}\label{eq:tunnel_barrier}
    V(r) = \frac{r-1}{r^3} \left(l(l+1) + \frac{1}{r}\right).
\end{equation}

This potential has the asymptotic behaviour
\begin{equation}
    V \approx \begin{cases}
    \frac{l (l+1)}{r_*^2} \ &r_{*} \to \infty, \\
    (l^2 + l + 1)e^{r_* -1 } \ &r_{*} \to -\infty.
    \end{cases}
\end{equation}
This potential vanishes polynomially at spatial infinity and exponentially at the event horizon, with a potential barrier in the middle, whose height scales with $l^2$. The potential for the first three $l$ can be seen in \cref{fig:V_radiation}.

\begin{figure}
    \centering
    \begin{tikzpicture}
    \draw[black, thick] (0,0) node[below] {$i^{-}$} -- node[right] {$J^{-}$}  (3,3) node[right] {$i^{0}$}  --node[right] {$J^{+}$}  (0,6) node[above] {$i^{+}$};
    \draw[black, wavy] (0,6) -- (-6,6)  node[above] {$i^{+}$};
    \draw[black, thick] (-6,6) -- node[left] {$J^{+}$} (-9,3) node[left] {$i^{0}$} -- node[left] {$J^{-}$} (-6,0) node[below] {$i^{-}$};
     \draw[YellowOrange, ultra thick, ->] (1.5,1.5) -- (0.5,2.5) node[pos=0.5, sloped,above] {B};
     \draw[Blue, ultra thick, <-] (1.5,4.5) -- (0.5,3.5) node[pos=0.5, sloped,above] {C};
     \draw[BrickRed, ultra thick, ->] (-1.5,1.5) -- (-0.5,2.5) node[pos=0.5, sloped,above] {A};
    \draw[ForestGreen, ultra thick, <-] (-1.5,4.5) -- (-0.5,3.5) node[pos=0.5, sloped,above] {D};
     \draw[black, wavy] (-6,0) -- (0,0);
    \draw[black, dotted] (0,0) --  (-6,6);
    \draw[black, dotted] (-6,0) --  (0,6);
    \end{tikzpicture}
    \caption[Penrose diagram of a black hole]{\textbf{Penrose diagram of a black hole.} The scattering modes in the Penrose diagram of a Schwarzschild black hole. The arrow (A) symbolises particles coming from the white hole, a region which matter can only exit; the arrow (B) symbolises particles coming from $J^{-}$, the past lightlike infinity; the arrow (C) symbolises particles scattered to $J^{+}$, the future lightlike infinity; and the arrow (D) symbolises particles scattered to the black hole horizon.
    }
    \label{fig:rad_scattering}
\end{figure}
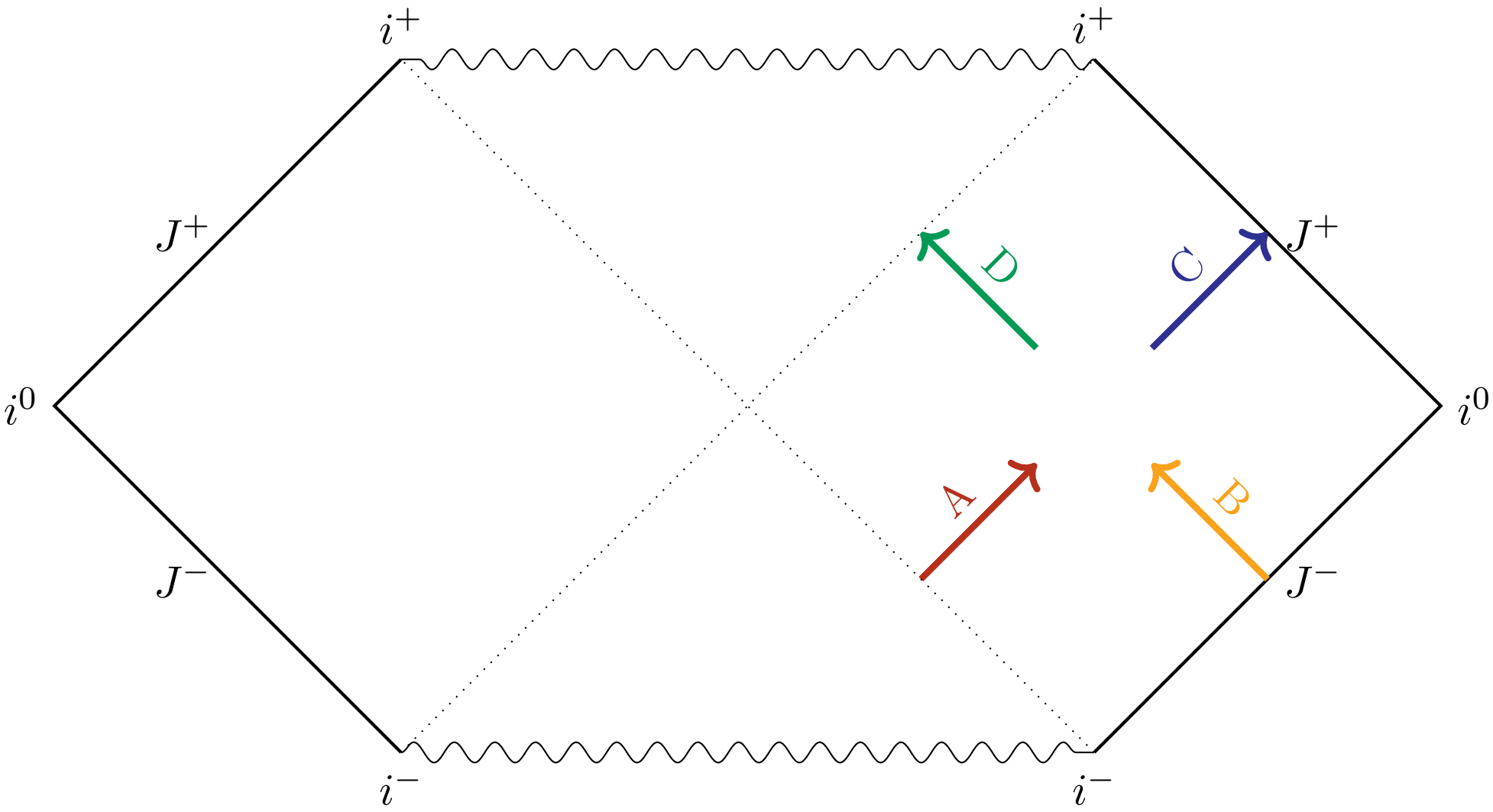

\begin{figure}
    \centering
    \definecolor{Vzero}{rgb}{0.368,0.507,0.710}
    \definecolor{Vone}{rgb}{0.881,0.611,0.142}
    \definecolor{Vtwo}{rgb}{0.560,0.692,0.195}
    \begin{tikzpicture}
    \node[anchor=south west,inner sep=0] (plot) at (0,0) {\includegraphics[width=\textwidth]{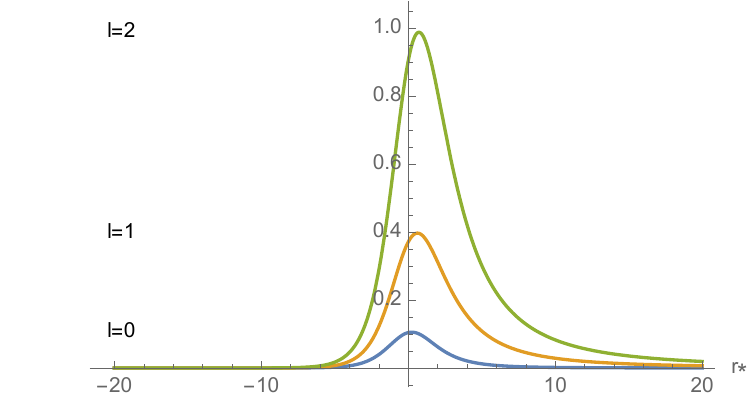}};
    \begin{scope}[x={(plot.south east)},y={(plot.north west)}]
        \fill[white] (0.13,0.15) rectangle (0.20,0.97);
        \node[inner sep=0, text=Vtwo] at (0.582,0.469) {$l=2$};
        \node[inner sep=0, text=Vone] at (0.583,0.215) {$l=1$};
        \node[inner sep=0, text=Vzero, anchor=base] at (0.589,0.032) {$l=0$};
    \end{scope}
    \draw[BrickRed, ultra thick, ->] (6,5.3) -- (7.5,5.3) node[pos=0.5, above] {A};
    \draw[ForestGreen, ultra thick, <-] (6,4) -- (7.5,4) node[pos=0.5, above] {D};
    \draw[Blue, ultra thick, ->] (10,5.3) -- (11.5,5.3) node[pos=0.5, above] {C};
    \draw[YellowOrange, ultra thick, <-] (10,4) -- (11.5,4) node[pos=0.5, above] {B};
\end{tikzpicture}
    \caption[Potential for Hawking radiation]{\textbf{Potential for Hawking radiation.} The potential $V$ as a function of $r_*$ for $l = 0,1,2$. The arrow (A) symbolises particles coming from the white hole, the arrow (B) symbolises particles coming from $J^{-}$, the arrow (C) symbolises particles scattered to $J^{+}$ and the arrow (D) symbolises particles scattered to the black hole horizon.}
    \label{fig:V_radiation}
\end{figure}
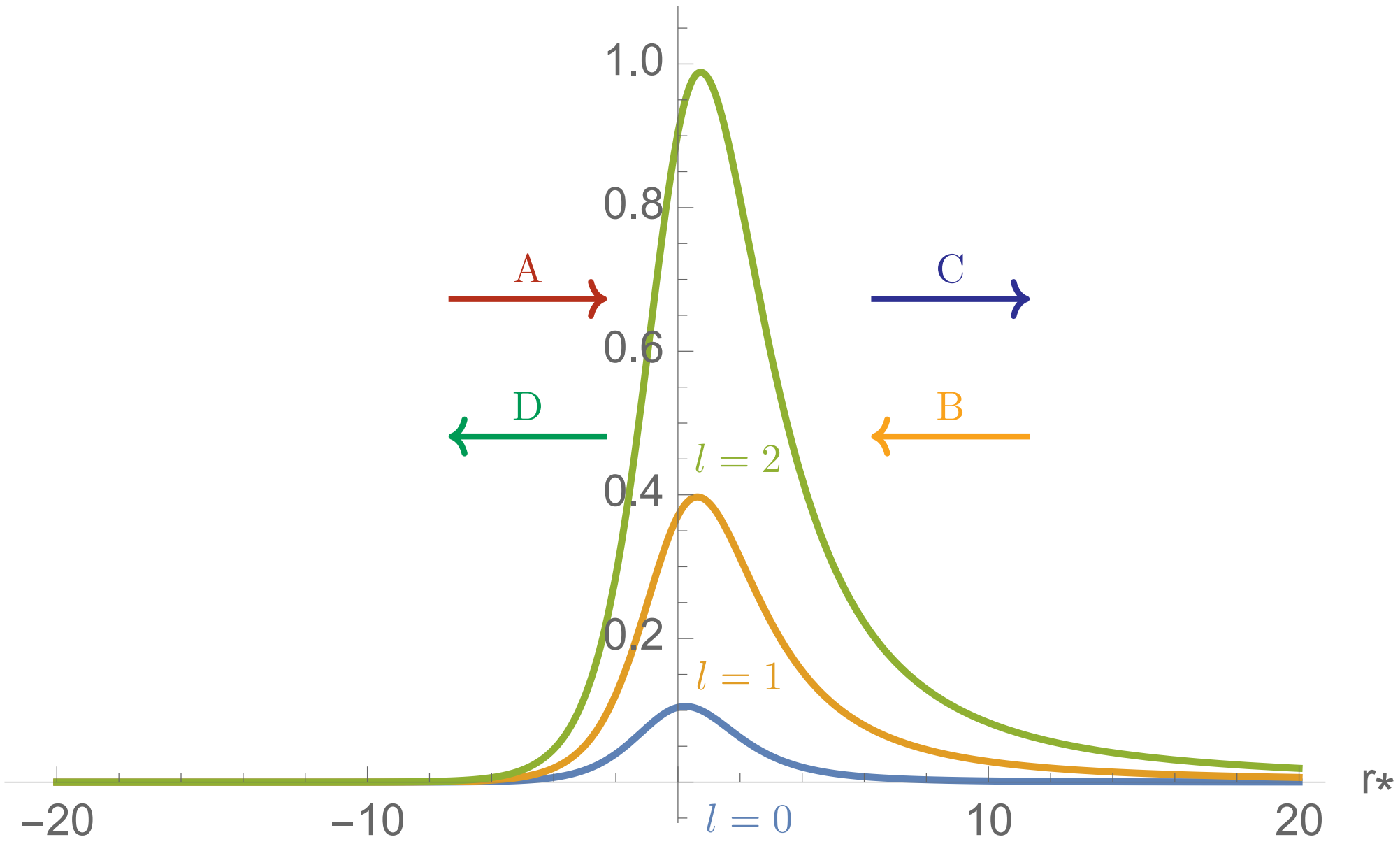

If one just considers the Schr\"odinger equation, the problem reduces to a scattering problem. Particles can either come from the white hole at $r_{*} \to - \infty$ or from $J^{-}$ at $r_{*} \to \infty$. These particles can either be scattered to the black hole horizon at $r_{*} \to - \infty$  or scattered to $J^{+}$ at $r_{*} \to \infty$. This is graphically shown in \cref{fig:rad_scattering}, where the red arrow indicates particles coming from the white hole, the orange arrow indicates particles coming from $J^{-}$, the blue arrow indicates particles scattered to $J^{+}$ and the green arrow indicates particles scattered to the black hole horizon.

Above we discussed the massless free field in the static Schwarzschild background. 
However, real black holes have a different spacetime geometry, where outside of the collapsing mass shell we have Schwarzschild space and inside we have Minkowski space. 
In Minkowski space, the solutions to the massless free scalar field equations are just plane waves. 
Therefore, we must apply continuity conditions at the boundary between the Schwarzschild modes and the plane wave solutions of Minkowski space. 
These conditions are complicated by the fact that we do not have global time-translation symmetry, which means that purely positive (or negative) frequencies outside of the shell can be a mix of negative and positive frequencies inside the shell and the other way around. 
We now consider a quantum state where there are no particles inside the shell, which means that the quantum state is annihilated by the Minkowski annihilation operators.
However, because positive and negative frequencies are mixed, the state outside of the shell will not be empty but populated with positive frequency particles. 
This construction is described in detail in~\cite{Hawking_1975} and reviewed in~\cite{wald1984general}.
The result of the calculation is that the energy flux at late times in a band of width $\mathrm{d}\omega$ and of particles with angular momentum $l$ is given by 
\begin{equation}\label{eq:bh_temp_rad}
    \frac{\mathrm{d}E_{l}}{\mathrm{d}t} = (2l+1) \frac{\omega \, \mathrm{d}\omega}{2 \pi }\frac{P_{\mathrm{abs}}(\omega,l)}{e^{\beta \omega} - 1},
\end{equation}
with $P_{\mathrm{abs}}(\omega,l)$ the transmission coefficient of the tunnel barrier $V$ defined in \cref{eq:tunnel_barrier} and 
\begin{equation}
    \beta = 8 \pi M = \frac{1}{T^E(M,L=0,Q=0)}
\end{equation}
the inverse temperature of a black hole. The function $P_{\mathrm{abs}}(\omega,l)$ is called the \emph{grey-body factor}, as the above formula is the standard black-body formula except for this factor. As the potential barrier we discussed scales with $l^2$, less radiation is emitted in higher angular momentum modes. For short times after the collapse the radiation will still heavily depend on details of the collapse itself. Thus, we cannot make a general statement about how such a black hole will radiate. 

Here we have only discussed Schwarzschild black holes.
However, if the initial matter were rotating or charged, then it would collapse into a Kerr-Newman black hole. 
For these cases, a similar analysis as above can be made, and one finds that the temperature of the radiation of such a black hole, in the sense of \cref{eq:bh_temp_rad}, in natural units is given by 
\begin{equation}
    T^E(M,L,Q) = \frac{1}{2 \pi} \frac{\sqrt{M^2-L^2/M^2-Q^2}}{2M (M + \sqrt{M^2-L^2/M^2-Q^2})-Q^2}.
\end{equation}

To understand Hawking radiation better, it is helpful to consider what different observers see at different distances from the black hole. 
In this discussion, we will follow~\cite{Wallace_2017a}. We call an observer hovering at a constant distance from a black hole a FIDO.\footnote{FIDucial Observer.} 
Such an observer follows an accelerated worldline. Let us consider three different FIDOs at three different distances from the black hole and an infalling observer.

\begin{description}
    \item[Far from the event horizon] This observer sees radiation emerging from the black hole. The radiation is not exactly black-body radiation due to the grey-body factor $P_{\mathrm{abs}}(\omega,l)$. In general, the observer will see modes with larger angular momentum suppressed. 
    \item[Close to the event horizon] This observer is so close to the horizon that he is between the potential barrier of $V(r)$ and the event horizon. This observer will see a bath of black-body radiation, of which most will be scattered back into the black hole. Due to the observer's redshift, the  energy-temperature of the radiation this observer will see is $\frac{T^{E}}{\alpha}$, with $\alpha$ the redshift factor of \cref{eq:bh_red_shift} and $T^{E}$ the Hawking temperature of the black hole.
    \item[At/inside the stretched horizon] The \emph{stretched horizon} is a surface that is one Planck area larger than the event horizon. Here, the redshift is so large that the temperature of the radiation is of the order of the Planck temperature or larger. This means that the field theory model we used is no longer valid, as quantum-gravitational effects can no longer be neglected.
    \item[Infalling observer] An infalling observer observes radiation with temperature of the order of $T^E$ on his entire worldline, similar to what a FIDO infinitely far away sees~\cite{Brynjolfsson_2008}. For a FIDO close to the horizon, the two observers' temperatures differ because the FIDO close to the horizon is a strongly accelerated observer while the infalling observer is non-accelerated. This can be understood as the Unruh effect seen by the accelerated observer~\cite{Unruh_1976}. 
\end{description}

\subsection{Black holes as thermodynamic objects}
\label{appendix:black-hole:thermo}

\paragraph{The membrane paradigm.}
We adopt the same notion of how to see a black hole as a thermodynamic object as in~\citet{Wallace_2017a}. Formally, this notion can be implemented with the membrane paradigm~\cite{Thorne_1986,Susskind_1993}. It considers a timelike surface, the stretched horizon. We can model the stretched horizon as a one-way surface, as only objects with a very large acceleration can still escape from it. In particular, light escaping from the stretched horizon would need to be described by Planck-scale physics. Moreover, the stretched horizon is just an ordinary timelike surface, the evolution in time of which we can describe --- and in the thermodynamics of a black hole, we consider the change of the stretched horizon as seen by an asymptotically far away FIDO.

Surprisingly, the stretched horizon can not only be used to make sense of a black hole as a thermodynamic object, but also has local ``physical properties'' even though it is only a fictional notion. If one considers the stretched horizon as a two-dimensional electrically conducting viscous fluid where energy and charge are distributed in such a way that they cause the outside gravitational and electromagnetic fields, then one can use this model to make predictions for an outside observer. However, if one were to fall to the stretched horizon, one would not encounter anything, as these things are purely fictional. For some examples see~\cite{Wallace_2017a} and for a more extensive discussion see~\cite{Thorne_1986}.

\paragraph{Relation to the Kerr-Newman solutions.}
We saw that charged and rotating black holes can be described by Kerr-Newman solutions,\footnote{The no-hair conjecture~\cite{Misner_1973} says that the unique stationary black hole solutions in Einstein-Maxwell theory, which considers gravity and electrodynamics combined, are the Kerr-Newman solutions. Much work has been done to prove the conjecture, but there are still some open questions. However, according to Carter the conjecture has been proven to a ``degree of rigour usually considered acceptable in physics''~\cite{Carter_1979}, so we will follow his lead and also adopt that assumption.} which are parametrised by three variables $(M,L,Q)$ with the constraint
\begin{equation}
    Q^2 + L^2/M^2 \leq M^2.
\end{equation}
In this manuscript, we only consider the case where $M > 0$ (otherwise, the black hole does not exist) and $L,Q \leq 0$. Mathematically, the quantities $M,L,Q$ are just parameters of the solution and do not need to imply a conservation law. To give them a physical meaning, one can use the  ADM formalism~\cite{Arnowitt_2008,Regge_1974}. It allows us to define mass, angular momentum and charge of a black hole as boundary integrals,\footnote{To be precise, the boundary integrals are taken over $i^0$, the spatial infinity, in the Penrose diagram.} which coincide with the parameters $M,L$ and $Q$. Each of these quantities obeys a global conservation law.

\paragraph{Dealing with black hole evaporation.} As famously shown by~\citet{Hawking_1975}, black holes slowly radiate energy and mass.\footnote{As there is no local conservation of energy, radiation itself does not yet imply that the black hole decreases in mass. To see that its mass must decrease, one can consider a large sphere around the black hole, far enough away to lie in approximately flat Minkowski spacetime, so that the energy inside it is the ADM mass of the black hole. Then, as the metric on the sphere has an approximate time-translation symmetry, one can define a conservation law such that the ADM mass of the black hole and the energy of the radiation outside of the sphere must together be conserved. Therefore, the radiation flow through the sphere results in a decrease of the black hole ADM mass. For a more detailed and quantitative discussion of the backreaction see~\cite{Wallace_2017a} and the references within.} Black holes are not the only systems exhibiting such behaviour --- any hot body in vacuum, for example, also radiates and loses energy. This observation complicates the thermodynamic picture: the physical act of leaving the black hole alone for a period of time does not correspond to an abstract identity process on that system, as it does not leave the state of the system invariant. On the other hand, our phenomenological framework requires the existence of identity processes for all systems. There are two practical ways to address this problem so that we can model black holes in our phenomenological framework. The first option is to assume that all relevant processes happen much faster than the black hole evaporates. Indeed, the timescale of evaporation is estimated to be proportional to $M^3$; for a solar mass black hole this means that the evaporation time is of order $10^{66}$ years, which is long compared even to the age of the universe, $13 \cdot 10^{9}$ years (see for example~\cite{Harlow_2016, Page_1976}). Alternatively, we can define our elementary system as a black hole in a box filled with radiation of the same temperature as the black hole~\cite{Wallace_2017a}, which is sufficient for showing the existence of an identity process~\cite{Davies_1978,Gibbons_1978}. We follow the latter approach, considering a finite cylindrical box filled with radiation and rotating at the same angular velocity as the black hole, so that the angular momentum of the black hole does not change under emission and absorption. For $Q = 0$, this angular velocity is~\cite{Davies_1978}
\begin{equation}
    \Omega = \frac{L}{2M^2(M+\sqrt{M^2-L^2/M^2})}.
\end{equation}
The box is isolated from the outside and small enough that the energy, angular momentum, charge and entropy of its content are negligible compared with those of the black hole, and that the equilibrium between the box and the black hole is stable. For example, if the black hole is non-rotating and non-charged, the energy of the radiation must be less than a quarter of the mass of the black hole~\cite{Hawking_1976}.

\subsection{Penrose processes}\label{appendix:black-hole:penrose}
Now that we have established the state space of a black hole, we can consider processes that are local on it. The family of processes we will look at is called the Penrose processes, first introduced in~\cite{Penrose_1969} as able to extract ``rotational energy'' from a black hole. Penrose's original idea was then further developed by~\citet{Christodoulou_1970}. For simplicity, we first consider the case of non-charged rotating black holes ($L \neq 0, Q = 0$), and then generalise the results to charged rotating black holes. 

\paragraph{Penrose process for rotating black holes.}
\begin{figure}[t]
    \centering
    \includegraphics[scale=0.7]{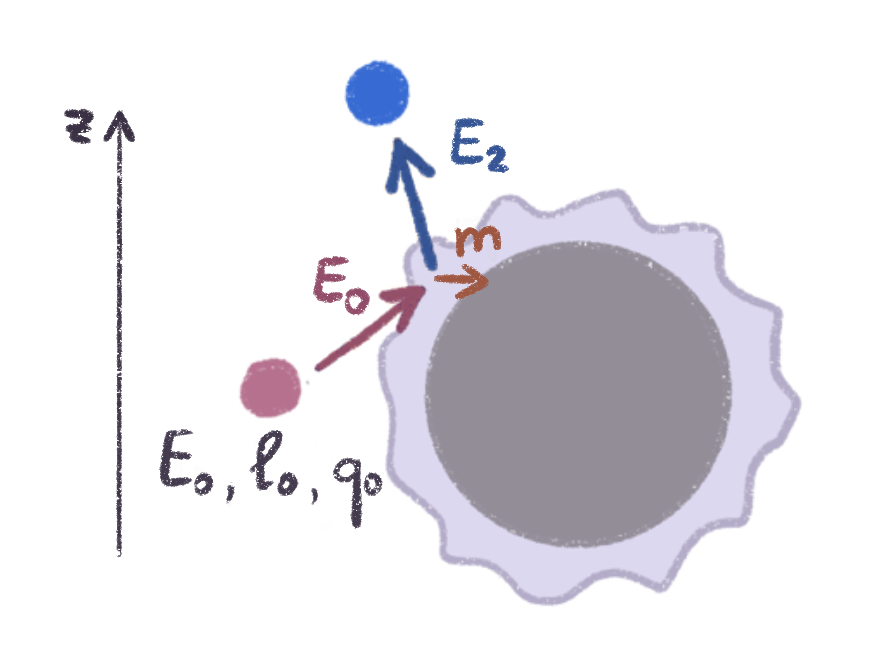}
    \caption[Penrose process]{\textbf{Penrose process.} A particle with energy $E_0$, angular momentum $\ell_0$ and charge $q_0$ is falling into a black hole. The particle is engineered such that it decays in the ergosphere into a particle $1$ with energy $m$, angular momentum $\ell$ and charge $q$ and a particle $2$ with energy $E_2$, angular momentum $\ell_2$ and charge $q_2$. Adapted from~\cite{Christodoulou_1970}.
    }
    \label{fig:penrose_p}
\end{figure}
In the Penrose process, a particle $0$ with four-momentum $\mathbf{p}_0$ is dropped from infinity towards the black hole. This particle is designed such that, in the ergosphere, it decays into two particles, particles $1$ and $2$, with four-momenta $\mathbf{p}_1,\mathbf{p}_2$, respectively. Furthermore, the decay is such that particle $2$ escapes to infinity and particle $1$ falls into the black hole. Suppose that initially the black hole had mass $M$ and angular momentum $L$. Angular momentum and energy (mass) are both conserved, and we find that the new angular momentum $L'$ and mass $M'$ of the black hole are given by 
\begin{align}
   L' &= \ell + L = \ell_0-\ell_2 + L, \\
   M' &= m + M = E_0 -E_2 + M,
\end{align}
where $E_0,E_2$ and $\ell_0,\ell_2$ are the energies and angular momenta of particles $0$ and $2$ respectively, and, to use the same notation as in \cref{sec:blackhole}, $m, \ell$ are those of particle $1$, which falls into the black hole. We denote this process by $p_{\mathrm{penrose}}(m,\ell)$.
As the decay happens in the ergosphere, the energy of particle $1$ can be negative as seen from infinity.
Graphically, such a process is depicted in \Cref{fig:penrose_p}.

Let us consider this process in our thermodynamic framework. The black hole can be in any initial state 
\begin{equation}
    \initial{p_{\mathrm{penrose}}(m,\ell)}{H} = (M,L,0),
\end{equation}
and the final state can be 
\begin{equation}
    \final{p_{\mathrm{penrose}}(m,\ell)}{H} = (M+m,L+\ell,0),
\end{equation}
if the decay in the process is described as above. 
During this process the energy-work 
\begin{equation}
    \W{E}{H}{p_{\mathrm{penrose}}(m,\ell)} = E_0-E_2 = m
\end{equation}
is done on the black hole, as this is the difference in the energy of the particle that was sent in from infinity and that arrives at infinity again. 
Similarly, for the angular-momentum-work we find 
\begin{equation}
    \W{L}{H}{p_{\mathrm{penrose}}(m,\ell)} = \ell_0-\ell_2 = \ell.
\end{equation}
This is the difference in the angular momentum of the particle that was sent in from infinity and that arrives at infinity again. 

In general, Penrose processes are not reversible in the usual manner --- naturally, the particle that has fallen into the black hole will never come out again. However, we do not consider the particle that was sent in as a thermodynamic system. Therefore, process reversibility in this framework only requires a second process that reverses the state of the black hole to its initial state. Such a process can be defined in the framework. In fact, a Penrose process is reversible if the decay happens at the event horizon and the radial velocity of the infalling particle is zero.

To see this, we follow~\cite{Christodoulou_1970}. 
The energy $m$ measured at infinity of a particle with a turning point at $r$, angular momentum $\ell$, and rest mass $\mu$ satisfies~\cite{Carter_1968}
\begin{equation}\label{eq:penrose:turnPointEnergy}
\begin{split}
    &m^{2}\left(r^3 + \left(\frac{L}{M}\right)^2 \left(r + 2M\right)\right) - 4 M m \frac{L}{M} \ell + \left(2M-r\right)\ell^2 \\
    &\qquad - \mu^2 r^2\left(r-2M\right) - \left(\frac{L}{M}\right)^2\mu^2r = 0.
\end{split}
\end{equation}

We can apply this equation to determine the energy $m$ and angular momentum $\ell$ of the particle falling into the black hole. To have the best chance at being reversible, we minimise the energy $m$ for a given angular momentum $\ell$ of the particle. This is the case if the turning point of the particle $r = r_{+}$ is at the event horizon.  In this case, the energy of the particle simplifies to 
\begin{equation}\label{eq:penrose:rev_relation}
    m = \frac{\frac{L}{M}}{r_{+}^2 + \left(\frac{L}{M}\right)^2} \ell.
\end{equation}
This is negative if the angular momentum of the infalling particle is opposed to the angular momentum of the black hole, $L\,\ell < 0$. Recall from \cref{appendix:black-hole:thermo} that we consider black holes with $L \leq 0$; for these, the condition means $\ell > 0$. By energy and angular momentum conservation, the black hole's mass and the magnitude of its angular momentum are reduced. By choosing the angular momentum in the same direction as the black hole's, this reduction in mass and angular momentum can again be reversed. 

If we assume that the mass and the angular momentum of the particle are infinitesimal relative to the mass of the black hole and apply energy and angular momentum conservation, then the black hole's state changes according to
\begin{equation}
    \mathrm{d}M = \frac{\frac{L}{M}}{r_{+}^2 + \left(\frac{L}{M}\right)^2} \, \mathrm{d}L.
\end{equation}
Repeating this procedure in infinitesimal steps means integrating the above state change formula. Starting from a state $(M_0,L_0,0)$, this process can reach the states that satisfy
\begin{equation}
    M^2 = M_{\mathrm{irr}}^2 + \frac{L^2}{4 M_{\mathrm{irr}}^2}\quad \text{with} \quad |L| < 2 M_{\mathrm{irr}}^2,
\end{equation}
where $M_{\mathrm{irr}} = \frac 1 2 \sqrt{(M_0 + \sqrt{M_0^2 - \frac{L_0^2}{M_0^2}})^2 + \frac{L_0^2}{M_0^2}}$ is the irreducible mass of the black hole in its initial state.

If the particle decays at the event horizon with the opposite energy and angular momentum (which also fulfils \Cref{eq:penrose:rev_relation}), we obtain the reverse process.
Together, these two processes allow us to reversibly reach all states with the same irreducible mass as implicitly defined in the above equation, with parameters ranging from $L = 0, M^2 = M_{\mathrm{irr}}^2$ up to, but not including, $|L| = M^2, M^2 = 2 M_{\mathrm{irr}}^2 $.
Furthermore, these processes are quasi-static, as we can add as much or as little mass to the black hole as we want, with the differential work given by $\delta \W{E}{H}{p} = \mathrm{d}m$ and the differential angular-momentum-work $\delta \W{L}{H}{p} = \mathrm{d}\ell$, related to each other by 
\begin{equation}
     \mathrm{d}m = \frac{\frac{L}{M}}{r_{+}^2 + \left(\frac{L}{M}\right)^2} \, \mathrm{d}\ell.
\end{equation}

\paragraph{Penrose process for charged rotating black holes.}
The Penrose process for a rotating black hole can be extended to a black hole that is both rotating and charged, where it can change both the charge and the angular momentum of the black hole~\cite{Christodoulou_1971}. The only difference to the process with non-charged black holes is that now the decaying particle also has a charge, i.e., a particle with charge $q_0$ decays into a particle with charge $q$ that falls into the black hole and a particle with charge $q_2$ that escapes.

In the same way as for the rotating black hole, the process can be done reversibly when the particle decay happens at the event horizon with zero radial velocity, and when the energy, charge, and angular momentum of the infalling particle can be seen as infinitesimal. 
In this case, the black hole evolves along a curve of constant irreducible mass, where for charged holes the irreducible mass is given implicitly by 
\begin{equation}\label{eq:charged_m_irr}
    M^2 = \left(M_{\mathrm{irr}} + \frac{Q^2}{4 M_{\mathrm{irr}}}\right)^2 + \frac{L^2}{4 M_{\mathrm{irr}}^2}.
\end{equation}
Unlike the reversible Penrose process for non-charged holes, for charged holes we have two parameters to be chosen, as states of the same irreducible mass constitute a two-dimensional surface in the state space.
Furthermore, the initial and final states of the process need to fulfil
\begin{equation}
    \frac{L^2}{4 M_{\mathrm{irr}}^4} + \frac{Q^4}{16 M_{\mathrm{irr}}^4} \leq 1.
\end{equation}
Similarly to the Penrose process for non-charged black holes, this process is quasi-static. The differential energy- and angular-momentum-work done on the black hole are the same as for non-charged black holes, and the charge of the infalling particle adds a differential charge-work:
\begin{align}
    \delta W_H^E &= \mathrm{d}m,\\
    \delta W_H^L &= \mathrm{d}\ell,\\
    \delta W_H^Q &= \mathrm{d}q.
\end{align}

\newpage
\section{Proofs}
\label{appendix:proofs}

\subsection{Results about systems and processes}    

First we must validate our basic definitions --- concatenation and parallel composition of processes --- through  mathematical consistency checks. The following lemmas prove that these operations are associative and well-behaved. 

\begin{lemma}[Compatibility with thermodynamic equivalence]\label{lemma:thermal_equivalence}
    The operations we defined on the physical processes are compatible with the equivalence relation $\sim_{\mathrm{th}}$. That is, for any system $S$ and $p,q,p',q' \in \mathcal{P}^{\mathrm{phys}}_S$ such that $p \sim_{\mathrm{th}} q$ and $p' \sim_{\mathrm{th}} q'$ it holds that  
    \begin{enumerate}
        \item \textbf{Initial and final states:} $\initial{p}{S} = \initial{q}{S}$ and $\final{p}{S} = \final{q}{S}$.
        \item \textbf{Work:} For all charges $B \in \mathcal{B}$ and all systems $T \in \mathcal{S}$ we have $\W{B}{T}{p} = \W{B}{T}{q}$.
        \item \textbf{Concatenation:} $p \circ p'$ is defined if and only if $q \circ q'$ is, and if $p \circ p'$ is defined then $p \circ p' \sim_{\mathrm{th}} q \circ q'$.
        \item \textbf{Trivial extension:} Let $R$ be a system disjoint from $S$ and $\sigma \in \Sigma_R$. Then $p \times i_{\sigma} \sim_{\mathrm{th}} q \times i_{\sigma}$.
        \item \textbf{Identity:} If $i_{\sigma}$ and $i_{\sigma}'$ are two identity processes, then $i_{\sigma} \sim_{\mathrm{th}} i_{\sigma}'$.
        \item \textbf{Neutral element:} $p \circ i_{\initial{p}{S}} \sim_{\mathrm{th}} p \sim_{\mathrm{th}} i_{\final{p}{S}} \circ p$.
        
        \item \textbf{Physical process definitions:} The set $\mathcal{P}$ of thermodynamic processes and the work functions $\QuantSystem WB{}$ induced on it satisfy \cref{pos:processes,pos:work}.
    \end{enumerate}
\end{lemma}
\begin{proof}
    The first property follows directly from the definition of $\sim_{\mathrm{th}}$.

    The second property follows from the definition of $\sim_{\mathrm{th}}$, the fact that work is additive over disjoint systems and that a process does no work on a system it is not involved in, i.e., for $T \cap S \neq \emptyset$ and $T \not\subseteq S$,
    \begin{equation}
       \W{B}{T}{p} = \W{B}{T \cap S}{p} + \W{B}{T \setminus S}{p} = \W{B}{T \cap S}{p}.
    \end{equation}
    If $T \subseteq S$ or $T \cap S = \emptyset$, then the statement is immediate.

    The first part of the third property follows from the fact that concatenation being well-defined depends only on the initial and final states. The second part follows from the fact that work is additive on all systems over process concatenation and because the two concatenations have the same initial and final states. 

    The fourth property follows directly from the definition of the initial and final states of $p \times i_{\sigma}$ and $q \times i_{\sigma}$ as well as from conditions~\ref{pos:work:identity} and~\ref{pos:work:additivity} of \cref{pos:work}.

    The fifth property follows from the definition of an identity process and condition~\ref{pos:work:identity} of \cref{pos:work}.

    The sixth property follows from the definition of identity processes, condition~\ref{pos:work:identity} of \cref{pos:work}, and the additivity of work under concatenation.

    The seventh property follows from the first six, because the conditions of \cref{pos:processes,pos:work} only involve initial and final states, work, concatenation, identity processes and trivial extensions, all of which are well-defined on equivalence classes.
\end{proof}

\begin{lemma}[Concatenation structure]
\label{lemma:closed_concatenation}
 The concatenation operation is associative, $p_3\circ (p_2 \circ p_1) = (p_3 \circ p_2)\circ p_1 \eqqcolon p_3 \circ p_2\circ p_1$. 
 
 For every system $S \in \mathcal S$, the set of processes $\mathcal{P}_S$ local on $S$ is closed under valid concatenations and trivial extensions of processes local on subsystems of $S$. 
 This makes $(\mathcal P_S, \circ)$  a \href{https://en.wikipedia.org/wiki/Partial_groupoid}{partial groupoid}. 
\end{lemma}

\begin{proof}
Closure under concatenation and trivial extensions was postulated in the constructive definition of the sets of physical processes local on each system. By \cref{lemma:thermal_equivalence}, this also applies to thermodynamic processes.

To see that concatenation is associative, consider three processes $p_1,p_2,p_3\in \mathcal P_S$  such that 
$p_3\circ (p_2 \circ p_1)$ is well-defined.  We want to show that 
\begin{align}
p_3\circ (p_2 \circ p_1) = (p_3 \circ p_2)\circ p_1,
\end{align}
that is, we must show that the right-hand side is (1) a valid process and (2) identical to the left-hand side.  
From the hypothesis, we have that firstly, $p_2 \circ p_1$ is well-defined, so 
\begin{align}
    \initial {p_2}S = \final {p_1}S  , \quad 
    \initial{p_2 \circ p_1}S = \initial {p_1} S, \quad 
    \final{p_2 \circ p_1}S = \final {p_2} S,
\end{align}
and secondly,  $p_3\circ (p_2 \circ p_1)$ is well-defined, so 
\begin{align}
    \initial {p_3}S &= \final {p_2 \circ p_1}S  = \final {p_2}S, \\
    \initial {p_3\circ (p_2 \circ p_1)}S &= \initial {p_2 \circ p_1}S = \initial {p_1} S, \\
    \final {p_3\circ (p_2 \circ p_1)}S &= \final  {p_3} S.
\end{align}
From the first line, $\initial {p_3}S = \final {p_2}S$, it follows that the concatenation $p_3 \circ p_2$ is well-defined and 
\begin{align}
    \initial{p_3 \circ p_2}S = \initial {p_2} S , \quad 
    \final{p_3 \circ p_2}S = \final {p_3} S.
\end{align}
But since $\initial {p_2} S = \final {p_1}S$, we have that $(p_3 \circ p_2) \circ p_1$ is also well-defined, and 
\begin{align}
\initial {(p_3\circ p_2 ) \circ p_1}S &=  \initial {p_1} S, \\
\final {(p_3\circ p_2 ) \circ p_1}S &= \final{p_3 \circ p_2} S = \final  {p_3} S.
\end{align}
Because the work cost is additive under concatenation on all systems (condition~\ref{pos:work:additivity} of \cref{pos:work}), it follows that the two processes $p_3\circ (p_2 \circ p_1)$ and $(p_3 \circ p_2)\circ p_1$ have the same work cost on all systems. As we have shown above that they have the same initial and final states, they are thus equal thermodynamic processes. Similarly, one can show that if $(p_3 \circ p_2)\circ p_1$ is defined then also $p_3\circ (p_2 \circ p_1)$ is defined and $p_3\circ (p_2 \circ p_1) = (p_3 \circ p_2)\circ p_1$.
\end{proof}

\begin{lemma}[Uniqueness of the reverse process]\label{lemma:reverse_unique}
    For any reversible process $p \in \mathcal{P}_S$ the reverse process $p^{-1}$ is unique.
\end{lemma}
\begin{proof}
    Suppose there is a reversible process $p \in \mathcal{P}_S$ with two reverse processes $p^{-1}, \bar{p}^{-1} \in \mathcal{P}_S$. Because they are reverse processes of $p$ it must hold that $\initial{p}{S} = \final{p^{-1}}{S} = \final{\bar{p}^{-1}}{S}$ and $\final{p}{S} = \initial{p^{-1}}{S} = \initial{\bar{p}^{-1}}{S}$. From $p^{-1} \circ p =i_{\initial{p}{S}}=\bar{p}^{-1} \circ p$ and the additivity of work over process concatenation it follows for all systems $S' \subseteq S$ and charges $B\in \mathcal{B}$ that $\W{B}{S'}{p^{-1}} = \W{B}{S'}{\bar{p}^{-1}}$. Thus, it follows that, as thermodynamic processes, $p^{-1} = \bar{p}^{-1}$.
\end{proof}

\begin{lemma}[Concatenation of reversible processes]\label{lemma:reversible_concatenation}
    If two reversible processes $p, p'\in \mathcal P_S$ can be concatenated as $p \circ p'$, then this is also a reversible process, and $(p \circ p')^{-1} = p'^{-1} \circ p^{-1}$.  
\end{lemma}

\begin{proof}
    First, because $p \circ p'$ is well-defined, so is $p'^{-1} \circ p^{-1}$.
    The claim then follows from the associativity of concatenation and from the fact that identity processes are neutral elements under concatenation:
    \begin{align}
        (p'^{-1} \circ p^{-1}) \circ (p \circ p') &= p'^{-1} \circ (p^{-1} \circ p) \circ p' =  p'^{-1} \circ (i_{\initial{p}{S}}) \circ p' =  i_{\initial{p'}{S}},\\
        (p \circ p') \circ (p'^{-1} \circ p^{-1}) &= p \circ (p' \circ p'^{-1}) \circ p^{-1} =  p \circ (i_{\final{p'}{S}}) \circ p^{-1} =  i_{\final{p}{S}}.
    \end{align}
\end{proof} 

\begin{lemma}[Reversible extensions]\label{lemma:reversible_extensions}
    If $S, R$ are disjoint systems, and $p\in \mathcal P_S$ is a reversible process on $S$, then for every state $\sigma_R \in \Sigma_R$, the trivial extension $p \times i_{\sigma_R}$ is a reversible process, and the  global reverse process is $(p \times  i_{\sigma_R})^{-1} = p^{-1} \times i_{\sigma_R} $. 
\end{lemma}

\begin{proof}
We first check the initial and final states of the candidate reverse process, $p^{-1} \times i_{\sigma_R}$. We have
\begin{align}
    \initial{p^{-1} \times i_{\sigma_R}}{SR} &= (\initial{p^{-1} }S ,  \initial{i_{\sigma_R}} R) = 
    (\final p S, \sigma_R) = \final{p \times i_{\sigma_R}}{SR}, \quad \checkmark\\ 
    \final{p^{-1} \times i_{\sigma_R}}{SR} &= (\final{p^{-1} }S ,  \final{i_{\sigma_R}} R) = 
     (\initial p S, \sigma_R) = \initial{p \times i_{\sigma_R}}{SR}. \quad \checkmark
\end{align}
Thus, the concatenations $(p^{-1} \times i_{\sigma_R}) \circ (p \times  i_{\sigma_R})$ and $(p \times  i_{\sigma_R}) \circ (p^{-1} \times i_{\sigma_R})$ are well-defined and cyclic on $RS$. Finally, from conditions~\ref{pos:work:identity} and~\ref{pos:work:additivity} of \cref{pos:work} as well as the fact that $p^{-1}$ is the reverse process of $p$, it follows that their work cost vanishes on every system, which makes them identity processes.
\end{proof}

\lemmaparallelprocesses*
\begin{proof}

To show that the first  concatenation is  well-defined, we must prove that $\initial{p \times i_{\final{p'}R}} {SR} = \final{i_{\initial{p}S} \times p'} {SR}$. This comes directly from the definition of the trivial extensions, as $\initial {i_{\sigma_{S'}}}{S'} =\final {i_{\sigma_{S'}}}{S'} = \sigma_{S'} $ for all systems $S'$. In particular, we have
\begin{align}
\initial{p \times i_{\final{p'}R}} {SR} 
&= (\initial p S, \initial {i_{\final{p'}R}}R ) = (\initial p S, \final{p'}R ),  \\
\final{i_{\initial{p}S} \times p'} {SR} 
&= (\final{i_{\initial{p}S}}S,  \final {p'}R  ) = (\initial{p}S, \final {p'}R). \quad \checkmark
\end{align}
Similarly, to show that the second concatenation is well-defined we need 
that $\initial{i_{\final{p}S} \times p' }{SR} = \final {p \times i_{\initial{p'}R}}{SR}$, which comes from
\begin{align}
\initial{i_{\final{p}S} \times p' }{SR} 
&= (\initial{i_{\final{p}S}}S, \initial {p'}R) = (\final{p}S , \initial {p'}R)  , \\
 \final {p \times i_{\initial{p'}R}}{SR} 
 &= (\final p S, \final{i_{\initial{p'}R}} R) =
 (\final{p}S , \initial {p'}R) . \quad \checkmark
\end{align}
To show that the two concatenations represent the same process, we must show that they have the same global initial and final states as well as that they have the same work cost on all systems. For the initial states, we have, by the definition of concatenated processes,
\begin{align}
\initial{(p \times i_{\final{p'}R} )\ \circ \ (i_{\initial{p}S} \times p')}{SR} 
&= \initial{i_{\initial{p}S} \times p'}{SR} 
= (\initial p S , \initial {p'}R), \\
\initial{(i_{\final{p}S} \times p' ) \ \circ \ (p \times i_{\initial{p'}R})} {SR}
&= \initial{p \times i_{\initial{p'}R}}{SR} 
= (\initial p S , \initial {p'}R). \quad \checkmark
\end{align}
For the final states, we have 
\begin{align}
\final{(p \times i_{\final{p'}R} )\ \circ \ (i_{\initial{p}S} \times p')}{SR} 
&=  \final{p \times i_{\final{p'}R}}{SR} 
= (\final p S , \final {p'}R), \\ 
\final{(i_{\final{p}S} \times p' ) \ \circ \ (p \times i_{\initial{p'}R})} {SR} 
&= \final{i_{\final{p}S} \times p'}{SR} 
= (\final p S, \final {p'}R). \quad \checkmark
\end{align}
For the work cost, let $B \in \mathcal{B}$, $S' \subseteq S$ and $R' \subseteq R$. Then 
\begin{align}
    \W{B}{S'R'}{(p \times i_{\final{p'}R} )\ \circ \ (i_{\initial{p}S} \times p')} &= 
    \W{B}{S'R'}{p \times i_{\final{p'}R}} + \W{B}{S'R'}{i_{\initial{p}S} \times p'} \\
   &= \W{B}{R'}{p'} + \W{B}{S'}{p} \\
   &= \W{B}{S'R'}{i_{\final{p}S} \times p'} + \W{B}{S'R'}{p \times i_{\initial{p'}R}} \\
   &= \W{B}{S'R'}{(i_{\final{p}S} \times p' ) \ \circ \ (p \times i_{\initial{p'}R})},
\end{align}
where we used condition~\ref{pos:work:additivity} of \cref{pos:work}. An analogous argument shows that the two concatenations also have the same work cost on only $S'$ or $R'$.
\end{proof}

\begin{lemma}[Subsystems concatenation] \label{lemma:subsystem_concatenation}
Let $R,S, R'$ be three disjoint systems, and let $p\in \mathcal P_{RS}$ and $p'\in \mathcal P_{SR'}$ be two  processes such that $\final {p'}S = \initial p S$. Then 
\begin{align}
(p \times i_{\final{p'}{R'}}) \circ (i_{\initial p R} \times p')  \in \mathcal P_{SRR'}
\end{align}
 is a valid concatenation, with global initial state $(\initial p R, \initial {p'} S , \initial {p'} {R'})$ and global final state $(\final p R , \final p S, \final {p'} {R'})$. To keep the notation simple, we will abbreviate $(p \times i_{\final{p'}{R'}}) \circ (i_{\initial p R} \times p') $ by $p \circ p'$.
\end{lemma}

\begin{proof}
To show that it is a valid concatenation, we need to show that $\final{i_{\initial p R} \times p'}{RSR'} = \initial {p \times i_{\final{p'}{R'}}}{RSR'}$. 
We have 
\begin{align}
\final{i_{\initial p R} \times p'}{RSR'} 
&=(\final{i_{\initial p R} }R, \final {p'}S, \final {p'}{R'}  ) 
= (\initial p R, \final {p'}S, \final {p'}{R'}  ) , \\
\initial {p \times i_{\final{p'}{R'}}}{RSR'}
&= (\initial p R , \initial p S , \initial{i_{\final{p'}{R'}}}{R'} )
= (\final{i_{\initial p R} }R, \final {p'}S, \final {p'}{R'}  ) . \quad \checkmark
\end{align}
The global initial state of the concatenation is 
\begin{align}
\initial{(p \times i_{\final{p'}{R'}}) \circ (i_{\initial p R} \times p')  }{RSR'} = \initial{(i_{\initial p R} \times p')  }{RSR'}  = (\initial p R, \initial {p'}S, \initial {p'}{R'}),
\end{align}
and the global final state is 
\begin{align}
\final{(p \times i_{\final{p'}{R'}}) \circ (i_{\initial p R} \times p')  }{RSR'} = 
\final{(p \times i_{\final{p'}{R'}})   }{RSR'}
= (\final p R, \final p S, \final {p'}{R'}).
\end{align}
\end{proof}

\begin{corollary}[Concatenation and parallel composition of processes]\label{cor:concatenation_cyclic_in_subsystem}
    Let $S,  R, R'$ be three disjoint systems, and let $p\in \mathcal P_{RS}$ and $p'\in \mathcal P_{SR'}$ be two reversible processes which act identically on $S$, that is $\initial p S =\initial {p'}S$ and $\final p S= \final {p' } S$. 

    Then the two concatenations 
    \begin{align}
        (p^{-1} \times i_{\final{p'}{R'}}) \circ (i_{\final p R} \times p')  \quad \text{and} \quad
          (i_{\initial p R} \times p') \circ 
         (p^{-1} \times i_{\initial {p'}{R'} })
    \end{align}
    are well-defined reversible processes in $\mathcal P_{RSR'}$. They are both cyclic on $S$, the former with local initial and final state $\initial p S$, and the latter with initial and final state $\final p S$.
\end{corollary}

\begin{proof}
    The concatenations are valid, as this is a special case of \cref{lemma:subsystem_concatenation}. The global processes are reversible, as this follows from \cref{lemma:reversible_concatenation,lemma:reversible_extensions}. Cyclicity on $S$ comes from the reduced initial and final states in $S$, which are given by \cref{lemma:subsystem_concatenation}. 
\end{proof}

\begin{lemma}[Work cost of parallel processes] \label{lemma:additive_costs_parallel} Let $S$ and $R$ be disjoint systems. Then for all processes $p\in \mathcal P_S$ local on $S$ and $p'\in \mathcal P_R$ local on $R$, every conserved charge $B \in \mathcal B$, and all subsystems $S' \subseteq S$, $R' \subseteq R$,
\begin{align}
    \W B{S'R'}{p\times p'} &= \W B{S'}p + \W B{R'}{p'}.
\end{align}
\end{lemma}
\begin{proof}
    By definition the process $p\times p'$ decomposes as $p\times p' = (p \times i_{\final{p'}R} )\ \circ \ (i_{\initial{p}S} \times p')$. As the work is additive under concatenation, we only need to show that $\W B{S'R'}{p \times i_{\final{p'}R}} = \W B{S'}{p}$. 
    As the systems are disjoint, we find, using \cref{pos:work},
    \begin{equation}
        \W B{S'R'}{p \times i_{\final{p'}R} } = \W B{S'}{p \times i_{\final{p'}R} }+ \W B{R'}{p \times i_{\final{p'}R} } = \W B{S'}{p}.
    \end{equation}
\end{proof}

In the following we show that heat, work and internal charges are well-behaved. 

\lemmalocalnoheat*

\begin{proof}
    Suppose that $p \in \mathcal{P}_S$. Then, let $(p_i)_{i = 0}^{N-1},(q_i)_{i = 0}^{M-1}  \subseteq \mathcal{P}_S$ be sequences of processes and $(\rho_{0}, \dots, \rho_N), (\sigma_{0}, \dots, \sigma_M)$ sequences of states as in condition~\ref{pos:processes:connectivity} of \cref{pos:processes} for the pairs of states $\sigma_S^{0}, \initial{p}{S}$ and $\sigma_S^{0}, \final{p}{S}$, respectively. Then, also the two sequences of processes $(p_0, \dots, p_{N-1},p)$ and $(q_i)_{i = 0}^{M-1}$ form two undirected paths from $\sigma_S^{0}$ to $\final{p}{S}$. Thus, by condition~\ref{pos:work:path} of \cref{pos:work} it follows that 
    \begin{align}
       \U{B}{S}{\final{p}{S}}&= \sum_{i = 0}^{M-1} s(q_i) \W{B}{S}{q_i} + \QuantSystem{U}{B}{0} \\
       &= \W{B}{S}{p} +  \sum_{i = 0}^{N-1} s(p_i) \W{B}{S}{p_i}  + \QuantSystem{U}{B}{0} \\
       &= \U{B}{S}{\initial{p}{S}} + \W{B}{S}{p}.
    \end{align}
    Thus, we find that $\Delta \U{B}{S}{p} = \W{B}{S}{p}$.
\end{proof}

\begin{lemma}[Additivity of heat, work and difference in internal charge] \label{lemma:additivity}
For each conserved charge $B$, the corresponding $B$-heat, $B$-work and difference in internal $B$-charge satisfy the properties 
\begin{enumerate}
    \item \textbf{Additivity under concatenation of processes:} Let $p_1,p_2 \in \mathcal{P}$ be such that  $p = p_1 \circ p_2 $ is well-defined. Then, for every system $S$,
        \begin{align}
        \Q BSp = \Q BS{p_1}+\Q BS{p_2},  \qquad
        \Delta \U BSp = \Delta \U BS{p_1}+ \Delta \U BS{p_2}.
    \end{align}
   In particular, if $p$ is reversible, then $p\circ p^{-1}$  is an identity process, so
     \begin{align}
        \Q BSp+  \Q BS{p^{-1}}= 
        \W BSp +\W BS{p^{-1}}=
        \Delta \U BSp+ \Delta \U BS{p^{-1}}=0.
    \end{align}
    
    \item \textbf{Additivity over disjoint subsystems:} 
    If $S_1 \cap S_2 = \emptyset $ and $S = S_1 \cup S_2$, then for all processes $p \in \mathcal{P}$
    \begin{align}
        \W BSp = \W B{S_1}p+\W B{S_2}p,  \qquad
        \Delta \U BSp &= \Delta \U B{S_1}p+ \Delta \U B{S_2}p,\\
        \Q BSp &= \Q B{S_1}p+\Q B{S_2}p.
    \end{align}

    \item \textbf{Null for non-involved systems:} If a system $S$ is not involved in a process $p \in \mathcal{P}$, then 
    \begin{equation}
         \Q BSp = \Delta \U BSp =0.
    \end{equation}
\end{enumerate}
\end{lemma}

\begin{proof}
    \begin{itemize}
        \item 
        \textbf{Additivity under concatenation of processes:}
        This relation follows directly from the definition of $\Delta \U BSp$ and the fact that internal charge is a state function.
        \begin{align}
            \Delta \U BSp &= \U BS{\final p S} -\U BS{\initial p S} \\
            &= \U BS{\final {p_1} S} -\U BS{\initial {p_2} S} \\
            &= \U BS{\final {p_1} S} -\U BS{\initial {p_1} S} + \U BS{\final {p_2} S} -\U BS{\initial {p_2} S} \\
            &= \Delta \U B{S}{p_1} + \Delta \U B{S}{p_2}.
        \end{align}
        
        The additivity of heat follows directly from the additivity of differences of internal charge and the additivity of work as required in \cref{pos:work}.

        If $p$ is reversible, the statement that $\Delta \U BSp+ \Delta \U BS{p^{-1}}=0$ follows directly from the definition of $\Delta \U BS{p}$ and the observation that $\initial p S = \final{p^{-1}}{S}$. To prove the claim for work, note that if $p$ is reversible, then by definition $q = p \circ p^{-1}$ is an identity process, so by condition~\ref{pos:work:identity} of \cref{pos:work}
        \begin{equation}
            0 = \W BSq = \W BSp +\W BS{p^{-1}}.
        \end{equation}
       
        \item \textbf{Additivity over disjoint subsystems:} 
        The additivity of work over disjoint subsystems follows directly from condition~\ref{pos:work:additivity} of \cref{pos:work}.

        We now show the additivity of internal charge differences. Let $(p_i)_{i = 0}^{N-1} \subseteq \mathcal{P}_{S_1}$ and $(q_i)_{i = 0}^{M-1} \subseteq \mathcal{P}_{S_2}$ be the sequences of processes used to calculate the internal charge differences $\Delta \U{B}{S_1}{p}$ and $\Delta \U{B}{S_2}{p}$, respectively. That is, they form undirected paths from $\initial{p}{S_i}$ to $\final{p}{S_i}$. Then, the sequence of processes  $(p_0 \times i_{\initial{p}{S_2}}, \dots, p_{N-1} \times i_{\initial{p}{S_2}}, i_{\final{p}{S_1}} \times q_0, \dots, i_{\final{p}{S_1}} \times q_{M-1})$ can be used to calculate the internal charge difference $\Delta \U{B}{S}{p}$. Thus, using condition~\ref{pos:work:additivity} of \cref{pos:work}, we find
        \begin{equation}
            \Delta \U{B}{S}{p} = \sum_{i = 0}^{N-1} s(p_i) \W{B}{S_1}{p_i} +  \sum_{i = 0}^{M-1} s(q_i) \W{B}{S_2}{q_i} = \Delta \U{B}{S_1}{p} + \Delta \U{B}{S_2}{p}.
        \end{equation}
    
        By definition of $\Q BSp = \Delta \U BSp - \W BSp$ and both $\Delta \U BSp, \W BSp$
        being additive, $\Q BSp$ is also additive.
        \item \textbf{Null for non-involved systems:} 
        By definition of a system $S$ not being involved in a process $p$, 
        the state of the system is not affected. Since the internal charge is a state function, it therefore also does not change, i.e., $\Delta \U BSp =0$.

        By \cref{pos:work} no work is done on the system $S$, so 
        $\Q BSp = \Delta \U BSp - \W BSp = 0$.
    \end{itemize}
\end{proof}

\begin{corollary}[Heat flow of parallel processes] \label{lemma:additive_heat_parallel} Let $S$ and $R$ be disjoint systems. Then for all processes $p\in \mathcal P_S$ local on $S$ and $p'\in \mathcal P_R$ local on $R$, every conserved charge $B \in \mathcal B$, and all subsystems $S' \subseteq S$, $R' \subseteq R$,
\begin{align}
    \Q B{S'R'}{p\times p'} &= \Q B{S'}p + \Q B{R'}{p'}.
\end{align}
\end{corollary}
\begin{proof}
    This follows directly from the additivity of work (\cref{lemma:additive_costs_parallel}) and internal charge (\cref{lemma:additivity}) over parallel processes.
\end{proof}

\begin{lemma}[Processes on degenerate atomic systems] \label{lemma:degenerate_B_processes}
If an atomic system $S$ is degenerate in all charges except $B$, then $\mathcal P_S = \mathcal P^B_S$.  
\end{lemma}
\begin{proof}
    For all conserved charges $B'$, and all processes $p \in \mathcal P_S$ local on $S$ by  \cref{lemma:no_heat_local_processes} we have that $\Q {B'}Sp=0$. In addition, if $B'\neq B$, $\W {B'}Sp=0$ and   $\Delta \U {B'}Sp =0$. Since $S$ is atomic, it cannot be decomposed into smaller subsystems. Thus, $p \in \mathcal P^{B}_S$.
\end{proof}

\begin{lemma}[Degenerate subsystems]
\label{lemma:degenerate_subsystems}
If a system $S$ is degenerate in a subset of conserved charges $\mathcal B' \subseteq \mathcal B$, then $\U BS\sigma$ is constant for all $\sigma \in \Sigma_S$  and  $B \in \mathcal B'$. Unless otherwise stated, the convention is to set it to zero. In addition all subsystems of $S$ are also degenerate in $\mathcal B'$.
\end{lemma}
\begin{proof} 
The first statement is a direct consequence of the definition of the internal charge. The second is a consequence of the local connectivity condition, the Cartesian structure of the global state space, and the fact that differences in internal charge are additive (\cref{lemma:additivity}). 

Let $B \in \mathcal B'$, and let $T \subseteq S$ be a subsystem. If $S = T$, then there is nothing to show, so suppose that $T \neq S$. Consider two states $\rho_T, \sigma_T \in \Sigma_T$ and a state $\tau \in \Sigma_{S \setminus T}$. We define the two states $\rho = (\rho_T, \tau)$ and $\sigma = (\sigma_T, \tau)$ of the system $S$. By the local connectivity condition, there is a sequence of processes $(p_i)_{i = 0}^{N-1}$ forming an undirected path from $\rho$ to $\sigma$ and a sequence of states $(\bar{\sigma}_0,\dots, \bar{\sigma}_N)$ as in condition~\ref{pos:processes:connectivity} of \cref{pos:processes}. Then, from degeneracy of $S$, 
\begin{align}
    0 &= \sum_{i = 0}^{N-1} s(p_i)\W BS{p_i} = \sum_{i = 0}^{N-1} s(p_i) \Delta \U BS{p_i} \\
    &= \sum_{i = 0}^{N-1} s(p_i) \bigl( \Delta \U BT{p_i} + \Delta \U B{S \setminus T}{p_i} \bigr) \\
    &= \U BT{\sigma_T} - \U BT{\rho_T} + \U B{S \setminus T}{\tau} - \U B{S \setminus T}{\tau} \\
    &= \U BT{\sigma_T} - \U BT{\rho_T},
\end{align}
where we used \cref{lemma:additivity,lemma:no_heat_local_processes} and $s(p_i)$ is as in condition~\ref{pos:work:path} of \cref{pos:work}. Thus, we have that $\U BT{\rho_T} = \U BT{\sigma_T}$ for all $\rho_T, \sigma_T \in \Sigma_T$. For every process $q \in \mathcal P_T$, \cref{lemma:no_heat_local_processes} then gives $\W BTq = \Delta \U BTq = 0$, which means that $T$ is degenerate in $\mathcal B'$.
\end{proof}

\begin{restatable}
 [Heat and work flows of partially cyclic processes]{lemma}{lemmacyclicreservoir}
\label{lemma:cyclic_reservoir} 
Let $S$ and $R$ be two disjoint systems. Then, if $p\in \mathcal P_{SR }$ is a process that is cyclic on $S$, we have: 
\begin{enumerate}
    \item  $\W B S p = \Q B R p = -\Q BSp$, for all $B\in \mathcal B$;  
    \item  If $R$ is degenerate in all charges except a subset $\mathcal B_R \subseteq \mathcal B$ and $\W B R p = 0$ for all $B \notin \mathcal B_R$, then $\W B S p = 0$ for all $B \notin \mathcal B_R$. 
\end{enumerate}
    
\end{restatable}

\begin{proof}
    From $p\in \mathcal P_{SR}$, we have, due to \cref{lemma:no_heat_local_processes}, $0 = \Q B {RS} p = \Q B {R} p + \Q B {S} p$ and thus $\Q B {R} p = - \Q B {S} p$. Since $p$ is cyclic on $S$, then for every conserved charge $B$ we have that $\Delta \U B S p = 0$. Thus $\W B S p = -\Q B S p$.
    
    For all $B\notin \mathcal B_R$, we have that $\Q B R p=0$, because $R$ is degenerate in $B$ so $\Delta \U BRp =0$ (\cref{lemma:degenerate_subsystems}), and $\W B R p = 0$  by assumption. Thus, it follows by the first part of the statement that $\W B S p = 0$.
\end{proof}

\subsection{The bathroom lemmas: results with heat reservoirs and ordered systems}
\begin{figure}[ht]
    \centering
    \includegraphics[width=0.8\textwidth]{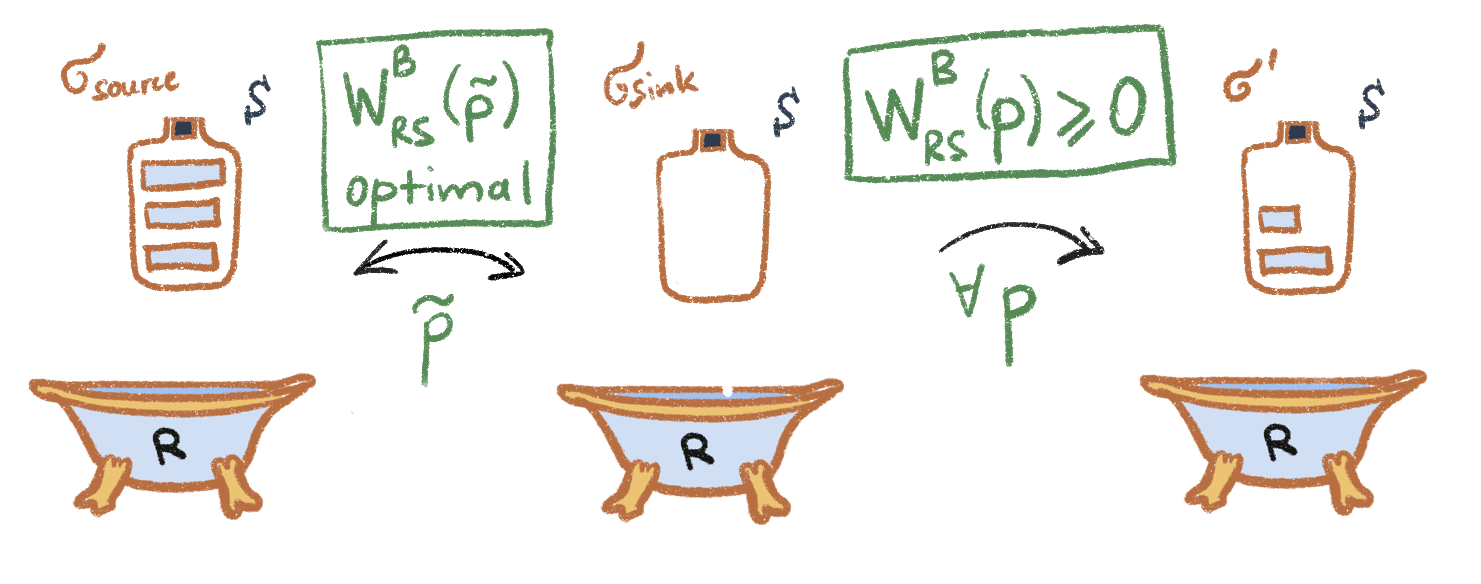}
    \caption[Bathroom lemmas]{\textbf{Bathroom lemmas.} Limiting the consideration to a single conserved charge $B$, the process optimal for work extraction on system $S$ (which is portrayed here as a battery with some charge) and heat reservoir $R$ is a reversible process $\tilde p$ which brings $S$ from its source state (fully charged) to the sink state (uncharged). In turn, no process can extract work from the uncharged sink state.}
    \label{fig:bathroom-lemmas}
\end{figure}

Here, we state and prove that for an ordered system: first, no process can extract work from the sink state; second, when a single charge is concerned, the optimal process for the work extraction is the one which brings the system from its source to sink state. Intuitively, imagine that the system in question is a battery with some charge; the optimal way to use this battery is to use its charge fully, unloading it from the fully charged to the empty state. It is also evident that no charge can be extracted when the battery is empty (\cref{fig:bathroom-lemmas}).

\begin{restatable}
 [Don't work in the bathroom] {lemma}{lemmawc}
\label{lemma:bathroom}
One cannot extract work from a reservoir and a sink. 
That is, if $S$ is an ordered  atomic system with sink $\sink{}$, and degenerate in all charges except~$B$, then no $B$-process on $S$ and a disjoint $\mathcal{B}_R$-heat reservoir $R$ that starts in the sink can extract work, 
\begin{align}
    p \in \mathcal P^B_{RS}, \  \initial p S = \sink{} \implies \W {B}{RS}p  \geq 0.
\end{align}
\end{restatable}

\begin{proof} 
If $\final p S = \sink{}$ the process is cyclic on $S$ and the result follows directly from the definition of a reservoir if $B \in \mathcal{B}_R$. If $B \notin \mathcal{B}_R$, then a $B$-process changes none of the internal charges of $R$, so by simplicity of $R$ the process is cyclic on $RS$ and thus its $B$-work is zero. If $\final p S \neq \sink{}$, then, since $S$ is ordered, we can  (by \cref{def:sink_source}) find a process local on $S$,
\begin{align}
    p' \in \mathcal P_{S}: 
    \ \final p S \pto{p'}\sink{}, \quad  \W BS{p'} \leq 0.
\end{align}  
From \cref{lemma:degenerate_B_processes} and the fact that $S$ is atomic, we know that $\mathcal P_S = \mathcal P^B_S$, so this is a $B$-process, $p'\in \mathcal P^B_S$. 
We find the trivial extension of this process in the reservoir, $p' \times i_{\final p R} \in \mathcal P^B_{SR}$. Then the concatenated process $(p' \times i_{\final p R}) \circ p \in \mathcal P^B_{SR}$ is cyclic on $S$ so if $B \in \mathcal{B}_R$ by definition of reservoir 
\begin{align}
    0 &\leq  \W B {RS} {(p' \times i_{\final p R}) \circ p }  \\ 
    &=  \W B {RS} {p' \times i_{\final p R} } +  \W B {RS} { p } \\
    &=  \W B {S} {p'}   +  \W B {RS} { p } \\ 
    &\leq   \W B {RS} { p }.
\end{align}
Otherwise, we find that $W^{B}_{RS}((p' \times i_{\final p R}) \circ p) = 0$, as the process $(p' \times i_{\final p R}) \circ p $ is cyclic on both $S$ and $R$, and thus also $0 \leq \W B {RS} { p }$.
\end{proof}

\begin{restatable}[Bathe reversibly from the source]  {lemma}{lemmabathesource} \label{lemma:bathe_optimally}
Let $S$ be an ordered  atomic system with sink $\sink{}$ and source $\source{}$,  degenerate in all charges except $B$. 
If there is a reversible $B$-process local on $S$ and a disjoint $\mathcal{B}_R$-heat reservoir $R$ that takes $S$ from the source to the sink, 
\begin{align}
   \tilde p \in \mathcal P^B_{SR}: \  \initial {\tilde p}S = \source{}, \quad
    \final{\tilde p}S = \sink{},
\end{align}
then this process is optimal for work extraction on these two systems, that is, \begin{align}
   \forall \ p\in \mathcal P^B_{SR}: \ 
    \W B{SR} {\tilde p} \leq  \W B {SR} p. 
\end{align}

More generally, this is also true when considering auxiliary systems that may act as catalysts. That is, for every other disjoint system $T\in \mathcal S$, i.e., $T\cap S = T \cap R = \emptyset$, processes cyclic on $T$ cannot extract more $B$-work than the reversible process $\tilde p$,
\begin{align} 
\forall \ p\in \mathcal P^B_{SRT}: \ \initial p{T}=\final p{T}  
         &\implies \W B{SR} {\tilde p} \leq  \W B {SRT} p .
\end{align}
\end{restatable}

\begin{proof} 
The first claim is a special case of the second, in which $T$ is acted on trivially, so we will prove the latter. 
First note that by definition of heat reservoirs, there exist families of  processes equivalent to $\tilde p$ and its reverse $\tilde p^{-1}$, one for every initial state of the reservoir $R$. These families of processes have the same work costs, and in a (forgivable?) abuse of notation we denote them by the same symbol.  

We compose $p$ with processes that make the overall composition cyclic on $ST$. From the definition of ordered system, 
\begin{align}
   \exists \ p_1, p_2 \in \mathcal P^B_S: \ 
    &\source{} \pto{p_1} \initial pS  \pto{p} \final pS \pto{p_2} \sink{},\\
    & \W BS{p_1}, \ \W BS{p_2} \leq 0, \
\end{align}
so that 
\begin{align}
   (\tilde p^{-1} \times i_{\final pT})\ \circ \ (p_2 \times i_{\final{p}{RT}}) \ \circ  \  p \ \circ \ (p_1 \times i_{\initial{p}{RT}}) \ \in \mathcal P^B_{SRT}
\end{align}
is cyclic on $ST$ (by \cref{lemma:closed_concatenation}, the concatenation needs no brackets and is a process local on $SRT$). The following holds by definition of the reservoir if $B \in \mathcal{B}_R$, and, if $B \notin \mathcal{B}_R$, because the process is globally cyclic,
\begin{align}
    0 &\leq  \W B {SRT} {(\tilde p^{-1} \times i_{\final pT})\ \circ \ (p_2 \times i_{\final{p}{RT}}) \ \circ  \  p \ \circ \ (p_1 \times i_{\initial{p}{RT}})} \\
    &=\underbrace{ \W B {SR} {\tilde p^{-1}}}_{ -\W B {SR} {\tilde p} } + \underbrace{\W B {S} {  p_2}}_{\leq 0} + \W B {SRT} p + \underbrace{\W B {S} {  p_1}}_{\leq 0} \\
    &\leq -\W B {SR} {\tilde p} + \W B {SRT} p.
\end{align}
\end{proof}

\subsection{Special thermodynamic resources and systems}

The following lemmas collect properties of thermodynamic resources.

\begin{lemma}[A box is not a reservoir] \label{lemma:box_not_bath}
    A Landauer box $L$ and a heat reservoir $R$ are always disjoint systems.
\end{lemma}

\begin{proof}
    A Landauer box is a degenerate system, so any two states $\rho,\sigma$ have identical internal charge $\U B L {\rho} = \U B L {\sigma}$ (\cref{lemma:degenerate_subsystems}). Furthermore, as the identity process $i_{\sink{}}$ does not have any work cost (condition~\ref{pos:work:identity} of \cref{pos:work}), it follows from the definition of ordered systems that $\sink{} \neq \source{}$. Thus, a Landauer box has two different states with the same internal charge, violating the simplicity condition of a reservoir. 
    
    Suppose that $L \subseteq R$. Then $R$ would have two states, which have the same internal charge. Thus, $L \not \subseteq R$. Because $L$ is atomic, it follows that $L \cap R = \emptyset$.
\end{proof}

\lemmameaningless*
\begin{proof}
    If $w \geq 0$, then by the assumption that $S$ is boundless such a process exists.

    If $w < 0$, we use that the system $S$ is not completely passive.
    If the system $S$ is not completely passive, there must exist a system $C$, which, without loss of generality, we can assume to be disjoint from $S$, and a process $p \in \mathcal P_{SC}$ such that
    \begin{align}
        \initial p {C} = \final p {C}
        \ \land \
        \left( \forall \ \bar B\neq {B^*}: \ \W {\bar B}Sp = \Q {\bar B}Sp = 0 \right)
        \ \land \
        \W {B^*}{CS}p < 0.
    \end{align}
    As the process is cyclic on $C$ and $\forall \ \bar B\neq B^*: \ \Q {\bar B}Sp = 0$, the first law implies that $\forall \ \bar B\neq B^*: \ \W {\bar B}{C}p = 0$. As the process $p$ is cyclic on $C$ and $S$ is translationally invariant, the process $p$ can be repeated as many times as desired. We denote the $n$-fold repetition of $p$ with $p_n$. The work cost of $p_n$ is $\W {B^*}{CS}{p_n} = n\W {B^*}{CS}p$. Choosing $n \geq \frac{w}{\W {B^*}{CS}p}$ we find that $p_n$ has the desired properties $\W {B^*}{SC}{p_n} = n\W {B^*}{SC}p \leq w$ and $\W {\bar{B}} {SC}{p_n} = n \W {\bar{B}} {SC}p = n \left(\W {\bar{B}} {S}p + \W {\bar{B}} {C}p \right) = 0$.
\end{proof}

\subsection{Properties of heat engines}

\begin{lemma}[Properties of heat engines] \label{lemma:thermal_engines_properties}
    Let $p \in \mathcal P^{BB'}_{RSR'}$ be a non-trivial heat engine between a $B$-reservoir $R$ and a $B'$-reservoir $R'$, using an engine $S$. Then:
    \begin{enumerate}
        \item\label{item:heateqwork} If $B\neq B'$, then $\W B {S} p =\Q B {R} p  $ and $\W {B'} {S} p =\Q {B'} {R'} p $.
        \item\label{item:heatsumwork} If $B= B'$ then $ \W B {S} p =\Q B {R} p  +  \Q B {R'} p $.
        \item\label{item:negativity} Either $\Q B R p >0$, $\Q {B'} {R'} p >0$, or both. 
        \item\label{item:thermalengine} If $p$ is reversible, then $p^{-1}$ is also a heat engine. 
        \item\label{item:negProd} If $p$ is reversible, the heat flows into the reservoirs have opposite signs, i.e.,
        \begin{equation}
            \Q B R p \ \Q {B'} {R'} p <0.
        \end{equation}
    \end{enumerate}
\end{lemma}

\begin{proof}
This proof follows the same strategy as~\cite{Kammerlander_2020,thermo_thesis} for the single-charge Carnot theorem.  Note that since $p$ is cyclic on $S$, we have that $0=\Delta \U B Sp= \Delta \U {B'} S p$. Recall also that for heat engines, all the work flows into reservoirs are zero.  In the following we \blue{colour in blue} the terms that equal zero. 
\begin{enumerate}
    \item If $B\neq B'$ then by definition of $p$, it holds that $\Q B {R'} p = \W B {R'} p =0$ and $\Q {B'} {R} p = \W {B'} {R} p =0$. Given that the engine does not perform work on the reservoirs, we have from \cref{def:heat} that $\Delta \U B {R'} p = \Delta \U {B'} {R} p  =0$.  Globally, since $p \in \mathcal P_{RSR'}$, we have
    \begin{align}
        \Delta \U B {RSR'} p 
        &=  \W B {RSR'} p \\
        \iff \Delta \U B {R} p + \blue{\Delta \U B {S} p }+ \blue{\Delta \U B {R'} p}
        &=  \blue{\W B {R} p} +\W B {S} p +\blue{\W B {R'} p  } \\
        \iff \Q B {R} p +\blue{\W B {R} p} 
        &= \W B {S} p \\
        \iff \Q B {R} p 
        &= \W B {S} p ,
    \end{align}
    and analogously, $\Q {B'} {R'} p = \W {B'} {S} p $. 

    \item If $B=B'$, we find 
    \begin{align}
        \Delta \U B {RSR'} p 
        &=  \W B {RSR'} p \\
        \iff \Delta \U B {R} p + \blue{\Delta \U B {S} p }+ \Delta \U B {R'} p
        &=  \blue{\W B {R} p} +\W B {S} p +\blue{\W B {R'} p  } \\
        \iff \Q B {R} p +\blue{\W B {R} p}  +  \Q B {R'} p +\blue{\W B {R'} p} 
        &= \W B {S} p \\ 
        \iff        \Q B {R} p  +  \Q B {R'} p
        &= \W B {S} p .
    \end{align}
    
    \item Suppose that both $\Q B R p \leq 0, \Q {B'} {R'} p \leq 0$. As the engine is non-trivial, by properties~\ref{item:heateqwork} and~\ref{item:heatsumwork} at least one heat flow must be non-zero, so we can assume, without loss of generality, $\Q {B'} {R'} p < 0$. Recall that by definition of a heat engine, $\W B R p=0$. 
    Then $\Delta \U B R p = \Q B R p + \W B R p \leq 0$. From the definition of the reservoir $R$ (properties ``boundlessness'' and ``simplicity''), it is possible to find a process  $p' \in \mathcal P^B_R$ local on $R$ that performs work on the reservoir to return it to its initial state, 
    \begin{equation}
        \initial p R \pto{p} \final p R \pto{p'} \initial p R.
    \end{equation}
    The concatenated process $(p' \times i_{\final p {SR'}}) \circ p$ is cyclic on $RS$. 

    The work done on the reservoir by $p'$ is precisely 
    \begin{align}
        \W B R {p'} &= \Delta \U B R {p'} \\
        &= \U B R {\final {p'} R} - \U B R {\initial {p'} R}  \\
        &= \U B R {\initial {p} R} - \U B R {\final {p} R} \\
        &= - \Delta \U  B R p \\
        &= - \Q B R p - \blue{\W  B R p} \\
        &= - \Q B R p  \geq 0.
    \end{align}

    First we look at the case $B\neq B'$.  Note that the trivial extension of $p'$ only exchanges charge $B$, that is $(p' \times i_{\final p {SR'}}) \in \mathcal P^B_{RSR'}$. Furthermore, the process $(p' \times i_{\final p {SR'}}) \circ p$ is cyclic on $RS$ and only exchanges charge $B'$ with $R'$. Therefore, from complete passivity of $R'$ it follows that 
    \begin{align}
     0
     &\leq \W {B'} {RSR'} {(p' \times i_{\final p {SR'}}) \circ p} \\
     &=\blue{\W {B'} {RSR'} {p' \times i_{\final p {SR'}}}} + \W {B'} {RSR'} {p}   \\
     &= \W {B'} {S} {p}  \\
     &= \Q {B'} {R'} p ,
    \end{align}
    where in the last step we have used property~\ref{item:heateqwork}. This contradicts the hypothesis that $\Q {B'} {R'} p<0$. 
    
    Now we look at the case $B=B'$. From complete passivity of $R'$ and property~\ref{item:heatsumwork} it follows 
    \begin{align}
     0
     &\leq \W {B} {RSR'} {(p' \times i_{\final p {SR'}}) \circ p} \\
     &=\W {B} {RSR'} {p' \times i_{\final p {SR'}}}+ \W {B} {RSR'} {p}   \\
     &= \W B R {p'} + \blue{\W  B {SR'}  {i_{\final p {SR'}} }} +   \W {B} {S} {p}  \\
     &= \W B R {p'} + \Q {B} R p  + \Q  B{R'} p \\
     &= - \Q {B} R p  + \Q {B} R p  + \Q B {R'} p \\
     &= \Q B {R'} p,
    \end{align}
    again contradicting the hypothesis that $\Q {B} {R'} p<0$.

    \item It follows from \cref{lemma:additivity} that all heat and work flows of $p^{-1}$ are the reverse of those for $p$. In particular, $0= \W B R {p^{-1}}  =  \W {B} {R'} {p^{-1}} = \W {B'} {R}{p^{-1}}  = \W {B'} {R'} {p^{-1}} $. 
    Also, $p^{-1}$ is cyclic on $S$, since $\initial{p^{-1}}S = \final p S = \initial p S = \final {p^{-1}} S$. 

    \item  From property~\ref{item:negativity}, either $\Q B R p$ or $\Q {B'} {R'} p$ is positive, say $\Q B R p$. From property~\ref{item:thermalengine}, $p^{-1}$ is also a heat engine, so either $\Q B R {p^{-1}} $ or $ \Q {B'} {R'} {p^{-1}} $ is positive. Note that $\Q B R {p^{-1}} = - \Q B R p$ and $\Q {B'} {R'} {p^{-1}} = -\Q {B'} {R'} p $. As $\Q B R p > 0$, this implies that $\Q {B'} {R'} {p^{-1}} = -\Q {B'} {R'} p > 0$. Thus, the two heat flows have opposite signs, i.e., $\Q B R p \ \Q {B'} {R'} p <0$.
\end{enumerate}
\end{proof}

\begin{lemma}[Composition of heat engines]\label{lemma:concatenation_thermal_engines} 
If $p_1, p_2\in \mathcal P_{RSR'}$ are two processes which act on the three pairwise disjoint systems $R,R',S$, such that $R$ and $R'$ are reservoirs, then: 
\begin{enumerate}
    \item If $p_1, p_2 \in \mathcal P^{BB'}_{RSR'}$ are heat engines and the concatenation $p_2\circ p_1$ is well-defined, then $p_2\circ p_1$ is also a heat engine.
    
    \item\label{item:compo} If the direct concatenation is not well-defined but $\initial {p_2}S=\final {p_1}S$, then it is possible to find an equivalent process $p_2'$ (with the same work and heat flows as $p_2$, and same initial and final state in $S$) such that $p_2'\circ p_1$ is well-defined. 
    In this case, we may denote
    \begin{align}
        p_2 \circth p_1 \coloneqq p_2'\circ p_1.
    \end{align}
    If $p_1$ and $p_2$ are heat engines in $\mathcal P^{BB'}_{RSR'}$, then so is $p_2 \circth p_1$.

    \item If instead $p_2 \in \mathcal P_{RS'R'}$ acts on $S'$ disjoint from $S$, $R$ and $R'$, the concatenation 
    \begin{align}
        p_2 \circpar p_1
        \coloneqq  (i_{\final {p_1}S} \times p_2 ) \circth (p_1 \times i_{\initial {p_2}{S'}})
        \in \mathcal P_{RSS'R'}
    \end{align}
    is well-defined. If $p_1 \in \mathcal P^{BB'}_{RSR'}$ and $p_2 \in \mathcal P^{BB'}_{RS'R'}$ are heat engines, then $p_2 \circpar p_1$ is a heat engine with engine $S\cup S'$.
\end{enumerate} 
\end{lemma}

\begin{proof}
\begin{enumerate}
    \item If $p_2 \circ p_1$ is well-defined, then note that it is still cyclic on $S$, since $\initial{p_2\circ p_1} S = \initial {p_1}S= \final {p_1} S = \initial {p_2} S = \final {p_2} S = \final {p_2\circ p_1} S$. Furthermore, since work is additive over concatenations, no work is ever performed on the reservoirs. From the additivity of heat flows under process concatenation it follows that $p_2 \circ p_1$ does not cross heat flows. 
    \item The challenge in this case is that $p_1$ and $p_2$ may act on different states of the reservoirs. To find $p_2'$ we apply the translational invariance property to one reservoir at a time,   to find a suitable $p_2'$ such that $\initial {p_2'}R = \final {p_1}R$ and  $\initial {p_2'}{R'} = \final {p_1}{R'}$. If $p_1$ and $p_2$ are heat engines, then so is $p_2'$, because it has the same work and heat flows as $p_2$ on all systems and the same initial and final state in $S$. Hence, $p_2' \circ p_1$ is a heat engine by the first property.

    \item The trivial extensions $p_1 \times i_{\initial {p_2}{S'}}$ and $i_{\final {p_1}S} \times p_2$ are processes in $\mathcal P_{RSS'R'}$ satisfying the conditions of property~\ref{item:compo}. Thus, their concatenation is well-defined. If $p_1$ and $p_2$ are heat engines, then so are their trivial extensions, with engine $S \cup S'$. Thus, by property~\ref{item:compo}, their concatenation is a heat engine.
\end{enumerate}
\end{proof}

To not make the proofs unnecessarily complicated, whenever we concatenate processes that act on the same reservoir, we will, as in the above lemma, replace each process, when necessary, by an equivalent process that starts in the reservoir state in which the preceding one ends; such a process exists by translational invariance.

\lemmaequivalencecarnotengines*
\begin{proof}
    From \cref{lemma:thermal_engines_properties}, property~\ref{item:negProd}, we have that for the reversible engine 
    \begin{align}\frac{- \Q B R {p'}   } {  \Q {B'} {R'} {p'} }>0. 
    \end{align}
    In this setting, this gives us the signs
    \begin{align}
        \Q B R {p'}  <0< \Q {B'} {R'} p, \Q {B'} {R'} {p'} ,
    \end{align}
    with the sign for $\Q BRp$ undetermined. 
    The proof works by contradiction, following a similar strategy to~\cite{Kammerlander_2020,thermo_thesis}. First we prove the inequality. 
    Assume by contradiction that  
    \begin{align}
      \frac{-  \Q B R p   } { \Q {B'} {R'} p } > \frac{- \Q B R {p'}   } {  \Q {B'} {R'} {p'} }.  \label{eq:contradiction_hypothesis}
    \end{align}
    This implies $\Q BRp <0$, and so our assumption is equivalent to
    \begin{align}
        \frac{\Q B R {p'} } { \Q B R p   }  < \frac {  \Q {B'} {R'} {p'} } { \Q {B'} {R'} p } ,
    \end{align}
    where both sides of the inequality are positive.   
    Since the rational numbers are dense in the reals, this means that we can find two positive integers $k, m \in \mathbbm N$ such that 
    \begin{align}
        \frac{\Q B R {p'} } { \Q B R p   }  < \frac k m < \frac {  \Q {B'} {R'} {p'} } { \Q {B'} {R'} p } .
    \end{align}
    Let us construct a new process $q$ out of $m$ repetitions of $p'^{-1}$ preceded by $k$ applications of $p$. For this we use \cref{lemma:concatenation_thermal_engines} repeatedly, which tells us that $q$ is still a heat engine, 
\begin{equation}
    q =  (\underbrace{p'^{-1} \circth \dots \circth p'^{-1}}_{m \text{ applications}}  ) \circpar ( \underbrace{p \circth \dots \circth p}_{k \text{ applications}}) .
\end{equation} 
   Due to additivity of heat flows over concatenations, the total heat flows into both reservoirs are
   \begin{align}
       \Q B R q 
    &= k  \ \Q B R p + m\ \Q B R {p'^{-1}} \\
    &=  k  \ \Q B R p - m \ \Q B R {p'} \\
    &= \frac {m \ \Q B R p} {m \ \Q B R p} \ \left( k  \ \Q B R p - m \ \Q B R {p'} \right) \\
    &= \underbrace{m\  \Q B R p }_{< 0} \underbrace{\left( \frac k m - \frac{\Q B R {p'}}{\Q B R p} \right)}_{>0} <0, \\
    \Q {B'} {R'} q 
    &= k  \ \Q {B'} {R'} p + m\ \Q {B'} {R'} {p'^{-1}} \\
    &=  k  \ \Q {B'} {R'} p - m \ \Q {B'} {R'} {p'} \\
    &= \frac {m \ \Q {B'} {R'} p} {m \ \Q {B'} {R'} p} \ \left( k  \ \Q {B'} {R'} p - m \ \Q {B'} {R'} {p'} \right) \\
    &= \underbrace{m\  \Q {B'} {R'} p }_{> 0} \underbrace{\left( \frac k m - \frac{\Q {B'} {R'} {p'}}{\Q {B'} {R'} p} \right)}_{<0} <0 .
   \end{align}
    This gives us 
    $\Q B R q , \Q {B'} {R'} q <0$,
    in contradiction with \cref{lemma:thermal_engines_properties}, property~\ref{item:negativity}, which tells us that at least one of the heat flows must be positive.  
    We conclude that hypothesis \eqref{eq:contradiction_hypothesis} is wrong, that is, that 
    \begin{align}
      \frac{-  \Q B R p   } { \Q {B'} {R'} p } \leq \frac{- \Q B R {p'}   } {  \Q {B'} {R'} {p'} }.
    \end{align}
    If $p$ is also reversible, we can repeat the argument with exchanged roles for $p,p'$ for hypothesis
    \begin{align}
      \frac{-  \Q B R p   } { \Q {B'} {R'} p } <\frac{- \Q B R {p'}   } {  \Q {B'} {R'} {p'} },
    \end{align}
    and conclude that
    \begin{align}
      \frac{-  \Q B R p   } { \Q {B'} {R'} p } =\frac{- \Q B R {p'}   } {  \Q {B'} {R'} {p'} }.
    \end{align}
\end{proof}

\lemmalc*

\begin{proof}
First note that the two Landauer processes act identically on $L$, that is  $\initial \landauer L = \initial {\landauer'} L$ and $\final \landauer L = \final {\landauer'} L$, so the processes $\landauer, \landauer'$ and $(\landauer)^{-1}, (\landauer')^{-1}$ fulfil the conditions of \cref{cor:concatenation_cyclic_in_subsystem}, which tells us that the two concatenations are valid, globally reversible, and cyclic on $L$. 

By definition of Landauer processes $\W B R \landauer = \W {B' } {R'} {\landauer'} =0 $. 
Since each individual Landauer process only affects one charge, if $B \neq B'$ then $\Q B {R'} {\landauer'} = \Q {B' } {R} {\landauer} =0$ and $\W B {R'} {\landauer'} = \W {B'} {R} {\landauer} = 0$. In addition, the identity processes  in the reservoirs featuring in the trivial extensions do not exchange any heat or work. 
\end{proof}

\corollarymeaningless*

\begin{proof}
    By \cref{lemma:meaningless} we can extract any amount of $B^*$-work. Repeated applications of the non-trivial Carnot engine $p$ (or its reverse $p^{-1}$) allow us to convert the $B^*$-work into $B$-work. By \cref{lemma:thermal_engines_properties} the $B$-work obtained through this process has the same sign as the  $B^*$-work obtained through the process of \cref{lemma:meaningless}. 
\end{proof}

\subsection{Defining temperature from Landauer erasure}
\corlandaueroptimal*

\begin{proof}
This is a special case of \cref{lemma:bathe_optimally}.  In addition, given the condition that $\W B{R} {\landauer}=0$, we have that $\W B{L} {\landauer} = \W B{LR} {\landauer}$. 
\end{proof}

\begin{lemma}[Heat flows in Landauer processes]\label{lemma:landauer_heat_flows}
    If $\landauer \in \mathcal P^B_{LR}$ is a Landauer process between a Landauer box $L$ and a $\mathcal{B}_R$-heat reservoir $R$, then 
    \begin{align}
        \W B {LR} \landauer = \W B L \landauer = - \Q B L \landauer = \Q B {R} \landauer < 0.
    \end{align}
\end{lemma}

\begin{proof}
    For the first equality, since by definition $\W BR\landauer=0$, we have $ \W B {LR} \landauer = \W B L \landauer + \W BR\landauer =  \W B L \landauer $. 
    
    For the second equality, since $L$ is degenerate (\cref{lemma:degenerate_subsystems}), $0 = \Delta \U BL \landauer =\W B L \landauer +\Q B L \landauer $, so  $\W B L \landauer = - \Q B L \landauer $. 

    For the third equality, since $\landauer \in \mathcal{P}^B_{LR} $, $0 = \Q B {LR} \landauer =  \Q B {L} \landauer  + \Q B {R} \landauer $, which gives us the third equality.
    
    To show the strict inequality, we first show that for every Landauer process $\W B L\landauer \neq 0$. Suppose there is a Landauer process that has trivial work cost, $\W B L\landauer = 0$. Then also no heat flows into the reservoir $R$. Thus, $R$ is a work-neutral catalyst for $\sink{} \pto{\landauer^{-1}} \source{}$, but this contradicts the definition of an ordered system (\cref{def:sink_source}).

    It follows from \cref{cor:Landauer_optimal} and by taking $p$ to be the global identity process, which has zero work cost, that $\Q B {R} \landauer \leq 0$. But because of the above equalities $\Q B {R} \landauer \neq 0$, which implies the strict inequality.
\end{proof}

\entropylandauerdefined*
\begin{proof}
    First note that we do not divide by $0$ in \cref{def:entropy_range_Landauer_boxes}, because by \cref{lemma:landauer_heat_flows} for every Landauer process $\W B L\landauer \neq 0$.

    To prove that $\frac{\Delta S(L)}{\Delta S(L')}$ is well-defined, consider for each Landauer box two Landauer processes $\landauer \in \mathcal{P}^B_{LR}, \bar{\landauer} \in \mathcal{P}^{\Bar{B}}_{L\bar{R}}$ and $\landauer' \in \mathcal{P}^B_{L'R}, \bar{\landauer}' \in \mathcal{P}^{\Bar{B}}_{L'\bar{R}}$ for disjoint heat reservoirs $R$ and $\bar{R}$. Consider the Landauer-Carnot process $p_{\ell \bar{\ell}^{-1}}$ associated to $\landauer, \bar{\landauer}$ and $p'_{\ell \bar{\ell}^{-1}}$ associated to $\landauer', \bar{\landauer}'$. 

    For Landauer processes, we have that $\W B {L} {\landauer}, \W {\bar{B}} {L} {\bar{\landauer}} < 0$. Therefore, using \cref{lemma:landauer_heat_flows}, we find that $\Q B R {p_{\ell \bar{\ell}^{-1}}} = \Q B R {\landauer} = \W B {L} {\landauer} < 0$ and $\Q {\bar{B}} {\bar{R}} {p_{\ell \bar{\ell}^{-1}}} = -\Q {\bar{B}} {\bar{R}} {\bar{\landauer}} = -\W {\bar{B}} {L} {\bar{\landauer}} > 0$, and analogously for $p'_{\ell \bar{\ell}^{-1}}$. Then we apply \cref{lemma:equivalence_carnot_engines} to the two reversible Landauer-Carnot processes $p_{\ell \bar{\ell}^{-1}}$ and $p'_{\ell \bar{\ell}^{-1}}$ and find
    \begin{equation}
        \frac{\W B {L} {\landauer}}{\W {\bar{B}} {L} {\bar{\landauer}}} = \frac{\W B {L'} {\landauer'}}{\W {\bar{B}} {L'} {\bar{\landauer}'}},
    \end{equation}
    which is equivalent to 
    \begin{equation}
        \frac{\W B {L} {\landauer}}{\W B {L'} {\landauer'}} = \frac{\W {\bar{B}} {L} {\bar{\landauer}}}{\W {\bar{B}} {L'} {\bar{\landauer}'}}.
    \end{equation}
    This shows that $\frac{\Delta S(L)}{\Delta S(L')}$ is the same for all processes $\landauer$, $\landauer'$, charges $B$ and all heat reservoirs $\bar{R}$ disjoint from $R$. To cover the case where $R$ and $\bar{R}$ are not disjoint, we compare both with a third reservoir $\tilde{R}$ disjoint from both of them, which exists by the abundance assumption.
\end{proof}

\temperaturereservoirdefined*

\begin{proof}
    Let $L,\bar{L}$ be two Landauer boxes and consider for each Landauer box two Landauer processes $\landauer \in \mathcal{P}^B_{LR}, \landauer' \in \mathcal{P}^{B}_{LR'}$ and $\bar{\landauer} \in \mathcal{P}^B_{\bar{L}R}, \bar{\landauer}' \in \mathcal{P}^{B}_{\bar{L}R'}$ for disjoint $R$ and $R'$. Consider the Landauer-Carnot process $p_{\ell \ell'^{-1}}$ associated to $\landauer, \landauer'$ and $\bar{p}_{\ell \ell'^{-1}}$ associated to $\bar{\landauer}, \bar{\landauer}'$. 
    Then by the same argument as in the proof of \cref{lemma:entropy_landauer_defined}, it follows that 
    \begin{equation}
        \frac{\W B {L} {\landauer}}{\W {B} {L} {\landauer'} } = \frac{\W B {\bar{L}} {\bar{\landauer}}}{\W {B} {\bar{L}} {\bar{\landauer}'}}.
    \end{equation}
    This shows that $\frac{\T{B}{R}}{\T{B}{R'}}$ is independent of $L$ and the choice of processes $\landauer$, $\landauer'$ when $R$ and $R'$ are disjoint. If $R$ and $R'$ are not disjoint, we compare both with a third reservoir $\tilde{R}$ disjoint from them, which exists by the abundance assumption. 
\end{proof}

\lemmaboltzmanntrading*

\begin{proof}
The statement follows from the definition of $k_B$ if $k_B$ is independent of $R$ and $L$ and the process $\landauer$ used in the definition of $k_B$. To show this independence, we define, for a Landauer box $L$, 
\begin{equation}
 k_B(R,L,\landauer^{(LR)}) \coloneqq - \frac{\W B{L} {\landauer^{(LR)}} }{\Delta S(L) \ \T B R} ,
\end{equation}
where $\landauer^{(LR)} \in \mathcal{P}^{B}_{LR}$ is a Landauer process.
Let $\bar{R}$ be any $B$-reservoir and $\bar{L}$ any Landauer box, and let $\landauer^{(\bar{L}\bar{R})} \in \mathcal{P}^{B}_{\bar{L}\bar{R}}$ and $\landauer^{(\bar{L}R)} \in \mathcal{P}^{B}_{\bar{L}R}$ be Landauer processes.
Consider the ratio
\begin{align}
     \frac{k_B(R,L,\landauer^{(LR)})}{k_B(\bar{R},\bar{L},\landauer^{(\bar{L}\bar{R})})} &= \frac{\W B{L} {\landauer^{(LR)}}}{\W B{\bar{L}} {\landauer^{(\bar{L}\bar{R})}}} \frac{ \Delta S(\bar{L}) \ \T B  {\bar{R}}}{\Delta S(L) \ \T B R \ } \\
     &= \frac{\W B{L} {\landauer^{(LR)}}}{\W B{\bar{L}} {\landauer^{(\bar{L}\bar{R})}}}  \frac{\W B{\bar{L}} {\landauer^{(\bar{L}R)}}}{\W B{\bar{L}} {\landauer^{(\bar{L}R)}}}\frac{\Delta S(\bar{L}) \ \T B {\bar{R}}}{\Delta S(L) \ \T B R \ } \\
     &= \frac{\Delta S(L) \T B R}{\Delta S(\bar{L}) \T B {\bar{R}} }\frac{\Delta S(\bar{L}) \ \T B {\bar{R}}}{\Delta S(L) \ \T B R \ } = 1,
\end{align}
so $ k_B(R,L,\landauer^{(LR)}) = k_{B}(\bar{R},\bar{L},\landauer^{(\bar{L}\bar{R})})$. This implies the desired independence.
\end{proof}

\lemmascalability*
\begin{proof}
    For every $h>0$, $B, B'\in \mathcal B$, $R, R'$ disjoint reservoirs and every system $S$, we take a Landauer box $L$ disjoint from $S$ with $\Delta S (L)= h/ (k_{B'} \ \T {B'}{R'}) $ and build the Landauer-Carnot process  $p_{\ell \ell'^{-1}} \in \mathcal P_{RLR'}$, which is a Carnot process satisfying $\Q {B '} {R'} {p_{\ell \ell'^{-1}}} = h $.
\end{proof}

\subsection{Landauer potential and entropy of Landauer boxes}

\begin{lemma}[Reversible processes between any two states]\label{lemma:reversible_between_states}
   For any thermally reversible system $S$, any two states $\rho_S, \sigma_S \in \Sigma_S$ and any system $\tilde{S}$, there exist heat reservoirs $R_1, \dots, R_N$ disjoint from $\tilde{S}$ and a reversible process $p \in \mathcal{P}_{SR_1 \dots R_N}$ such that $\initial{p}{S} = \rho_S$ and $\final{p}{S} = \sigma_S$.
\end{lemma}

\begin{proof}
    By condition~\ref{pos:processes:connectivity} of \cref{pos:processes} there exists a sequence of processes $(p_i)_{i = 0}^{M-1} \subseteq \mathcal{P}_S$ forming an undirected path from $\rho_S$ to $\sigma_S$ through a sequence of states $(\sigma_0, \dots, \sigma_M)$. As $S$ is thermally reversible, for every $p_i$ there exists a set of reservoirs $R^{p_i}_{1}, \dots, R^{p_i}_{n_{p_i}}$ disjoint from $\tilde{S}$ and a reversible process $q_i \in \mathcal{P}_{SR^{p_i}_{1} \dots R^{p_i}_{n_{p_i}}}$, a thermal replacement process of $p_i$, with the same initial and final states as $p_i$. By thermal reversibility, we can choose the reservoirs $R^{p_i}_{1}, \dots, R^{p_i}_{n_{p_i}}$ to be disjoint from each other for different $i$. Thus, the concatenation $p = q^{s(p_{M-1})}_{M-1} \circ \dots \circ q^{s(p_0)}_0$, where $q_i^{1} = q_i$ and $s(p_i)$ is as in condition~\ref{pos:work:path} of \cref{pos:work}, is well-defined if each $q_i$ is appropriately trivially extended. By construction, $\initial{p}{S} = \rho_S$ and $\final{p}{S} = \sigma_S$, and the reservoirs $R_1, \dots, R_N$ are all the $R^{p_i}_{j}$ taken together. Furthermore, $p$ is reversible as it is composed of reversible processes.
\end{proof}

\lemmarevoptimal*
\begin{proof}
    To show that the reversible process is optimal we have to distinguish three cases: (1) $\initial pL= \sink{}, \final pL = \source{}$, (2) $\initial pL= \source{}, \final pL = \sink{}$, and finally (3) $\initial pL= \final pL = \source{}$.

    \begin{enumerate}
        \item For this case, let $p \in \mathcal P_{SCLR}$ be a reversible process with the properties as considered in \cref{def:landauer_free_potential}, i.e.,
        \begin{align}
            \quad 
             & L \text{ Landauer box disjoint from $S$}, \\
             & \initial pL= \sink{}, \final pL = \source{}, \\
             &\initial p {S} = \sigma, \ 
             \final p {S}= \rho,  \\
             &\initial p {C} = \final p {C}, \\
            &\forall \ B \in \mathcal B: \ \W B {SCLR} p = \W B R p= 0.
         \end{align}   
        We first show the following. If $p' \in \mathcal P_{SC'L'R}$ fulfils the analogous properties to $p$ and $C'L'$ is disjoint from $CL$, then $\Delta S(L') \leq \Delta S(L)$. A process $p'$ that takes its Landauer box from source to sink or leaves it in its source state enters the supremum of \cref{def:landauer_free_potential} with $-\Delta S(L') \leq 0$ or with $0$ and therefore cannot exceed $\Delta S(L)$, so it is enough to consider processes that fill their box. Assume to the contrary that $\Delta S(L') > \Delta S(L)$.

        As $p$ is reversible, we can consider the process
        \begin{equation}\label{eq:proc_q}
            q = (p^{-1}\times  i_{\final {p'}{C'L'}})\circ (i_{\final {p}{CL}} \times p').
        \end{equation}
        This process is cyclic on $SCC'$ and from the first law it follows for every charge $B \in \mathcal{B}$ that $Q_R^{B}(p) =Q_R^{B}(p')= U_S^B(\sigma)-U_S^B(\rho)$. So $Q_R^{B}(q) = 0$. By applying a Landauer process $\landauer' \in \mathcal P^{B^*}_{L'R}$ to $L'$ and a reverse Landauer process $\landauer^{-1} \in \mathcal P^{B^*}_{LR}$ to $L$ with $B^*$ an arbitrary conserved charge, after performing $q$, the process $q$ can be made cyclic on $L L'$. We call this concatenation $q_{\mathrm{tot}}$. This process has the following work cost 
        \begin{align}
            \W{B^*} {SCC'LL'R}{q_{\mathrm{tot}}} &= \W{B^*}{L'R}{\landauer'}-\W{B^*}{LR}{\landauer} \\
            &= \W{B^*}{L'R}{\landauer'}\left(1-\frac{\W{B^*}{LR}{\landauer}}{\W{B^*}{L'R}{\landauer'}}\right) \\
            &= \W{B^*}{L'R}{\landauer'}\left(1-\frac{\Delta S(L)}{\Delta S(L')}\right).
        \end{align}
        Due to \cref{lemma:landauer_heat_flows} it follows that $ \W{B^*}{L'R}{\landauer'} < 0$. Furthermore, as $\Delta S(L') > \Delta S(L) \geq 0$, and by our assumption $\frac{\Delta S(L)}{\Delta S(L')} < 1$ we find
        \begin{equation}
            \W{B^*}{L'R}{\landauer'}\left(1-\frac{\Delta S(L)}{\Delta S(L')}\right) < 0.
        \end{equation}
        Therefore, $q_{\mathrm{tot}}$ violates the complete passivity of a heat reservoir and $\Delta S(L') \leq \Delta S(L)$. 

        \item Now consider the second case, i.e., the reversible process $p$ is such that $\initial {p}L= \source{}, \final {p}L = \sink{}$. Additionally, suppose there is a process $p' \in \mathcal P_{SC'L'R}$ such that $\initial {p'}{L'}= \source{}, \final {p'}{L'} = \sink{}$ and $-\Delta S(L') > -\Delta S(L)$. Then an analogous argument as above applies. 
        
        Suppose that $p' \in \mathcal P_{SC'L'R}$ is such that $\initial {p'}{L'}= \sink{}, \final {p'}{L'} = \source{}$ and $\Delta S(L') > -\Delta S(L)$. Then the process $q$ from \cref{eq:proc_q} takes both $L$ and $L'$ from sink to source. Let $\landauer \in \mathcal P^{B^*}_{LR}$ and $\landauer' \in \mathcal P^{B^*}_{L'R}$ be two Landauer processes. Then $\landauer \circ \landauer' \circ q$, with each Landauer process extended trivially to the other systems, is cyclic on $LL'$ and has work cost $\W{B^*}{LR}{\landauer} + \W{B^*}{L'R}{\landauer'} < 0$, where we used that $p$ and $p'$ are globally work-neutral. This violates complete passivity. 
        
        Finally suppose that $p' \in \mathcal P_{SC'L'R}$ leaves $L'$ in its source state, so that it enters the supremum with $0 > -\Delta S(L)$. This implies that the process $q$ from \cref{eq:proc_q} is cyclic on $L'$ and takes $L$ from sink to source. The process $\landauer \circ q$ with $\landauer \in \mathcal P^{B^*}_{LR}$ a Landauer process then violates complete passivity as it is cyclic on $LL'$ and has work cost $\W{B^*}{SCC'LL'R}{\landauer \circ q} = \W{B^*}{LR}{\landauer} < 0$, where we used that $p$ and $p'$ are globally work-neutral. 

        \item We now consider the case where the reversible process $p$ leaves the Landauer box in its source state. We only need to consider the case where the process $p' \in \mathcal P_{SC'L'R}$ has the property $\initial {p'}{L'}= \sink{}, \final {p'}{L'} = \source{}$ (in the other non-trivial case $p'$ enters the supremum with $- \Delta S(L') < 0$). Then the process $q$ from \cref{eq:proc_q} takes $L'$ from sink to source and is cyclic on $L$. Similarly to before, we can construct a process with $q$ that violates complete passivity.
    \end{enumerate}

    To show that all reversible processes $p' \in \mathcal P_{SC'L'R}$ as considered in \cref{def:landauer_free_potential} and such that $CL$ is disjoint from $C'L'$ are optimal we apply the above argument to any two reversible processes $p$ and $p'$. 
    We define 
    \begin{equation}
        s(p) \coloneqq \begin{cases}
             1, & \text{if } \initial pL= \sink{}, \final pL = \source{}, \\
              0, & \text{if } \initial pL= \source{}, \final pL = \source{}, \\
              - 1, & \text{if } \initial pL= \source{}, \final pL =\sink{}.
         \end{cases}
    \end{equation}
    The above argument shows that $s(p') \Delta S(L') \leq s(p) \Delta S(L)$. As both $p$, $p'$ are reversible we can apply the same argument again but exchanging the roles of $p$ and $p'$. This proves the opposite inequality $s(p') \Delta S(L') \geq  s(p) \Delta S(L)$. In summary, we find $s(p') \Delta S(L') = s(p) \Delta S(L)$. 

    As the theory is Landauer-scalable and $S$ is thermally reversible, for any process $p$ as above there is always a reversible process $p'$ as required above. By \cref{lemma:reversible_between_states}, there exists a reversible process $\tilde{q}\in \mathcal{P}_{SR_1 \dots R_N}$ such that $\initial{\tilde{q}}{S} = \sigma_S$, $\final{\tilde{q}}{S} = \rho_S$ and the reservoirs are disjoint from any other systems considered in this proof. Since the theory is Landauer-scalable, all Landauer boxes used here can also be chosen disjoint from any other system we consider. One can use Landauer-Carnot engines to make this process cyclic on all reservoirs except $R$ and use appropriate Landauer processes on $R$ and their reverses to convert all work expended during the previous processes to work of a single charge $B$. Finally, if any work is left, we use another appropriately sized Landauer process on $R$ to make the total process work-neutral. In case no work is left, we extend the process with $i_{\source{}}$ on the Landauer box. 

    Let now $p \in \mathcal P_{SCLR}$ be a reversible process and $p' \in \mathcal P_{SC'L'R}$ a process with the properties as considered in \cref{def:landauer_free_potential}. Then the above construction shows that there is always a reversible process $p'' \in \mathcal P_{SC''L''R}$ such that $C'' L''$ is disjoint from both $CL$ and $C' L'$. We can now apply the first two steps to both $p$ and $p''$ as well as $p'$ and $p''$, from which we conclude that
    \begin{equation}
        s(p') \Delta S(L') \leq s(p'') \Delta S(L'') = s(p) \Delta S(L),
    \end{equation}
    with equality if $p'$ is reversible. Thus, every reversible process attains the maximum.

    The reverse process $p^{-1}$ is also reversible and by construction satisfies the definition of a process considered in the definition of $\A S R {\rho_S }{\sigma_S}$ with an opposite sign. As it is reversible, it is also maximal.
 \end{proof}

\begin{restatable}[Bound on Landauer potential]{lemma}{lemmaboundlandauerpotential}\label{lemma:bound_landauer_potential}
    In a Landauer-scalable theory, if there exists a process $p \in \mathcal P_S$ with $\sigma_S \pto{p} \rho_S$ local on a thermally reversible system $S$, then 
    \begin{align} 
        \A SR {\sigma_S}{\rho_S} \geq \sum_{B \in \mathcal B} \frac{\U B S  {\sigma_S} - \U BS {\rho_S} } {k_B \ \T B R} ,
    \end{align}
    with equality if $p$ is reversible.
\end{restatable}
 
\begin{proof}
Any Landauer box we introduce in this proof is disjoint from the other systems that are considered in this proof. This is possible as we are in a Landauer-scalable theory.

By definition and because $p$ is local on $S$, $\Delta \U B S p = \U B S {\rho_S} - \U B S {\sigma_S} = \W{B}{S}{p}$. 
Landauer boxes $L_1, \dots, L_N$ of the appropriate size, one for each of the $N$ conserved charges with $\W{B}{S}{p} \neq 0$ other than a fixed charge $B^*$, and the reservoir $R$ can be used to construct from Landauer processes on $R$ and their reverses a process $q \in \mathcal{P}_{RL_1 \dots L_N}$ which converts the work expended in process $p$ to a single charge $B^*$. 
The total work expended during $q\times p$ is given by 
\begin{equation}
    W^{B^*} = \W{B^*}{SRL_1 \dots L_N}{q\times p} = k_{B^*}\T{B^*}{R}\sum_{B\in \mathcal B} \frac{\W{B}{S}{p}}{k_B \T{B}{R}}.
\end{equation}
Depending on whether $\W{B^*}{SRL_1 \dots L_N}{q\times p}$ is positive or negative, we can construct a process as considered in \cref{def:landauer_free_potential}, by concatenating $q\times p$ with a Landauer process or its reverse with a Landauer box $L$ of size $\Delta S(L) = \frac{|W^{B^*}|}{k_{B^*} \T{B^*}{R}}$, such that the total process~$q_{\mathrm{tot}}$ is globally work-neutral. If $\frac{|W^{B^*}|}{k_{B^*} \T{B^*}{R}} = 0$, then we extend $q\times p$ with $i_{\source{}}$ on a Landauer box $L$.
By definition of $\A SR {\sigma_S}{\rho_S}$, we find 
\begin{equation}
    \A SR {\sigma_S}{\rho_S} \geq - \mathrm{sign}(W^{B^*})\Delta S(L) = 
    \frac{-W^{B^*}}{k_{B^*} \T{B^*}{R}} = \sum_{B\in \mathcal B} \frac{-\W{B}{S}{p}}{k_B \T{B}{R}} = \sum_{B\in \mathcal B} \frac{-\Delta \U B S p}{k_B \T{B}{R}},
\end{equation}
with equality if $p$ is reversible. The reason this holds is that if $p$ is reversible, then also $q_{\mathrm{tot}}$ is reversible and by \cref{lemma:revoptimal} it follows that the inequality is an equality.
\end{proof}

\lemmaentropylandauerbox*

\begin{proof}
    We prove this lemma by direct construction of a reversible process that satisfies the conditions of \cref{def:landauer_free_potential}. 
    We first apply the Landauer process $\landauer \in \mathcal{P}^{B}_{LR}$ for some charge $B$ to $L$ and then apply the reverse Landauer process $(\landauer')^{-1} \in \mathcal{P}^{B}_{L'R}$ to $L'$, where $L'$ is another Landauer box such that $\Delta S(L') = \Delta S(L)$, which always exists in a Landauer-scalable theory. The process $(\landauer')^{-1} \circ \landauer$ is reversible, and as $L'$ has the same entropy range as $L$ it fulfils the conditions of \cref{def:landauer_free_potential}. Although the Landauer box $L$ need not be thermally reversible, the proof of \cref{lemma:revoptimal} applies. The reason is that the proof uses thermal reversibility only to obtain a reversible process between the two states $\source{}$ and $\sink{}$ with auxiliary systems disjoint from any given system. For the source and sink of $L$ the process above is such a process, as $L'$ can be chosen disjoint from any given system. Therefore, by \cref{lemma:revoptimal},
    \begin{equation}
         \A LR {\source{}}{\sink{}} = \Delta S(L),
    \end{equation}
    and the entropy difference between ${\source{}}$ and ${\sink{}}$ is
    \begin{equation}
        \Delta \EntR LR {\source{} \to \sink{}} = \Delta S(L),
    \end{equation}
    as the internal charge difference between $\source{}$ and $\sink{}$ is zero (\cref{lemma:degenerate_subsystems}).
\end{proof}

\subsection{Efficiency of heat engines and consistency of temperature}
\thmcarnottemperature*
\begin{proof}
    From \cref{lemma:equivalence_carnot_engines} and the fact that $k_B, k_{B'}$ only depend on the conserved charges, we know that all Carnot engines $p'$ have the same ratio 
    \begin{align}
         \frac{- k_B^{-1} \ \Q B R {p'}   } {k_{B'}^{-1}\  \Q {B'} {R'} {p'} }. 
    \end{align}
    We will therefore pick a convenient choice for the Carnot engine: a Landauer-Carnot process. Let $L$ be a Landauer box with entropy range $\Delta S(L)$ and disjoint from $S$. Such a box exists by the abundance assumption. 
    A Landauer-Carnot process that satisfies the convention for the choice of heat flow sign is 
    \begin{align}
        p'= p_{\ell\ell'^{-1}}&\coloneqq  \left( \landauer\times i_{\initial {\landauer'}{R'}}\right)  \ \circ \ \left(  i_{\initial {\landauer}{R}} \times  \landauer'^{-1}  \right).     
    \end{align}
    To compute the heat flows, we use what we know from additivity over composition and trivial extensions, plus the performance of each individual Landauer process. In the following, we \blue{colour in blue} the terms that equal zero. We have
    \begin{align}
        \Q {B'} {R'} {p'} 
        &= \blue{\Q{B'}{R'}{ \landauer\times i_{\initial {\landauer'}{R'}}}} + \Q{B'}{R'} { i_{\initial {\landauer}{R}} \times  \landauer'^{-1}}\\
        &= - \Q{B'}{R'} {\landauer'}\\ 
        &= - \W {B'}L{\landauer'}\\
        &= k_{B'}\  \T {B'} {R'}\ \Delta S(L),\\
        \Q {B} {R} {p'} 
        &= \Q{B}{R}{ \landauer\times i_{\initial {\landauer'}{R'}}} + \blue{\Q{B}{R} { i_{\initial {\landauer}{R}} \times  \landauer'^{-1}}}\\
        &=  \Q{B}{R} {\landauer}\\ 
        &= \W {B}L{\landauer}\\
        &= - k_{B}\  \T {B} {R}\  \Delta S(L),
    \end{align}
    leading us to 
    \begin{align}
        \frac{- k_B^{-1} \ \Q B R {p'}   } {k_{B'}^{-1}\  \Q {B'} {R'} {p'} } &= \frac{\T B R}{\T {B'} {R'}  } .
    \end{align}
    The inequality for non-reversible engines comes from \cref{lemma:equivalence_carnot_engines}. 
\end{proof}

\corcarnotsingleefficiency*
\begin{proof}
From \cref{lemma:thermal_engines_properties}, we have that $\W B S p = \Q B {R'}p  + \Q B {R}p $, so 
\begin{align}
    \eta(p) &= \frac{ \W B S p}{\Q B {R}p } 
    = \frac{  \Q B {R'}p  + \Q B {R}p }{\Q B {R}p } 
    =1 +  \frac{ \Q B {R'}p }{\Q B {R}p } 
    = 1 - \frac{- k_B^{-1} \ \Q B {R'}p }{ k_B^{-1} \ \Q B {R}p }   \\
    & \leq 1 - \frac{\T B {R'}}{\T B {R} } , 
\end{align}
where the last step (and the equality for reversible engines) comes from \cref{theorem:temp_carnot_engines} using that $\Q{B}{R}{p} < 0$, which holds because $\W{B}{S}{p} < 0$ and $\Q{B}{R'}{p} > 0$. 

As $\W B S p, \Q B R p < 0$, it follows that 
\begin{equation}
   \frac{\T B {R'}}{\T B {R} }  < 1  \iff \frac{\T B {R}}{\T B {R'} }  > 1 \iff  \T B {R} > \T B {R'}.
\end{equation}
\end{proof}

\thmzerolaw*

\begin{proof}
For $h = 0$, the identity process on $RSR'$ has the desired properties. By Carnot-scalability, for any $h > 0$, we can find a Carnot engine $p_h \in \mathcal{P}_{RSR'}^{BB'}$ such that $\Q {B'}{R'}{p_h} = h$. For $h < 0$, the process $p_{|h|}^{-1}$ satisfies $\Q {B'}{R'}{p_{|h|}^{-1}} =-|h| =h$.  

We now show that any generalised Carnot engine $p \in \mathcal{P}_{RSR'}^{BB'}$ has the desired heat flows for some $h$. From \cref{theorem:temp_carnot_engines}, we have that  
\begin{align}
    \Q {B'}{R'}{p} =  -  \Q {B} R {p} \frac{k_{B'} \T {B'}{R'} }{k_{B} \T {B} R }  = -  \Q {B} R {p} \eqqcolon h. 
\end{align}
All other heat flows into the reservoirs are zero. All work flows into the reservoirs are zero. The work flows into the engine $S$ are as stated (from \cref{lemma:thermal_engines_properties}). If $B=B'$ then given that $\W B S p =0$ and $p$ is cyclic on $S$, $S$ is a work-neutral catalyst. 

If a theory is catalyst-motile, then since $S$ is a work-neutral catalyst for $p$ and $p^{-1}$, there are processes $p', (p')^{-1} \in \mathcal{P}_{RR'}$ such that $p'$ has the desired heat and work flows and $(p')^{-1}$ is its inverse. 
\end{proof}

\subsection{Work version of the second law and the Clausius theorem}
\thmsecondlaw*

\begin{proof}
    First let us identify the non-trivial heat and work flows of $p$. 
    Since $p$ is cyclic on~$S$, from \cref{lemma:cyclic_reservoir} we have
    \begin{align}
       \W B S p = \Q B R p = -\Q B S p.  
    \end{align}
    For all $B\notin \mathcal B_R$, we have that $\Q B R p=0$ (because the reservoir is degenerate in $B$ so $\Delta \U BRp =0$ by \cref{lemma:degenerate_subsystems}, and $\W BRp=0$ by assumption). 
    Denote by $\mathcal B_N \subseteq \mathcal B_R$ the set of $N= |  {\mathcal B_N} |$  conserved charges  $\{B_i\}_{i=1}^N$  with non-trivial heat flows into the reservoir, $\Q {B_i} R p \neq 0$. 
    For all $B\notin \mathcal B_N$, we have $\W BSp = \Q BRp=0$.
    Therefore, 
    \begin{align}\label{eq:second_law_sum_work}
        \sum_{B \in \mathcal B_R} \frac{\W B S p}{k_B \ \T BR} 
        = \sum_{i=1}^N \ \frac{\W {B_i} S p}{k_{B_i}\ \T {B_i} R} .
    \end{align}

    We will now concatenate $p$ with a few Carnot processes to make up a new process $q$ such that $\Q B R q = 0$ for all conserved charges $B$.

    If $N = 0$ then the sum in \cref{eq:second_law_sum_work} is zero and we are done. Let $R'$ be a $B_1$-reservoir disjoint from $R$ and $S$, which exists by the abundance assumption. We then use Carnot-scalability to take $N$ Carnot engines,
    \begin{align}
       \{ p_i  \in \mathcal P^{B_i B_1}_{RS_i R'} \}_{i=1}^N,
    \end{align}
    each between the two reservoirs and a new engine $S_i$, such that $\Q {B_i} {R} {p_i} = - \Q {B_i} {R} {p} $.
    Consider the concatenation of these engines,
    \begin{align}
        r = p_1 \circpar p_2 \circpar \dots   \circpar p_N. 
    \end{align}
    By construction, for all conserved charges, we have that
    \begin{align}
         \Q B R r= -  \Q B R p,
    \end{align} 
    in that they are $0$ for $B\notin \mathcal B_N$ and  for $B = B_i \in \mathcal B_N$ we have $ \Q {B_i} R r  = \Q {B_i} R {p_i} = -\Q {B_i} R {p} $.  
   Since the work flows to $R$ are zero both in $r$ and $p$, 
    \begin{align}
         \forall \ B \in \mathcal B: \ \Delta \U B R r = - \Delta \U B R p.
    \end{align}
    From \cref{theorem:temp_carnot_engines}, we know that for each individual Carnot engine, the $B_1$-heat flow to~$R'$ is
    \begin{align}
        \Q {B_1}{R'} {p_i} =  - \frac{ \Q {B_i} R {p_i} }{k_{B_i} \T {B_i} R } \ k_{B_1} \T {B_1}{R'} = k_{B_1} \T {B_1}{R'} \ \frac{ \Q {B_i} R p }{k_{B_i} \T {B_i} R }. 
    \end{align}
    The total heat flow to $R'$ is 
    \begin{align}
        \Q {B_1} {R'} r 
        &= \sum_{i=1}^N \Q {B_1} {R'} {p_i}
        =  k_{B_1} \T {B_1}{R'} \sum_{i=1}^N  \frac{ \Q {B_i} R p }{k_{B_i} \T {B_i} R }.
    \end{align}
    
    Note that the first Carnot engine $p_1$ is a $B_1$-charge engine and all others are two-charge engines. Therefore, the non-trivial work flows are, for the first engine
    \begin{align}
        \W {B_1} {S_1} {p_1} &=  \Q {B_1}R{p_1} + \Q {B_1}{R'} {p_1} 
        = -  \Q {B_1}R{p} +  k_{B_1} \T {B_1}{R'} \ \frac{ \Q {B_1} R p }{k_{B_1} \T {B_1} R },
    \end{align}
    and for all the other engines $\{p_i\}_{i=2}^N$,
    \begin{align}
        \W {B_1} {S_i} {p_i} &=  \Q {B_1}{R'} {p_i}  =  k_{B_1} \T {B_1}{R'} \ \frac{ \Q {B_i} R p }{k_{B_i} \T {B_i} R } , \\
        \W {B_i} {S_i} {p_i} &=  \Q {B_i}{R} {p_i}  = - \Q {B_i}{R} {p}. 
    \end{align}
    Using $\W {B_i} S p = \Q {B_i} R p$, we find that the total work flows of $r$ are 
    \begin{align}
        \W {B_1} {S_1 \dots S_N} r &= -  \Q {B_1}R{p} +  k_{B_1} \T {B_1}{R'} \ \frac{ \Q {B_1} R p }{k_{B_1} \T {B_1} R }  + k_{B_1} \T {B_1}{R'} \sum_{i=2}^N  \frac{ \Q {B_i} R p }{k_{B_i} \T {B_i} R } \\
        &= -  \W {B_1}S{p} + k_{B_1} \T {B_1}{R'} \sum_{i=1}^N  \frac{ \W {B_i} S p }{k_{B_i} \T {B_i} R }, \\ 
        \W {B_i} {S_1 \dots S_N} r &= - \W {B_i}{S} {p}, \quad 2\leq i\leq N.
    \end{align}
    
    Since we still have one degree of freedom on $R$ (thanks to translational invariance of the reservoir), we adjust the choice of the Carnot process such that $\final r R = \initial p R $.
    We consider the concatenated process 
    \begin{align}
        q \coloneqq ( p \times i_{ \final r {S_1 
        \dots S_N R'}} )  \ \circ \ \left( r \times i_{\initial p S} \right). 
    \end{align}
    From the construction of $q$, we have 
    \begin{align}
        \W {B_i} {R'S S_1\dots S_N R }{q} 
        &=  \W {B_i} S p + \W {B_i} {S_1 \dots S_N} r \\
        &= 
        \begin{cases}
             \W {B_1} S p  - \W {B_1}S{p} + k_{B_1} \T {B_1}{R'} \sum_{j=1}^N  \frac{ \W {B_j} S p }{k_{B_j} \T {B_j} R } , &i=1, \\ 
              \W {B_i} S p  - \W {B_i}S{p}, &2\leq i \leq N
        \end{cases} \\
        &= 
        \begin{cases}
             k_{B_1} \T {B_1}{R'} \sum_{j=1}^N  \frac{ \W {B_j} S p }{k_{B_j} \T {B_j} R } , &i=1, \\ 
             0, &2\leq i \leq N.
        \end{cases}
    \end{align}

    Note that $q$ is cyclic on $R S S_1 \dots S_N $, because it is a composition of cyclic processes on $S S_1\dots S_N$ and, as for $R$,  for all conserved charges $B \in \mathcal B$
    \begin{align}
        \Delta \U B R {q} =  \Delta \U B R p + \Delta \U B R r = 0, 
    \end{align}
    which together with the simplicity property of the reservoir gives us $\final  {q}R = \initial  {q} R$.  

    Now we use the fact that $R'$ is also a heat reservoir and, therefore, completely passive, to prove the inequality.
    Since $q$ only exchanges $B_1$-heat and $B_1$-work with $R'$,  and in addition is cyclic on $R S S_1\dots S_N$,  we have from the complete passivity property of heat reservoirs that 
    \begin{align}
        0 &\leq \W {B_1} {R'SS_1\dots S_N R }{q} 
        = k_{B_1} \T {B_1}{R'} \sum_{i=1}^N  \frac{ \W {B_i} S p }{k_{B_i} \ \T {B_i} R } .
    \end{align}
    Dividing by $k_{B_1} \T {B_1}{R'} > 0$ gives the inequality of the theorem.

    If $p$ is reversible, we apply the result to $p^{-1}$, obtaining 
    \begin{align}
        0 &\leq  \sum_{i=1}^N  \frac{ \W {B_i} S {p^{-1}} }{k_{B_i} \ \T {B_i} R }  =  - \sum_{i=1}^N  \frac{ \W {B_i} S {p} }{k_{B_i} \ \T {B_i} R } ,
    \end{align}
    which proves the equality.
\end{proof}

\thmclausius*
\begin{proof}
Let $B^* \in \mathcal B_j$ for some $j$, and let $R$ be a $\mathcal B_R$-reservoir such that $B^* \in \mathcal B_R$, and it is disjoint from $S$ and every $R_i$. Such a reservoir exists by the abundance assumption. We will compose each of the $p_i$s with a bunch of Carnot engines so that the global concatenated process is cyclic on all the relevant systems except $R$, and then we will apply the second law. 

Because of Carnot-scalability, for each $i$, there are $|\mathcal B_i|$ Carnot engines $q_i^B \in \mathcal P^{BB^*}_{R_i S_i^B R}$, one for each $B \in \mathcal{B}_i$, running between reservoirs $R$ and $R_i$ and a new engine $S_i^B$, exchanging $B$-heat with $R_i$ and $B^*$-heat with $R$, and satisfying $\Q B {R_i}  {q_i^B} = - \Q B {R_i} {p_i}$. If $\Q B {R_i} {p_i} = 0$, then we choose $q_i^B$ to be the identity process.
For each of these engines we have, from \cref{theorem:temp_carnot_engines}, 
\begin{align}
    \Q {B^*} R {q_i^B} &= - \Q B {R_i}  {q_i^B}\ \frac{ k_{B^*}\  \T {B^*} {R} }{k_B\  \T B {R_i}} =  \Q B {R_i}  {p_i} \ \frac{ k_{B^*}\  \T {B^*} R}{k_B\  \T B {R_i}}. 
\end{align}
For the identity process these properties hold trivially.
We define the composed process, where $p_i$ is trivially extended to $R$, 
\begin{align}
q_i \coloneqq  q_i^{B_1}  {\circpar}  \dots {\circpar} q_i^{B_{|\mathcal B_i|}} {\circpar} p_i.
\end{align}
Concatenating now all of these processes (with suitable trivial extensions, \cref{lemma:closed_concatenation}), we obtain a process 
\begin{align}
    q \coloneqq q_N\circ \dots \circ q_1 \in \mathcal P_{\mathrm{global}}, 
\end{align}
where ``global'' stands for all systems involved: $S \cup R \cup \bigcup_{i=1}^N  \left(R_i \cup \bigcup_{B \in \mathcal B_i} S_i^B \right) $. Because none of the $p_i$ perform work on a reservoir, this global process 
is cyclic on all systems except the reservoir~$R$ and does not perform any work on~$R$, so $\W B {\mathrm{global}} q = \Q B R q$ for all conserved charges $B\in \mathcal B$. Since the Carnot engines only exchange $B^*$-heat with $R$, we have $\Q B R q = 0$ for all $B \neq B^*$.
The global process $q$ also satisfies the conditions of the second law, \cref{theorem:second_law}, so 
\begin{align}
    0&\leq \sum_{B\in \mathcal B_R} \ \frac{\W B {\mathrm{global}} q} {k_B \ \T B R} \\
    &= \sum_{B\in \mathcal B_R} \ \frac{ \Q B R q} {k_B \ \T B R}  \\
    &= \sum_{i=1}^N\ \sum_{B\in \mathcal B_i} \frac{ \Q {B^*} R {q_i^B}} {k_{B^*} \ \T {B^*} R} \\
     &=  \sum_{i=1}^N\ \sum_{B\in \mathcal B_i}  \frac{ \Q B {R_i} {p_i} }{k_{B^*}\ \T {B^*} {R}} \frac{k_{B^*}\ \T {B^*} {R}}{k_B\ \T B {R_i}}  \\
     &=  \sum_{i=1}^N\ \sum_{B\in \mathcal B_i}  \frac{ \Q B {R_i} {p_i}}{k_B\ \T B {R_i}} \\
     &=  \sum_{i=1}^N\ \sum_{B\in \mathcal B_i}  \frac{-  \Q B S {p_i}}{k_B\ \T B {R_i}}  ,
\end{align}
where we used that $\Q{B}{R_i}{p_i} = -\Q{B}{S}{p_i}$.
This holds with equality if $q$ is reversible --- which holds if all the $\{p_i\}_{i=1}^N$ are reversible, given that all the Carnot engines in the concatenation are reversible.  
\end{proof}

\subsection{Extractable work and entropy}

The following theorem would also apply to theories where Landauer boxes are discrete, as long as they are coarse-grained to the same extent as batteries and work-extraction processes. Issues only arise if Landauer boxes are coarser than batteries, because then there are finite-size effects and some losses in the translation between work and ``information value'' when we concatenate the processes in the proof. 

\lemmalandauerpotentialwork*

\begin{proof}
    The idea of the proof is the following: we first show that reversible processes are optimal and then use Landauer boxes to construct a process that fulfils the assumptions of \cref{def:landauer_free_potential}.

    As the system $S$ is thermally reversible we can apply \cref{lemma:reversible_between_states}, which implies that there is a reversible process with initial state $\sigma_S$ and final state $\rho_S$ and such that the reservoirs it acts on are disjoint from any other system we consider in this proof. Using the same construction as in the proof of \cref{lemma:revoptimal}, we can use Landauer-Carnot engines, whose Landauer boxes are also chosen disjoint from any other system we consider in this proof, to construct a process $p$ that is cyclic on these reservoirs and does not perform any work on $R$. The resulting process $p$ is local on $SCR$, with $C$ consisting of these reservoirs and the Landauer boxes, and fulfils the conditions of the theorem.

    We now prove there is a reversible process that attains the maximal value of the quantity $D(p) \coloneqq \sum_{B \in \mathcal B} \frac{ -\W B {SC} p  }{k_B\  \T B R}$. Let $p' \in \mathcal{P}_{SC'R}$ be a not necessarily reversible process fulfilling the conditions in the theorem. Using the construction above, we can choose the reversible process $p \in \mathcal{P}_{SCR}$ such that its catalyst $C$ is disjoint from $C'$. Assume that 
    $\sum_{B \in \mathcal B} \frac{ \W B {SC} p  }{k_B\  \T B R} > \sum_{B \in \mathcal B} \frac{ \W B {SC'} {p'}  }{k_B\  \T B R}$. Then we can consider the concatenation $q' = p^{-1} \circ p'$. This process is cyclic on $SCC'$ and fulfils 
    \begin{equation}
        \sum_{B \in \mathcal B} \frac{ \W B {SCC'} {q'}  }{k_B\  \T B R} < 0.
    \end{equation}
    This contradicts the generalised second law, \cref{theorem:second_law}. Therefore, $D(p) \geq D(p')$.

    As in the proof of \cref{lemma:bound_landauer_potential}, we use Landauer boxes $L_1,\dots,L_N$, disjoint from any other system we consider in this proof, one for each of the $N$ conserved charges with $\W{B}{SC}{p} \neq 0$ other than a fixed charge $B^*$, and the reservoir $R$ to convert the work expended during the process $p$ of different charges to a single charge $B^*$ during a process $q$. These boxes exist, as the theory is Landauer-scalable. By the same argument as in the proof of \cref{lemma:bound_landauer_potential}, we find that we then need to expend 
    \begin{equation}
        W^{B^*} = \W{B^*}{SRCL_1 \dots L_N}{q\circ p} = k_{B^*}\T{B^*}{R}\sum_{B\in \mathcal B} \frac{\W{B}{SC}{p}}{k_B \T{B}{R}}
    \end{equation}
    amount of work of the charge $B^{*}$ when we consider the total process $q\circ p$. To make the total process work-neutral, we finally perform a Landauer process or its reverse on an appropriately sized Landauer box $L$ that is disjoint from any other system considered in this proof. As we saw in the proof of \cref{lemma:bound_landauer_potential}, the size of this box is $\Delta S(L) = \frac{|W^{B^*}|}{k_{B^*}\T {B^*}{R}}$. If $W^{B^*} = 0$, we instead extend the process with $i_{\source{}}$ on a Landauer box $L$. By \cref{lemma:revoptimal}, this process attains the maximum in \cref{def:landauer_free_potential}, as it is composed of reversible processes. Therefore, we find that 
    \begin{equation}
         \A SR {\sigma_S}{\rho_S} = - \mathrm{sign}(W^{B^*}) \Delta S(L) = 
    \frac{-W^{B^*}}{k_{B^*} \T{B^*}{R}} = \sum_{B\in \mathcal B} \frac{-\W{B}{SC}{p}}{k_B \T{B}{R}}.
    \end{equation}
    The value $D(p)$ is thus the same for every reversible process. Thus, every such process achieves the maximum.
\end{proof}

\lemmaentropytempindependent*

\begin{proof}
    Let $R$ and $R'$ be two reservoirs with temperatures $\{ \T B R\}_{B \in \mathcal B}$ and $\{ \T B {R'}\}_{B \in \mathcal B}$ respectively. 
    
    Let $p \in \mathcal P_{SCR}$, $p' \in \mathcal P_{SC'R'}$ be reversible processes as in the proof of \cref{lemma:landauer_potential_work} to calculate the Landauer potential from $\sigma$ to $\rho$ in the presence of $R$ and of $R'$, respectively, and such that the catalysts $C$ and $C'$ are disjoint from each other and from both reservoirs. 
    Using \cref{lemma:landauer_potential_work} for $p$ we find
    \begin{equation}
        \A SR {\sigma}{\rho} = \sum_{B \in \mathcal B} \frac{ -\W B {SC} p  }{k_B\  \T B R}.
    \end{equation}
    Therefore, the entropy difference between these two states is 
    \begin{equation}
        \DEntR S{R}(\sigma \to \rho) = \sum_{B \in \mathcal B} \frac{-\W B {SC} p+(\U B S  {\rho_S}  -\U B S  {\sigma_S}) }{k_B\  \T B R} = \sum_{B \in \mathcal B} \frac{\Q B {SC} p}{k_B\  \T B R}.
    \end{equation}
    Analogously, for $p'$ and $R'$ we find 
    \begin{equation}
        \DEntR S{R'}(\sigma \to \rho) = \sum_{B \in \mathcal B} \frac{\Q B {SC'} {p'}}{k_B\  \T B {R'}}.
    \end{equation}
    Subtracting the two results from each other, we find
    \begin{align}
        \DEntR S{R}(\sigma \to \rho) -\DEntR S{R'}(\sigma \to \rho) &= \sum_{B \in \mathcal B} \bigg( \frac{\Q B {SC} p}{k_B\  \T B R} - \frac{\Q B {SC'} {p'}}{k_B\  \T B {R'}} \bigg) \nonumber \\
        &= \sum_{B \in \mathcal B} \bigg( \frac{\Q B {SC} p}{k_B\  \T B R} + \frac{\Q B {SC'} {(p')^{-1}}}{k_B\  \T B {R'}} \bigg).
    \end{align}
    We can apply the Clausius theorem to $(p')^{-1}, p$, with suitable trivial extensions, the system $SCC'$ and the reservoirs $R,R'$, which implies that 
    $\DEntR {S}{R}(\sigma \to \rho) - \DEntR S{R'}(\sigma \to \rho)= 0$.

    Now let us show that for any states $\sigma, \rho, \rho'$ it holds that 
    \begin{equation}
        \DEntR S{R}(\sigma \to \rho) = \DEntR S{R}(\sigma \to \rho') + \DEntR S{R}(\rho' \to \rho).
    \end{equation}
    Let $p_{\sigma \to \rho'} \in \mathcal P_{SCR}$, $p_{\rho' \to \rho} \in \mathcal P_{SC'R}$ be reversible processes as in \cref{lemma:landauer_potential_work} with the catalysts chosen disjointly from each other to calculate the Landauer potentials $\A SR {\sigma}{\rho'}$ and $\A SR {\rho'}{\rho}$, respectively. Then $q = p_{\rho' \to \rho} \circ p_{\sigma \to \rho'} \in \mathcal P_{SCC'R}$ is a reversible process with initial state $\sigma$ and final state $\rho$, so it satisfies the conditions of \cref{lemma:landauer_potential_work}, so in particular it follows that 
    \begin{equation}
        \A SR {\sigma}{\rho} = \sum_{B \in \mathcal B} \frac{ -\W B {SCC'} q  }{k_B\  \T B R},
    \end{equation}
    and by the analogous argument as before 
    \begin{align}
        \DEntR S{R}(\sigma \to \rho) &= \sum_{B \in \mathcal B} \frac{\Q B {SCC'} {q}}{k_B\  \T B R} \\
        &= \sum_{B \in \mathcal B} \frac{\Q B {SC} {p_{\sigma \to \rho'}}}{k_B\  \T B R} + \sum_{B \in \mathcal B} \frac{\Q B {SC'} {p_{\rho' \to \rho}}}{k_B\  \T B R} \\
        &= \DEntR S{R}(\sigma \to \rho') + \DEntR S{R}(\rho' \to \rho).
    \end{align}
\end{proof}

\lemmaentropytraditional*
\begin{proof}
    As $p'$ in \cref{def:entropy_processes} is reversible, we can use \cref{lemma:landauer_potential_work} to calculate 
    \begin{equation}
        \A SR {\sigma}{\rho} = \sum_{B \in \mathcal B} \frac{ -\W B {SC} {p'}  }{k_B\  \T B R}.
    \end{equation}
    Therefore, the entropy difference between these two states is 
    \begin{align}
        S_S(\rho) - S_S(\sigma) &= \Delta \EntR SR {\sigma \to \rho}  \\
        &= \sum_{B \in \mathcal B} \frac{-\W B {SC} {p'}+(\U B S  {\rho_S}  -\U B S  {\sigma_S}) }{k_B\  \T B R} \\
        &= \sum_{B \in \mathcal B} \frac{\Q B {SC} {p'}}{k_B\  \T B R}.
    \end{align}
    As $p'$ is local on $SRC$ it holds
    \begin{equation}
       S_S(\rho) - S_S(\sigma) = \sum_{B \in \mathcal B} \frac{-\Q B {R} {p'}}{k_B\  \T B R}  = \Delta S_S(p).
    \end{equation}
    The left-hand side does not depend on $p'$, so $\Delta S_S(p)$ does not depend on $p'$.

    To show that the process entropy is non-negative, note that it follows from \cref{lemma:entropy_independent,lemma:bound_landauer_potential} that 
    \begin{align}
        \Delta S_S(p) &=  S_S(\rho) - S_S(\sigma) = \Delta \EntR SR {\sigma \to \rho} \nonumber \\
        &= \A SR {\sigma_S}{\rho_S} -\left( \sum_{B \in \mathcal B} \frac{\U B S  {\sigma_S} -\U B S  {\rho_S}  } {k_B \ \T B R}  \right) \geq 0,
    \end{align}
    with equality if $p$ is reversible.
\end{proof}

 \begin{restatable}[One reservoir is enough]{theorem}{thmonereservoir} 
\label{thm:one_reservoir_to_rule_them_all}
    Let $p \in \mathcal P_{S R_1\dots R_N}$ be a process local on a system $S$ and $\mathcal{B}_i$-reservoirs $R_1,\dots, R_N$ such that $S$ is disjoint from all $R_i$, the reservoirs $R_i$ are pairwise disjoint, and $p$ performs no work on any of the $R_i$. 
    
    In a Carnot-scalable theory, for any charge $B^* \in \mathcal B$ and $B^*$-reservoir $R$ disjoint from $R_1,\dots, R_N$ and $S$, there exists a reversible process $q \in \mathcal P_{R R_1  \dots R_N A }$ on the reservoirs and an auxiliary system $A$, such that the concatenation $q \circ p \in \mathcal{P}_{SRC}$ is cyclic on the catalyst  $C= R_1 \cup \dots \cup R_N \cup A $ and satisfies 
\begin{align}
    \sum_{i=1}^N \sum_{B \in \mathcal B_i} \frac{\Q B {R_i} {p}}{k_B\ \T B {R_i}} = \frac{\Q {B^*} {R} {q\circ p}}{k_{B^{*}}\ \T {B^*} {R}}.
\end{align}
    Note that the concatenated process implements the same state transformation in $S$ as $p$ and  preserves the local heat and work flows, $\Q {B} S {p} = \Q {B} S {q\circ p}$  and $\W {B} S {p} = \W {B} S {q\circ p}$ for all  charges $B\in \mathcal B$.
\end{restatable}

\begin{proof}
    As the theory is Carnot-scalable, we can find for each reservoir $R_i$ Carnot engines $S^{B_1}_i,\dots,S^{B_{|\mathcal{B}_i|}}_i$ that are pairwise disjoint and disjoint from all other systems considered in this proof and Carnot processes (or an identity process if $p$ does not exchange any $B_j$-heat with $R_i$) $q^{B_1}_i \in \mathcal{P}^{B_1B^*}_{S^{B_1}_iRR_i}, \dots, q^{B_{|\mathcal{B}_i|}}_i \in \mathcal{P}^{B_{|\mathcal{B}_i|}B^*}_{S^{B_{|\mathcal{B}_i|}}_iRR_i}$ such that each process $q^{B_j}_i$ exchanges one charge $B^*$ with $R$ and the concatenation of all of these processes $q$ satisfies that $q \circ p$ is cyclic on $R_1 \dots R_N$. 

    As $q \circ p$ is cyclic on $R_i$ and $\W B {R_i} {p} = 0$, it holds that 
    $\Q {B} {R_i}{p} = -\Q {B} {R_i}{q}$. From the reversibility of the Carnot process it follows that 
    \begin{equation}
        \frac{\Q {B} {R_i}{p}}{k_B \T B {R_i}}
        =  \frac{-\Q {B} {R_i}{q}}{k_B \T B {R_i}}
        = \frac{\Q {B^*} {R}{q^{B}_{i}}}{k_{B^*} \T {B^*} {R}}.
    \end{equation}
    Summing over $i$ and $B$ and using the additivity of heat under concatenation gives the desired result.
\end{proof}

\subsection{\texorpdfstring{$S$-$\vec T$}{S-T} diagrams}

\lemmaSTdiag*

\begin{proof}
    If there is no heat flow to the reservoir, that is, for all $B \in \mathcal{B}$ we have $\Q B R p = 0$, and if the process performs no work on $R$, then by simplicity of $R$ the process is cyclic on $R$. Extending the process $p$ trivially to a universal heat reservoir, it follows from \cref{def:entropy_processes} that it does not change the entropy of $S$, by \cref{thm:entropy_traditional}.

    If there is $B$-heat flow to the reservoir, and it is a reversible process, then the end state in $S$ is also at the same $B$-temperature, by definition of operational temperature, since $\final p S = \initial {p^{-1}} S$, and $p^{-1}$ is also an elementary, reversible isothermal process with a reservoir of the same temperature.
    Additionally, if there is heat flow of more than one charge, $B$ and $B'$, then neither temperature changes, i.e., $\T B {\initial{p}{S}} = \T B {\final{p}{S}}$ and $\T {B'} {\initial{p}{S}} = \T {B'} {\final{p}{S}}$, by definition of operational temperature. 
\end{proof}

\diffheat*

\begin{proof}
    The heat flowing into the system during a process is additive under process concatenation by \cref{lemma:additivity}, so it suffices to prove the statement for any elementary process satisfying the assumptions of the theorem. To such a process, we can apply \cref{lemma:qs_ST_diag}. 
    
    If $\Q B {R_i} p = 0$, then by \cref{lemma:no_heat_local_processes,lemma:additivity}, $\Q B S p = - \Q B {R_i} p = 0$, and by \cref{lemma:qs_ST_diag}, also $\int_{\gamma_p} T \, \mathrm{d}S = 0$. 
    
    If on the other hand there is some non-trivial heat flow into a reservoir $R_i$, then by \cref{lemma:landauer_potential_work,def:entropy,def:state_entropy} and because $p$ is reversible and performs no work on $R_i$ we have that $\Q B S p = k_B \T B {R_i} \left(S(\final{p}{S}) - S(\initial{p}{S})\right)$. Moreover, as the initial and final states are thermal states, we have $\T B {R_i} = \T B {\final{p}{S}} = \T B {\initial{p}{S}}$. In particular, the temperature is constant along the straight line $\gamma_p$, so 
    \begin{equation}
      k_B \int_{\gamma_p} T \, \mathrm{d}S = k_B \T B {\final{p}{S}} \left(S(\final{p}{S}) - S(\initial{p}{S})\right) = \Q B S p.
    \end{equation}

    If the process $p$ is cyclic on $S$, then 
    \begin{equation}
        0= \Delta \U B S p  = \Q B S p + \W B S p \quad \iff \quad  \W B S p = -\Q B S p = - k_B \int_{\gamma_p} T \, \mathrm{d}S.
    \end{equation}
\end{proof}

\subsection{Recovering the usual differential forms}

As in \cref{sec:continuous}, we choose the temperature of the reference reservoirs such that $k_B = 1$ for all charges $B$ in the proofs of this subsection.

\quasistaticwork*

\begin{proof}
    This result follows directly from the additivity of work under concatenation of processes, as defined in \cref{pos:work}.
\end{proof}

\differentialheatTdS*

\begin{proof}
    Let us check the properties required by \cref{def:differential_heat_work}.
    \begin{enumerate}
        \item 
    The first property is satisfied as a consequence of \cref{thm:diff_heat},
    \begin{align}
        \int_{\gamma_{p}} T \, \mathrm{d}S &=  \Q {} A p.
    \end{align}
    
    \item If $p$ is local on $A$, then by \cref{lemma:qs_ST_diag} the curve $\gamma_p$ will be parallel to the $T$ axis, so every sub-curve $\gamma_p'$ of $\gamma_p$ is also parallel to the $T$ axis and thus
    \begin{align}
        \int_{\gamma_{p}'} T \, \mathrm{d}S &=  0.
    \end{align}
    \end{enumerate}
\end{proof}

\xdY*

\begin{proof}
    Note that with the choice of $\delta Q_A(p) = T \, \mathrm{d}S$ the work $\delta W_A(p)$ is independent of which elementary reversible process $p \in \mathcal{P}_A \cup \mathcal{P}_{AR}$ is chosen and also independent of the reservoir~$R$. For any such process $p$ the differential work $\delta W_A(p)$ is given by $\delta W_A(p) = \mathrm{d} U_A - T \, \mathrm{d}S$ with its domain restricted to the tangent spaces at the points of $\gamma_p$. So we define $\delta W_A \coloneqq \mathrm{d} U_A - T \, \mathrm{d}S$.

    Note that as we are in two dimensions $\mathrm{d}(\delta W_A) \wedge \delta W_A = 0$ and $\delta W_A \neq 0$, so we can apply Frobenius' theorem~\cite[Theorem B.3.2]{wald1984general}, which implies that there is a neighbourhood $\Gamma$ and a smooth integrating factor $x^{-1}: \Gamma \to \mathbbm{R}$ of $\delta W_A$ such that $x^{-1} \delta W_A = \mathrm{d}Y$ for some smooth function $Y$ defined in the neighbourhood~$\Gamma$. 
\end{proof}

\MaxwellRelations*

\begin{proof}
    As $(S,T) \mapsto (S,Y)$ is smooth and injective with a smooth inverse, we can express the internal energy $U_A$ as a smooth function of $(S,Y)$ instead of $(S,T)$. Thus it holds that 
    \begin{equation}
        \mathrm{d}U_A = \left.\frac{\partial U_A}{\partial S}\right|_{Y} \, \mathrm{d}S + \left.\frac{\partial U_A}{\partial Y}\right|_{S} \, \mathrm{d}Y.
    \end{equation}
    But it must also hold that 
    \begin{equation}
        \mathrm{d}U_A = T \, \mathrm{d}S + x \, \mathrm{d}Y,
    \end{equation}
    so by comparison of coefficients, we find that 
    \begin{equation}
        \left.\frac{\partial U_A}{\partial S}\right|_{Y} = T \quad \text{and} \quad \left.\frac{\partial U_A}{\partial Y}\right|_{S} = x.
    \end{equation}
    Furthermore, from  
    \begin{equation}
        \frac{\partial^2 U_A}{\partial S \partial Y} =\frac{\partial^2 U_A}{\partial Y \partial S},
    \end{equation}
    we find the Maxwell relation
    \begin{equation}
        \left.\frac{\partial T}{\partial Y}\right|_{S} = \left.\frac{\partial x}{\partial S}\right|_{Y}.
    \end{equation}
\end{proof}

\DiffHeatOneType*

\begin{proof}
    Let us check the properties required by \cref{def:differential_heat_work}.

    \begin{enumerate}
        \item For $B \neq E$, no work is done on $A$, so for any such process 
        \begin{equation}
            Q_A^B(p) = U^B_A(\final{p}{A}) - U_A^B(\initial{p}{A}) = \int_{\gamma_p} \mathrm{d}U_A^B = \int_{\gamma_p} \delta Q_A^B.
        \end{equation}
        
        For the conserved charge $E$, we first consider an elementary process $p$ with $Q_A^E(p) \neq 0$ and use that the entropy difference between the initial and final state is given by
        \begin{equation}
            S_A(\final{p}{A}) - S_A(\initial{p}{A}) = \sum_{B \in \mathcal{B}} \frac{Q_A^B(p)}{T^B(R)},
        \end{equation}
        where $T^B(R)$ are the temperatures of the reservoir, and we used \cref{lemma:landauer_potential_work,def:entropy,def:state_entropy}, as $p$ is reversible and performs no work on the reservoir.
        
        For $E$ and for the charges $B \neq E$ where there is non-trivial heat flow, the temperatures are constant along $\gamma_p$ by \cref{lemma:qs_ST_diag} and correspond to the temperatures of the reservoir. For the charges $B \neq E$ with $Q_A^B(p) = 0$, the internal charge $U_A^B$ is constant along $\gamma_p$ by the first condition of the theorem, so these charges contribute neither to the sums nor to the integrals below. Together with the above observation, we find
        \begin{equation}
            S_A(\final{p}{A}) - S_A(\initial{p}{A}) = \sum_{B \in \mathcal{B} \setminus \{E\}} \frac{\int_{\gamma_p} \mathrm{d}U_A^B}{T^B}  + \frac{Q_A^E(p)}{T^E}.
        \end{equation}
        Rearranging this equation for $Q_A^E(p)$ we find
        \begin{align}
            Q_A^E(p) &= T^{E}\left(S_A(\final{p}{A}) - S_A(\initial{p}{A})\right) - T^{E} \sum_{B \in \mathcal{B} \setminus \{E\}} \frac{\int_{\gamma_p} \mathrm{d}U_A^B}{T^B} \\
            &= T^{E}\left(\int_{\gamma_p} \mathrm{d}S\right) -\int_{\gamma_p}  \sum_{B \in \mathcal{B} \setminus \{E\}} \mathrm{d}U_A^B \frac{T^{E}}{T^B},
        \end{align}
        as desired. 
        
        Let us now consider a process where $Q_A^E(p) = 0$. Then by the second condition of the theorem the one-form $T^E \, \mathrm{d}S - \sum_{B \neq E} \frac{T^E}{T^B} \, \mathrm{d}U_A^B$ vanishes along $\gamma_p$, so its integral over $\gamma_p$ is zero and equals $Q_A^E(p)$, which is zero by assumption.

        \item  For $B \neq E$, no work is done, and if the process is local on $A$, no heat flows. Therefore, by the first condition of the theorem, $\mathrm{d}U_A^B = 0$ along $\gamma_p$, so also $\delta Q_A^B = 0$.

        For $B = E$, we have $\delta \Q E A p = T^E \, \mathrm{d}S$, as $\mathrm{d}U_A^{B'} = 0$ for $B' \neq E$. But as the process $p$ is reversible, the initial state's entropy equals the final state's entropy, and as $\gamma_p$ is a straight line, $S$ is constant along $\gamma_p$. Therefore, for any reversible process $p$ that is local on $A$ and any segment $\gamma' \subseteq \gamma_p$, we find that
        \begin{equation}
            \int_{\gamma'} \delta \Q E A p = 0.
        \end{equation}
    \end{enumerate}
\end{proof}

%-------Bibliography---------
\newpage
\bibliographystyle{unsrtnat}

\bibliography{bibliography}

\end{document}